\documentclass[11pt]{article}
\usepackage{fullpage}

\usepackage{comment,amsfonts,amsmath,amsthm,amssymb,graphicx,%algorithm,
            algorithmic,mathtools,tablefootnote,multirow,bbm, caption}

\usepackage[colorlinks,linkcolor=blue,filecolor=blue,citecolor=blue,urlcolor
=blue,pdfstartview=FitH,linktocpage=true]{hyperref}

\newtheorem*{theorem*}{Theorem}
\newtheorem{theorem}{Theorem}
\newtheorem*{definition*}{Definition}
\newtheorem{definition}{Definition}
\newtheorem*{lemma*}{Lemma}
\newtheorem{lemma}{Lemma}
\newtheorem*{claim*}{Claim}
\newtheorem{claim}{Claim}
\newtheorem*{corollary*}{Corollary}
\newtheorem{corollary}{Corollary}
\newtheorem{remark}{Remark}
\newtheorem{fact}[theorem]{Fact}
\newtheorem*{fact*}{Fact}

\newtheorem{observation}{Observation}
\newtheorem{question}{Open Question}

\begin{document}
\title{Near-Optimal Almost-Ramsey Spanning Tree Covers, via Layered Clusterings\footnote{A preliminary draft}}

\author{Michael Elkin\footnote{Ben-Gurion University of the Negev, Beer-Sheva, Israel. elkinm@bgu.ac.il}, Idan Shabat\footnote{Ben-Gurion University of the Negev, Beer-Sheva, Israel. shabati@post.bgu.ac.il}{\let\thefootnote\relax\footnote{{Supported by Lynn and William Frankel Center for Computer Sciences and ISF grant 3413/25.}}
}
}
\date{}
\maketitle

\pagenumbering{gobble}

\begin{abstract}
Given an $n$-vertex undirected weighted graph $G=(V,E)$, a {\em spanning tree cover} $\tau$ with stretch $\alpha$ for $G$ is a set of $s$ spanning trees, that satisfies that for every $u,v \in V$, there exists a tree $T \in \tau$ with
$d_T(u,v) \le \alpha \cdot d_G(u,v)$. The parameter $\alpha$ is  the {\em stretch} of the cover and $s$ is its {\em size}. 

Spanning tree covers are a fundamental metric construct with numerous important applications. However, the currently best-known stretch-size tradeoffs for them fail to provide constant stretch (with sublinear size). Specifically, for general graphs the state-of-the-art tradeoff is due to Abraham et al. \cite{ACEFN20}: they devised a Ramsey spanning tree cover with stretch $O(k \cdot \log\log n)$ and size $O(k \cdot n^{1/k})$. For genus-$g$ graphs, 
there are spanning tree covers with stretch $O(k \log\log g)$ and size $O(k \cdot g^{1/k} \cdot \log^2 n)$, and for $K_r$-minor-free graphs there are spanning tree covers with stretch $O(k \cdot \log\log r)$ and size $O(k r^{2+1/k} \cdot \log^2 n)$ \cite{ES26}. (There are also spanning tree covers with size at least linear in $g$ or polynomial in $r$ with high exponent that achieve stretch $1+\epsilon$.)

We provide spanning tree covers for general graphs with almost-optimal stretch $(2k+\epsilon)$ and size $O_\epsilon(n^{1/k}) \log^{O(1)} n$, for genus-$g$ graphs with stretch $(4k-2 + \epsilon)$ and size $O_\epsilon(k^2 g^{1/k} \log^2 n)$, and for $K_r$-minor-free graphs with stretch $O(k)$ and size $O(k \cdot r^{2+1/k} \cdot \log^2 n)$. We also devise spanning tree covers that exhibit similar tradeoffs for doubling graphs and graphs with bounded highway dimension.

It is well-known \cite{BLMN04} that path-separable graphs, such as genus-$g$ or $K_r$-minor-free graphs, do not admit Ramsey tree covers with stretch-size tradeoffs comparable  to their non-Ramsey counterparts. On the other hand, Ramsey tree covers are much more convenient than non-Ramsey ones for numerous applications, such as routing schemes and distance oracles. To alleviate this issue we introduce and develop {\em almost-Ramsey}
spanning tree covers both for general graphs, and for various restricted graph families. We derive from them significantly improved path-reporting distance oracles and routing schemes for numerous graph families.

Our results rely on a simple yet very powerful equivalence between tree covers and layered clusterings, that we discover and explore in this paper. Specifically, there are reductions in both directions: given a layered (strong) neighborhood cover, one can get a (spanning) almost-Ramsey tree cover with similar parameters, and given a (spanning) almost-Ramsey tree cover, one can obtain a layered (strong) neighborhood cover with similar parameters.

\end{abstract}

\newpage
\tableofcontents
\newpage

\pagenumbering{arabic}
\setcounter{page}{1}

\section{Introduction}

\subsection{Tree Covers}

Given an $n$-vertex undirected weighted graph $G=(V,E,w)$, with a positive weight function $w:E\rightarrow\mathbb{R}_{+}$, a collection $\mathcal{T}$ of spanning trees of $G$ is said to be a \textit{spanning tree cover} with stretch $\alpha$ (for some $\alpha\geq1$), if for every vertex pair $u,v\in V$, there exists a tree $T\in\mathcal{T}$ with
\[d_T(u,v)\leq\alpha\cdot d_G(u,v)~.\]

Devising spanning tree covers with small stretch an \textit{size} (i.e., number of trees) for various graph families is a subject of intensive research \cite{GKR04,ACEFN20,CCLMST23,CCLMST24,ES26}.
A common relaxation of this problem is \textit{non-spanning tree covers}. In this variant the trees $T\in\mathcal{T}$ may use edges that do not belong to the original graph $G$, but they are required to be dominating (i.e., for every $u,v\in V$, $d_G(u,v)\leq d_T(u,v)$). This variant of the problem is also extremely well-studied \cite{BLMN04,MN06,NT12,ACEFN20,BFN22,CCLMST23,CCLMST24,ES26}.

Yet another common variant of this problem is \textit{HST covers}, or \textit{ultrametric covers} \cite{BLMN04,MN06,NT12,ACEFN20,BFN22,FL22,ES26}. Here, each tree $T\in\mathcal{T}$ is required to be an HST (equivalently, an ultrametric; see Definition \ref{def:HST} and Fact \ref{fact:UM<->HST}), but it is allowed to use Steiner vertices that are not present in $G$. We will also distinguish between \textit{strong HSTs} and \textit{weak HSTs}. An HST can be viewed as a laminar family of partitions, in which each node of the HST corresponds to a cluster in one of the partitions. The label of the node $v_C$ in the HST that corresponds to a cluster $C$ is an upper bound on either its strong or weak diameter\footnote{For a cluster $C\subseteq V$, its \textit{weak diameter} is $\max_{u,v\in C}d_G(u,v)$, while its \textit{strong diameter} is $\max_{u,v\in C}d_{G[C]}(u,v)$.}. An HST in which the label of each node is an upper bound on its strong (respectively, weak) diameter is called a \textit{strong} (resp., \textit{weak}) HST, and an HST cover in which all HSTs are strong (resp., weak) is called a \textit{strong} (resp., \textit{weak}) HST cover.

Another very important variant, that is useful for many applications, is that of \textit{Ramsey tree covers} \cite{BLMN04,MN06,NT12,ACEFN20,BFN22}. In this variant the tree cover $\mathcal{T}$ needs to satisfy a stronger property: for every vertex $v\in V$ there should be a tree $T\in\mathcal{T}$ such that for every $u\in V$, we have $d_T(u,v)\leq\alpha\cdot d_G(u,v)$ (the tree $T$ is called the \textit{home tree} of $v$ in $\mathcal{T}$).

\subsubsection{State-of-the-art Spanning Tree Covers for General Graphs}

Despite the long history of extensive research, many fundamental problems in the context of \textit{spanning} tree covers are currently wide open. Specifically, for general graphs Abraham et al. \cite{ACEFN20} devised a construction of Ramsey spanning tree covers with stretch $O(k\log\log n)$ (for any positive integer parameter $k\geq1$) and size $O(kn^{\frac{1}{k}})$. 
Following the statement of their result they wrote:
\\
\\
``{\em Until now even the following weaker question was open: does there exist a
spanner which is a union of a sublinear in n number of trees, such that every pair of vertices has a
low stretch path in one of these trees.
}''
\\
\\
Note, however, that the stretch in the result of \cite{ACEFN20} is never constant (it is always $\Omega(\log\log n)$). The factor of $\log\log n$ in \cite{ACEFN20} is inherited from the petal decompositions of \cite{AN12}. The latter is a complex tool used by \cite{AN12} (see also \cite{EEST05, ABN08} for earlier related constructions) to build spanning trees with average stretch $O(\log n\cdot\log\log n)$. It is a notoriously hard open question whether this factor can be eliminated either in the context of spanning tree covers or of low-stretch spanning trees.

\begin{question} \label{question:EliminateLogLog}
    Can one eliminate the factor of $O(\log\log n)$ in the context of spanning tree covers? In other words, do spanning tree covers for general graphs with {\em constant} stretch  and sublinear size in $n$ exist?
    %$\tilde{O}(n^{\frac{1}{k}})$
    %\footnote{$\tilde{O}$-notation in this paper hides polylogarithmic factor in $n$.} exist?
\end{question}

We remark that even for \textit{non-spanning} tree covers, the state-of-the-art bound for general graphs leaves much to desire. Specifically, for a long time it was a corollary of the state-of-the-art Ramsey HST cover due to Naor and Tao \cite{NT12}. They showed that any $n$-point metric $X$ contains a subset $Y$ of $\Omega(n^{1-\frac{1}{k}})$ points that embeds into an ultrametric $\rho_Y$ with stretch at most $2ek$. To obtain an HST cover from their result, one extends the ultrametric $\rho_Y$ from $Y$ to the entire metric $X$, guaranteeing stretch $O(k)$ to all pairs of points in $X\times Y$ (this step loses a factor of $6$, via Lemma 4.1 from \cite{MN06}). By extracting such subsets for $O(kn^{\frac{1}{k}})$ times, one obtains an HST cover with stretch $12ek$ and size $O(kn^{\frac{1}{k}})$. This bound was lately improved by \cite{FL22}, albeit for weak HST covers. Specifically, Filtser and Le \cite{FL22} devised a weak HST cover with similar size $O(n^{\frac{1}{k}} \cdot  \log n \cdot  {{k^2} \over \epsilon} \cdot \log {k \over \epsilon})$ and stretch $2k+\epsilon$, for any pair of parameters $\epsilon>0$ and $k=1,2,\ldots$. For non-spanning tree covers the state-of-the-art bound for general graphs is obtained by converting each HST in the HST cover of \cite{FL22} into a (dominating) tree (that contains no Steiner points). This step is done via Gupta's transformation \cite{Gupta01}, that loses a factor of $8$ in the stretch. Hence, the state-of-the-art construction of non-spanning tree covers for general graphs provides stretch $16k+\epsilon$ with size $\tilde{O}(n^{\frac{1}{k}})$. This leads to the following open question.

\begin{question} \label{question:SmallStretch}
    Do general graphs admit tree covers with stretch close to $2k-1$ and size $\tilde{O}(n^{\frac{1}{k}})$?
\end{question}

We note that by Erd\H{o}s girth conjecture, one cannot have stretch less than $2k-1$ with tree covers of size $\tilde{O}(n^{\frac{1}{k}})$.

\subsubsection{State-of-the-art Spanning Tree Covers for Restricted Graphs Families}

Spanning tree covers were also extensively studied in various restricted graph families \cite{GKR04,BFN22,CCLMST23,CCLMST24,ES26}. Most notable, in their  pioneering work, Gupta et al. \cite{GKR04} devised a spanning tree cover for $p$-path-separable graphs with stretch $3$ and size $O(p\log n)$. \textit{$p$-path-separable} graphs are graphs that admit a balanced recursive path-separator with at most $p$ paths (see Definition \ref{def:PathSeparable}). There are a number of variants of this notion. The more restricted one is \textit{strongly $p$-path-separable} graphs, which is still wide enough to contain genus-$g$ graphs and $s$-vertex-separable graphs. The most general one is that of \textit{weakly $(\ell,\pi)$-path-separable} graphs, that contains the extremely well-studied family of $K_r$-minor-free graphs.

Bartal et al. \cite{BFN22} devised a non-spanning tree cover for $p$-path-separable graphs with stretch $1+\epsilon$ and size $O\left(p\cdot\frac{\log^2n}{\epsilon^2}\right)$. Recently, Elkin and Shabat \cite{ES26} improved this bound by devising a \textit{spanning} tree cover with the same stretch and size $O\left(p\cdot\frac{\log^2 n}{\epsilon}\right)$. They also devised a trade-off: for strongly $p$-path-separable graphs, and for any $k=1,2,\ldots$, they provided a stretch-$O(k\log\log p)$ spanning tree cover with size $O(kp^{\frac{1}{k}}\cdot\log^2n)$. The factor $O(\log\log p)$ in their construction is also inherited from the construction of Ramsey spanning tree covers of \cite{ACEFN20}, which is invoked as a black-box within \cite{ES26}. This leads to the following open problem.

\begin{question} \label{question:SublinearSize}
    Are there spanning tree covers for strongly $p$-path-separable graphs with {\em constant} stretch and size sublinear in $p$?
\end{question}

Tree covers were also extensively studied in doubling graphs and metrics \cite{CCLST25,LLS+25}. Most notably Chang et al. \cite{CCLST25} devised a $(1+\epsilon)$-stretch spanning tree cover with $\epsilon^{-\tilde{O}(\lambda)}$ trees, for graphs with doubling dimension $\lambda$. A number of earlier works devised non-spanning tree covers for this graph family. In particular, Bartal et al. \cite{BFN22}, improving and generalizing a result of \cite{CGMZ16}, constructed a non-spanning tree cover and an HST cover with stretch $O(k)$ and size $O(D^{\frac{1}{k}}\cdot\lambda\cdot\log k)$, where $D=2^\lambda$ is the doubling parameter\footnote{In the literature this is typically called ``doubling constant''. We view this parameter, however, as super-constant, and thus call it ``doubling parameter'' rather than doubling constant.}.

Feldman and Filtser \cite{FF26} recently studied tree covers in graphs with (functional) highway dimension\footnote{See Definition \ref{def:FunctionalHighway}; a graph $G$ has a (functional) highway dimension $h$, for a function $h:\mathbb{R}_{+}\rightarrow\mathbb{N}\cup\{\infty\}$, if for every $\epsilon>0$, $\Delta>0$, and $v\in V$, there exists a hitting subset $H_\epsilon\subseteq V$ with $|H_\epsilon|\leq h(\epsilon)$ vertices, such that for any vertex pair $x,y$ inside a $(4+O(\epsilon))\Delta$-ball $B$ around $v$ in $G$ with $d_G(x,y)>\Delta$ and such that there is a $(1+\epsilon)$-approximate shortest $x$-$y$ path which is contained in $B$, some $(1+\epsilon)$-approximate shortest $x$-$y$ path intersects $H_{\epsilon}$.} $h$. They showed that such graphs admit stretch-$(1+\epsilon)$ non-spanning tree covers with size $O\left(h(\epsilon)\cdot\frac{1}{\epsilon}\log\frac{1}{\epsilon}\right)$. However, to the best of our knowledge, no spanning tree cover is known for this graph family.

\subsection{Our Contribution}

\subsubsection{General Graphs}

In this paper we devise a very simple general method for building both spanning and non-spanning tree covers, as well as strong HST covers. Our method leads to numerous constructions of (spanning and non-spanning) tree covers and HST covers, both for general graphs and for restricted graph families.

For general graphs, we answer in the affirmative both Open Question \ref{question:EliminateLogLog} and Open Question \ref{question:SmallStretch}.

\begin{theorem}[See Theorem \ref{thm:TreeCoversForGeneralGraphs} for more details] \label{thm:IntroTreeCoversForGeneralGraphs}
    For any $k=1,2,\ldots$ and $\epsilon>0$, every $n$-vertex undirected weighted graph admits a $(2+\epsilon)k$-stretch \textbf{spanning} tree cover, and a \textbf{strong} HST cover with the same stretch, both with size $O(n^{\frac{1}{k}}\cdot\frac{\log^2n}{\epsilon})$.
\end{theorem}

Recall that the previous state-of-the-art spanning tree cover with size $\tilde{O}(n^{\frac{1}{k}})$ (specifically, $O(kn^{\frac{1}{k}})$) has stretch $O(k\log\log n)$ \cite{ACEFN20}. Our spanning tree cover not only eliminates the factor $O(\log\log n)$, but it actually achieves a near-optimal stretch (as Erd\H{o}s girth conjecture stipulates that it cannot be smaller than $2k-1$). Rescaling $\epsilon'=\frac{\epsilon}{k}$, we can have here $(2k+\epsilon)$-stretch spanning tree cover with size $O(kn^{\frac{1}{k}}\cdot\frac{\log^2n}{\epsilon})$, i.e., the stretch is only by an \textit{additive} term of $1+\epsilon$ off the conjectured lower bound (this is in a stark contrast to the result of \cite{ACEFN20}, which is off by a multiplicative factor of $O(\log\log n)$).

On the other hand, the spanning tree cover of \cite{ACEFN20} is a Ramsey one, while our spanning tree cover is not. Ramsey tree covers are particularly convenient for many applications such as path-reporting distance oracles (PRDOs) and routing schemes (see Definition \ref{def:PathReportingStructures} and Section \ref{sec:RoutingSchemes}). We introduce a new notion of \textit{almost-Ramsey tree covers}, and show that in these applications Ramsey tree covers can be replaced by almost-Ramsey ones, while incurring overhead of $O(\log n)$ or $O(\log\Lambda)$, where $\Lambda=\frac{\max_{u\neq v}d_G(u,v)}{\min_{u\neq v}d_G(u,v)}$ is the aspect ratio, in some parameters, and $O\left(\max\{\log\log\Lambda,\log\log n+\frac{\log n}{k}\}\right)$ in others (see Section \ref{sec:Applications} for details). On the other hand, the stretch that we achieve for almost-Ramsey tree covers is significantly smaller than the state-of-the-art stretch of their Ramsey counterparts. Moreover, in restricted graph families our almost-Ramsey tree covers achieve parameters that are known to be infeasible for Ramsey tree covers.

We say that a tree or an HST cover $\mathcal{T}$ of a graph $G$ is an {\em almost-Ramsey (shortly, AR) cover} with stretch $\alpha$ if for every vertex $u$ and scale $\Delta>0$, there exists a tree $T=home(u,\Delta)$ (a \textit{home tree} for the vertex $u$ in scale $\Delta$) such that for any $v\in B_G(u,\Delta)$ (where $B_G(u,\Delta)$ is a $\Delta$-radius ball around $u$ in $G$), we have 
\[d_T(u,v)\leq\alpha\cdot\Delta~.\]

From the perspective of applications, the basic idea is that when using a Ramsey tree cover, each vertex $v$ needs to store only its label in its home tree. When using an almost-Ramsey tree cover, $v$ stores its labels in $\approx\log_{1+\epsilon}\Lambda$ home trees, one for each scale $\Delta_i=(1+\epsilon)^i$ (we also argue that for PRDOs, the logarithmic dependence on $\Lambda$ can be replaced by a logarithmic dependence on the number of vertices $n$).

We show that our spanning tree covers and strong HST covers from Theorem \ref{thm:IntroTreeCoversForGeneralGraphs} can be made almost-Ramsey, at the expense of increasing their stretch by a factor of $2$.

\begin{theorem}[See Theorem \ref{thm:TreeCoversForGeneralGraphs} for details] \label{thm:IntroARTreeCoversForGeneralGraphs}
For every $k=1,2,\ldots$ and $\epsilon>0$, every $n$-vertex undirected weighted graph admits an almost-Ramsey spanning tree cover and an almost-Ramsey strong HST cover, both with stretch $(4+\epsilon)k$ and size $O(kn^{\frac{1}{k}}\cdot\frac{\log n}{\epsilon})$.
\end{theorem}

See Table \ref{table:TreeCoversForGeneralGraphs} for a concise summary of our and previous results concerning tree covers and HST covers for general graphs.

\begin{table}[htbp]
\begin{tabular}{|l|l|l|l|l|l|}
\hline
\textbf{Stretch} & \textbf{Size} & \textbf{Type} & \textbf{Ramsey?} & \textbf{Almost} & \textbf{Source} \\ 
 & & & & \textbf{-Ramsey?} & \\ \hline
 $O(k\log\log n)$ & $O(kn^{\frac{1}{k}})$ & Spanning & YES & YES & \cite{ACEFN20} \\ \hline
 $\boldsymbol{2k+\epsilon}$ & $O(\boldsymbol{kn^{\frac{1}{k}}\cdot\frac{\log^2 n}{\epsilon}})$ & \textbf{Spanning} & \textbf{NO} & \textbf{NO} & \textbf{NEW} \\ \hline
 $\boldsymbol{4k+\epsilon}$ & $O(\boldsymbol{k^2n^{\frac{1}{k}}\cdot\frac{\log n}{\epsilon}})$ & \textbf{Spanning} & \textbf{NO} & \textbf{YES} & \textbf{NEW} \\ \hline
 $2k+\epsilon$ & $O(k^2n^{\frac{1}{k}}\cdot\frac{\log n}{\epsilon}\cdot\log\frac{k}{\epsilon})$ & Weak HST & NO & NO & \cite{FL22} \\ \hline
 $12ek$ & $O(kn^{\frac{1}{k}})$ & Strong HST & YES & YES & \cite{NT12} \\ \hline
 $\boldsymbol{2k+\epsilon}$ & $O(\boldsymbol{kn^{\frac{1}{k}}\cdot\frac{\log^2 n}{\epsilon}})$ & \textbf{Strong HST} & \textbf{NO} & \textbf{NO} & \textbf{NEW} \\ \hline
 $\boldsymbol{4k+\epsilon}$ & $O(\boldsymbol{k^2n^{\frac{1}{k}}\cdot\frac{\log n}{\epsilon}})$ & \textbf{Strong HST} & \textbf{NO} & \textbf{YES} & \textbf{NEW} \\ \hline
 $16k+\epsilon$ & $O(k^2n^{\frac{1}{k}}\cdot\frac{\log n}{\epsilon}\cdot\log\frac{k}{\epsilon})$ & Non-Spanning & NO & NO & \cite{FL22} \\ \hline
 $\boldsymbol{2k+\epsilon}$ & $O(\boldsymbol{kn^{\frac{1}{k}}\cdot\frac{\log^2 n}{\epsilon}})$ & \textbf{Non-Spanning} & \textbf{NO} & \textbf{NO} & \textbf{NEW} \\ \hline
\end{tabular}
\caption{A concise summary of new and existing results on tree covers and HST covers for general graphs. Here, $k\geq1$ is any choice of an integer parameter and $\epsilon\in(0,1]$ is any choice of a real parameter.}
\label{table:TreeCoversForGeneralGraphs}
\end{table}

\subsubsection{Restricted Graph Families}

We answer Open Question \ref{question:SublinearSize} affirmatively and devise spanning tree covers of stretch $(4k-2)(1+\epsilon)$ and size $O\left(k\left(\frac{1}{\epsilon}\right)^{1+\frac{1}{k}}\cdot p^{\frac{1}{k}}\cdot\log^2n\right)$ for strongly $p$-path-separable graphs, for any $k=1,2,\ldots$ and $\epsilon>0$. This includes genus-$g$ graphs (as for them $p=O(g)$). Recall that the previous state-of-the-art trade-off (of \cite{ES26}) was stretch $O(k\log\log p)$ with the same size.
For $s$-vertex-separable graphs, our bound is slightly better: the stretch is $4k-2$ and the size is $O(ks^{\frac{1}{k}}\cdot\log^2n)$. The previous state-of-the-art trade-off \cite{ES26} is stretch $O(k\log\log s)$, albeit with slightly better size $O(ks^{\frac{1}{k}}\cdot\log n)$.
For $K_r$-minor-free graphs, the state-of-the-art trade-off \cite{ES26} is stretch $O(k\log\log r)$ with size $O(kr^{2+\frac{1}{k}}\cdot\log^2n)$. Our new spanning tree covers provide stretch $O(k)$ with the same size $O(kr^{2+\frac{1}{k}}\cdot\log^2n)$. We also provide strong HST covers with the same trade-offs as for spanning tree covers for all these graph families. %See also Table \ref{?} for our additional results about more general weakly path-separable graphs.

We also devise almost-Ramsey counterparts of these tree covers, albeit with somewhat larger stretch. Specifically, for (weakly or strongly) $p$-path-separable graphs we devise an almost-Ramsey spanning tree cover with stretch $3+\epsilon$ and a strong HST cover with stretch $4+\epsilon$, both with size $O(p\cdot\frac{\log^2n}{\epsilon^2})$. Moreover, we show that strongly $p$-path-separable graphs admit an almost-Ramsey spanning tree cover and an almost-Ramsey strong HST cover with stretch $(8k-4)(1+\epsilon)$ and size $O\left(k\left(\frac{1}{\epsilon}\right)^{1+\frac{1}{k}}\cdot p^{\frac{1}{k}}\cdot\log^2n\right)$, for any $k=1,2,\ldots$ and $\epsilon>0$. For $s$-vertex-separable graphs, the stretch of our almost-Ramsey spanning tree cover and almost-Ramsey strong HST cover is $8k-4$ and the size is $O(ks^{\frac{1}{k}}\cdot\log^2n)$. For $K_r$-minor-free graphs, the stretch is still $O(k)$ (as the factor of $2$ is swallowed by the $O$-notation) and the size (of the almost-Ramsey spanning tree cover and the almost-Ramsey strong HST cover) is $O(kr^{2+\frac{1}{k}}\cdot\log^2n)$.
In addition, we devise almost-Ramsey spanning tree covers and almost-Ramsey strong HST covers for more general {\em weakly} path-separated graph families. %See Table \ref{?} for details.

We also construct almost-Ramsey spanning tree covers and almost-Ramsey strong HST covers for doubling graphs and graphs with bounded highway dimension. For the former, we provide stretch-$O(k)$ with size $O(D^{\frac{1}{k}}\cdot\lambda\cdot\log n\cdot\log k)$ (here $D=2^\lambda$ is the doubling parameter). Up to a factor of $O(\log n)$ in the size bound, this result  matches the tradeoff that Bartal et al. \cite{BFN22} provided for non-spanning tree covers for doubling metrics.
For graphs with highway dimension $h$, we provide almost-Ramsey spanning tree covers and almost-Ramsey strong HST covers with stretch $O\left(\frac{1}{\epsilon}\right)$ and size $O\left(\frac{h(\epsilon)}{\epsilon}\cdot\log n\right)$, for any $0<\epsilon\leq\frac{1}{4}$.

We also devise two new \textit{non-spanning} almost-Ramsey tree covers and HST covers. First, for $K_r$-minor-free graphs, our tree cover and (weak) HST cover have stretch $O(k)$ and size $O(r^{\frac{1}{k}}\cdot\log^{2+\frac{1}{k}}n)$ (recall that our \textit{spanning} almost-Ramsey tree cover and almost-Ramsey strong HST cover with this stretch has size $O(kr^{2+\frac{1}{k}}\cdot\log^2n)$). Second, for graphs with highway dimension $h$, our almost-Ramsey non-spanning tree cover and (weak) HST cover has stretch $O_\epsilon(k)$ size size $O(h(\epsilon)^{\frac{1}{k}}\cdot\log^2n)$ (for any $k=1,2,\ldots$ and $0<\epsilon\leq\frac{1}{4}$). See Table \ref{table:TreeCoversForPathSeparable} for a concise summary of our new and existing tree covers for path-separable graphs.

\begin{table}[htbp]
\begin{tabular}{|l|l|l|l|l|l|}
\hline
\textbf{Graph}  & \textbf{Stretch} & \textbf{Size} & \textbf{Type} & \textbf{AR?} & \textbf{Source} \\
\textbf{Family} & & & & & \\ \hline
\multirow{4}{*}{\begin{tabular}[c]{@{}l@{}} $p$-path \\ -separable \end{tabular}} 
 & $1+\epsilon$ & $O\left(p\cdot\frac{\log^2}{\epsilon}\right)$ & Spanning & NO & \cite{ES26} \\ \cline{2-6}
 & $2+\epsilon$  & $O\left(p\cdot\frac{\log^2n}{\epsilon}\right)$ & Strong HST & NO & \cite{ES26} \\ \cline{2-6}
 & $\boldsymbol{3+\epsilon}$ & $\boldsymbol{O\left(p\cdot\frac{\log^2n}{\epsilon^2}\right)}$ & \textbf{Spanning} & \textbf{YES} & \textbf{New} \\ \cline{2-6}
 & $\boldsymbol{4+\epsilon}$ & $\boldsymbol{O\left(p\cdot\frac{\log^2n}{\epsilon^2}\right)}$ & \textbf{Strong HST} & \textbf{YES} & \textbf{New} \\ \hline

\multirow{7}{*}{\begin{tabular}[c]{@{}l@{}} Tree-like \\ $(\ell,\pi)$-path \\ -separable \end{tabular}} 
 & $O(k\log\log\pi)$ & $O\left(k\ell\pi^{\frac{1}{k}}\log^2n\right)$ & Spanning & NO & \cite{ES26} \\ \cline{2-6}
 & $O(k)$ & $O\left(k\ell\pi^{\frac{1}{k}}\log^2n\right)$ & Non-Spanning & NO & \cite{ES26} \\
 &  &  & or Weak HST &  &  \\ \cline{2-6}
 & $\boldsymbol{(4k-2)(1+\epsilon)}$ & $\boldsymbol{O\left(k\left(\frac{1}{\epsilon}\right)^{1+\frac{1}{k}}\ell\pi^{\frac{1}{k}}\log^2n\right)}$ & \textbf{Spanning} & \textbf{NO} & \textbf{New} \\
 &  &  & \textbf{or Strong HST} &  &  \\ \cline{2-6}
 & $\boldsymbol{(8k-4)(1+\epsilon)}$ & $\boldsymbol{O\left(k\left(\frac{1}{\epsilon}\right)^{1+\frac{1}{k}}\ell\pi^{\frac{1}{k}}\log^2n\right)}$ & \textbf{Spanning} & \textbf{YES} & \textbf{New} \\ 
 &  &  & \textbf{or Strong HST} &  &  \\ \hline

\multirow{8}{*}{\begin{tabular}[c]{@{}l@{}} $s$-vertex \\ -separable \end{tabular}} 
 & $O(k\log\log s)$ & $O\left(ks^{\frac{1}{k}}\log n\right)$ & Spanning & NO & \cite{ES26} \\ 
 &  &  & or Strong HST &  & \\ \cline{2-6}
 & $O(k)$ & $O\left(ks^{\frac{1}{k}}\log n\right)$ & Non-Spanning & NO & \cite{ES26} \\
 &  &  & or Weak HST &  &  \\ \cline{2-6}
 & $\boldsymbol{4k-2}$ & $\boldsymbol{O\left(ks^{\frac{1}{k}}\log^2n\right)}$ & \textbf{Spanning} & \textbf{NO} & \textbf{New} \\
 &  &  & \textbf{or Strong HST} &  &  \\ \cline{2-6}
 & $\boldsymbol{8k-4}$ & $\boldsymbol{O\left(ks^{\frac{1}{k}}\log^2n\right)}$ & \textbf{Spanning} & \textbf{YES} & \textbf{New} \\ 
 &  &  & \textbf{or Strong HST} &  &  \\ \hline

\multirow{8}{*}{\begin{tabular}[c]{@{}l@{}} $K_r$-minor \\ -free \end{tabular}} 
 & $O(k\log\log r)$ & $O\left(kr^{2+\frac{1}{k}}\log^2 n\right)$ & Spanning & NO & \cite{ES26} \\ \cline{2-6}
 & $O(k)$ & $O\left(kr^{2+\frac{1}{k}}\log^2 n\right)$ & Non-Spanning & NO & \cite{ES26} \\
 &  &  & or Weak HST &  &  \\ \cline{2-6}
 & $\boldsymbol{O(k)}$ & $\boldsymbol{O\left(kr^{2+\frac{1}{k}}\log^2n\right)}$ & \textbf{Spanning} & \textbf{YES} & \textbf{New} \\
 &  &  & \textbf{or Strong HST} &  &  \\ \cline{2-6}
 & $\boldsymbol{O(k)}$ & $\boldsymbol{O\left(kr^{\frac{1}{k}}\log^{2+\frac{1}{k}}n\right)}$ & \textbf{Non-Spanning} & \textbf{YES} & \textbf{New} \\ 
 &  &  & \textbf{or Weak HST} &  &  \\ \hline 

\end{tabular}
%\captionsetup{font=small}
\caption{A concise summary of new and existing results on tree covers and HST covers for path-separable graph families. Here, $k\geq1$ is any choice of an integer parameter and $\epsilon\in(0,1]$ is any choice of a real parameter. The column name ``AR?'' stands for ``Almost-Ramsey'', i.e., it indicates whether the respective tree/HST cover is an almost-Ramsey one.
The new results for tree-like path-separable graphs hold also for (not necessarily tree-like) path-separable graphs, where the number of trees is multiplied by $\frac{\log n}{k}$. Results for strongly (tree-like) path-separable graphs are obtained by substituting $\ell=1$. Results for genus-$g$ graphs are obtained by substituting $\ell=1$ and $\pi=O(g)$ (see Theorem \ref{thm:PathSeparableFamilies}).
}
\label{table:TreeCoversForPathSeparable}
\end{table}

\subsection{Technical Overview}

\subsubsection{Equivalence between Tree Covers and Layered Covers}

We devise simple reductions from tree covers to layered pairwise covers and backwards, and from almost-Ramsey tree covers to layered neighborhood covers and backwards. Moreover, we show that \textbf{strong} layered pairwise covers are nearly equivalent (up to a logarithmic factor) to \textbf{spanning} tree covers, and \textbf{strong} layered neighborhood covers are nearly equivalent to almost-Ramsey \textbf{spanning} tree covers.

Neighborhood covers were introduced in a seminal paper of Awerbuch and Peleg \cite{AP90a}. See also \cite{P00} for an extensive discussion. Given a graph $G=(V,E)$, a collection $\mathcal{C}=\{C_1,C_2,\ldots,C_q\}$ of vertex sets $C_i\subseteq V$, $i=1,2,\ldots,q$, with designated centers $v_i\in V$ of $C_i$, is called a \textit{strong (respectively, weak) $(\Delta,\alpha)$-neighborhood cover} of $G$ (for parameters $\Delta>0,\alpha\geq1$) if for every vertex $u\in V$, its $\Delta$-ball $B_G(u,\Delta)=\{z\in V\;|\;d_G(u,z)\leq\Delta\}$ is contained in a cluster $C\in\mathcal{C}$, and for every cluster $C\in\mathcal{C}$ centered at some vertex $v$, it holds that $Rad_{G[C]}(C,v)=\max_{u\in C}d_{G[C]}(v,u)\leq\alpha\Delta$ (resp., $Rad_G(C,v)=\max_{u\in C}d_G(v,u)\leq\alpha\Delta$). The parameter $\alpha$ is called the \textit{radius blow-up} of $\mathcal{C}$. A closely related notion of \textit{pairwise covers} is defined in Section \ref{sec:ProbDecompositions}.

The \textit{overlap} of a cover $\mathcal{C}$ is the maximum number of clusters of $\mathcal{C}$ that contain a vertex $v\in V$. A \textit{layered} %strong (respectively, weak) 
\textit{$(\Delta,\alpha)$-neighborhood cover}\footnote{In some recent papers \cite{Fil19,FL22,CF25} it is also  called \textit{sparse partition cover scheme}.} is a %strong (resp., weak) 
$(\Delta,\alpha)$-neighborhood cover that decomposes into a disjoint union of $s$ partitions
\[\mathcal{C}=\Pi_1\cup\Pi_2\cup\cdots\cup\Pi_s~,\]
which are called the \textit{layers} of $\mathcal{C}$. Awerbuch and Peleg \cite{AP90a} constructed strong $O(kn^{\frac{1}{k}})$-layered $(\Delta,2k-1)$-neighborhood covers\footnote{Explicitly they showed that the overlap of their cover is $O(kn^{\frac{1}{k}})$. However, it is immediate from their construction that the cover is $O(kn^{\frac{1}{k}})$-layered.}. Applying our reduction to their cover gives rise to an almost-Ramsey spanning tree cover for general graphs with stretch $(4k-2)(1+\epsilon)$ and size $O(kn^{\frac{1}{k}}\cdot\frac{\log n}{\epsilon})$.

Our reduction works the following way: build the layered neighborhood cover $\mathcal{C}_i$, for each scale $\Delta_i=(1+\epsilon)^i$. For each partition $\Pi\in\mathcal{C}_i$, build a spanning tree $T_\Pi$ that is obtained by merging the clusters of $\Pi$ into a single spanning tree. The overall number of trees in this construction is $O\left(\frac{\log\Lambda}{\epsilon}\cdot kn^{\frac{1}{k}}\right)$. We show that an aspect ratio reduction (closely related to the one devised by \cite{ES26}) decreases the size to $O\left(\frac{\log n}{\epsilon}\cdot kn^{\frac{1}{k}}\right)$, while retaining the almost-Ramsey property. In general, this direction of the reduction is summarized in the following theorem.

\begin{theorem}[Layered Neighborhood/Pairwise Covers $\rightarrow$ (almost-Ramsey) tree covers; informal; see Corollary \ref{lemma:PCtoFC} for further details] \label{thm:PCtoTCIntro}
Consider an $n$-vertex undirected weighted graph $G$, and suppose that for any $\Delta>0$, every minor of $G$ admits a strong (respectively, weak) $s$-layered $(\Delta,\alpha)$-pairwise cover. Then, $G$ admits a stretch-$2(1+\epsilon)\alpha$ spanning (resp., not necessarily spanning) tree cover $\mathcal{T}$ of size $O(s\cdot\frac{\log n}{\epsilon})$. Moreover, if the input pairwise covers are also $(\Delta,\alpha)$-neighborhood covers, then $\mathcal{T}$ is an almost-Ramsey tree cover with the same stretch and size.
\end{theorem}

Our reduction in the opposite direction works as follows. Suppose that we are given a stretch-$\alpha$ tree cover $\mathcal{T}$ of size $s$. Let $\epsilon>0$ and $\Delta>0$ be control parameters of the reduction. Consider a tree $T\in\mathcal{T}$, and let $rt$ be its designated root vertex. We now ``cut'' the tree $T$ at depths $\alpha(1+\epsilon)\Delta,2\alpha(1+\epsilon)\Delta,3\alpha(1+\epsilon)\Delta,\ldots$, etc. As a result we obtain a partition $\Pi_0(T)$ of the graph. Now we shift the cuts by $\epsilon\Delta$, i.e., the first cut is now at distance $\epsilon\Delta$ from the root, the second is at distance $\alpha(1+\epsilon)\Delta+\epsilon\Delta$, etc. This results in a partition $\Pi_1(T)$. More generally, for every $i=0,1,\ldots,\lceil\frac{1}{\epsilon}\rceil$, layer $\Pi_i(T)$ of our resulting cover is created by cutting $T$ at depths 
\[i\cdot\epsilon\Delta,\;i\cdot\epsilon\Delta+\alpha(1+\epsilon)\Delta,\;i\cdot\epsilon\Delta+2\alpha(1+\epsilon)\Delta,\;i\cdot\epsilon\Delta+3\alpha(1+\epsilon)\Delta\ldots~.\]
We do it for every $T\in\mathcal{T}$. As a result, we obtain an $\alpha(1+\epsilon)\Delta$-bounded cover (i.e., each cluster has radius at most $\alpha(1+\epsilon)\Delta$) with $O\left(\frac{1}{\epsilon}\cdot s\right)$ layers.

\begin{figure}
    \centering
    \includegraphics[width=1\linewidth]{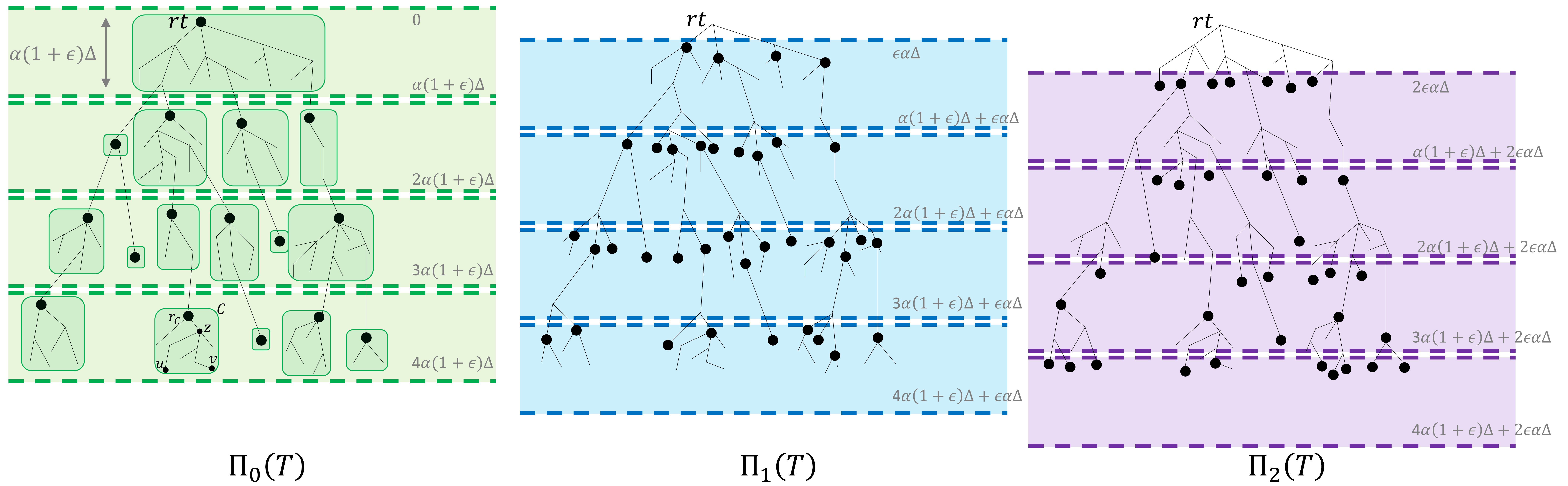}
    \caption{An illustration of the partitions $\Pi_i(T)$, for a tree $T$ with root $rt$, in a given stretch-$\alpha$ tree cover $\mathcal{T}$, as defined in the proof of Theorem \ref{thm:Backwards_Reduction}. For every $i=0,1,2,\ldots,\left\lceil\frac{1}{\epsilon}\right\rceil$ (here only $i=0,1,2$ are depicted), the partition $\Pi_i(T)$ is formed by considering the vertices of $T$ with depth in the intervals $[j\cdot\alpha(1+\epsilon)\Delta+i\cdot\epsilon\alpha\Delta,(j+1)\cdot\alpha(1+\epsilon)\Delta+i\cdot\epsilon\alpha\Delta)$, for every $j\geq0$. These disjoint sets of vertices are themselves a union of disjoint clusters. For every such cluster $C$, its designated center is the closest vertex $r_C\in C$ to $rt$ in $T$. We prove that any two vertices $u,v$ with $d_G(u,v)\leq\Delta$ are contained in such a cluster $C$, together with their lowest common ancestor $z$ in $T$.}
    \label{fig:Backwards_Reduction}
\end{figure}

If the input tree cover $\mathcal{T}$ guarantees stretch $\alpha$, then for every $u,v\in V$ there is a tree $T\in\mathcal{T}$ such that $d_T(u,v)\leq\alpha\cdot d_G(u,v)$. But then there is a shift $i\cdot\epsilon\Delta$ that cuts $T$ ``right above'' the lowest common ancestor $z=LCA(u,v)$. The next cut is at depth greater by $\alpha(1+\epsilon)\Delta$ than the cut that is $\epsilon\Delta$-close to $z$, and thus the uncut section of $T$ between these two cuts contains both $u$ and $v$. Hence the partition $\Pi_i(T)$ contains a cluster $C$ that contains both $u$ and $v$, providing them with stretch $(1+\epsilon)\alpha$. See Figure \ref{fig:Backwards_Reduction} for an illustration. We informally summarize this direction of the reduction in the following theorem.

\begin{theorem}[(Almost-Ramsey) Tree Covers $\rightarrow$ Layered Neighborhood/Pairwise Covers; informal, see Corollaries \ref{cor:tree_cover_to_pairwise_cover} and \ref{cor:AR_cover_to_neighb_cover} for details.] \label{thm:Backwards_Reduction}
%\footnote{The full version of this paper includes theorems with detailed results}]
Given an undirected weighted graph $G$ that admits a tree cover (respectively, an almost-Ramsey tree cover) $\mathcal{T}$ with stretch $\alpha$ and size $s$, it also admits an $O\left(\frac{s}{\epsilon}\right)$-layered pairwise (resp., neighborhood) cover $\mathcal{C}$ with radius blow-up $(1+\epsilon)\alpha$ (resp., $(2+\epsilon)\alpha$).
Moreover, if $\mathcal{T}$ is spanning then $\mathcal{C}$ is strong.
\end{theorem}

%%%%%%%%%%%%%%%%%%%%%%%%%%%%%%%%%%%%%%%%%%%%%%%%%%%%%%%%%5
\subsubsection{Probabilistic Decompositions} \label{sec:ProbDecompositions}
%%%%%%%%%%%%%%%%%%%%%%%%%%%%%%%%%%%%%%%%%%%%%%%%%%%%%%%%%%%

As was discussed above, applying our reduction on top of Awerbuch-Peleg neighborhood cover, already provides almost-Ramsey spanning tree covers with stretch $(4k-2)(1+\epsilon)$ and size $O(kn^{\frac{1}{k}}\cdot\frac{\log n}{\epsilon})$. To decrease the stretch further, we consider \textit{layered pairwise covers}. Pairwise covers were introduced in a classical paper of Cohen \cite{Coh93}. A collection $\mathcal{C}$ of centered clusters is said to be a strong (respectively, weak) \textit{$(\Delta,\alpha)$-pairwise cover} if its strong (resp., weak) radius is at most $\alpha\Delta$ and for every pair of vertices $u,v\in V$ with $d_G(u,v)\leq\Delta$, there exists a cluster $C\in\mathcal{C}$ with $u,v\in C$. Cohen \cite{Coh93} devised a construction of strong $(\Delta,2(1+\epsilon)k)$-pairwise covers with overlap $\tilde{O}_\epsilon(n^{\frac{1}{k}})$. They are, however, not layered. A natural approach to obtain layered pairwise covers is to use \textit{probabilistic decompositions}. 

Given a graph $G=(V,E)$, a $(\Delta,\alpha)$-probabilistic decomposition with probability parameter $p$ is a distribution $\mathcal{D}$ over partitions of $G$ with bounded radius of $\alpha\Delta$ for every cluster, such that every $u,v\in V$ with $d_G(u,v)\leq\Delta$ have probability at least $p$ of being contained in the same cluster $C\in\Pi$ (when drawing a partition $\Pi$ from the distribution $\mathcal{D}$). 
Probabilistic decompositions were introduced in a seminal paper of Bartal \cite{Bar96}, where he used them to build stochastic embeddings into ultrametrics. Since then they became an invaluable tool used throughout the area of Metric Embeddings \cite{KLMN04,MN06,ACEFN20,EEST05,CF25}. %See Definition \ref{def:Decompositions}.

Improving upon Bartal's original construction, Filtser \cite{Fil19} recently showed that any undirected weighted $n$-vertex graph, for any $k=1,2,\ldots$, admits a $(\Delta,k+1)$-probabilistic decomposition\footnote{In \cite{Fil19} the notion is called \textit{ThProbabilistic Decomposition}.} with probability parameter $p=\Omega(n^{-\frac{1}{k}})$.

There is a folklore reduction that samples $O(\frac{\log n}{p})$ partitions from a probabilistic decomposition $\mathcal{D}$ as above, and obtains an $O(\frac{\log n}{p})$-layered $(\Delta,\alpha)$-pairwise cover. Using it on top of Filtser's probabilistic decomposition provides us with an $O(\log n\cdot n^{\frac{1}{k}})$-layered $(\Delta,k+1)$-pairwise cover for general graphs. Invoking our reduction (Theorem \ref{thm:PCtoTCIntro}) above on top of this pairwise cover results in a spanning tree cover with stretch $(2k+2)(1+\epsilon)$ and size $O(\frac{\log^2n}{\epsilon}\cdot n^{\frac{1}{k}})$.

This bound is much closer to the desired optimal bound of stretch-$(2k-1)$ tree covers with size $O(n^{\frac{1}{k}})\cdot\text{polylog}(n)$, but for small $k$ there is still an annoying gap. For example, for $k=2$, this result provides a $(6+\epsilon)$-stretch spanning tree cover with size $\tilde{O}(n^{\frac{1}{2}})$, while ideally one should have stretch $3$.

To alleviate this issue we devise a new probabilistic decomposition for general graphs, that improves upon the result of Filtser \cite{Fil19}. Specifically, we show:
\begin{theorem}[see Theorem \ref{thm:GeneralProbabilisticDecomposition}]
    For any $k=1,2,\ldots$, and any $\Delta>0$, any undirected weighted $n$-vertex graph admits a $(\Delta,k)$-probabilistic decomposition with probability parameter $\Omega(n^{-\frac{1}{k}})$.
\end{theorem}

Note that this bound is \textit{optimal}, as a $(\Delta,k-1)$-probabilistic decomposition with this probability parameter would imply existence of $\tilde{O}_\epsilon(n^{\frac{1}{k}})$-layered $(\Delta,2k-2+\epsilon)$-pairwise covers, i.e., in particular, $(2k-2+\epsilon)$-spanners with size $\tilde{O}_\epsilon(n^{1+\frac{1}{k}})$, contradicting Erd\H{o}s girth conjecture (in fact, for certain values of $k$, such as $k=2,3,5$, this would contradict proven lower bounds \cite{Ben66,Brown66,FS13}).

We use our new probabilistic decomposition in the chain of the reductions described above, to produce $(2k+\epsilon)$-stretch spanning tree covers with size $\tilde{O}_\epsilon(n^{\frac{1}{k}})$. This bound is only by an \textit{additive term} of $1+\epsilon$ off the described optimal stretch of $2k-1$. In particular, for $k=2$, we get a $(4+\epsilon)$-stretch spanning tree cover with size $\tilde{O}(n^{\frac{1}{2}})$.

%%%%%%%%%%%%%%%%%%%%%%%%%%%%%%%%%%%%%%%%%%%%%%%%%%%%%%%%%%%%%%%%%%%%%%%%%%%%%%%%%%%%%%%%%%%%%%%%%%%55
%Michael:
%%%%%%%%%%%%%%%%%%%%%%%%%%%%%%%%%%%%%%%%%%%%%%%%%%%%%%%%%%%%%%%%%%%%%%%%%%%%%%%%%%%%%%%%%%%%%%%%%%

\subsubsection{Path-Separable Graphs}

Recall that the state-of-the-art spanning tree covers for strongly $p$-path-separable graphs provide stretch 
$O(k\log\log p)$ and have size $O(k p^{1/k} \log^2 n)$ \cite{ES26}; for weakly $p$-path-separable graphs the annoying factor of $O(\log\log p)$ in the stretch (that comes from Ramsey spanning tree covers of \cite{ACEFN20}) is as persistent.
To apply our reduction from spanning tree covers, one needs strong layered covers for path-separable graphs. Some covers of this type exist in the literature. Specifically,
for $K_r$-minor-free graphs Filtser \cite{Fil23} constructed strong $O(r^2)$-layered $(\Delta,O(r))$-neighborhood covers for any $\Delta>0$.
Another construction of \cite{Fil23}  provides $O\left({1 \over \epsilon}\right)^r$ layers and radius blow-up $4+ \epsilon$. Using these results in conjunction with our reduction provides two almost-Ramsey spanning tree covers for $K_r$-minor-free graphs. The first one has stretch $O(r)$ and size $O(r^2 \log n)$, and the second one has stretch $8 + \epsilon$ and size $O\left({1 \over \epsilon}\right)^{r+1} \log n$. 

The tradeoff of \cite{ES26} for $K_r$-minor-free graphs provides 
stretch $O(k \log\log r)$ and size $O(k r^{2+1/k} \cdot \log^2 n)$. To eliminate the factor of $O(\log\log r)$ from the stretch, we devise neighborhood covers for $p$-path-separable graphs.\footnote{Diot and Gavoille \cite{DP20} 
showed that any $p$-path-separable graph is $K_r$-minor-free, for $r = p^{O(1)}$. The constant hidden by the $O$-notation in this result is, however, huge, and thus using this result to port bounds for $K_r$-minor-free graphs to $p$-path-separable graphs yields major blow-ups in the exponents. We therefore treat path-separable graphs and minor-free graphs separately.}
For strongly $p$-path-separable graphs (e.g., for genus-$g$ graphs $p = O(g)$), we provide strong $O(k \cdot p^{1/k} \cdot {{\log n} \over {\epsilon^{1/k}}})$-layered pairwise and neighborhood covers with radius blow-up of $(2k-1)(1+\epsilon)$ and $(4k-2)(1+\epsilon)$, respectively. 
In conjunction with our reduction this provides spanning tree covers with stretch $(4k-2)(1+\epsilon)$ and size $O(k p^{1/k} {{\log^2 n} \over {\epsilon^{1+1/k}}})$. For the almost-Ramsey case the stretch becomes $(8k-4)(1+\epsilon)$.

For weakly tree-like\footnote{See Definition \ref{def:PathSeparable} for various notions of separators. For the sake of this discussion, we note that $K_r$-minor-free graphs admit only weakly tree-like path separators.} $(\ell,\pi)$-path-separable graphs we devise pairwise and neighborhood covers with the same radius blow-up as above, but the size bound becomes $O(k \ell (\pi/\epsilon)^{1/k} \log n)$. Using them to construct almost-Ramsey spanning tree covers results in our new constructions with stretch $O(k)$ (without the $O(\log\log \pi)$ factor) and size 
$O(k \ell {{\pi^{1/k}} \over {\epsilon^{1+1/k}}} \log^2 n)$. 
In the particularly important special case of $K_r$-minor-free graphs this results in almost-Ramsey spanning tree covers with stretch $O(k)$ and size $O(k r^{2+1/k} \log^2 n)$. 
For almost-Ramsey non-spanning tree covers and HST covers for $K_r$-minor-free graphs, we obtain a better tradeoff: stretch $O(k)$ and size $O(r^{1/k} \log^{2+1/k} n)$ (see Theorem \ref{thm:NonSpanningTCForMinorFree}).

Our constructions of strong pairwise and neighborhood covers for $p$-path-separable graphs (for a given scale $\Delta>0$) start with placing \textit{landmarks} on each of the paths of the recursive separator. These are designated special vertices, with distances of $\approx\epsilon\Delta$ between pairs of consecutive landmarks. We then grow balls of radius $(1+\epsilon)\Delta$ around each landmark, and analyze the intersection graph $L$ of these balls. 

We note that this strategy was also employed in \cite{ES26} in their direct construction of spanning tree covers for path-separable graphs. Here, however, we diverge from \cite{ES26}. There, the construction was based on computing a \textit{clustered coloring} of $L$, i.e., a partition of it into small-sized clusters, whose cluster-graph can be colored using a small number of colors. Within each cluster, \cite{ES26} invoked the construction of \cite{ACEFN20} for general graphs, which led to ultimate stretch of $O(k\log\log p)$.

Our construction, on the other hand, starts with building pairwise and neighborhood covers for $p$-path-separable graphs, and then employs our reduction on top of these clusterings to obtain much better spanning tree covers. To do it, we argue that the intersection graph $L$ of landmark-balls admits a very good \textit{network decomposition}. A network decomposition, introduced in \cite{AGLP89}, is an extremely important and well-studied construct in distributed computing \cite{LS93,PS92,BEG18,EN16c,RG20,GG24}. Given an unweighted undirected graph $G=(V,E)$ and a pair $Z,\Gamma$ of integer parameters, a \textit{$(Z,\Gamma)$-network decomposition} of $G$ is a partition $\Pi$ of $G$ into clusters of radius at most $\Gamma$, such that the cluster-graph induced by the partition is $Z$-colorable.

Existential near-tight bounds for network decompositions for general $n$-vertex graphs were shown by Linial and Saks \cite{LS93}. They showed that for every integer parameter $k\geq1$, and any $n$-vertex graph $G$, there exists a $(O(kn^{\frac{1}{k}}),k-1)$-network decomposition. We show that the intersection graph $L$ of landmarks placed on separator paths (in $p$-path-separable graphs) admits much better network decompositions; roughly speaking, the dependence on $n$ can be replaced in them by a similar dependence on $p$. In other words, we construct a $(O_{\epsilon}(kp^{\frac{1}{k}}),k-1)$-network decomposition $\Pi$ of $L$ (for strongly tree-like separators; for weak separators we get a higher bound on the number of colors). For each cluster $C\in\Pi$, we compute a cluster $\hat{C}$ of our ultimate clustering (pairwise or neighborhood cover) by taking the union of all landmark-balls that belong to $C$. It is not hard to see that the resulting clustering is a neighborhood cover for the original graph with near-optimal (up to factors polylogarithmic in $n$) parameters. Most notably, this approach completely bypasses the invocation of the algorithm of \cite{ACEFN20} for building spanning tree covers for general graphs, which is central to the construction of \cite{ES26}. As a result, the stretch of our ultimate spanning tree covers is $O(k)$, as opposed to $O(k\log\log p)$ of \cite{ES26}, while the number of trees remains the same.

\subsection{Applications}

We devise improved path-reporting distance oracles (PRDOs) and routing schemes for path-separable graphs. Those are based on our new almost-Ramsey spanning tree covers. For example, the routing label of a vertex $v$ is a concatenation of its labels in its 
$\approx \log \Lambda$ home trees. This is in contrast to the previous state-of-the-art PRDOs of \cite{ES26} for $K_r$-minor-free graphs that uses a spanning (but not almost-Ramsey) tree cover with stretch $O(k \log\log r)$, and each vertex had to store its routing label in each of the $O(k r^{2+1/k} \log^2 n)$ trees of the cover.  Thus our PRDOs both enjoy much smaller stretch ($O(k)$ instead of $O(k \log \log r)$) and use much shorter labels (of size $O(\log \Lambda \log n)$ instead of $O(k r^{2+1/k} \log^3 n)$.

Using our new HST covers we also devise oblivious reliable spanners for  numerous graph families. This result uses a reduction of Filtser and Le \cite{FL22}: they showed that HST covers can be used to construct triangle locality sensitive orderings with related properties, which, in turn, imply oblivious reliable spanners.

Finally, we also devise a host of {\em almost-Ramsey embeddings} from numerous graph families to $\ell_p$ spaces. An {\em almost-Ramsey embedding of a graph $G =(V,E)$} into $\ell_p$ accepts as input scale parameter $\Delta > 0$.
 It is a mapping $f:V \rightarrow \ell_p$ for which there exists a large subset $U \subseteq V$ of vertices such that for every $u \in U$ and $v \in B_G(u,\Delta)$, we have
 $d_G(u,v) \le || f(u)- f(v)||_p \le \alpha\cdot d_G(u,v)$, where $\alpha$ is the distortion of the embedding. Our almost-Ramsey embeddings start with building a single ultrametric $T$ that  provides stretch $\alpha$ for a large subset $U \subseteq V$ for a given scale $\Delta >0$. We then isometrically embed $T$ into  $\ell_2$ or embed it into $\ell_p$ with constant distortion (see \cite{BLMN03}). 
 A sample result of this kind is an almost-Ramsey embedding of $K_r$-minor-free graphs into $\ell_p$ with distortion $O(k)$, that takes care of $|U| = \Omega\left({n \over { k r^{2+1/k} \log^2 n}}\right)$ points.
 Recall that for Ramsey embeddings such a result is impossible in view of a lower bound of Bartal et al. \cite{BLMN04} that shows that $|U| = n^{1 - {1 \over {O(k \log k})}}$, even in series-parallel graphs (in which $r=O(1)$). 

\subsection{Organization}

In Section \ref{sec:Preliminaries} we provide necessary definitions regarding clusterings and partitions, metrics, and graph separators. In Section \ref{sec:Decompositions}, we discuss padded and probabilistic decompositions for general graphs and for restricted graph families. Then, in Section \ref{sec:Covers} we present previous and new results for neighborhood and pairwise covers, and we discuss reductions between them and padded/probabilistic decompositions. Section \ref{sec:TreeCoversBasic} contains the main contribution of the paper, i.e., constructions of almost-Ramsey spanning and non-spanning tree covers. Next, in Sections \ref{sec:ARTrees}, \ref{sec:Applications}, \ref{sec:Embeddings}, and \ref{sec:ReliableSpanners} we show the main applications of our new almost-Ramsey tree covers.

\newpage
\section{Preliminaries} \label{sec:Preliminaries}

Unless stated otherwise, all logarithms are in base $2$, and all graphs are undirected and weighted.

Given an undirected graph $G=(V,E)$, we denote by $V(G)$ and $E(G)$ the sets of $G$'s vertices and edges, respectively. When the graph $G$ is clear from the context, we denote $n=|V(G)|$ and $m=|E(G)|$. We also denote $\binom{V}{2}=\{\{u,v\}\;|\;u,v\in V,\;u\neq v\}$. 

A \textbf{minor} of $G$ is a graph that is obtained from $G$ by a sequence of vertex deletions, edge deletions and edge contractions.

If the graph $G$ is weighted, with positive weights on the edges, we denote by $d_G(u,v)$ the distance between two vertices $u,v\in V$, i.e., the weight of the shortest path between them. If $u,v$ are on a path $P$, we denote by $P[u,v]$ the sub-path of $P$ between $u$ and $v$. The \textbf{diameter} of $G$ is $diam(G)=\max_{u,v\in V}d_G(u,v)$, and its \textbf{aspect ratio} is 
\[\Lambda=\frac{\max_{u,v\in V}d_G(u,v)}{\min_{u\neq v\in V}d_G(u,v)}=\frac{diam(G)}{\min_{e\in E}w(e)}~.\]

%A \textbf{spanning tree} of $G$ is a sub-graph $T=(V_T,E_T)$, which is a tree, such that $V_T\subseteq V$ (here, a spanning tree does not necessarily contain all the vertices, but it is a sub-graph of the original graph). 
Given a rooted tree $T$ and two of its vertices $u,v$, we denote by $LCA_T(u,v)$ the lowest common ancestor of $u,v$ in the tree. That is, the sub-tree of $T$ rooted at $LCA_T(u,v)$ contains $u,v$, but none of the children of $LCA_T(u,v)$ satisfies the same property.

%Unless stated otherwise, we assume that the given graph $G$ is connected. All our results translate to disconnected graphs by applying these results on every connected component.

\subsection{Clusterings and Partitions}

We define the general notion of \textit{clustering}.

\begin{definition}
    Given an undirected weighted graph $G=(V,E)$, a \textbf{cluster} is a subset $C\subseteq V$ of vertices. A \textbf{clustering} of $G$ is a collection $\mathcal{C}$ of clusters in $G$. 
    The \textbf{overlap} of a clustering $\mathcal{C}$ is defined as $\max_{v\in V}|\{C\in\mathcal{C}\;|\;v\in C\}|$.
    If $\bigcup_{C\in\mathcal{C}}C=V$ and the clusters in $\mathcal{C}$ are pairwise disjoint ($C\cap C'=\emptyset$ for every pair of distinct clusters $C,C'\in\mathcal{C}$), the clustering $\mathcal{C}$ is called a \textbf{partition}. 
    The clustering $\mathcal{C}$ is called \textbf{$\boldsymbol{s}$-layered} if $\mathcal{C}=\Pi_1\cup\Pi_2\cup\cdots\cup\Pi_s$, where $\{\Pi_i\}_{i=1}^{s}$ are partitions.
\end{definition}

Note that the overlap of partitions is clearly $1$, and that any $s$-layered clustering has overlap $s$.

A crucial parameter of clusterings, which is important to many applications, is their \textit{radius} and \textit{diameter}. In the following definition, we consider both \textit{strong} and \textit{weak} radius/diameter.

\begin{definition} \label{def:DiameterAndRadius}
    Given an undirected weighted graph $G=(V,E)$ and a cluster $C$, denote by $G[C]$ the induced graph of $G$ on $C$. The \textbf{strong diameter} of $C$ is defined as $\max_{u,v\in C}d_{G[C]}(u,v)$, and its \textbf{weak diameter} is $\max_{u,v\in C}d_{G}(u,v)$. 
    We say that the \textbf{strong (respectively, weak) radius} of $C$ is at most $R$ if there is a designated \textbf{center} $u\in C$ (resp., $u\in V$) with $d_{G[C]}(u,v)\leq R$ (resp., $d_G(u,v)\leq R$) for every $v\in C$.
    %Similarly, the \textbf{strong radius} of $C$ is defined as $\min_{u\in C}\max_{v\in C}d_{G[C]}(u,v)$, and its \textbf{weak radius} is $\min_{u\in V}\max_{v\in C}d_{G}(u,v)$. Each vertex $u\in C$ for which $\max_{v\in C}d_{G[C]}(u,v)$ (respectively, $\max_{v\in C}d_{G}(u,v)$) equals the strong (resp., weak) radius of $C$ is called a \textbf{center} of $C$.
\end{definition}

%In other words, a weak diameter of $\Delta$ implies that every two vertices in the cluster $C$ are connected by a path \textit{in $G$} with weight at most $\Delta$. If the diameter $\Delta$ is strong, there is such path that consists only of vertices of $C$. Similarly, a weak radius of $R$ around a center $u$ implies that $u$'s shortest path tree \textit{in $G$} up to radius $R$ contains all of $C$. If $R$ is a strong radius, this shortest path tree is completely contained in $C$.

\begin{remark} \label{remark:WeakCenter}
    In Definition \ref{def:DiameterAndRadius}, note that the definition of the weak radius of a cluster $C$ considers a center vertex $u$ \textbf{in $\boldsymbol{V}$}, and not only in $C$. That is, a center of a cluster can be \textbf{outside} the cluster itself, when considering weak radius. %THIS IS FOR THE CF REDUCTION (NIEGHBORHOOD COVERS TO PADDED DECOMPOSITIONS) TO WORK FOR RADIUS AND NOT ONLY DIAMETER.
\end{remark}

\begin{comment}
\begin{remark} \label{remark:CentersOfClusters}
    In our work, we use a relaxed notion of a center of a cluster $C$. Specifically, given a cluster with strong (respectively, weak) radius $R$, we consider every vertex $u\in C$ with $\max_{v\in C}d_{G[C]}(u,v)\leq R$ (resp., $u\in V$ with $\max_{v\in C}d_G(u,v)\leq R$) as a center of $C$. Thus, the definition of a center of a cluster $C$ depends also on a specified bound $R$ on its radius, which is typically clear from the context.
\end{remark}
\end{comment}

\subsection{Ultrametrics and HSTs} \label{sec:UMHST}

\begin{comment}
The following definitions, regarding metric spaces, are useful for constructing non-spanning tree covers (for the definition of tree covers, see Section \ref{sec:TreeCoversBasic}).
\begin{definition} \label{def:MetricSpace}
A \textbf{metric space} is a pair $(X,d)$, where $X$ is a set and $d:X\rightarrow\mathbb{R}_{\geq0}$ satisfies
\begin{enumerate}
    \item For every $x,y\in X$, $d(x,y)=0$ if and only if $x=y$.
    \item For every $x,y\in X$, $d(x,y)=d(y,x)$.
    \item (Triangle Inequality) For every $x,y,z\in X$, $d(x,z)\leq d(x,y)+d(y,z)$.
\end{enumerate}
\end{definition}

\subsubsection{Ultrametrics} \label{sec:PreUltrametrics}
\end{comment}

Given a metric space $(X,d)$, if $d$ satisfies $d(x,z)\leq\max\{d(x,y),d(y,z)\}$ for every $x,y,z\in X$, then $d$ is called an \textbf{ultrametric} on $X$, and $(X,d)$ is called an \textbf{ultrametric space}.

\begin{definition} \label{def:HST}
A \textbf{hierarchically (well) separated tree}, or \textbf{HST},\footnote{This is the definition of a $1$-HST. See \cite{BLMN03} for the more general definition of a $k$-HST, for a parameter $k$.} is a rooted tree $T=(V,E)$ with labels\footnote{The original definition by Bartal in \cite{B96} uses weights on the \textit{edges} instead of labels on the vertices. We use a different equivalent notion, that was given by Bartal et al. in another paper \cite{BLMN03}.} $\ell:V\rightarrow\mathbb{R}_{\geq0}$, such that if $v\in V$ is a child of $u\in V$, then $\ell(v)\leq\ell(u)$, and for every leaf $v\in V$, $\ell(v)=0$. %if and only if $v$ is a leaf in $T$.
\end{definition}

Let $x,y$ be two vertices in a rooted tree (e.g., in an HST), and let $LCA(x,y)$ denote their lowest common ancestor. Given an HST, let $L$ be its set of leaves, and define the function $d(x,y)=\ell(LCA(x,y))$. It is not hard to see that $(L,d)$ is an ultrametric space. %\footnote{Strictly speaking, one needs to require that all internal labels are strictly positive.}. 
In \cite{BLMN03}, Bartal et al. proved the following fact

\begin{fact} \label{fact:UM<->HST}
\textit{Every} finite ultrametric $(X,\rho)$ can be represented by an HST $T=(V,E)$ with labels $\ell:V\rightarrow\mathbb{R}_{\geq0}$, where the leaves of $T$ are exactly the points of $X$, and $\rho(x,y)=\ell(LCA_T(x,y))$ for every $x,y\in X$.
\end{fact}

For convenience, we always assume that an HST $T$ contains labels $\ell$, and we denote $\rho_T(u,v)=\ell(LCA_T(u,v))$, for every $u,v\in L(T)$ (where $L(T)$ is the set of leaves of $T$).

\begin{comment}
Elkin and Shabat \cite{ES23} showed how to use a result by Gupta \cite{Gupta01} to construct a tree $T=(X,E)$ such that the shortest path metric in $T$ equals $\rho$, up to a stretch of at most $8$ (see also Konjevod et al. \cite{KRS01}, Theorem 5.1, for a related argument). For convenience, we state this result here.
\end{comment}

We will also use the following lemma from \cite{ES23} (see also \cite{Gupta01,KRS01}).

\begin{lemma}[\cite{ES23,Gupta01,KRS01}] \label{lemma:FromUMToTree}
Let $(X,\rho)$ be an ultrametric. Then, there is a tree $T=(X,E)$ such that for every $u,v\in X$,
\[\rho(u,v)\leq d_T(u,v)\leq8\rho(u,v)~.\]
\end{lemma}

\begin{comment}
\begin{proof}

By \cite{BLMN03}, there is an HST $T'=(V,E')$, in which the leaves are the elements of $X$, and there are labels $\ell:V\rightarrow\mathbb{R}_{\geq0}$ that satisfy
\begin{enumerate}
    \item $\ell(v)=0$ for every leaf $v\in X$,
    \item $\ell(v)\leq\ell(u)$ if $v\in V$ is a child of $u\in V$,
    \item $\ell(LCA(u,v))=\rho(u,v)$ for every $u,v\in X$, where $LCA(u,v)$ is the lowest common ancestor of $u,v$ in $T'$.
\end{enumerate}

Define a new weight function $w:E'\rightarrow\mathbb{R}_{\geq0}$ on the edges of $T'$, by $w(e)=\frac{\ell(u)-\ell(v)}{2}$, where $e=\{u,v\}$ such that $v$ is a child of $u$ (by (2) above, $w(e)\geq0$). It is easy to check that the weight of the unique path in $T'$ between two leaves $u,v\in X$ is exactly $\ell(LCA(x,y))=\rho(x,y)$.

We now use the following result by Gupta \cite{Gupta01}.
\begin{lemma}[Gupta \cite{Gupta01}] \label{lemma:Gupta}
Given a weighted tree $T'$ and a subset $R$ of vertices in $T'$, there exists a weighted tree $T$ on $R$ such that for every $x,y\in R$,
\[d_{T'}(x,y)\leq d_{T}(x,y)\leq8d_{T'}(x,y)~.\]
\end{lemma}

Applying Lemma \ref{lemma:Gupta} on $T$, we obtain a tree $T=(X,E)$, such that for every $u,v\in X$,
\[\rho(u,v)=d_{T'}(u,v)\leq d_{T}(u,v)\leq8d_{T'}(x,y)=8\rho(u,v)~.\]
    
\end{proof}
\end{comment}

Lemma \ref{lemma:FromUMToTree} can be thought of as an approximation of an ultrametric by a \textit{tree metric} (i.e., a metric space $(V,d_T)$, where $V$ are the vertices of a tree $T$, and $d_T$ is the shortest path metric of $T$).

\subsection{Vertex Separators and Path Separators} \label{sec:SeparatorsPreliminaries}

Below we define various notions of graph \textit{separators}.

\begin{definition} \label{def:VertexSeparator}
Given an $n$-vertex undirected graph $G=(V,E)$, a \textbf{balanced vertex separator}, or shortly, a \textbf{separator}, is a subset $S\subseteq V$ such that each connected component of the graph $G'=G[V\setminus S]$ contains at most $\frac{n}{2}$ vertices.
\end{definition}

A well-known bound, that relates between the graph \textit{treewidth} and its separators, is provided below (see, e.g., \cite{BGHK95}, Lemma 6).

\begin{fact} \label{fact:Separators}
Any graph $G=(V,E)$ with treewidth at most $t$ has a separator of size at most $t+1$.
\end{fact}

%Fact \ref{fact:Separators} is proved, e.g., in \cite{BGHK95} (Lemma 6), but as mentioned in this paper of Bodlaender et al., it has already appeared in several prior works, including \cite{GRE84,RS86a}.

For several families of graphs (e.g., planar or constant treewidth graphs), one can show that not only the graph itself has a small separator, but so does each of its sub-graphs. This motivates the following definition.

\begin{definition} \label{def:RecursiveSeparators}
Given an undirected graph $G=(V,E)$, we say that $G$ is \textbf{$s$-vertex-separable} for some function $s=s(\theta)$, if every sub-graph of $G$ with $\theta$ vertices has a separator of size at most $s(\theta)$.
\end{definition}

The following definition of path-separators is from \cite{ES26} (see also \cite{AG06}).

\begin{definition}[\cite{ES26}, based on \cite{AG06}] \label{def:PathSeparable}
  Suppose that every sub-graph $G'$ of a graph $G$ has a balanced vertex separator of the form $P_0\cup P_1\cup\cdots\cup P_{\ell-1}$, where $P_i$ is a union of $p_i$ shortest paths in the graph $H_i=G'\setminus\bigcup_{j<i}P_j$ (i.e., $G'$ with the vertices of $\bigcup_{j<i}P_j$ removed).
  \begin{enumerate}
      \item We say that $G$ is \textbf{(weakly) $p$-path-separable} if $\sum_{i=0}^{\ell-1}p_i\leq p$.
      \item We say that $G$ is \textbf{strongly $p$-path-separable} if $\ell=1$, and thus the separator $P_0$ consists of at most $p$ shortest paths in $G$.
      \item We say that $G$ is \textbf{(weakly) $(\ell,\pi)$-path-separable} if $p_i\leq\pi$ for every $0\leq i<\ell$.
      %\item We say that $G$ is \textbf{recursively $(\ell,\pi)$-path-separable} if every sub-graph of $G$ is $(\ell,\pi)$-path-separable.
      \item We say that $G$ is \textbf{(weakly) tree-like $(\ell,\pi)$-path-separable} (or \textbf{ (weakly) tree-like $p$-path-separable}) if it is $(\ell,\pi)$-path-separable (or $p$-path-separable), and the paths that form $P_i$ share a common endpoint $r_i\in V$ (and thus $P_i$ is a tree rooted at $r_i$), for every $0\leq i<\ell$.
  \end{enumerate}
\end{definition}

\begin{theorem}  \label{thm:PathSeparableFamilies}
    The following graph families are path-separable.
    \begin{enumerate}
        \item By \cite{LT79,Tho04}, any planar graph is strongly tree-like $3$-path-separable.
        \item By \cite{AG06,GSW25}, any $H$-minor-free graph is both tree-like $p$-path-separable and tree-like $(\ell,\pi)$-path-separable, where $\ell\leq|E(H)|$, and both $p$ and $\pi$ are $O(RS(H)^2\cdot|E(H)|)$, where $RS(H)$ is the Robertson-Seymour function \cite{RS86b,RS03}. By \cite{GSW25}, $RS(H)=O(|V(H)|^{2300})$. Denote $c_{AG}=2\cdot2300+2=4602$. Then $p,\pi=O(r^{c_{AG}})$.
        \item By \cite{AD96}, any graph with orientable or non-orientable genus at most $g$ is strongly tree-like $(2g+2)$-path-separable.
    \end{enumerate}
\end{theorem}

\subsection{Doubling and Highway Dimension}

The concept of doubling dimension for metric spaces was formally introduced by Assouad \cite{Assouad83}.

\begin{definition}[Doubling Dimension] \label{def:DoublingDimension}
Let $(X,d_X)$ be a metric space. The \textbf{doubling parameter} $D$ is the smallest integer such that for every $r>0$, any ball of radius $r$ in $X$ can be covered by at most $D$ balls of radius $\frac{r}{2}$. The \textbf{doubling dimension} of $X$ is defined as $\lambda=\log_2D$.

For an undirected weighted graph $G$, the doubling dimension is defined as the doubling dimension of the metric space $(V,d_G)$.
\end{definition}

The original definition of highway dimension was introduced by Abraham et al. \cite{AFGW10}. A new relaxed definition of highway dimension was introduced by Feldmann and Filtser \cite{FF26}. We bring here the two definitions (we refer to the latter as the \textit{functional} highway dimension of the given graph $G$).

\begin{definition}[Original Definition by \cite{AFGW10}] \label{def:OriginalHighway}
Let $c\geq 4$ be a universal constant. An undirected weighted graph $G=(V,E)$ with shortest-path metric $d_G$ has highway dimension $h\in \mathbb{N}$ if for every $r>0$ and every vertex $v\in V$, there is a hitting set $H\subseteq B_G(v, cr)$ of size $|H|\leq h$ such that every shortest path $P$ in $B_G(v,cr)$ of length $w(P)>r$ intersects $H$.
\end{definition}

\begin{definition}[Functional Highway Dimension \cite{FF26}] \label{def:FunctionalHighway}
An undirected weighted graph $G=(V,E)$ has highway dimension $h:\mathbb{R}_{+}\rightarrow\mathbb{N}\cup\{\infty\}$ if for every $\varepsilon>0$, $r>0$, and $v\in V$, there is a hitting set $H\subseteq B_v = B_G(v,(4+8\epsilon)r)$ of size $|H|\leq h(\epsilon)$, such that for every $x,y\in B_v$ with $d_G(x,y)>r$, there is a path $P$ between $x$ and $y$ in $B_v$ of length $w(P)\leq(1+\epsilon)d_G(x,y)$ such that $P\cap H \neq\emptyset$.
\end{definition}

\section{Padded and Probabilistic Decompositions} \label{sec:Decompositions}

We now define key tools for producing neighborhood covers and pairwise covers. Namely, these are \textit{padded decompositions} and \textit{probabilistic decompositions} (see \cite{Bar96,CF25}).

\begin{definition}[Based on \cite{Bar96}] \label{def:Decompositions}
    Let $G=(V,E)$ be an undirected weighted graph, and let $\Delta>0$, $\alpha>0$ and $0<p\leq1$ be real parameters. A \textbf{strong (respectively, weak) $\boldsymbol{(\Delta,\alpha)}$-padded decomposition} with probability parameter $p$ is a distribution $\mathcal{D}$ of partitions with strong (resp., weak) radius at most $\alpha\Delta$, such that for every $u\in V$, the probability of the $\Delta$-ball $B_G(u,\Delta)=\{v\in V\;|\;d_G(u,v)\leq\Delta\}$ to be fully contained in one of the clusters is at least $p$, i.e.,
    \[\Pr_{\Pi\sim \mathcal{D}}[\exists_{C\in\Pi}\;B_G(u,\Delta)\subseteq C]\geq p~.\]

    A \textbf{strong (respectively, weak) $\boldsymbol{(\Delta,\alpha)}$-probabilistic decomposition} with probability parameter $p$ is a distribution $\mathcal{D}$ of partitions with strong (resp., weak) radius at most $\alpha\Delta$, such that for every $u,v\in V$ with $d_G(u,v)\leq\Delta$, the probability of $u$ and $v$ to be contained in one of the clusters is at least $p$, i.e.,
    \[\Pr_{\Pi\sim \mathcal{D}}[\exists_{C\in\Pi}\;u,v\in C]\geq p~.\]

    The parameter $\alpha$ is called the \textbf{radius blow-up} of the padded/probabilistic decomposition $\mathcal{D}$.
\end{definition}

Note that probabilistic decompositions are a relaxed notion of padded decompositions. That is, every padded decomposition is also a probabilistic decomposition. Indeed, for every $u,v\in V$ with $d_G(u,v)\leq\Delta$, the event $\exists_{C\in\Pi}\;u,v\in C$ contains the event $\exists_{C\in\Pi}\;B_G(u,\Delta)\subseteq C$, and thus has at least the same probability.

%\subsection{Known Results for Padded and Probabilistic Decompositions} \label{sec:KnownDecompositions}

Padded decompositions are extremely well-studied \cite{Bar96,Fil19,CF25}. We provide here a few bounds that are most relevant to this work.

%In Section \ref{sec:PDtoNC} we cite a result by \cite{CF25}, which converts neighborhood covers to weak padded decompositions. Applying this %result on Theorem \ref{thm:CFNeighborhoodCover} below gives the following padded decomposition.

\begin{theorem} \label{thm:KnownDecompositions}
Let $G=(V,E)$ be an $n$-vertex undirected weighted graph, let $k\geq1$ be an integer parameter, and let $\Delta>0$ be a real parameter.
\begin{enumerate}
    \item (\cite{Bar96}) The graph $G$ admits a strong $(\Delta,2k)$-padded decomposition with probability parameter $\Omega(n^{-1/k})$.

    \item (\cite{Fil19}, Theorem 4) The graph $G$ admits a strong $(\Delta,k+1)$-probabilistic decomposition with probability parameter $\Omega(n^{-1/k})$.

    \item (\cite{CF25}) If $G$ is $K_r$-minor-free, then it admits a weak $(\Delta,O(k))$-padded decomposition with probability parameter at least $r^{-1/k}$.

    \item (\cite{Fil19}, Corollary 1) If $G$ has doubling parameter $D$, then it admits a strong $(\Delta,O(k))$-padded decomposition with probability parameter at least $D^{-\frac{1}{k}}$
\end{enumerate}
\end{theorem}

\subsection{A New Probabilistic Decomposition for General Graphs} \label{sec:NewDecompositions}

In this section we improve the probabilistic decomposition for general graphs of \cite{Fil19}.
Our construction relies on a technique that was also used by \cite{LS93,CF25}. Specifically, we build a partition of the input graph $G=(V,E)$ by repeatedly selecting an uncovered vertex and growing a ball around it with a random radius $r$, such that $\frac{r}{\Delta}$ is a \textit{truncated} geometric random variable.

\begin{theorem} \label{thm:GeneralProbabilisticDecomposition}
    Any $n$-vertex undirected weighted graph $G=(V,E)$ admits a strong $(\Delta,k)$-probabilistic decomposition with probability parameter $\frac{1}{4}n^{-\frac{1}{k}}$, for any choice of a real parameter $\Delta>0$ and an integer parameter $k>0$.
\end{theorem}

\begin{proof}

Denote $p=(2n)^{-\frac{1}{k}}$. We say that $X$ is a truncated-geometric distributed random variable with parameters $k,p$, i.e., $X\sim TG(k,p)$, if
\[\Pr[X=i]=\begin{cases}
    (1-p)p^i & 0\leq i\leq k-1 \\
    p^k & i=k~.
\end{cases}\]

Since $p^k=(1-p)p^k+p\cdot p^k=(1-p)p^k+p^{k+1}$, we can say that for any $i\in\{0,1,...,k\}$ we have
\begin{equation} \label{eq:ProbBound}
    \Pr[X=i]\leq(1-p)p^i+p^{k+1}~.
\end{equation}
In addition, note that for any $i\in\{0,1,...,k\}$,
\begin{equation} \label{eq:TruncatedGeometricPDF}
    \Pr[X\geq i]=p^i~.
\end{equation}

We create a random partition $\Pi$ of $G$ as follows. Initialize $U=V$ as the set of yet uncovered vertices. Each time, and as long as $U\neq\emptyset$, we select an arbitrary vertex $z\in U$ and we draw an independent truncated-geometric distributed random variable $r_z\sim TG(k,p)$. Then, we insert the ball $B_z=B_{G[U]}(z,r_z\cdot\Delta)$ as a cluster to $\Pi$, and we remove all its vertices from $U$: $U\leftarrow U\setminus B_i$. When $U=\emptyset$, we obtain a partition $\Pi$ of $G$. By definition, each of the clusters in $\Pi$ has a strong radius of at most $k\Delta$ (i.e., radius blow-up of $k$).

Fix $u,v\in V$ with $d_G(u,v)\leq\Delta$, and let $P$ be a shortest $u$-$v$ path. For every vertex $z\in V$ we define two events: $\text{First}(z)$ denotes the event that $z$ is the first vertex to have $V(P)\cap B_z\neq\emptyset$ (in particular, $z$ was selected as a center of a cluster in the partition $\Pi$); next, $\text{Fail}(z)\subseteq\text{First}(z)$ denotes the event that $z$ is the first vertex to have $V(P)\cap B_z\neq\emptyset$, but $V(P)\nsubseteq B_z$.

We will now prove that for all vertices $z\in V$, the probability of $\text{Fail}(z)$ is bounded approximately by $(1-p)\Pr[\text{First}(z)]$.

\begin{claim} \label{claim:EventProbRatio}
    For every $z\in V$, $\Pr[\text{Fail}(z)]\leq(1-p)\cdot\Pr[\text{First}(z)]+p^{k+1}$.
\end{claim}

\begin{proof}

Fix a vertex $z\in V$. We estimate the probability of $\text{Fail}(z)$ \textit{conditioned} on the state of the graph when $z$ was selected. That is, we condition on the vertices in $U_z$, the set of uncovered vertices before the cluster $B_z$ is constructed. We consider two cases. First, if $V(P)\nsubseteq U_z$, then $z$ cannot be the first to have $V(P)\cap B_z\neq\emptyset$, and thus $\Pr[\text{Fail}(z)]=0\leq(1-p)\Pr[\text{First}(z)]+p^{k+1}$.

The second case is that $V(P)\subseteq U_z$. Note that in this case we have $V(P)\cap B_z\neq\emptyset$ (i.e., $\text{First}(z)$ occurs) if and only if the radius $r_z\cdot\Delta$ is at least $d_z(P)=d_{G[U_z]}(z,P)$, the distance between $z$ and its closest vertex on $P$ in the remaining graph. Moreover, if $r_z\cdot\Delta\geq d_z(P)+\Delta$, then we also have $V(P)\subseteq B_z$ (i.e., $\text{Fail}(z)$ does not occur), since for every vertex $x$ on $P$, and for the closest vertex $z_0\in V(P)$ to $z$,
\begin{eqnarray*}
    d_{G[U_z]}(z,x)\leq d_{G[U_z]}(z,z_0)+d_{G[U_z]}(z_0,x)
    \leq d_{G[U_z]}(z,P)+w(P)\leq d_z(P)+\Delta\leq r_z\cdot\Delta~.
\end{eqnarray*}
Recall that $r_z$ is always an integer. Thus, we conclude that, conditioned on $U_z$, $\text{First}(z)$ occurs if and only if $r_z\geq\left\lceil\frac{d_z(P)}{\Delta}\right\rceil$, and that if $\text{Fail}(z)$ occurs then $r_z<\left\lceil\frac{d_z(P)}{\Delta}\right\rceil+1$, i.e., $r_z=\left\lceil\frac{d_z(P)}{\Delta}\right\rceil$. Hence, in this case
\begin{eqnarray*}
    \Pr[\text{Fail}(z)|U_z]&\leq&\Pr\left[r_z=\left\lceil\frac{d_z(P)}{\Delta}\right\rceil\bigg|U_z\right]\\
    &\stackrel{(\ref{eq:ProbBound})}{\leq}&(1-p)p^{\left\lceil\frac{d_z(P)}{\Delta}\right\rceil}+p^{k+1}\\
    &\stackrel{(\ref{eq:TruncatedGeometricPDF})}{=}&(1-p)\cdot\Pr\left[r_z\geq\left\lceil\frac{d_z(P)}{\Delta}\right\rceil\bigg|U_z\right]+p^{k+1}\\
    &=&(1-p)\Pr[\text{First}(z)|U_z]+p^{k+1}~.
\end{eqnarray*}

In conclusion, we obtained $\Pr[\text{Fail}(z)|U_z]\leq(1-p)\cdot\Pr[\text{First}(z)|U_z]+p^{k+1}$, for every subset $U_z\subseteq V$. Summing over all these subsets, we get
\begin{eqnarray*}
    \Pr[\text{Fail}(z)]&=&\sum_{U\subseteq V}\Pr[\text{Fail}(z)|U_z=U]\cdot\Pr[U_z=U]\\
    &\leq&\sum_{U\subseteq V}\left[(1-p)\cdot\Pr[\text{First}(z)|U_z=U]+p^{k+1}\right]\cdot\Pr[U_z=U]\\
    &=&(1-p)\cdot\sum_{U\subseteq V}\Pr[\text{First}(z)|U_z=U]\cdot\Pr[U_z=U]+p^{k+1}\cdot\sum_{U\subseteq V}\Pr[U_z=U]\\
    &=&(1-p)\Pr[\text{First}(z)]+p^{k+1}~,
\end{eqnarray*}
as desired.
    
\end{proof}

Note that if the path $P$ is fully contained in a cluster $B_z\in\Pi$, it means that $z$ is the first vertex with $V(P)\cap B_z\neq\emptyset$, i.e., $\text{First}(z)$ occurs. That is, this is the event $\text{First}(z)\setminus\text{Fail}(z)$. Therefore, $P$ is not fully contained in a cluster of $\Pi$ if and only if $\bigcup_{z\in V}\text{Fail}(z)$ occurs. We use Claim \ref{claim:EventProbRatio} to bound the probability of this event.
\begin{eqnarray*}
    \Pr[\forall_{B\in\Pi}\;V(P)\nsubseteq B]
    &=&\Pr\left[\bigcup_{z\in V}\text{Fail}(z)\right]\leq\sum_{z\in V}\Pr[\text{Fail}(z)]\\
    &\stackrel{\text{Claim }\ref{claim:EventProbRatio}}{\leq}&\sum_{z\in V}\left[(1-p)\Pr[\text{First}(z)]+p^{k+1}\right]\\
    &\leq&(1-p)\cdot\sum_{z\in V}\Pr[\text{First}(z)]+p^{k+1}\cdot n\\
    &=&1-p+p^{k+1}\cdot n~.\\
\end{eqnarray*}
The last step is due to the fact that the events $\text{First}(z)$ are pairwise disjoint, and at least one $z\in V$ has $V(P)\cap B_z\neq\emptyset$. 

We conclude that for a single vertex pair $u,v\in V$ with $d_G(u,v)\leq\Delta$, the probability that there is a cluster $B\in\Pi$ that contains both $u$ and $v$ is at least 
\[1-[1-p+p^{k+1}\cdot n]=p(1-p^k\cdot n)=p(1-(2n)^{-\frac{k}{k}}\cdot n)=\frac{1}{2}p=\frac{1}{2}(2n)^{-\frac{1}{k}}\geq\frac{1}{4}n^{-\frac{1}{k}}~,\]
as desired.

\end{proof}

It is not hard to see that with probability at least $\frac{1}{2}$, the algorithm of Theorem  \ref{thm:GeneralProbabilisticDecomposition} produces a $(\Delta,k-1)$-probabilistic decomposition with probability parameter $\frac{1}{4}n^{-\frac{1}{k}}$ (note that it produces a $(\Delta,k)$-probabilistic decomposition with the same probability parameter, with probability $1$). We note that Theorem \ref{thm:GeneralProbabilisticDecomposition} cannot be strengthened to produce such a $(\Delta,k-1)$-probabilistic decomposition with probability $1$, or with high probability. Indeed, there is a folklore reduction (explicated in Lemma \ref{lemma:PDtoNC} below), which produces an $O(n^{\frac{1}{k}}\log n)$-layered $(\Delta,k-1)$-pairwise cover (see Definition \ref{def:NCandPC} below), by sampling such probabilistic decompositions $O(n^{\frac{1}{k}}\log n)$ times. This reduction is applicable if the sampling procedure produces a valid probabilistic decomposition with high probability, but not with a constant probability. Such layered neighborhood cover scheme implies in turn $(2k-2+\epsilon)$-spanners of size $\tilde{O}_{\epsilon}(n^{1+\frac{1}{k}})$, for general unweighted graphs, for all $k=2,3,...$. However, there are values of $k$ (such as $k=3,4,6$) for which there exists $n$-vertex graphs of girth at least $2k$ with $O(n^{1+\frac{1}{k-1}})$ edges \cite{Ben66,Brown66,FS13}, i.e., any spanner with stretch $2k-2+\epsilon<2k-1$ for them requires $\Omega(n^{1+\frac{1}{k-1}})$ edges. This is a contradiction (for other values of $k$, this would contradict Erd\H{o}s girth conjecture).

\section{Neighborhood and Pairwise Covers} \label{sec:Covers}

The next notion we discuss is that of \textit{neighborhood covers} and \textit{pairwise covers}. Neighborhood covers were introduced by Awerbuch and Peleg \cite{AP90a} and have found numerous applications. Pairwise covers are a relaxed variant of neighborhood covers. Note that in many works \cite{AP90a,Fil19,CF25}, the definitions of these covers bound the \textit{diameter} of the clusters, rather than their radius.

\begin{definition} \label{def:NCandPC}
    Given an undirected weighted graph $G=(V,E)$ and real parameters $\Delta>0$ and $\alpha>0$, a \textbf{strong (respectively, weak) $\boldsymbol{(\Delta,\alpha)}$-neighborhood cover} is a clustering $\mathcal{C}$ with strong (resp., weak) radius at most $\alpha\Delta$, such that for every $u\in V$ there is a cluster $C\in\mathcal{C}$ with $B_G(u,\Delta)=\{v\in V\;|\;d_G(u,v)\leq \Delta\}\subseteq C$.

    A \textbf{strong (respectively, weak) $\boldsymbol{(\Delta,\alpha)}$-pairwise cover} is a clustering $\mathcal{C}$ with strong (resp., weak) radius at most $\alpha\Delta$, such that for every $u,v\in V$ with $d_G(u,v)\leq\Delta$, there exists a cluster $C\in\mathcal{C}$ that contains both $u$ and $v$.

    The parameter $\alpha$ is called the \textbf{radius blow-up} of the neighborhood/pairwise cover.
\end{definition}

Note that any $(\Delta,\alpha)$-neighborhood cover $\mathcal{C}$ is also a $(\Delta,\alpha)$-pairwise cover. Indeed, the clusters have the same bound on their radius, and if $u,v\in V$ have distance $d_G(u,v)\leq\Delta$, then $u$ and $v$ are in the ball $B_G(u,\Delta)$, which is contained in one of the clusters of $\mathcal{C}$.

We cite here the most relevant results that are known for neighborhood and pairwise covers, for several graph families. %We start with the following result by \cite{AP90a} for general graphs.

\begin{theorem} \label{thm:KnownNeighborhoodCovers}
    Let $G=(V,E)$ be an $n$-vertex undirected weighted graph, let $k\geq1$ be an integer parameter, and let $\Delta,\epsilon>0$ be real parameters.
    \begin{enumerate}
        \item (\cite{AP90a}) The graph $G$ admits a strong $O(kn^{\frac{1}{k}})$-layered strong $(\Delta,2k-1)$-neighborhood cover.

        \item (\cite{Fil25}) If $G$ is $K_r$-minor-free, then it admits a strong $O\left(r^2\right)$-layered $(\Delta,O(r))$-neighborhood cover.

        \item (\cite{Fil25}) If $G$ is $K_r$-minor-free, then it admits a strong $O\left(\frac{1}{\epsilon}\right)^r$-layered $(\Delta,4+\epsilon)$-neighborhood cover. %\ref{?} %CHECK IF THE RESULTS OF FIL25 HOLD FOR RADIUS

        \item (\cite{CF25}) If $G$ is $K_r$-minor-free, then it admits a weak $O\left(\frac{r^4}{\epsilon^2}\right)$-layered $(\Delta,8+\epsilon)$-neighborhood cover. %\ref{?} %CHECK IF THE RESULT HOLDS FOR RADIUS

        \item (\cite{FF26}, Theorem $6.5$) If $G$ has a highway dimension $h$, then it admits a strong $O(h(\epsilon)^2)$-layered $(\Delta,O\left(\frac{1}{\epsilon}\right))$-neighborhood cover.

        \item (\cite{FF26}) If $G$ has a highway dimension $h$, then it admits a strong $O(h(\epsilon)^{\frac{1}{k}}\cdot\log n)$-layered $(\Delta,O\left(k\right))$-neighborhood cover.
    \end{enumerate}
\end{theorem}

\subsection{Reductions to and from Padded or Probabilistic Decompositions} \label{sec:PDtoNC}

Given a padded (respectively, pairwise) decomposition of a given graph, there is an easy reduction that creates a layered neighborhood (resp., pairwise) cover. %This reduction appeared, e.g., in \cite{?}. 
We bring its  proof in Appendix \ref{sec:MissingProofs} for convenience.

\begin{lemma} \label{lemma:PDtoNC}
    Suppose that the graph $G=(V,E)$ admits a strong (respectively, weak) $(\Delta,\alpha)$-probabilistic decomposition $\mathcal{D}$ with probability parameter $p$. Then, $G$ also admits a strong (rep., weak) $O\left(\frac{\log n}{p}\right)$-layered $(\Delta,\alpha)$-pairwise cover $\mathcal{C}$. Moreover, if $\mathcal{D}$ is a strong (respectively, weak) $(\Delta,\alpha)$-\textbf{padded} decomposition with probability parameter $p$, then $\mathcal{C}$ is a strong (resp., weak) $O\left(\frac{\log n}{p}\right)$-layered $(\Delta,\alpha)$-\textbf{neighborhood} cover.
\end{lemma}

\def\Proof-lmPDtoNC
{
\begin{proof}

We draw $Z=\left\lceil\frac{3\ln n}{p}\right\rceil$ independent partitions $\Pi^1,\Pi^2,...,\Pi^Z$ from the distribution $\mathcal{D}$, and we define
\[\mathcal{C}=\Pi^1\cup\Pi^2\cup\cdots\cup\Pi^Z~.\]
By the definition of probabilistic decomposition, every cluster in any of the chosen partitions $\Pi^i$ has strong (resp., weak) radius at most $\alpha\Delta$. 

For a single vertex pair $u,v\in V$ with $d_G(u,v)\leq\Delta$ and a single index $i\in\{1,2,...,Z\}$, the probability that there is a cluster $C\in\Pi^i$ that contains both $u$ and $v$ is at least $p$. Equivalently, the probability of $u$ and $v$ \textit{not} to be contained in the same cluster of $\Pi^i$ is at most $1-p$. Thus, the probability of $u$ and $v$ not to be contained in a cluster of $\Pi^i$, for \textit{every} index $i=1,2,...,Z$, is at most
\[\left(1-p\right)^Z\leq e^{-pZ}\leq e^{-3\ln n}=\frac{1}{n^3}~.\]
By the union bound, the probability that there exists a vertex pair $u,v\in V$ with $d_G(u,v)\leq\Delta$, such that $u$ and $v$ are not contained in any of the clusters of $\Pi^i$, for any $i$, is at most $\binom{n}{2}\cdot\frac{1}{n^3}<\frac{1}{n}<1$. Therefore, there is a way to choose the partitions $\Pi^i$ such that for every $u,v\in V$ with $d_G(u,v)\leq\Delta$ there is an index $1\leq i\leq Z$ and a cluster $C\in\Pi^i$, such that $u,v\in C$. That is, the $Z$-layered clustering
\[\mathcal{C}=\Pi^1\cup\Pi^2\cup\cdots\cup\Pi^Z~,\]
for $Z=\left\lceil\frac{3\ln n}{p}\right\rceil=O\left(\frac{\log n}{p}\right)$, is a strong (resp., weak) $(\Delta,2k)$-pairwise cover.

A similar proof shows that if $\mathcal{D}$ is a strong (respectively, weak) $(\Delta,\alpha)$-\textbf{padded} decomposition with probability parameter $p$, then $\mathcal{C}$ is a strong (rep., weak) $O\left(\frac{\log n}{p}\right)$-layered $(\Delta,\alpha)$-\textbf{neighborhood} cover. Specifically, given a fixed vertex $u\in V$ and a fixed $i\in\{1,2,...,Z\}$, the probability of $B_G(u,\Delta)$ not to be contained in one of the clusters of $\Pi^i$ is at most $1-p$. Thus, the probability that it is not contained in any of the clusters of $\mathcal{C}$ is at most $(1-p)^Z\leq\frac{1}{n^3}$. By the union bound, the probability that there is some $u\in V$, such that $B_G(u,\Delta)$ is not contained in any of the clusters of $\mathcal{C}$, is at most $\frac{1}{n}<1$. Hence, there is a choice of the partitions $\Pi^i$ such that $\mathcal{C}$ is a strong (resp., weak) $(\Delta,\alpha)$-neighborhood cover.

\end{proof}
}
The next theorem follows from Lemma \ref{lemma:PDtoNC}, applied on our improved probabilistic decompositions for general graphs in Theorem \ref{thm:GeneralProbabilisticDecomposition}.

\begin{theorem} \label{thm:NewPairwiseCoverGeneral}
    Any $n$-vertex undirected weighted graph $G=(V,E)$ admits a strong $O(n^{\frac{1}{k}}\log n)$-layered $(\Delta,k)$-pairwise cover, for any choice of a real parameter $\Delta>0$ and an integer parameter $k>0$.
\end{theorem}

For $K_r$-minor-free graphs, we obtain the following result by applying Lemma \ref{lemma:PDtoNC} on Theorem \ref{thm:FilPaddedDecomposition} (with constant $\epsilon$ and $c\cdot k$ instead of $k$, for a suitable constant $c$).

\begin{theorem} \label{thm:CFAfterReductions}
    Suppose that $G=(V,E)$ is an $n$-vertex undirected weighted $K_r$-minor-free graph, and let $k\geq1$ and $\Delta>0$ be real parameters.
    Then, $G$ admits a weak $O(r^{\frac{1}{k}}\log n)$-layered $(\Delta,O(k))$-neighborhood cover.    
\end{theorem}

Similarly, for graphs with doubling parameter $D$, the following theorem follows by applying Lemma \ref{lemma:PDtoNC} on Item $(4)$ in Theorem \ref{thm:KnownDecompositions}.

\begin{theorem} \label{thm:NeighborhoodCoverForDoubling}
    Let $G=(V,E)$ be an $n$-vertex undirected weighted graph, let $k\geq1$ be an integer parameter, and let $\Delta>0$ be a real parameter. If the induced metric of $G$ has doubling parameter at most $D$, then $G$ admits a strong $O(D^{\frac{1}{k}}\cdot\log n)$-layered $(\Delta,O(k))$-neighborhood cover.
\end{theorem}

%\subsection{Reduction from Padded Decompositions to Neighborhood Covers} \label{sec:NCtoPD}

Consider Lemma \ref{lemma:PDtoNC}, which converts a padded decomposition into a layered neighborhood cover. Reductions in the opposite direction exist as well. For example, given an $s$-layered $(\Delta,\alpha)$-neighborhood cover $\mathcal{C}=\Pi^1\cup\Pi^2\cup\cdots\cup\Pi^s$, one can simply draw a partition $\Pi^i$ uniformly at random, i.e., define $\mathcal{D}$ as a uniform distribution over the set $\{\Pi^1,...,\Pi^s\}$. Since every $\Delta$-ball $B_G(u,\Delta)$ is contained in a cluster $C\in\Pi^i$ for \textit{some} $i$, there is a probability of at least $\frac{1}{s}$ that $B_G(u,\Delta)$ will be contained in a cluster of the chosen random partition. This simple reduction gives the following result.

\begin{lemma} \label{lemma:SimpleNCtoPD}
    Given a strong (respectively, weak) $s$-layered $(\Delta,\alpha)$-pairwise cover for a graph $G$, there is also a strong (resp., weak) $(\Delta,\alpha)$-probabilistic decomposition of $G$ with probability parameter $\frac{1}{s}$. Moreover, if $G$ admits a strong (resp., weak) $s$-layered $(\Delta,\alpha)$\textbf{-neighborhood} cover, then it also admits a strong (resp., weak) $(\Delta,\alpha)$\textbf{-padded} decomposition with probability parameter $\frac{1}{s}$.
\end{lemma}

In \cite{CF25}, the authors provided a reduction with a wider range of parameters. On the other hand, their reduction produces weak padded decompositions, even if one starts from a strong neighborhood cover.

\begin{lemma}[Theorem $4$ from \cite{CF25}] \label{lemma:NCtoPD}
    Suppose that the graph $G=(V,E)$ admits a $(\Delta,\alpha)$-neighborhood cover with overlap at most $s$. Then, for every parameter $k\geq1$, the graph $G$ admits a weak $(\Delta,4\alpha k)$-padded decomposition with probability parameter $s^{-O(\frac{1}{k})}$.
\end{lemma}

This reduction, applied on Item $(4)$ in Theorem \ref{thm:KnownNeighborhoodCovers}, implies the following result.

\begin{theorem} \label{thm:FilPaddedDecomposition}
    For any $k \ge 1$, $r = 2,3,\ldots$ and $\Delta > 0$, every undirected weighted $K_r$-minor-free graph admits a weak $(\Delta,O(k))$-padded decomposition with probability parameter $r^{-O(\frac{1}{k})}$.
\end{theorem}

%\subsection{Known Results for Neighborhood and Pairwise Covers} \label{sec:KnownCovers}

\subsection{New Results for Neighborhood and Pairwise Covers} \label{sec:NewCovers}

In this section, we devise new results for neighborhood and pairwise covers, which are not obtained by applying the reduction of Lemma \ref{lemma:PDtoNC}. %on the results of Section \ref{sec:Decompositions}.
For this purpose, we first prove a simple useful property of layered neighborhood/pairwise covers. Specifically, we show that $s$-layered clusterings for disjoint vertex sets can be merged into a single $s$-layered clustering, and that if these clusterings are neighborhood/pairwise covers, their union is a neighborhood/pairwise cover with the same parameters.

\begin{lemma} \label{lemma:UnifyDisjointCovers}
    Let $G=(V,E)$ be a graph with connected components $A_1,A_2,A_3,...$, and fix a parameter $s\geq0$. If $\mathcal{C}^j$ is an $s$-layered clustering of the component $A_j$, for every $j$, then the union $\mathcal{C}=\bigcup_{j\geq1}\mathcal{C}^j$ is an $s$-layered clustering of $G$. 
    
    Moreover, if $\mathcal{C}^j$ is a $(\Delta,\alpha)$-pairwise (respectively, $(\Delta,\alpha)$-neighborhood) cover for every $j\geq1$, then $\mathcal{C}$ is a $(\Delta,\alpha)$-pairwise (resp., $(\Delta,\alpha)$-neighborhood) cover.
\end{lemma}

\begin{proof}

By definition, for every $j\geq1$ there is a sequence of partitions $\Pi^j_1,\Pi^j_2,...,\Pi^j_s$ of $A_j$ such that $\mathcal{C}^j=\Pi^j_1\cup\cdots\cup\Pi^j_s$. Since the components $A_j$ are pairwise disjoint, the union $\bar{\Pi}_i=\bigcup_{j\geq1}\Pi^j_i$, for every fixed $1\leq i\leq s$, is a partition of $G$. Thus, we can write
\[\mathcal{C}=\bigcup_{j\geq1}\mathcal{C}^j=\bigcup_{j\geq1}\bigcup_{i=1}^s\Pi^j_i=\bigcup_{i=1}^s\bar{\Pi}_i~,\]
i.e., $\mathcal{C}$ is an $s$-layered clustering.

Suppose now that $\mathcal{C}^j$ is a $(\Delta,\alpha)$-pairwise cover for every $j\geq1$. If $u,v\in V$ satisfy $d_G(u,v)\leq\Delta$, then in particular, $u$ and $v$ are in the same connected component $A_j$, and therefore there is a cluster $C\in\mathcal{C}^j\subseteq\mathcal{C}$ that contains both $u$ and $v$.

Similarly, if $\mathcal{C}^j$ is a $(\Delta,\alpha)$-neighborhood cover for every $j\geq1$, then for every $u\in V$, the ball $B_G(u,\Delta)$ is fully contained in some component $A_j$. Thus, there is a cluster $C\in\mathcal{C}^j\subseteq\mathcal{C}$ such that $B_G(u,\Delta)\subseteq C$.

\end{proof}

\subsubsection{Small-Radius Covers for Path-Separable Graphs} \label{sec:SmallRadiusCoverPathSeparable}

In this section, we devise $(\Delta,\alpha)$-pairwise and $(\Delta,\alpha)$-neighborhood covers with $\alpha=1+\epsilon$ and $\alpha=2+\epsilon$, respectively, for path-separable graphs (see Definition \ref{def:PathSeparable}). A related construction with $\alpha=O(1)$ was provided by Busch et al. \cite{BLT14}, but their covers have larger values of $\alpha$. Our construction is also related to that of \cite{ES26}, but the latter construction produces tree covers rather than neighborhood/pairwise covers. Similarly to previous work by \cite{Tho04,Kle02,GKR04,BFN22,ES26}, we extract a small number of special vertices called \textit{landmarks} from each separator path, and grow clusters around each of these landmarks. To form a \textit{layered} cover out of all these clusters, we describe a delicate way to unify disjoint clusters into a single partition.

The following lemma is from \cite{ES26}. It finds a small number of landmarks on a given path $Q$, that divides $Q$ to sub-paths of bounded weight.

\begin{lemma}[\cite{ES26}] \label{lemma:FindLandmarks}
    Let $Q$ be a path in an undirected weighted graph $G=(V,E)$, and denote its endpoints by $x,y$. For every positive parameter $\eta>0$, there is a sequence $x=q_1,q_2,...,q_t=y$ of vertices on $Q$, called $\boldsymbol{\eta}$-\textbf{landmarks}, that satisfies the following properties (here, $Q[a,b]$ denotes the sub-path of $Q$ between $a$ and $b$, for any two vertices $a,b$ on $Q$).
\begin{enumerate}
    \item For every $1\leq i<t$, the sub-path $Q[q_i,q_{i+1}]$ is a path of weight at most $\eta$, or a single edge.
    \item For any sub-path $Q'$ of $Q$, there are at most $\frac{2w(Q')}{\eta}+1$ $\eta$-landmarks on $Q'$.
\end{enumerate}
\end{lemma}

The next theorem employs the landmarks of Lemma \ref{lemma:FindLandmarks} to construct layered $(\Delta,1+\epsilon)$-pairwise covers by growing $(1+\epsilon)\Delta$-bounded radius clusters around each landmark, using some of them to form a partition, and continuing recursively.

\begin{theorem} \label{thm:SmallRadiusCoversForPathSeparable}
    Fix some positive parameters $\Delta,\epsilon>0$. Every $n$-vertex $p$-path-separable graph $G=(V,E)$ has a strong $\left(\left\lceil\frac{2}{\epsilon}\right\rceil+3\right)p\log n$-layered $(\Delta,1+\epsilon)$-pairwise cover and strong $\left(\left\lceil\frac{4}{\epsilon}\right\rceil+3\right)p\log n$-layered $(\Delta,2+\epsilon)$-neighborhood cover.
\end{theorem}

\begin{proof}

We provide a recursive construction of a $\left(\left\lceil\frac{4}{\epsilon}\right\rceil+3\right)p\log n$-layered clustering $\mathcal{C}$, which is both a strong $(\Delta,1+\frac{\epsilon}{2})$-pairwise cover and a strong $(\frac{\Delta}{2},2+\epsilon)$-neighborhood cover. By replacing $\epsilon$ by $2\epsilon$ in the former, and replacing $\Delta$ by $2\Delta$ in the latter, we obtain the desired results.

By Definition \ref{def:PathSeparable}, the graph $G$ admits a separator $S=P_0\cup P_1\cup\cdots\cup P_{\ell-1}$, where every $P_i$ is a union of shortest paths in the graph $H_i=G\setminus\bigcup_{i'<i}P_{i'}$. Each connected component $A_j$ of the graph $G\setminus S$ contains at most $\frac{n}{2}$ vertices. Recursively, for each component $A_j$, we construct a $\left(\left\lceil\frac{4}{\epsilon}\right\rceil+3\right)p\log\frac{n}{2}$-layered clustering $\mathcal{C}^j$, which is both a strong $(\Delta,1+\frac{\epsilon}{2})$-pairwise cover and a strong $(\frac{\Delta}{2},2+\epsilon)$-neighborhood cover.

By Lemma \ref{lemma:UnifyDisjointCovers}, the union $\tilde{\mathcal{C}}=\bigcup_{j\geq1}\mathcal{C}^j$ is a $\left(\left\lceil\frac{4}{\epsilon}\right\rceil+3\right)p\log\frac{n}{2}$-layered strong $(\Delta,1+\frac{\epsilon}{2})$-pairwise cover and a strong $(\frac{\Delta}{2},2+\epsilon)$-neighborhood cover for the graph $G\setminus S$. %Moreover, every cluster $C\in\tilde{\mathcal{C}}$ originates in one of the clusterings $\mathcal{C}^j$, and thus satisfies the assertion of the lemma: there is a tree $T(C)$ such that for every $u,v\in C$, $d_{T(C)}(u,v)\leq d_G(u,v)+\epsilon\Delta$.

Next, fix $i\in\{0,1,...,\ell-1\}$, and let $Q$ be one of the paths that form $P_i$. Denote the endpoints of $Q$ by $x$ and $y$, and let $x=q_1,q_2,...,q_{t_Q}=y$ be $\eta$-\textit{landmarks} on $Q$, for $\eta=\epsilon\Delta$ (from Lemma \ref{lemma:FindLandmarks}):
\begin{enumerate}
    \item For every $s<t_Q$, the sub-path $Q[q_s,q_{s+1}]$ is a path of weight at most $\epsilon\Delta$, or a single edge.
    \item For any sub-path $Q'$ of $Q$, there are at most $\frac{2w(Q')}{\epsilon\Delta}+1$ landmarks in $Q'$.
\end{enumerate}

For every landmark $q_s$ on $Q$, let $C(Q,s)$ be the cluster of all vertices in the graph $H_i=G\setminus\bigcup_{i'<i}P_{i'}$ of distance at most $\left(1+\frac{\epsilon}{2}\right)\Delta$ from $q_s$. That is,
\[C(Q,s)=\left\{v\in V(H_i)\;\bigg|\;d_{H_i}(q_s,v)\leq\left(1+\frac{\epsilon}{2}\right)\Delta\right\}~.\]

We claim that for any two indices $s_1,s_2\leq t_Q$ such that $s_2>s_1+\frac{4}{\epsilon}+2$ we have $C(Q,s_1)\cap C(Q,s_2)=\emptyset$. Indeed, if there was $v\in C(Q,s_1)\cap C(Q,s_2)$, then
\[d_{H_i}(q_{s_1},q_{s_2})\leq d_{H_i}(q_{s_1},v)+d_{H_i}(v,q_{s_2})\leq2\left(1+\frac{\epsilon}{2}\right)\Delta=(2+\epsilon)\Delta~,\]
and since $Q$ is a shortest path in $H_i$, we conclude that $w(Q[q_{s_1},q_{s_2}])\leq(2+\epsilon)\Delta$. By Item $(2)$ above, it means that the number of landmarks in $Q[q_{s_1},q_{s_2}]$ is at most $\frac{2(2+\epsilon)}{\epsilon}+1=\frac{4}{\epsilon}+3$, i.e., $s_2\leq s_1+\frac{4}{\epsilon}+2$. This is a contradiction. 

This implies that for every $\sigma=1,2,...,\min\{\lceil\frac{4}{\epsilon}\rceil+3,t_Q\}$, the clusters
\[\left\{C\left(Q,s\right)\;\bigg|\;1\leq s\leq t_Q\;,\;s\equiv \sigma\mod{\left(\left\lceil\frac{4}{\epsilon}\right\rceil+3\right)}\right\}\]
are pairwise disjoint. We define a partition $\Pi(Q,\sigma)$ that includes all these clusters $C(Q,s)$ (where $s\equiv \sigma\mod{\left(\left\lceil\frac{4}{\epsilon}\right\rceil+3\right)}$). If $\bigcup_{C\in\Pi(Q,\sigma)}C\neq V$, we add to $\Pi(Q,\sigma)$ every vertex of $V\setminus\bigcup_{C\in\Pi(Q,\sigma)}C$ as a singleton. %See illustration in Figure \ref{fig:SinglePathForestCover}. 
We can finally define the resulting clustering $\mathcal{C}$ as follows.
\[\mathcal{C}=\tilde{\mathcal{C}}\cup\bigcup_{Q\text{ in }S}\bigcup_{s=1}^{\min\left\{\left\lceil\frac{4}{\epsilon}\right\rceil+3,t_Q\right\}}\Pi(Q,\sigma)~,\]
where ``$Q$ in $S$" means that $Q$ is one of the paths that form $P_i$, for some $i\in\{0,1,2,...,\ell-1\}$. Recall that $S=P_0\cup P_1\cup\cdots\cup P_{\ell-1}$, and that $\tilde{\mathcal{C}}$ is a $\left(\left\lceil\frac{4}{\epsilon}\right\rceil+3\right)p\log\frac{n}{2}$-layered clustering of $G\setminus S$, which is both a strong $(\Delta,1+\frac{\epsilon}{2})$-pairwise cover and a strong $(\frac{\Delta}{2},2+\epsilon)$-neighborhood cover.

Following its definition, the clustering $\mathcal{C}$ is the union of at most
\[\left(\left\lceil\frac{4}{\epsilon}\right\rceil+3\right)p\log\frac{n}{2}+\left(\left\lceil\frac{4}{\epsilon}\right\rceil+3\right)p=\left(\left\lceil\frac{4}{\epsilon}\right\rceil+3\right)p\log n,\] 
partitions, and therefore it is a $\left(\left\lceil\frac{4}{\epsilon}\right\rceil+3\right)p\log n$-layered clustering.

Next, we prove that $\mathcal{C}$ is a strong $(\Delta,1+\frac{\epsilon}{2})$-pairwise cover. Regarding the radius of the clusters, note that every cluster in $\mathcal{C}$ is either from the $(\Delta,1+\frac{\epsilon}{2})$-pairwise cover $\tilde{\mathcal{C}}$, and thus has strong radius at most $\left(1+\frac{\epsilon}{2}\right)\Delta$, or is of the form $C(Q,s)$, which has strong radius $\left(1+\frac{\epsilon}{2}\right)\Delta$ by definition.

Fix some $u,v\in V$ with $d_G(u,v)\leq\Delta$, and let $P_{u,v}$ be a shortest $u$-$v$ path in $G$. If $P_{u,v}$ does not intersect the separator $S$, then $P_{u,v}$ is contained in $G\setminus S$. In this case, by the induction hypothesis, there is $C\in\tilde{\mathcal{C}}\subseteq\mathcal{C}$ that contains both $u$ and $v$.

Otherwise, the path $P_{u,v}$ intersects $S$. Let $i$ be the smallest index such that $P_{u,v}$ intersects a path $Q$ from $P_i\subseteq S$. Let $z$ be a vertex in which $P_{u,v}$ and $Q$ intersect, and let $q_s$ be the $\epsilon\Delta$-landmark on $Q$ that is the closest to $z$. If $z=q_s$, then clearly $d_{H_i}(z,q_s)=0$. If $z\neq q_s$, then $z$ must be either on the sub-path $Q[q_{s-1},q_s]$ or on the sub-path $Q[q_s,q_{s+1}]$. We assume the former, as the latter is analyzed analogously. Since $z\in Q[q_{s-1},q_s]$ and is not equal to $q_s$ or $q_{s-1}$, we conclude by Item $(1)$ of Lemma \ref{lemma:FindLandmarks} that $w(Q[q_{s-1},q_s])\leq\epsilon\Delta$. The vertex $q_s$ is closer to $z$ than $q_{s-1}$, and therefore $d_{H_i}(z,q_s)= d_Q(z,q_s)\leq\frac{\epsilon}{2}\Delta$. This shows that in any case, $d_{H_i}(z,q_s)\leq\frac{\epsilon}{2}\Delta$.

Next, note that
\begin{equation} \label{eq:uDist}
    d_{H_i}(u,q_s)\leq d_{H_i}(u,z)+d_{H_i}(z,q_s)\leq d_{H_i}(u,z)+\frac{\epsilon}{2}\Delta\leq\left(1+\frac{\epsilon}{2}\right)\Delta~,
\end{equation}
and similarly,
\begin{equation} \label{eq:vDist}
    d_{H_i}(v,q_s)\leq d_{H_i}(v,z)+\frac{\epsilon}{2}\Delta\leq\left(1+\frac{\epsilon}{2}\right)\Delta~.
\end{equation}
In particular, $u,v\in C(Q,s)\in\mathcal{C}$. This concludes the proof that $\mathcal{C}$ is a strong $(\Delta,1+\frac{\epsilon}{2})$-pairwise cover. 

To prove that $\mathcal{C}$ is also a strong $(\frac{\Delta}{2},2+\epsilon)$-neighborhood cover, recall that the strong radius of each cluster in $\mathcal{C}$ is at most $\left(1+\frac{\epsilon}{2}\right)\Delta=(2+\epsilon)\cdot\frac{\Delta}{2}$. For every vertex $u\in V$, if the ball $B_G(u,\frac{\Delta}{2})$ is fully contained in $G\setminus S$, then by our recursive construction, this ball is contained in a cluster $C\in\tilde{\mathcal{C}}\subseteq\mathcal{C}$. 

Otherwise, let $i$ be the smallest index such that $B_G(u,\frac{\Delta}{2})$ intersects a path $Q$ from $P_i\subseteq S$. Let $z$ be a vertex in which $B_G(u,\frac{\Delta}{2})$ and $Q$ intersect, and let $q_s$ be the $\epsilon\Delta$-landmark on $Q$ that is the closest to $z$. Using the same argument as above, we can show that $d_{H_i}(z,q_s)\leq\frac{\epsilon}{2}\Delta$. Thus,
\begin{equation} \label{eq:uDistBall}
    d_{H_i}(u,q_s)\leq d_{H_i}(u,z)+d_{H_i}(z,q_s)\leq \frac{\Delta}{2}+\frac{\epsilon}{2}\Delta\leq\left(\frac{1}{2}+\frac{\epsilon}{2}\right)\Delta~,
\end{equation}
and therefore for every $v\in B_G(u,\frac{\Delta}{2})$,
\begin{equation} \label{eq:vDistBall}
    d_{H_i}(v,q_s)\leq d_{H_i}(v,u)+d_{H_i}(u,q_s)\leq d_{H_i}(v,u)+\left(\frac{\Delta}{2}+\frac{\epsilon}{2}\right)\Delta\leq\left(1+\frac{\epsilon}{2}\right)\Delta~.
\end{equation}
Hence, $v\in C(Q,s)$, and this implies that $B_G(u,\frac{\Delta}{2})\subseteq C(Q,s)\in\mathcal{C}$. We conclude that $\mathcal{C}$ is a strong $(\frac{\Delta}{2},2+\epsilon)$-neighborhood cover.

%That means that $u$ and $v$ are vertices in the tree $T(Q,s)$, and that
%\[d_{T(Q,s)}(u,v)\leq d_{H_i}(u,q_s)+d_{H_i}(q_s,v)\leq d_{H_i}(u,z)+\frac{\epsilon}{2}\Delta+d_{H_i}(v,z)+\frac{\epsilon}{2}\Delta=d_G(u,v)+\epsilon\Delta~.\]
%The last step here is due to the fact that $i$ is the smallest index such that $P_{u,v}$ intersects a separator path $Q$ from $P_i$. Therefore, $P_{u,v}$ is fully contained in $H_i=G\setminus\bigcup_{i'<i}P_{i'}$, and $d_{H_i}(u,z)+d_{H_i}(z,v)=d_G(u,z)+d_G(z,v)=d_G(u,v)$.

%Lastly, let $\sigma$ be the unique index in $\{1,2,...,\min\{\lceil\frac{4}{\epsilon}\rceil+3,t_Q\}\}$ such that $\sigma\equiv s\mod{(\lceil\frac{4}{\epsilon}\rceil+3)}$. By the definition of the forest $F(Q,\sigma)\in\mathcal{F}_\Delta$, it contains $T(Q,s)$ as a sub-graph. We conclude that, as desired, there is a forest $F=F(Q,\sigma)\in\mathcal{F}_\Delta$ such that $d_F(u,v)\leq d_G(u,v)+\epsilon\Delta~.$
    
\end{proof}

\begin{remark} \label{remark:StrongerCovers}
    By Inequalities (\ref{eq:uDist}),(\ref{eq:vDist}),(\ref{eq:uDistBall}),(\ref{eq:vDistBall}) in the proof of Theorem \ref{thm:SmallRadiusCoversForPathSeparable}, we conclude that the resulting strong $(\Delta,1+\frac{\epsilon}{2})$-pairwise cover $\mathcal{C}$ satisfies the following stronger property. Every cluster $C\in\mathcal{C}$ has a \textit{center} $q(C)$, such that for every $u,v\in V$ with $d_G(u,v)\leq\Delta$, not only that $u,v\in C$ for some cluster $C\in\mathcal{C}$, but also (by Inequalities (\ref{eq:uDist}) and (\ref{eq:vDist}))
    \[d_{G[C]}(u,q(C))+d_{G[C]}(q(C),v)\leq d_G(u,v)+\epsilon\Delta~.\]
    Similarly, as a $(\frac{\Delta}{2},2+\epsilon)$-neighborhood cover, not only that every $u\in V$ has $B_G(u,\frac{\Delta}{2})\subseteq C$, for a cluster $C\in\mathcal{C}$, but also for every $v\in B_G(u,\frac{\Delta}{2})$ (by Inequalities (\ref{eq:uDistBall}) and (\ref{eq:vDistBall})),
    \[d_{G[C]}(u,q(C))+d_{G[C]}(q(C),v)\leq d_G(u,v)+(1+\epsilon)\Delta~.\]
\end{remark}

Using Lemma \ref{lemma:SimpleNCtoPD} we can also derive new probabilistic and padded decompositions from our new pairwise and neighborhood covers (via Theorem \ref{thm:SmallRadiusCoversForPathSeparable}).

\begin{corollary} \label{cor:SmallRadiusDecompositionsForPathSeparable}
    For any real parameters $\Delta,\epsilon>0$, any $n$-vertex $p$-path-separable graph admits a strong $(\Delta,1+\epsilon)$-probabilistic decomposition, and a strong $(\Delta,2+\epsilon)$-padded decomposition, both with probability parameter $\Omega\left(\frac{\epsilon}{p\log n}\right)$.
\end{corollary}

Recall that $K_r$-minor-free graphs are (weakly) tree-like $(\ell,\pi)$-path-separable, for $\ell=O(r^2)$ and $\pi=O(r^{c_{AG}})$, where $c_{AG}=4602$, and that graphs with bounded genus $g$ are strongly tree-like $O(g)$-path-separable (see Items $(2)$ and $(3)$ in Theorem \ref{thm:PathSeparableFamilies}). Thus, the following corollary is derived by Theorem \ref{thm:SmallRadiusCoversForPathSeparable} and Corollary \ref{cor:SmallRadiusDecompositionsForPathSeparable}.

\begin{corollary} \label{cor:SmallRadiusCoversForSpecialFamilies}
    Let $G$ be an $n$-vertex graph, let $k>0$ be an integer, and let $0<\epsilon\leq1$ and $\Delta>0$ be real parameters.
    \begin{enumerate}
        \item If $G$ is $K_r$-minor-free, then it admits a strong $O(r^{c_{AG}}\cdot\frac{\log n}{\epsilon})$-layered $(\Delta,1+\epsilon)$-pairwise cover and a strong $O(r^{c_{AG}}\cdot\frac{\log n}{\epsilon})$-layered $(\Delta,2+\epsilon)$-neighborhood cover.
        In addition, $G$ admits a strong $(\Delta,1+\epsilon)$-probabilistic decomposition and a strong $(\Delta,2+\epsilon)$-padded decomposition, both with probability parameter $\Omega\left(\frac{\epsilon}{r^{c_{AG}}\cdot\log n}\right)$.
        
        \item If $G$ has bounded genus $g$, then it admits a strong $O(g\cdot\frac{\log n}{\epsilon})$-layered $(\Delta,1+\epsilon)$-pairwise cover and a strong $O(g\cdot\frac{\log n}{\epsilon})$-layered $(\Delta,2+\epsilon)$-neighborhood cover. 
        In addition, $G$ admits a strong $(\Delta,1+\epsilon)$-probabilistic decomposition and a strong $(\Delta,2+\epsilon)$-padded decomposition, both with probability parameter $\Omega\left(\frac{\epsilon}{g\cdot\log n}\right)$.
        
    \end{enumerate}

\end{corollary}

\begin{comment}
\begin{corollary}
    For any real parameters $\Delta,\epsilon>0$ and any $n$-vertex graphs $G$, if $G$ is $K_r$-minor-free (respectively, if $G$ has bounded genus $g$), then it admits a strong $O\left(r^{c_{AG}}\cdot\frac{\log n}{\epsilon}\right)$-layered (resp., a strong $O\left(g\cdot\frac{\log n}{\epsilon}\right)$-layered) $(\Delta,1+\epsilon)$-pairwise cover and $(\Delta,2+\epsilon)$-neighborhood cover. 
    
    In addition, it admits a strong $(\Delta,1+\epsilon)$-probabilistic decomposition and a strong $(\Delta,2+\epsilon)$-padded decomposition, both with probability parameter $\Omega\left(\frac{\epsilon}{r^{c_{AG}}\cdot\log n}\right)$ (resp., with probability parameter $\Omega\left(\frac{\epsilon}{g\cdot\log n}\right)$).

    Finally, if $G$ is $s$-vertex-separable, the radius blow-up parameter can be improved from $1+\epsilon$ to $1$ in the case of pairwise covers and probabilistic decompositions, and from $2+\epsilon$ to $2$ in the case of neighborhood covers and padded decompositions. The number of layers and the probability parameter become $O(s\cdot\log n)$ and $\Omega\left(\frac{1}{s\cdot\log n}\right)$, respectively.
\end{corollary}
\end{comment}

\subsubsection{Covers with Fewer Layers for Path-Separable Graphs} \label{sec:LargeRadiusCoverPathSeparable}

In Section \ref{sec:SmallRadiusCoverPathSeparable}, we constructed  $s$-layered $(\Delta,\alpha)$-pairwise and $(\Delta,\alpha)$-neighborhood covers for $p$-path-separable graphs, with a very low value of $\alpha$, but with number of layers at least linear in $p$. In this section, we use a similar approach to that of \cite{ES26} to devise $s$-layered covers with larger $\alpha\approx2k$ or $\alpha\approx4k$, and with significantly lower number of layers $s\approx O(p^\frac{1}{k})$ (for any choice of an integer parameter $k>0$). For this purpose, we consider the clusters $C(Q,s)$ from the proof of Theorem \ref{thm:SmallRadiusCoversForPathSeparable}, and we glue many of them together into a single cluster. Note that this increases the radius of the resulting clustering. Specifically, it is now proportional to the maximum distance between the different clusters that had been glued together. Thus, we must find a way to ensure that these clusters are not too far from one another. To cope with this problem, we consider the intersection graph of the clusters, called \textit{path-clusters graph} by \cite{ES26}.

\begin{definition} \label{def:PathClustersGraph}
    Let $\Delta,\eta>0$ be positive real parameters. Suppose that the graph $G=(V,E)$ has a path-separator $S=P_0\cup P_1\cup\cdots\cup P_{\ell-1}$ (see Definition \ref{def:PathSeparable}), and denote $H_i=G\setminus\bigcup_{j<i}P_j$ for every $i=0,1,...,\ell-1$. The \textbf{path-clusters graph} $L=(V_L,E_L)$ of $G$ with respect to $S,\Delta$ and $\eta$ is defined as follows. For every $i=0,1,...,\ell-1$ and a path $Q$ in $P_i$, let $q_1,q_2,...,q_{t_Q}$ be $\eta$-landmarks on $Q$ (see Lemma \ref{lemma:FindLandmarks}). For every $s=1,2,...,t_Q$, define the cluster $C(Q,s)=\{v\in V(H_i)\;|\;d_{H_i}(q_s,v)\leq\Delta+\frac{1}{2}\eta\}$. Then, the set of vertices $V_L$ is defined as the set of these clusters $C(Q,s)$, for every $Q$ and $1\leq s\leq t_Q$, and there is an edge between $C(Q,s)$ and $C(Q',s')$ if and only if $C(Q,s)\cap C(Q',s')\neq\emptyset$.

    Given a cluster $C=C(Q,s)\in V_L$, we denote by $q(C)$ the landmark $q_s$ on $Q$, which is the \textbf{center} of this cluster. %See Figure \ref{fig:PathClustersGraph} for an illustration.
\end{definition}

The clusters $C(Q,s)$, that are defined in Definition \ref{def:PathClustersGraph} and in the proof of Theorem \ref{thm:SmallRadiusCoversForPathSeparable} (with $\eta=\epsilon\Delta$), have the property that paths of length at most $\Delta$, that intersect the path-separator, are fully contained in one of these clusters, and are well-approximated by a path that goes through the corresponding $\eta$-landmark. Thus, unifying several clusters takes care of all the $\Delta$-paths that are contained in these clusters, given that these clusters are not too far from one another. The remaining challenge is to find a way to divide all the clusters into a small number of such sets. In terms of the path-clusters graph, this can be formalized using the notion of \textit{network decomposition}. This notion was introduced in \cite{AGLP89}, and it is very well-studied \cite{LS93,PS92,EN16c,RG20}.

\begin{definition}[\cite{AGLP89}] \label{def:NetworkDecomposition}
    Given an undirected graph $L=(V,E)$, a (strong) $\boldsymbol{(Z,\Gamma)}$\textbf{-network decomposition} of $L$ is a vertex coloring of $L$ with $Z$ colors, in which every monochromatic connected component $C$ has (strong) radius at most $\Gamma$ (with respect to $G[C]$). More formally, it is a function $f:V\rightarrow\{1,2,...,Z\}$ such that for every color $1\leq c\leq Z$, every connected component in the graph $L[f^{-1}(c)]$ has (strong) radius at most $\Gamma$. Here, $f^{-1}(c)=\{v\in V\;|\;f(v)=c\}$ is the set of vertices colored by $c$, and $L[f^{-1}(c)]$ is the induced graph on $f^{-1}(c)$.
\end{definition}

Next, we argue that for producing pairwise and neighborhood covers with small radius and size, one can employ network decompositions with small parameters for the cluster graphs $L=L(S)$ obtained from path-separators $S$ on different levels of the recursion.

\begin{lemma} \label{lemma:NDtoPCandNC}
    Fix two real parameters $\eta,\Delta>0$, an integer parameter $k>0$, and a graph $G=(V,E)$ on $n$ vertices. Suppose that every sub-graph $G'$ of $G$ has a path-separator $S$, such that the path-clusters graph of $G'$ with respect to $S,\Delta,\eta$ admits a $(Z,\Gamma)$-network decomposition. Then, $G$ admits a $Z\cdot\log n$-layered clustering, which is both a strong $(\Delta,(\Gamma+\frac{1}{2})\cdot(2+\frac{\eta}{\Delta}))$-pairwise cover and a strong $(\frac{\Delta}{2},(2\Gamma+1)\cdot(2+\frac{\eta}{\Delta}))$-neighborhood cover.
\end{lemma}

\begin{proof}

We prove the lemma by induction over $n$ (while the other parameters are fixed). For a constant $n$, the claim is trivial. For a general $n$, let $S=P_0\cup P_1\cup\cdots\cup P_{\ell-1}$ be a path-separator of $G$, and let $A_1,A_2,A_3,...$ be the connected components of $G\setminus S$, all of which with at most $\frac{n}{2}$ vertices. By the induction hypothesis, every component $A_j$ has a $Z\cdot\log\frac{n}{2}$-layered clustering $\mathcal{C}^j$ that satisfies the assertion of the lemma. By Lemma \ref{lemma:UnifyDisjointCovers}, the union $\tilde{\mathcal{C}}=\bigcup_{j\geq1}\mathcal{C}^j$ is a  $Z\cdot\log\frac{n}{2}$-layered clustering for the graph $G\setminus S$, and it is also a strong $(\Delta,(\Gamma+\frac{1}{2})\cdot(2+\frac{\eta}{\Delta}))$-pairwise cover and a strong $(\frac{\Delta}{2},(2\Gamma+1)\cdot(2+\frac{\eta}{\Delta}))$-neighborhood cover (see Lemma \ref{lemma:UnifyDisjointCovers}).

Next, denote by $L$ the path-clusters graph of $G$ with respect to $S,\Delta,\eta$. Consider its $(Z,\Gamma)$-network decomposition $f$, whose existence is guaranteed by the assumption of the lemma. Fix some color $c\in\{1,2,...,Z\}$. In the graph $L[f^{-1}(c)]$ that is induced by the clusters (vertices of $L$) colored by $c$, we consider a connected component $L'$. Note that the radius of $L'$ is at most $\Gamma$, by the properties of the network decomposition $f$. We define a cluster $\bar{C}_{L'}=\bigcup_{C\in L'}C$. Since the radius of $L'$ is at most $\Gamma$, and the radius of every cluster $C\in V_{L'}$ (as a sub-graph of $G$) is at most $\Delta+\frac{1}{2}\eta$, we conclude that the strong radius of $\bar{C}_{L'}$ is at most $(\Gamma+\frac{1}{2})\cdot(2\Delta+\eta)$.

Consider all connected components $L'$ of $L[f^{-1}(c)]$. By the definition of the path-clusters graph $L$, clusters do not intersect in $G$ if they are not neighbors in $L$. This implies that the cluster $\bar{C}_{L'}$, for every connected component $L'$ of $L[f^{-1}(c)]$, are pairwise disjoint. Denote by $\Pi^c$ the partition that is formed by these clusters, where vertices of $V$ that are not in any of these clusters are added to $\Pi^c$ as singletons.

Finally, we define the desired clustering by 
\[\mathcal{C}=\tilde{\mathcal{C}}\cup\Pi^1\cup\cdots\Pi^Z~.\]
The clustering $\mathcal{C}$ is the union of at most $Z+Z\cdot\log\frac{n}{2}=Z\cdot\left(1+\log\frac{n}{2}\right)=Z\cdot\log n$ partitions, and thus it is a $Z\cdot\log n$-layered clustering, as desired.

We next show that $\mathcal{C}$ is a strong $(\Delta,(\Gamma+\frac{1}{2})\cdot(2+\frac{\eta}{\Delta}))$-pairwise cover. We already proved above that all clusters in $\mathcal{C}$ have a bound of $(\Gamma+\frac{1}{2})\cdot(2\Delta+\eta)=(\Gamma+\frac{1}{2})\cdot(2+\frac{\eta}{\Delta})\cdot\Delta$ on their strong radius. Fix two vertices $u,v\in V$ with $d_G(u,v)\leq\Delta$. If there is a shortest $u$-$v$ path $P_{u,v}$ that does not intersect $S$, then we have $d_{G\setminus S}(u,v)=d_G(u,v)\leq\Delta$, and since $\tilde{\mathcal{C}}$ is a $(\Delta,(\Gamma+\frac{1}{2})\cdot(2+\frac{\eta}{\Delta}))$-pairwise cover for $G\setminus S$, there is a cluster $C\in\tilde{\mathcal{C}}\subseteq\mathcal{C}$ that contains both $u$ and $v$.

Otherwise, we fix a shortest (with respect to $G$) $u$-$v$ path $P_{u,v}$, which must intersect $S$. Let $i$ be the smallest index such that $P_{u,v}$ intersects a path $Q$ from $P_i\subseteq S$. Let $z$ be a vertex in which $P_{u,v}$ and $Q$ intersect, and let $q_s$ be the $\eta$-landmark on $Q$ that is the closest to $z$. In the same way as in the proof of Theorem \ref{thm:SmallRadiusCoversForPathSeparable}, it is easy to prove that 
$d_{H_i}(z,q_s)\leq\frac{1}{2}\eta$ (using Lemma \ref{lemma:FindLandmarks}). Recall that $H_i=G\setminus\bigcup_{j<i}P_j$. This implies that $z$ is in the cluster $C=C(Q,s)$, and in fact, so are all the vertices $y$ of $P_{u,v}$, since
\[d_{H_i}(y,q_s)\leq d_{H_i}(y,z)+d_{H_i}(z,q_s)\leq d_{H_i}(y,z)+\frac{1}{2}\eta\leq\Delta+\frac{1}{2}\eta~.\]
In particular, the vertices $u$ and $v$ are contained in the cluster $C$. Suppose that $C$ is colored by $c$ in the network decomposition $f$, i.e., $f(C)=c$, and is in a connected component $L'$ of $L[f^{-1}(c)]$. Recall that the cluster $\bar{C}_{L'}\in\Pi^c$ contains the cluster $C$ as a subset, by definition. Thus, $u,v\in\bar{C}_{L'}\in\Pi^c\subseteq\mathcal{C}$, as desired.

Next, we prove that $\mathcal{C}$ is a strong $(\frac{\Delta}{2},(2\Gamma+1)\cdot(2+\frac{\eta}{\Delta}))$-neighborhood cover. Recall that the strong radius of each cluster in $\mathcal{C}$ is at most $(\Gamma+\frac{1}{2})\cdot(2\Delta+\eta)=(2\Gamma+1)\cdot(2+\frac{\eta}{\Delta})\cdot\frac{\Delta}{2}$. For every vertex $u\in V$, if the ball $B_G(u,\frac{\Delta}{2})$ is fully contained in $G\setminus S$, then by our recursive construction, this ball is contained in a cluster $C\in\tilde{\mathcal{C}}\subseteq\mathcal{C}$. 

Otherwise, let $i$ be the smallest index such that $B_G(u,\frac{\Delta}{2})$ intersects a path $Q$ from $P_i\subseteq S$. Let $z$ be a vertex in which $B_G(u,\frac{\Delta}{2})$ and $Q$ intersect, and let $q_s$ be the $\eta$-landmark on $Q$ that is the closest to $z$. Again, it is easy to show that $d_{H_i}(z,q_s)\leq\frac{1}{2}\eta$. Thus,
\[d_{H_i}(u,q_s)\leq d_{H_i}(u,z)+d_{H_i}(z,q_s)\leq\frac{\Delta}{2}+\frac{1}{2}\eta~,\]
and therefore for every $v\in B_G(u,\frac{\Delta}{2})$,
\[d_{H_i}(v,q_s)\leq d_{H_i}(v,u)+d_{H_i}(u,q_s)\leq\frac{\Delta}{2}+\frac{\Delta}{2}+\frac{1}{2}\eta=\Delta+\frac{1}{2}\eta~.\]
Hence, $v\in C(Q,s)$, and this implies that $B_G(u,\frac{\Delta}{2})\subseteq C(Q,s)$. Then, by the same argument as for pairwise covers, there is a cluster $\bar{C}_{L'}\in\Pi^c$, for some color $c\in\{1,2,...,Z\}$, such that $C(Q,s)\subseteq\bar{C}_{L'}$. As $\Pi^c$ is a layer of the clustering $\mathcal{C}$, we conclude that $\mathcal{C}$ is a strong $(\frac{\Delta}{2},(2\Gamma+1)\cdot(2+\frac{\eta}{\Delta}))$-neighborhood cover.

\end{proof}

Lemma \ref{lemma:NDtoPCandNC} reduces the problem of finding layered covers in path-separable graphs to finding a network decomposition of its corresponding path-clusters graph.
Next, we show that for any $(\ell,\pi)$-path-separator, and any parameters $k$, $\Delta$ and $\eta=\epsilon\Delta$, there always exists a network decomposition for the path-clusters graph with $O\left(\ell\cdot\left(\frac{\pi}{\epsilon}\right)^{\frac{1}{k}}\cdot\log n\right)$ colors and radius $k$. Using Lemma \ref{lemma:NDtoPCandNC}, this will lead to $s$-layered covers with larger radius than in Theorem \ref{thm:SmallRadiusCoversForPathSeparable}, but with a significantly smaller $s$.

\begin{lemma} \label{lemma:EllPiColoring}
    Let $G=(V,E)$ be an $n$-vertex $(\ell,\pi)$-path-separable graph, and let $S=P_0\cup P_1\cup\cdots\cup P_{\ell-1}$ be a path-separator such that $P_i$ consists of at most $\pi$ shortest paths in $H_i=G\setminus\bigcup_{j<i}P_j$. Fix some parameters $\Delta\geq\eta>0$ and an integer $k>0$, and denote $\epsilon=\frac{\eta}{\Delta}$. Then, the path-clusters graph of $G$ with respect to $S,\Delta$ and $\eta$ admits an $\left(O\left(\ell\cdot\left(\frac{\pi}{\epsilon}\right)^{\frac{1}{k}}\cdot\log n\right),k-1\right)$-network decomposition.
\end{lemma}

\begin{proof}

Denote by $L=(V_L,E_L)$ the path-clusters graph of $G$ with respect to $S,\Delta$ and $\eta$. Recall that the vertices of $L$ are all the clusters of the form $C(Q,s)=\{v\in V(H_i)\;|\;d_{H_i}(q_s,v)\leq\Delta+\frac{1}{2}\eta\}$, for some $0\leq i\leq\ell-1$, where $q_s$ is the $s$'th $\eta$-landmark (see Lemma \ref{lemma:FindLandmarks}) on the path $Q$ from $P_i$. Denote by $L^i$ the sub-graph of $L$ that is induced by such clusters $C(Q,s)$, where $Q$ is a path from $P_i$. Note that the $L^i$'s are pairwise vertex disjoint (for $i\neq i'$ and paths $Q$ from $P_i$ and $Q'$ from $P_{i'}$, respective clusters $C(Q,s),C(Q',s')$ may intersect in $G$ as subsets of $V$, but $C(Q,s)$ is a vertex of $L^i$, and $C(Q',s')$ is a vertex of $L^{i'}$). We construct a network decomposition of $L$ by focusing on a different $L^i$ each time, and using a distinct palette of $O((\frac{\pi}{\epsilon})^{\frac{1}{k}}\cdot\log n)$ colors for each of them. This results in $O(\ell\cdot(\frac{\pi}{\epsilon})^{\frac{1}{k}}\cdot\log n)$ colors overall.

Fix an index $i\in\{0,1,...,\ell-1\}$. Given a cluster $C$ in $L^i$ and an integer $r\geq0$, we define the $r$-ball 
\[B_{L^i}(C,r)=\{C'\in V(L^i)\;|\;d_{L^i}(C,C')\leq r\}~.\]
Note that the graph $L^i$ is unweighted. Thus, the notation $d_{L^i}(C,C')$ stands for the unweighted distance (i.e., the smallest number of edges on a path) between $C$ and $C'$ in $L^i$.

Next, we argue that for every cluster $C$ and radius $r>0$, we have the following bound on the size of its ball with radius $r$.
\begin{equation} \label{eq:BallSizeBound}
    |B_{L^i}(C,r)|\leq\left(\frac{12}{\epsilon}\cdot r+1\right)\cdot\pi
\end{equation}

Indeed, given a path $Q$ in $P_i$ and its $\eta$-landmarks $q_1,q_2,...,q_t$, suppose that there is an index $s$ such that $C(Q,s)\in B_{L^i}(C,r)$. Let $(C(Q,s)=C_0,C_1,...,C_l=C)$ be a path in $L^i$ from $C(Q,s)$ to $C$, such that $l\leq r$. Note that the radius of each cluster in this path, as a sub-graph of $H_i$, is at most $\Delta+\frac{1}{2}\eta$, and therefore there is a path in $H_i$ from $q_s$ to $q(C)$ -- the center of $C$ -- with weight at most $(1+(l-1)\cdot2+1)\cdot(\Delta+\frac{1}{2}\eta)=2l\cdot(\Delta+\frac{1}{2}\eta)\leq r\cdot(2\Delta+\eta)$. Let $s_1$ be the lowest index such that $C(Q,s_1)\in B_{L^i}(C,r)$, and let $s_2$ be the highest index such that $C(Q,s_2)\in B_{L^i}(C,r)$. Using the bound we proved for the distances from the landmarks $q_{s_1},q_{s_2}$ to $q(C)$, we conclude that $d_{H_i}(q_{s_1},q_{s_2})\leq2r\cdot(2\Delta+\eta)$. %See Figure \ref{fig:BallSizeBound} for an illustration. 
By Lemma \ref{lemma:FindLandmarks}, the number of landmarks on $Q[q_{s_1},q_{s_2}]$ is at most
\[\frac{2w(Q[q_{s_1},q_{s_2}])}{\eta}+1=\frac{2d_{H_i}(q_{s_1},q_{s_2})}{\eta}+1\leq4r\cdot\left(\frac{2\Delta}{\eta}+1\right)+1<\frac{12}{\epsilon}\cdot r+1~.\]
Here we used the fact that $\frac{\Delta}{\eta}=\frac{1}{\epsilon}\geq1$, and that $Q$ is a shortest path in $H_i$, and therefore $Q[q_{s_1},q_{s_2}]$ is the shortest path between $q_{s_1},q_{s_2}$. We conclude that there are at most $\frac{12}{\epsilon}\cdot r+1$ clusters in $B_{L^i}(C,r)$ that are centered in landmarks of $Q$, and therefore there are at most $(\frac{12}{\epsilon}\cdot r+1)\cdot\pi$ clusters in $B_{L^i}(C,r)$ (since there are at most $\pi$ paths $Q$ in $P_i$).

We proceed with a standard ball-carving technique \cite{AP90a,LS93,Bar96,FRT03,ES26}. We iterate over the colors $\sigma=1,2,3,...$, starting with $\sigma=1$. Fix an arbitrary cluster $C\in V(L^i)$ and consider the product
\begin{eqnarray*}
    \frac{|B_{L^i}(C,1)|}{|B_{L^i}(C,0)|}\cdot\frac{|B_{L^i}(C,2)|}{|B_{L^i}(C,1)|}\cdots\frac{|B_{L^i}(C,k)|}{|B_{L^i}(C,k-1)|}&=&\left|B_{L^i}\left(C,k\right)\right|
    \stackrel{(\ref{eq:BallSizeBound})}{\leq}\left(\frac{12}{\epsilon}k+1\right)\cdot\pi~.
\end{eqnarray*}
At least one of the terms in this product must be bounded by the geometric mean, i.e., there is $r\in\{0,1,...,k-1\}$ with 
\[\frac{|B_{L^i}(C,r+1)|}{|B_{L^i}(C,r)|}\leq\left[\left(\frac{12}{\epsilon}k+1\right)\cdot\pi\right]^{\frac{1}{k}}\leq\left(12k+1\right)^{\frac{1}{k}}\cdot\left(\frac{\pi}{\epsilon}\right)^{\frac{1}{k}}<26\left(\frac{\pi}{\epsilon}\right)^{\frac{1}{k}}~.\]

We color the clusters in $B_{L^i}(C,r)$ by the color $\sigma$ and remove all the clusters of the padded ball $B_{L^i}(C,r+1)$ from the graph $L^i$. After the deletion of these clusters, inequality (\ref{eq:BallSizeBound}) still holds, and we repeat the process with the remaining clusters of $L^i$ (each time coloring clusters by the same color $\sigma$). When all the clusters of $L^i$ are removed, we move on to the next color $\sigma+1$ and the graph $L^i$ \textit{without the clusters that were already colored}. This completes the construction of $f$.

To formalize notations, denote by $L^i_{\sigma,j}$ the remaining graph from $L^i$ after removing the $j$'th ball on the $\sigma$'th iteration. The arbitrary cluster that is fixed as center is denoted by $C_{\sigma,j}$ and the corresponding radius $r$, such that $|B_{L^i_{\sigma,j}}(C_{\sigma,j},r+1)|/|B_{L^i_{\sigma,j}}(C_{\sigma,j},r)|\leq26\left(\frac{\pi}{\epsilon}\right)^{\frac{1}{k}}$, is denoted by $r_{\sigma,j}$. That is, the clusters of $B_{L^i_{\sigma,j}}(C_{\sigma,j},r_{\sigma,j})$ are colored by $\sigma$, and the clusters of the padded ball $B_{L^i_{\sigma,j}}(C_{\sigma,j},r_{\sigma,j}+1)$ are removed from $L^i_{\sigma,j}$ to obtain $L^i_{\sigma,j+1}$. 

If $\gamma_\sigma$ balls were removed in the $\sigma$'th iteration, then the padded balls $\{B_{L^i_{\sigma,j}}(C_{\sigma,j},r_{\sigma,j}+1)\}_{j=0}^{\gamma_\sigma-1}$ %are pairwise disjoint and 
cover all of $V(L^i_{\sigma,0})$. We bound the number of clusters colored by the color $\sigma$ as follows.
\[\sum_{j=0}^{\gamma_\sigma-1}|B_{L^i_{\sigma,j}}(C_{\sigma,j},r_{\sigma,j})|\geq\sum_{j=1}^{\gamma_\sigma-1}|B_{L^i_{\sigma,j}}(C_{\sigma,j},r_{\sigma,j}+1)|\cdot\frac{1}{26}\left(\frac{\pi}{\epsilon}\right)^{-\frac{1}{k}}\geq|V(L^i_{\sigma,0})|\cdot\frac{1}{26}\left(\frac{\pi}{\epsilon}\right)^{-\frac{1}{k}}~.\]

That is, each time we color a fraction of at least $\frac{1}{26}\left(\frac{\pi}{\epsilon}\right)^{-\frac{1}{k}}$ of the remaining uncolored clusters in $L^i$. Equivalently, a fraction of at most $1-\frac{1}{26}\left(\frac{\pi}{\epsilon}\right)^{-\frac{1}{k}}$ of the clusters remains uncolored. Thus, after $26\left(\frac{\pi}{\epsilon}\right)^{\frac{1}{k}}\cdot\ln n$ colors, the number of uncolored clusters in $L^i$ is at most
\[\left(1-\frac{1}{26}\left(\frac{\pi}{\epsilon}\right)^{-\frac{1}{k}}\right)^{26\left(\frac{\pi}{\epsilon}\right)^{\frac{1}{k}}\cdot\ln n}\cdot|V(L^i)|<e^{-\ln n}\cdot n=1~,\]
i.e., we color $L^i$ using at most $O\left(\left(\frac{\pi}{\epsilon}\right)^{\frac{1}{k}}\cdot\log n\right)$ colors. To color all clusters in $L$, the coloring $f$ uses a total of $O\left(\ell\cdot\left(\frac{\pi}{\epsilon}\right)^{\frac{1}{k}}\cdot\log n\right)$ colors.

Finally, notice that each ball $B_{L^i_{\sigma,j}}(C_{\sigma,j},r_{\sigma,j})$ that we colored by $\sigma$, for every $\sigma$ and $j$, is a connected component in $L[f^{-1}(\sigma)]$, since neighboring vertices of this ball are immediately removed from $L^i_{\sigma,j}$ (as they are in the padded ball $B_{L^i_{\sigma,j}}(C_{\sigma,j},r_{\sigma,j}+1)$), and are not colored by $\sigma$. As $r_{\sigma,j}$ is always at most $k-1$, we conclude that the radius of the network decomposition $f$ is at most $k-1$.

\end{proof}

Notice that $s$-vertex-separable graphs are also $(1,s)$-path-separable, as every separator vertex can be viewed as a shortest path of length $0$. Applying Lemma \ref{lemma:EllPiColoring} on an $s$-vertex-separable graph results in an $\left(O\left(\left(\frac{s}{\epsilon}\right)^{\frac{1}{k}}\cdot\log n\right),k-1\right)$-network decomposition for its path-clusters graph. However, one can slightly improve the number of colors in this network decomposition, by relying on the following result, which arises from a more careful analysis\footnote{For completeness, we provide the full proof in Appendix \ref{app:NetworkDecompositions}.} of a result by \cite{LS93}. We first state this result explicitly.

\begin{theorem}[Theorem 2.1 in \cite{LS93}, for $p=N^{-\frac{1}{k}}$] \label{thm:LSNetworkDecomposition}
    Any $N$-vertex unweighted graph admits a $\left(O(kN^{\frac{1}{k}}),k-1\right)$-network decomposition, for any choice of a parameter $k\geq1$.
\end{theorem}

For $s$-vertex-separable graphs, the path-clusters graph contains at most $s$ vertices (clusters). Thus we obtain the following result.

\begin{lemma} \label{lemma:VertexSeparableColoring}
    Let $G=(V,E)$ be an $n$-vertex $s$-vertex-separable graph. Let $S$ be a vertex-separator with at most $s$ vertices, which are viewed as $0$-length paths. Fix $\Delta>0$ and an integer $k>0$. Then, the path-clusters graph of $G$ with respect to $S,\Delta$ and $\eta=0$ has an $\left(O(ks^{\frac{1}{k}}),k-1\right)$-network decomposition.
\end{lemma}

In the next lemma we consider \textit{tree-like} $(\ell,\pi)$-path-separable graphs, where all the path-separators in a single path collection $P_i$ are rooted at the same vertex. For this important case (that includes, e.g., $K_r$-minor-free graphs), we devise an improved network decomposition of the path-clusters graph, again by using Theorem \ref{thm:LSNetworkDecomposition}.

\begin{lemma} \label{lemma:TreelikeColoring}
    Let $G=(V,E)$ be an $n$-vertex tree-like $(\ell,\pi)$-path-separable graph, and let $S=P_0\cup P_1\cup\cdots\cup P_{\ell-1}$ be a path-separator such that $P_i$ consists of at most $\pi$ shortest paths in $H_i=G\setminus\bigcup_{j<i}P_j$ with a common root $r_i$. Fix parameters $\Delta\geq\eta>0$ and an integer $k>0$, and denote $\epsilon=\frac{\eta}{\Delta}$. Then, the path-clusters graph of $G$ with respect to $S,\Delta$ and $\eta$ has an $\left(O\left(\ell\cdot k\left(\frac{\pi}{\epsilon}\right)^{\frac{1}{k}}\right),k-1\right)$-network decomposition.
\end{lemma}

\begin{proof}

Similarly to the proof of Lemma \ref{lemma:EllPiColoring}, given the path-clusters graph $L$ of $G$ with respect to $S,\Delta$ and $\eta$, we denote by $L^i$ the sub-graph of $L$ that contains the clusters with center on a path from $P_i$. Fix an index $i\in\{0,1,...,\ell-1\}$. For every shortest path $Q$ in $P_i$, let $q_1,q_2,...,q_t$ be the $\eta$-landmarks of $Q$ from Lemma \ref{lemma:FindLandmarks}. Recall that the sub-graph $L^i$ consists of clusters of the form $C(Q,s)=\{v\in V(H_i)\;|\;d_{H_i}(q_s,v)\leq\Delta+\frac{1}{2}\eta\}$, for a shortest path $Q$ in $P_i$.

We define a coloring $f$ that will serve as an initial coloring of the graph $L^i$. It colors any cluster $C(Q,s)$ in $L^i$ according to the distance between $q_s$, the center of this cluster, and the common root $r_i$ (which is an endpoint of $Q$).
\[f(C(Q,s))=\left\lfloor\frac{d_{H_i}(r_i,q_s)}{\Delta}\right\rfloor\mod{5}~.\]
That is, the color that $f$ sets to the cluster $C(Q,s)$ is the remainder when dividing $\left\lfloor\frac{d_{H_i}(r_i,q_s)}{\Delta}\right\rfloor$ by $5$. Clearly, the coloring $f$ uses at most $5$ different colors for $L^i$.%, i.e., at most $5\ell$ colors for the entire path-clusters graph $L$.

We will now show that for every color $c\in\{0,1,2,3,4\}$, the induced graph $L^i[f^{-1}(c)]$ on the clusters colored by $c$ consists only of connected components with at most $\left\lceil\frac{2}{\epsilon}\right\rceil\cdot\pi$ vertices. Such coloring is known as \textit{clustered coloring} with block size at most $\left\lceil\frac{2}{\epsilon}\right\rceil\cdot\pi$ (see \cite{KMRV97,ADOV03,EF05,W12,ES26}). Fix two separator paths $Q_1,Q_2$ in $P_i$, a landmark $q_{s_1}$ on $Q_1$ and a landmark $q_{s_2}$ on $Q_2$. Suppose that $C(Q_1,s_1)$ and $C(Q_2,s_2)$ intersect each other, and let $v\in C(Q_1,s_1)\cap C(Q_2,s_2)$. Recall that $Q_1,Q_2$ have a common endpoint $r_i$. Then, by the triangle inequality,
\begin{eqnarray*}
    |d_{H_i}(r_i,q_{s_1})-d_{H_i}(r_i,q_{s_2})|
    &\leq&d_{H_i}(q_{s_1},q_{s_2})
    \leq d_{H_i}(q_{s_1},v)+d_{H_i}(v,q_{s_2})\\
    &\leq&\Delta+\frac{1}{2}\eta+\Delta+\frac{1}{2}\eta=2\Delta+\eta~.
\end{eqnarray*}
Therefore, we have
\[\left|\frac{d_{H_i}(r_i,q_{s_1})}{\Delta}-\frac{d_{H_i}(r_i,q_{s_2})}{\Delta}\right|\leq2+\frac{\eta}{\Delta}=2+\epsilon\leq3~,\]
and thus $\left|\left\lfloor\frac{d_{H_i}(r_i,q_{s_1})}{\Delta}\right\rfloor-\left\lfloor\frac{d_{H_i}(r_i,q_{s_2})}{\Delta}\right\rfloor\right|\leq4$.
Hence, by the definition of $f$, if the two clusters have the same color $f(C(Q_1,s_1))=f(C(Q_2,s_2))$, i.e., $\left\lfloor\frac{d_{H_i}(r_i,q_{s_1})}{\Delta}\right\rfloor=\left\lfloor\frac{d_{H_i}(r_i,q_{s_2})}{\Delta}\right\rfloor\mod{5}$ then it must be that $\left\lfloor\frac{d_{H_i}(r_i,q_{s_1})}{\Delta}\right\rfloor=\left\lfloor\frac{d_{H_i}(r_i,q_{s_2})}{\Delta}\right\rfloor$. This implies that for any color $c\in\{0,1,...,4\}$, and any connected component $L'$ in $L^i[f^{-1}(c)]$, all the clusters $C(Q,s)$ in $L'$ have the same value of $\left\lfloor\frac{d_{H_i}(r_i,q_s)}{\Delta}\right\rfloor$.

Fix a color $c\in\{0,1,...,4\}$ and a connected component $L'$ of $L^i[f^{-1}(c)]$. Given a path $Q$ in $P_i$, let $s_1$ be the lowest index such that $C(Q,s_1)$ is in $L'$, and let $s_2$ be the highest index such that $C(Q,s_2)$ is in $L'$. The argument above shows that $\left\lfloor\frac{d_{H_i}(r_i,q_{s_1})}{\Delta}\right\rfloor=\left\lfloor\frac{d_{H_i}(r_i,q_{s_2})}{\Delta}\right\rfloor$, and therefore
\[0\leq w(Q[q_{s_1},q_{s_2}])=|d_{H_i}(r_i,q_{s_1})-d_{H_i}(r_i,q_{s_2})|<\Delta~,\]
where we used the fact that $r_i$ is an endpoint of $Q$, and $Q$ is a shortest path in $H_i$. By Lemma \ref{lemma:FindLandmarks}, the number of landmarks in $Q[q_{s_1},q_{s_2}]$ is at most $\frac{2w(Q[q_{s_1},q_{s_2}])}{\eta}+1<\frac{2\Delta}{\eta}+1=\frac{2}{\epsilon}+1$, and therefore the number of the clusters in $L'$ that are centered on $Q$ is at most $\left\lceil\frac{2}{\epsilon}\right\rceil$. This shows that the component $L'$ has at most $\left\lceil\frac{2}{\epsilon}\right\rceil\cdot\pi$ clusters overall, i.e., the clustered coloring $f$ has block size at most $\left\lceil\frac{2}{\epsilon}\right\rceil\cdot\pi$.

Next, we invoke Theorem \ref{thm:LSNetworkDecomposition} on every connected component $L'$ of the graph $L^i[f^{-1}(c)]$, for every color $c\in\{0,1,2,3,4\}$. The result is a network decomposition $f_{L'}$ of $L'$ with radius at most $k-1$ and $O(kN^{\frac{1}{k}})$ colors, for $N=\left\lceil\frac{2}{\epsilon}\right\rceil\cdot\pi$. Given these network decompositions, we define a new network decomposition $g$ of $L^i$ as follows. For any cluster $C$ in $L^i$, define $g(C)=(f(C),f_{L'}(C))$, where $L'$ is the connected component of $L^i[f^{-1}(c)]$ that contains $C$, where $c=f(C)$ is the color of $C$ in the network decomposition.

The number of colors in the network decomposition $g$ is at most
\[5\cdot O(kN^{\frac{1}{k}})=O\left(k\left(\frac{\pi}{\epsilon}\right)^{\frac{1}{k}}\right)~.\]
Every connected component of $L^i[g^{-1}(c,c')]$, for every color $(c,c')$ (of $g$), $c\in\{0,1,2,3,4\}$, is contained in a component $L'$ of $L^i[f^{-1}(c)]$. Thus, it is a connected component of $L'[f^{-1}_{L'}(c')]$ (of the network decomposition $f_{L'}$), and has radius at most $k-1$. Hence, $g$ is a $\left(O\left(k\left(\frac{\pi}{\epsilon}\right)^{\frac{1}{k}}\right),k-1\right)$-network decomposition for the graph $L^i$. By applying $g$ on $L^i$, for every $0\leq i<\ell$, each time with distinct new colors, we obtain an $\left(O\left(\ell\cdot k\left(\frac{\pi}{\epsilon}\right)^{\frac{1}{k}}\right),k-1\right)$-network decomposition for the entire path-clusters graph $L$, as desired.

\end{proof}

Next, we apply the reduction from Lemma \ref{lemma:NDtoPCandNC} to the network decompositions from Lemmas \ref{lemma:EllPiColoring}, \ref{lemma:VertexSeparableColoring}, and \ref{lemma:TreelikeColoring}, and obtain the following results.

\begin{theorem} \label{thm:LargeRadiusCoversForPathSeparable}
    Let $G=(V,E)$ be an $n$-vertex undirected weighted $(\ell,\pi)$-path-separable graph, let $\epsilon,\Delta>0$ be real parameters, and let $k>0$ be an integer parameter. Then, $G$ admits a strong $\sigma$-layered $\left(\Delta,(2k-1)(1+\epsilon)\right)$-pairwise cover and a strong $\sigma$-layered $\left(\Delta,(4k-2)(1+\epsilon)\right)$-neighborhood cover, both with $\sigma=O(\ell\cdot\left(\frac{\pi}{\epsilon}\right)^{\frac{1}{k}}\cdot\log^2n)$.
    If $G$ is \textbf{tree-like} $(\ell,\pi)$-path-separable, then in both results, $\sigma=O(\ell\cdot k\cdot\left(\frac{\pi}{\epsilon}\right)^{\frac{1}{k}}\cdot\log n)$.
    
    If $G$ is $\boldsymbol{s}$\textbf{-vertex-separable}, then it admits a strong $\sigma$-layered $(\Delta,2k-1)$-pairwise cover and a strong $\sigma$-layered $\left(\Delta,4k-2\right)$-neighborhood cover, both with $\sigma=O(k\cdot s^{\frac{1}{k}}\cdot\log n)$.
\end{theorem}

In Appendix \ref{app:NCForGeneral} we show that the result of \cite{AP90a} given in Item $(1)$ in Theorem \ref{thm:KnownNeighborhoodCovers} ($O(kn^{\frac{1}{k}})$-layered $(\Delta,2k-1)$-neighborhood covers for general graphs) can be derived from Lemma \ref{lemma:NDtoPCandNC}.

Probabilistic and padded decompositions for path-separable graphs can also be derived by applying Lemma \ref{lemma:SimpleNCtoPD} on the results in Theorem \ref{thm:LargeRadiusCoversForPathSeparable}.

\begin{corollary} \label{cor:LargeRadiusDecompositionsForPathSeparable}
    Let $G=(V,E)$ be an $n$-vertex undirected weighted $(\ell,\pi)$-path-separable graph, let $\epsilon,\Delta>0$ be real parameters, and let $k>0$ be an integer parameter. The graph $G$ admits a strong $\left(\Delta,(2k-1)(1+\epsilon)\right)$-probabilistic decomposition and a strong $\left(\Delta,(4k-2)(1+\epsilon)\right)$-padded decomposition, both with probability parameter $\Omega\left(\frac{1}{\ell\cdot\log^2n}\left(\frac{\pi}{\epsilon}\right)^{-\frac{1}{k}}\right)$. 
    If $G$ is \textbf{tree-like} $(\ell,\pi)$-path-separable, then the probability parameter is $\Omega\left(\frac{1}{k\ell\cdot\log n}\left(\frac{\pi}{\epsilon}\right)^{-\frac{1}{k}}\right)$.

    If $G$ is $\boldsymbol{s}$\textbf{-vertex-separable}, then it admits a strong $(\Delta,2k-1)$-probabilistic decomposition and a strong $\left(\Delta,4k-2\right)$-padded decomposition, both with probability parameter $\Omega\left(\frac{1}{k\log n}\cdot s^{-\frac{1}{k}}\right)$.
\end{corollary}

Recall that $K_r$-minor-free graphs are (weakly) tree-like $(\ell,\pi)$-path-separable, for $\ell=O(r^2)$ and $\pi=O(r^{c_{AG}})$, where $c_{AG}=4602$, and that graphs with bounded genus $g$ are strongly tree-like $O(g)$-path-separable (see Items $(2)$ and $(3)$ in Theorem \ref{thm:PathSeparableFamilies}). Thus, the following corollary is derived by Theorem \ref{thm:LargeRadiusCoversForPathSeparable} and Corollary \ref{cor:LargeRadiusDecompositionsForPathSeparable}.

\begin{corollary} \label{cor:LargeRadiusCoversForSpecialFamilies}
    Let $G$ be an $n$-vertex graph, let $k>0$ be an integer, and let $0<\epsilon\leq1$ and $\Delta>0$ be real parameters.
    \begin{enumerate}
        \item If $G$ is $K_r$-minor-free, then it admits a strong $O(kr^{2+\frac{1}{k}}\cdot\log n)$-layered $(\Delta,O(k))$-neighborhood cover.
        In addition, $G$ admits a strong $(\Delta,O(k))$-padded decomposition with probability parameter $\Omega\left(\frac{1}{k\log n}\cdot r^{-2-\frac{1}{k}}\right)$.
        
        \item If $G$ has bounded genus $g$, then it admits a strong $O(k\cdot\left(\frac{g}{\epsilon}\right)^{\frac{1}{k}}\cdot\log n)$-layered $(\Delta,(2k-1)(1+\epsilon))$-pairwise cover and a strong $O(k\cdot\left(\frac{g}{\epsilon}\right)^{\frac{1}{k}}\cdot\log n)$-layered $(\Delta,(4k-2)(1+\epsilon))$-neighborhood cover.
        In addition, $G$ admits a strong $(\Delta,(2k-1)(1+\epsilon))$-probabilistic decomposition and a strong $(\Delta,(4k-2)(1+\epsilon))$-padded decomposition, both with probability parameter $\Omega\left(\frac{1}{k\log n}\cdot\left(\frac{g}{\epsilon}\right)^{-\frac{1}{k}}\right)$.
        These results apply for both orientable and non-orientable genus.
    \end{enumerate}

\end{corollary}

\section{Tree Covers} \label{sec:TreeCoversBasic}

The notion of \textit{tree covers} of a graph plays a crucial role in the construction of a variety of graph metric structures, such as spanners, emulators, distance oracles, distance labeling and routing schemes. The use of tree covers for these purposes appears, both implicitly and explicitly, in many papers, such as \cite{AP92,TZ01,TZ01-spaa,KLMS22}. In each of these results, the definition of a tree cover of a graph $G=(V,E)$ may slightly vary. In particular, they differ on whether the trees are sub-graphs of $G$, or whether their vertex set is the entire $V$ or rather just a subset of $V$. In our paper, we use a generalized definition of tree covers that captures all of these different scenarios. In fact, we first define \textit{forest} covers, rather than tree covers.

\begin{definition}[Forest Covers and Tree Covers] \label{def:PairwiseForestCover}
Given an undirected weighted graph $G=(V,E)$, a \textbf{forest cover} is a set $\mathcal{F}$ of weighted\footnote{In case of a forest edge that does not exist in the input graph $G$, we allow any positive edge weight, including $\infty$ (this is necessary for graphs that consist of more than one connected component).} forests, where $V(F)\subseteq V$ for every $F\in\mathcal{F}$, such that $d_G(u,v)\leq\min_{F\in\mathcal{F}}d_F(u,v)$ for every $u,v\in V$. If for all $F\in\mathcal{F}$, the forest $F$ is a tree, we call $\mathcal{F}$ a \textbf{tree cover}. The \textbf{size} of $\mathcal{F}$ is $|\mathcal{F}|$.

%The (maximum) \textbf{overlap} of $\mathcal{F}$ is $\max_{v\in V}|\{F\in\mathcal{F}\;|\;v\in V(F)\}|$, %and its \textbf{average overlap} is
%\[\frac{1}{|V|}\sum_{v\in V}|\{F\in\mathcal{F}\;|\;v\in V(F)\}|=\frac{1}{|V|}\sum_{F\in\mathcal{F}}|V(F)|~.\]
%The sum $\sum_{F\in\mathcal{F}}|V(F)|$, is called the \textbf{covering} of $\mathcal{F}$, and $|\mathcal{F}|$ is its size.

If every $u,v\in V$ satisfy $\min_{F\in\mathcal{F}}d_F(u,v)\leq\alpha\cdot d_G(u,v)$, for some parameter $\alpha\geq1$, we say that the forest cover $\mathcal{F}$ has \textbf{stretch} at most $\alpha$.

\end{definition}

Note that the forests of a forest cover do not have to be sub-graphs of the given graph $G=(V,E)$. However, an important special case is when they are sub-graphs, i.e., $E(F)\subseteq E$ for every $F\in\mathcal{F}$. We call such a forest cover a \textbf{spanning forest cover}, or \textbf{spanning tree cover} when the forests are trees.

We say that a tree cover is a \textbf{Ramsey tree cover} if every vertex $u\in V$ has a \textit{home tree} $T=home(u)\in\mathcal{T}$, such that for every $v\in V$, 
\[d_T(u,v)\leq\alpha\cdot d_G(u,v)~,\]
where $\alpha$ is the stretch of the tree cover.

We emphasize that every tree cover is also a forest cover with the same properties, since a tree is a special case of a forest. In the other direction, a forest cover can be perceived as a tree cover, possibly with a larger number of trees. The following observation from \cite{ES26} elaborates on these connections between forest covers and tree covers.

\begin{observation}[Observation $1$ in \cite{ES26}] \label{obs:FromForestCoverToTreeCover}
    Let $\mathcal{F}$ be a %$\mathcal{P}$-pairwise 
    forest cover of $G=(V,E)$.%, where $\mathcal{P}\subseteq V^2$. 
    The set $\mathcal{T}$ of all trees in the forests of $\mathcal{F}$ is a %$\mathcal{P}$-pairwise 
    tree cover with the same stretch %and overlap %and average overlap 
    as $\mathcal{F}$ (but not necessarily with the same size). If $\mathcal{F}$ is spanning, so is $\mathcal{T}$.

    In addition, there is a %$\mathcal{P}$-pairwise 
    tree cover $\bar{\mathcal{T}}$, which is not necessarily spanning (even if $\mathcal{F}$ is spanning), with equal or smaller stretch, %and overlap, %and average overlap, 
    such that $|\bar{\mathcal{T}}|=|\mathcal{F}|$.
    
    Lastly, if $G$ is a connected graph and $\mathcal{F}$ is spanning, there is a spanning %$\mathcal{P}$-pairwise 
    tree cover $\bar{\mathcal{T}}_{span}$ of $G$ with $|\bar{\mathcal{T}}_{span}|=|\mathcal{F}|$ and equal or smaller stretch as $\mathcal{F}$. %(with no guarantee on the overlap).
\end{observation}

A closely related notion of \textit{HST covers} was studied in \cite{FL22,ES26} (HSTs are defined in Definition \ref{def:HST}).

\begin{definition}[HST Cover] \label{def:HSTCover}
Given an undirected weighted graph $G=(V,E)$, an \textbf{HST cover} with stretch $\alpha$ is a set $\mathcal{H}$ of HSTs, each $T\in\mathcal{H}$ with a set $L(T)\subseteq V$ of leaves, such that $d_G(u,v)\leq\min_{T\in\mathcal{H}}\rho_T(u,v)$ for every $u,v\in V$. The \textbf{size} of $\mathcal{H}$ is $|\mathcal{H}|$.

%The (maximum) \textbf{overlap} of $\mathcal{H}$ is $\max_{v\in V}|\{T\in\mathcal{H}\;|\;v\in L(T)\}|$, %its \textbf{average overlap} is $\frac{1}{|V|}\sum_{T\in\mathcal{H}}|L(T)|$, and its \textbf{covering} is $\sum_{T\in\mathcal{H}}|L(T)|$.
If every $u,v\in V$ satisfy $\min_{T\in\mathcal{H}}\rho_T(u,v)\leq\alpha\cdot d_G(u,v)$, for some parameter $\alpha\geq1$, we say that the HST cover $\mathcal{H}$ has \textbf{stretch} at most $\alpha$.
\end{definition}

Note that using Lemma \ref{lemma:FromUMToTree} (and recalling that every HST represents an ultrametric), it is possible to convert any HST cover with stretch $\alpha$ into a (not necessarily spanning) tree cover with stretch $8\alpha$, and with the same size. % overlap.

The forest covers and HST covers that we build in this paper are always the union of forest covers and HST covers \textit{for a single scale $\Delta$}. That is, these covers give a small stretch to pairs of vertices with distance $\approx\Delta$. Next, we define such forest and HST covers.

\begin{definition} \label{def:ScaleDeltaRamsey}
    Given an undirected weighted graph $G=(V,E)$ and real parameters $\Delta>0$ and $\alpha\geq1$, a \textbf{scale-$\boldsymbol{\Delta}$ forest cover} with stretch $\alpha$ is a forest cover $\mathcal{F}$, such that if $d_G(u,v)\leq\Delta$ then
    \[\min_{F\in\mathcal{F}}d_F(u,v)\leq\alpha\Delta~.\]
    We say that $\mathcal{F}$ is a \textbf{Ramsey} scale-$\Delta$ forest cover, if for every $u\in V$ there is a forest $home(u)\in\mathcal{F}$ (called the home forest of $u$), such that if $d_G(u,v)\leq\Delta$ for some $v\in V$, then $d_{home(u)}(u,v)\leq\alpha\Delta$.

    Similarly, a \textbf{scale-$\boldsymbol{\Delta}$ HST cover} with stretch $\alpha$ is an HST cover $\mathcal{H}$, such that if $d_G(u,v)\leq\Delta$ then
    \[\min_{T\in\mathcal{H}}\rho_T(u,v)\leq\alpha\Delta~.\]
    We say that $\mathcal{H}$ is a \textbf{Ramsey} scale-$\Delta$ HST cover, if for every $u\in V$ there is an HST $home(u)\in\mathcal{H}$ (called the home HST of $u$), such that if $d_G(u,v)\leq\Delta$ for some $v\in V$, then $\rho_{home(u)}(u,v)\leq\alpha\Delta$.
\end{definition}

Indeed, unifying scale-$\Delta$ forest or HST covers with stretch $\alpha$, for different values of the scale $\Delta$, provides a cover with stretch close to $\alpha$. If these covers are Ramsey scale-$\Delta$ forest or HST covers, the result is not necessarily a Ramsey forest or HST cover, but rather satisfies a relaxed notion of \textit{almost-Ramsey} forest/HST cover. We present this new notion here.

\begin{definition}
    A forest (respectively, HST) cover $\mathcal{F}$ of $G=(V,E)$ is called an \textbf{almost-Ramsey forest (resp., HST) cover} with stretch $\alpha$, if for every $u\in V$ and every $\Delta>0$ there is a home forest (resp., HST) $home(u,\Delta)\in\mathcal{F}$, such that every $v\in V$ with $d_G(u,v)\leq\Delta$ satisfies $d_{home(u,\Delta)}(u,v)\leq\alpha\Delta$ (resp., $\rho_{home(u,\Delta)}(u,v)\leq\alpha\Delta$).
\end{definition}

Next, we formalize the argument above, that claims that the union of scale-$\Delta$ forest or HST covers with stretch $\alpha$ is a forest or HST cover with stretch $\approx\alpha$.

\begin{lemma} \label{lemma:UnifyScalesForestCovers}

Let $G=(V,E)$ be an undirected weighted graph with aspect ratio $\Lambda=\frac{\max_{x\neq y\in V}d_G(x,y)}{\min_{x\neq y\in V}d_G(x,y)}$, and let $\alpha>1$ and $s\geq0$ be fixed parameters. Suppose that for every $\Delta>0$, the graph $G$ admits a scale-$\Delta$ forest cover $\mathcal{F}_\Delta$ with stretch at most $\alpha$ and size at most $s$. Then, for every $\epsilon>0$, the graph $G$ admits a forest cover $\mathcal{F}$ with stretch at most $(1+\epsilon)\alpha$ and size at most $s\cdot\lceil\log_{1+\epsilon}\Lambda\rceil$. Moreover,
\begin{enumerate}
    \item If $\mathcal{F}_\Delta$ is spanning for every $\Delta>0$, then $\mathcal{F}$ is spanning.

    \item If $\mathcal{F}_\Delta$ is a Ramsey scale-$\Delta$ forest cover for every $\Delta>0$, then $\mathcal{F}$ is an almost-Ramsey forest cover with the same stretch and size.
\end{enumerate}

Similarly, if the graph $G$ admits a scale-$\Delta$ HST cover $\mathcal{H}_\Delta$ for every $\Delta>0$, with stretch at most $\alpha$ and size at most $s$, then $G$ also admits an HST cover $\mathcal{H}$ with stretch at most $(1+\epsilon)\alpha$ and size at most $s\cdot\lceil\log_{1+\epsilon}\Lambda\rceil$. Moreover, $\mathcal{H}$ is an almost-Ramsey HST cover if $\mathcal{H}_\Delta$ is a Ramsey scale-$\Delta$ HST cover for every $\Delta>0$.
    
\end{lemma}

\begin{proof}

Fix some $\epsilon>0$. For every integer $i\geq0$, define $\Delta_i=\min_{x\neq y\in V}d_G(x,y)\cdot(1+\epsilon)^i$. For every such $i$ there is a scale-$\Delta_i$ forest cover $\mathcal{F}_{\Delta_i}$ of $G$, and a scale-$\Delta_i$ HST cover $\mathcal{H}_{\Delta_i}$, both with stretch at most $\alpha$ and size at most $s$. Define
\begin{eqnarray*}
  \mathcal{F}&=&\bigcup_{i=1}^{\lceil\log_{1+\epsilon}\Lambda\rceil}\mathcal{F}_{\Delta_i}~.\\
  \mathcal{H}&=&\bigcup_{i=1}^{\lceil\log_{1+\epsilon}\Lambda\rceil}\mathcal{H}_{\Delta_i}~.\\
\end{eqnarray*}
Since the size of both $\mathcal{F}_{\Delta_i}$ and $\mathcal{H}_{\Delta_i}$ is at most $s$, the size of $\mathcal{F}$ and $\mathcal{H}$ is at most $s\cdot\lceil\log_{1+\epsilon}\Lambda\rceil$. Clearly, if all forest covers $\mathcal{F}_{\Delta_i}$ are spanning, then so is $\mathcal{F}$. This proves Item $(1)$ of the lemma.

We now prove that for every $u,v\in V$ we have $\min_{F\in\mathcal{F}}d_F(u,v)\leq(1+\epsilon)\alpha\cdot d_G(u,v)$ and $\min_{T\in\mathcal{H}}\rho_T(u,v)\leq(1+\epsilon)\alpha\cdot d_G(u,v)$. This is clear when $u=v$, as we can assume that every $u\in V$ is contained in at least one of the forests in $\mathcal{F}$, and in at least one of the HSTs in $\mathcal{H}$. For distinct $u,v\in V$, note that $\min_{x\neq y\in V}d_G(x,y)\leq d_G(u,v)\leq\min_{x\neq y\in V}d_G(x,y)\cdot\Lambda$, and therefore there is an integer $1\leq i\leq\lceil\log_{1+\epsilon}\Lambda\rceil$ such that 
\[\Delta_{i-1}=\min_{x\neq y\in V}d_G(x,y)\cdot(1+\epsilon)^{i-1}\leq d_G(u,v)\leq\min_{x\neq y\in V}d_G(x,y)\cdot(1+\epsilon)^i=\Delta_i~.\] 
In the scale-$\Delta_i$ forest cover $\mathcal{F}_{\Delta_i}$, there is a forest $F$ such that $d_F(u,v)\leq\alpha \Delta_i=\alpha\cdot(1+\epsilon)\Delta_{i-1}\leq(1+\epsilon)\alpha\cdot d_G(u,v)$. Similarly, there is an HST $T\in\mathcal{H}_{\Delta_i}$ such that $\rho_T(u,v)\leq\alpha\Delta_i\leq(1+\epsilon)\alpha\cdot d_G(u,v)$. Thus,
\begin{eqnarray*}
  \min_{F\in\mathcal{F}}d_F(u,v)&\leq&\min_{F\in\mathcal{F}_{\Delta_i}}d_F(u,v)\leq(1+\epsilon)\alpha\cdot d_G(u,v)~,\text{ and}\\
  \min_{T\in\mathcal{H}}\rho_T(u,v)&\leq&\min_{T\in\mathcal{H}_{\Delta_i}}\rho_T(u,v)\leq(1+\epsilon)\alpha\cdot d_G(u,v)~,
\end{eqnarray*}
i.e., $\mathcal{F}$ and $\mathcal{H}$ have stretch at most $(1+\epsilon)\alpha$.

To prove Item $(2)$ of the lemma, we now assume that each forest cover $\mathcal{F}_{\Delta_i}$ is a Ramsey scale-$\Delta_i$ forest cover. This means that for every $u\in V$ and for every $i$, there is a forest $home_i(u)\in\mathcal{F}_{\Delta_i}$ with $d_{home_i(u)}(u,v)\leq\alpha \Delta_i$, for every $v\in V$ of distance $d_G(u,v)\leq \Delta_i$ from $u$. Fixing $u$ and some $\Delta>0$, let $i$ be an integer such that $\Delta_{i-1}\leq\Delta\leq\Delta_i$ and set $home(u,\Delta)=home_i(u)$. Then, every $v\in V$ with $d_G(u,v)\leq\Delta\leq\Delta_i$ satisfies
\[d_{home(u,\Delta)}(u,v)\leq\alpha\Delta_i=(1+\epsilon)\alpha\cdot \Delta_{i-1}\leq(1+\epsilon)\alpha\cdot\Delta~.\]
That is, $\mathcal{F}$ is an almost-Ramsey forest cover with stretch $(1+\epsilon)\alpha$.

Similarly, if each $\mathcal{H}_{\Delta_i}$ is a Ramsey scale-$\Delta_i$ HST cover, then every $u\in V$ has an HST $home_i(u)\in\mathcal{H}_{\Delta_i}$ with $\rho_{home_i(u)}(u,v)\leq\alpha\Delta_i$, for every $v\in V$ such that $d_G(u,v)\leq \Delta_i$. For a given $u$ and $\Delta>0$, and for an integer $i$ such that $\Delta_{i-1}\leq\Delta\leq\Delta_i$, we set $home(u,\Delta)=home_i(u)$, then every $v\in V$ with $d_G(u,v)\leq\Delta\leq\Delta_i$ satisfies
\[\rho_{home(u,\Delta)}(u,v)\leq\alpha\Delta_i\leq(1+\epsilon)\alpha\cdot\Delta~.\]
    
\end{proof}

In Appendix \ref{app:AspectRatioReduction} we use a reduction by \cite{ES26} to unify scale-$\Delta$ forest or HST covers into one cover in a more subtle way. As a result, the factor of $\log_{1+\epsilon}\Lambda$ in the size bound of Lemma \ref{lemma:UnifyScalesForestCovers} is replaced by $O(\frac{1}{\epsilon}\log n)$. We summarize this result (see Lemma \ref{lemma:AspectRatioReductionForests}, Lemma \ref{lemma:AspectRatioReductionHSTs} and Remark \ref{remark:RedundantEpsilon}) in the following lemma.

\begin{lemma} \label{lemma:UnifyScalesAdvanced}
    Let $G=(V,E)$ be an $n$-vertex undirected weighted graph, and let $\epsilon\in(0,1]$ and $\alpha\geq1$ be real parameters. Suppose that, for every $\Delta>0$, every minor $G^*=(V^*,E^*)$ of $G$ admits a scale-$\Delta$ forest cover $\mathcal{F}^*_\Delta$ (respectively, a scale-$\Delta$ HST cover $\mathcal{H}^*_\Delta$) with size at most $M(\epsilon)$ and stretch at most $\alpha$. Then, $G$ admits a forest cover $\mathcal{F}$ (resp., an HST cover $\mathcal{H}$) with size $M(\frac{\epsilon}{5})\cdot O(\frac{1}{\epsilon}\log n)$ and stretch $(1+\epsilon)\alpha$. 

    Moreover, if for every $\Delta>0$ and every minor $G^*$ the forest cover $\mathcal{F}^*_{\Delta}$ is a Ramsey scale-$\Delta$ forest cover, then $\mathcal{F}$ is an almost-Ramsey forest cover with size $M(\frac{\epsilon}{2})\cdot O(\frac{1}{\epsilon}\log n)$ and stretch $(1+\epsilon)\alpha$. Similarly, if $\mathcal{H}^*_\Delta$ is a Ramsey scale-$\Delta$ HST cover, for every $\Delta>0$ and minor $G^*$, then $\mathcal{H}$ is an almost-Ramsey HST cover with size $M(\frac{\epsilon}{2})\cdot O(\frac{1}{\epsilon}\log n)$ and stretch $(1+\epsilon)\alpha$.

    In the results above, if for every $\Delta>0$ and minor $G^*$, the forest cover $\mathcal{F}^*_\Delta$ is a spanning, then $\mathcal{F}$ is a spanning forest cover as well.
\end{lemma}

\subsection{A Reduction to Neighborhood and Pairwise Covers} \label{sec:PCtoFC}

Lemmas \ref{lemma:UnifyScalesForestCovers} and \ref{lemma:UnifyScalesAdvanced} reduce the problem of constructing forest or HST covers to constructing scale-$\Delta$ forest or HST covers, for every distance scale $\Delta$. We next argue that a $(\Delta,\alpha)$-pairwise cover gives rise to scale-$\Delta$ forest and HST covers with stretch $2\alpha$. If the pairwise cover is strong, the resulting forest cover is spanning. Moreover, if the pairwise cover is $s$-layered, the resulting forest and HST covers have size at most $s$. We formalize these arguments in the following lemma.

\begin{lemma} \label{lemma:PCtoScaledFC}

Let $\mathcal{C}$ be an $s$-layered $(\Delta,\alpha)$-pairwise cover of a graph $G=(V,E)$. Then, $G$ admits a scale-$\Delta$ forest cover $\mathcal{F}$ and a scale-$\Delta$ HST cover $\mathcal{H}$, both with stretch at most $2\alpha$ and size at most $s$, such that
\begin{enumerate}
    \item if $\mathcal{C}$ is a strong pairwise cover, then $\mathcal{F}$ is a spanning forest cover.
    \item if $\mathcal{C}$ is a $(\Delta,\alpha)$-neighborhood cover, then $\mathcal{F}$ is a Ramsey scale-$\Delta$ forest cover and $\mathcal{H}$ is a Ramsey scale-$\Delta$ HST cover, both with stretch $2\alpha$.
\end{enumerate}
    
\end{lemma}

\begin{proof}

For every $C\in\mathcal{C}$, let $q(C)$ be a center of $C$, and let $T(C)$ be a tree with root $q(C)$, that is defined as follows. If $\mathcal{C}$ is a strong pairwise cover, the tree $T(C)$ is defined as the shortest path tree of $q(C)$ in the graph $G[C]$. It satisfies $d_{T
(C)}(q(C),v)\leq\alpha\Delta$ for every $v\in C$. If $\mathcal{C}$ is a weak pairwise cover, the tree $T(C)$ is a star that consists of all edges of the form $\{q(C),v\}$, for every $v\in C$. As these edges might not exist in the graph $G$, we define their weight as $d_G(q(C),v)$. This way, the tree $T(C)$ is dominating, i.e., $d_G(u,v)\leq d_{T(C)}(u,v)$ for every $u,v\in C$. Also, we again have $d_{T(C)}(q(C),v)\leq\alpha\Delta$ for every $v\in C$. %Note that in both cases, we have $V(T(C))=C$.

We also define an HST $H(C)$ for every cluster $C\in\mathcal{C}$, by setting the vertices of $C$ as leaves with a common parent $r(C)$, which is also the root of $H(C)$, with label $2\alpha\Delta$. Note that $H(C)$ is dominating as well, i.e., for every $u,v\in C$, 
\[d_G(u,v)\leq d_G(u,q(C))+d_G(q(C),v)\leq\alpha\Delta+\alpha\Delta=2\alpha\Delta=\rho_{H(C)}(u,v)~.\]

As $\mathcal{C}$ is $s$-layered, we can write $\mathcal{C}=\Pi_1\cup\Pi_2\cup\cdots\Pi_s$, where $\Pi_i$ are partitions. For any partition $\Pi_i$ in this union, the clusters $C\in\Pi_i$ are vertex disjoint, and therefore the trees $\{T(C)\}_{C\in\Pi_i}$ can only share their roots (this happens only if $\mathcal{C}$ is a weak cover, then the root $q(C)$ of $T(C)$ might not be inside $C$; see Remark \ref{remark:WeakCenter}). Thus, unifying the trees $\{T(C)\}_{C\in\Pi_i}$, while merging trees with the same root to a single tree\footnote{More formally, if for every $i$, the tree $T_i=(V_i,E_i)$ has the same root vertex $r$, but $V_1\setminus\{r\},V_2\setminus\{r\},V_3\setminus\{r\},...$ are pairwise disjoint, the union as $T=(\bigcup_{i\geq1}V_i,\bigcup_{i\geq1}E_i)$ is a tree with root $r$.}, we obtain a forest $F_i$. The collection $\mathcal{F}=\{F_1,F_2,...,F_s\}$ is the desired forest cover.

To define the HST cover $\mathcal{H}$, for every $i$ we create an HST $T_i$ with root $r_i$, in which the roots $r(C)$, for every $C\in\Pi_i$, are its direct children (thus, $T_i$ contains $H(C)$ for every $C\in\Pi_i$). The label of the new root $r_i$ is defined as $diam(G)$ or $\infty$. Then, we define $\mathcal{H}=\{T_1,T_2,...,T_s\}$.

%To define the covers $\mathcal{F}$ and $\mathcal{H}$ in the most general way, we first write $\mathcal{C}=\Phi_1\cup\Phi_2\cup\cdots\Phi_\sigma$, where each $\Phi_i$ is a collection of vertex-disjoint clusters in $G$ (but not necessarily a partition of $G$, i.e., it is possible that $\bigcup_{C\in\Phi_i}C\subsetneq V$). This presentation of $\mathcal{C}$ is always possible, as one can always set $\sigma=|\mathcal{C}|$ and set $\Phi_i=\{C_i\}$, where $C_i$ is the $i$'th cluster in $\mathcal{C}$. If $\mathcal{C}$ is $s$-layered, then by definition one can find $s$ partitions $\Pi_1,...,\Pi_s$ and set $\sigma=s$ and $\Phi_i=\Pi_i$ for every $i$.

%Given the presentation $\mathcal{C}=\Phi_1\cup\Phi_2\cup\cdots\Phi_\sigma$, for every $i$ we consider the clusters $C\in\Phi_i\setminus\bigcup_{j<i}\Phi_j$. We observe that the trees $T(C)$, for these clusters $C$, are vertex-disjoint, and therefore their union forms a forest $F_i$. That is, the forest $F_i$ is formed by the set of vertex-disjoint trees $\{T(C)\}_{C\in\Phi_i\setminus\bigcup_{j<i}\Phi_j}$. The collection $\mathcal{F}=\{F_1,F_2,...,F_\sigma\}$ is the desired forest cover. As $\mathcal{C}$ is $s$-layered, then we can assume that $\sigma=s$, and therefore $\mathcal{F}$ has size at most $s$.
%As the overlap of $\mathcal{C}$ is at most $s$, the overlap of $\mathcal{F}$ is
%\begin{eqnarray*}
%    \max_{v\in V}|\{F\in\mathcal{F}\;|\;v\in V(F)\}|&=&\max_{v\in V}|\{i\;|\;v\in C\text{ for some }C\in\Phi_i\setminus\bigcup_{j<i}\Phi_i\}|\\
%    &=&\max_{v\in V}|\{C\in\mathcal{C}\;|\;v\in C\}|\leq s~.
%\end{eqnarray*}

By the definition of pairwise cover, for every two vertices $u,v\in V$ such that $d_G(u,v)\leq\Delta$ there is a cluster $C\in\mathcal{C}$ such that $u,v\in C$. By the triangle inequality,
\[d_{T(C)}(u,v)\leq d_{T(C)}(u,q(C))+d_{T(C)}(q(C),v)\leq\alpha\Delta+\alpha\Delta=2\alpha\Delta~,\]
and therefore $d_F(u,v)\leq2\alpha\Delta$ for the forest $F\in\mathcal{F}$ that contains $T(C)$. We conclude that $\mathcal{F}$ is a scale-$\Delta$ forest cover with stretch at most $2\alpha$ and size at most $s$. In addition, in the HST $T_i$ that contains the cluster $C$, the LCA of $u$ and $v$ is the same as the one in $H(C)$, and both have label $\rho_{T_i}(u,v)=\rho_{H(C)}(u,v)=2\alpha\Delta$. By definition, $\mathcal{H}$ is a scale-$\Delta$ HST cover with stretch $2\alpha$ and size $s$.

Next, we note the following properties of our construction.
\begin{enumerate}
    \item If $\mathcal{C}$ is a strong pairwise cover, then $T(C)$ is a sub-graph of $G$ for every $C\in\mathcal{C}$. Thus, $\mathcal{T}$ is a spanning tree cover.

    \item If $\mathcal{C}$ is a $(\Delta,\alpha)$-neighborhood cover, then every $u\in V$ has a cluster $C_u$ with $B_G(u,\Delta)\subseteq C_u$. By definition, the tree $T(C_u)$ is contained in one of the forests in $\mathcal{F}$, and we set it as the home forest $home(u)$ of $u$. For every $v\in V$ with $d_G(u,v)\leq\Delta$, we have $v\in B_G(u,\Delta)\subseteq C_u$, and therefore
    \[d_{home(u)}(u,v)=d_{T(C_u)}(u,v)\leq2\alpha\Delta~.\]
    Similarly, the HST $H(C_u)$ is contained in one of the HSTs in $\mathcal{H}$, and we set it as the home HST $home(u)$ of $u$. For every $v\in V$ with $d_G(u,v)\leq\Delta$, since $v\in B_G(u,\Delta)\subseteq C_u$, we have
    \[\rho_{home(u)}(u,v)=\rho_{H(C_u)}(u,v)\leq2\alpha\Delta\]
    (an inequality can hold only if $u=v$ and then $\rho_{H(C_u)}(u,v)=0$).
\end{enumerate}
    
\end{proof}

\begin{remark} \label{remark:BoundedRadiusForestCover}
    In the proof of Lemma \ref{lemma:PCtoScaledFC}, we saw that $d_{T(C)}(q(C),v)\leq\alpha\Delta$ for every $v\in C$, where $T(C)$ is the corresponding (spanning or non-spanning) tree to the cluster $C$, with root $q(C)$. Then, for every partition $\Pi$ in the given cover $\mathcal{C}$, the trees $\{T(C)\}_{C\in\Pi}$ were unified into a forest in the resulting forest cover $\mathcal{F}$. We conclude that the forest cover $\mathcal{F}$ satisfies the following additional property: for every forest $F\in\mathcal{F}$, every tree $T$ in $F$ has a root $q$ such that for every $v\in V(T)$,
    \[d_F(q,v)=d_T(q,v)\leq\alpha\Delta~.\]
\end{remark}

Applying Lemma \ref{lemma:PCtoScaledFC} on any construction of neighborhood/pairwise cover gives rise to a scale-$\Delta$ forest or HST cover. Then, using Lemma \ref{lemma:UnifyScalesAdvanced}, we obtain (all scales) forest or HST covers, and even almost-Ramsey forest and HST covers. We formulate this transition in the following corollary.

\begin{corollary} \label{lemma:PCtoFC}
    Let $G=(V,E)$ be an $n$-vertex graph and let $\alpha\geq1$ and $0<\epsilon\leq1$ be some real parameters parameters. Suppose that for any $\Delta>0$, every minor $G^*$ of $G$ admits an $s$-layered $(\Delta,\alpha)$-pairwise cover $\mathcal{C}^*_{\Delta}$, where $s=s(\epsilon,n)$. Then, $G$ admits a forest cover $\mathcal{F}$ and an HST cover $\mathcal{H}$, both with stretch at most $(2+\epsilon)\alpha$ and size at most $s(\frac{\epsilon}{5},n)\cdot O(\frac{\log n}{\epsilon})$, such that
\begin{enumerate}
    \item if for every $\Delta>0$ and every minor $G^*$, $\mathcal{C}^*_{\Delta}$ is a strong pairwise cover, then $\mathcal{F}$ is a spanning forest cover.
    \item if for every $\Delta>0$ and every minor $G^*$, $\mathcal{C}^*_{\Delta}$ is a $(\Delta,\alpha)$-neighborhood cover, then $\mathcal{F}$ is an almost-Ramsey forest cover and $\mathcal{H}$ is an almost-Ramsey HST cover, both with stretch $(2+\epsilon)\alpha$.
\end{enumerate}

\end{corollary}

We now use Corollary \ref{lemma:PCtoFC} to obtain new results for tree covers and almost-Ramsey tree covers. We start by applying Lemma \ref{lemma:PCtoScaledFC} on Item $(1)$ in Theorem \ref{thm:KnownNeighborhoodCovers} and on Theorem \ref{thm:NewPairwiseCoverGeneral}, to obtain results for general graphs.

\begin{theorem} \label{thm:TreeCoversForGeneralGraphs}
    Let $k>0$ be an integer parameter and let $0<\epsilon\leq1$ be a real parameter. Any $n$-vertex undirected weighted graph $G$ admits a spanning forest cover $\mathcal{F}$ and a HST cover $\mathcal{H}$, both with stretch at most $(2+\epsilon)k$ and size at most $O(\frac{1}{\epsilon}n^{\frac{1}{k}}\cdot\log^2n)$.

    In addition, the graph $G$ admits an almost-Ramsey spanning forest cover $\mathcal{F}'$ and an almost-Ramsey HST cover $\mathcal{H}'$, both with stretch at most $(4k-2)(1+\epsilon)$ and size at most $O(\frac{1}{\epsilon}kn^{\frac{1}{k}}\cdot\log n)$.

    If $G$ is connected, then by Observation \ref{obs:FromForestCoverToTreeCover}, there is a spanning tree cover $\mathcal{T}$ and an almost-Ramsey spanning tree cover $\mathcal{T}'$ with the same stretch and size as $\mathcal{F}$ and $\mathcal{F}'$, respectively.
    
\end{theorem}

For $p$-path-separable graphs, Theorem \ref{thm:SmallRadiusCoversForPathSeparable} provides a strong $O(p\cdot\frac{\log n}{\epsilon})$-layered $(\Delta,1+\epsilon)$-pairwise cover and a strong $O(p\cdot\frac{\log n}{\epsilon})$-layered $(\Delta,2+\epsilon)$-neighborhood cover. Applying Corollary \ref{lemma:PCtoFC}, we obtain spanning forest cover and an HST cover with, both with size $O(p\cdot\frac{\log^2n}{\epsilon^2})$ and stretch $2+\epsilon$. Moreover, they are almost-Ramsey forest and HST covers with stretch $4+\epsilon$. In fact, by carefully analyzing the proof of Lemma \ref{lemma:UnifyScalesAdvanced}, and using the strong property stated in Remark \ref{remark:StrongerCovers}, one can obtain better results for forest covers. Namely, the size of the resulting forest cover is larger than the number of layers in the pairwise/neighborhood cover only by a multiplicative factor of $O(\log n)$, instead of $O(\frac{\log n}{\epsilon})$, and the stretch is smaller. We state these results in the following theorem, and defer the proof to Appendix \ref{app:strongerTreeCoversForPathSeparable} (this proof is similar to the proof of Lemma $B.1$ in \cite{ES26}).

\begin{theorem} \label{thm:SmallStretchForPathSeparable}
    Let $G=(V,E)$ be an $n$-vertex $p$-path-separable graph and let $0<\epsilon\leq1$ be a real parameter. Then, $G$ admits a spanning forest cover $\mathcal{F}$ with size $O(p\cdot\frac{\log^2n}{\epsilon})$ and stretch $1+\epsilon$, and an HST cover with size $O(p\cdot\frac{\log^2n}{\epsilon^2})$ and stretch $2+\epsilon$. 

    In addition, the graph $G$ admits an almost-Ramsey spanning forest cover $\mathcal{F}'$ with size $O(p\cdot\frac{\log^2n}{\epsilon^2})$ and stretch $3+\epsilon$, and an almost-Ramsey HST cover with size $O(p\cdot\frac{\log^2n}{\epsilon^2})$ and stretch $4+\epsilon$.
\end{theorem}

Given an $(\ell,\pi)$-path-separable graph $G$, Theorem \ref{thm:LargeRadiusCoversForPathSeparable} provides $s$-layered pairwise and neighborhood covers for $G$, with small $s$ and small radius. Applying Corollary \ref{lemma:PCtoFC} on this result, we obtain the following theorem.

\begin{theorem} \label{thm:LargeStretchTreeCoverForPathSeparators}
    Let $G=(V,E)$ be an $n$-vertex $(\ell,\pi)$-path-separable graph, such that every minor of $G$ is $(\ell,\pi)$-path-separable as well. Let $0<\epsilon\leq1$ be a real parameter, and let $k>0$ be an integer parameter. Then, $G$ admits a spanning forest cover and an HST cover, both with size $O(\frac{1}{\epsilon}\cdot\ell\cdot(\frac{\pi}{\epsilon})^{\frac{1}{k}}\cdot\log^3n)$ and stretch $(4k-2)(1+\epsilon)$. Moreover, $G$ admits an almost-Ramsey spanning forest cover and an almost-Ramsey HST cover with the same size and stretch $(8k-4)(1+\epsilon)$.
    If $G$ is \textbf{tree-like} $(\ell,\pi)$-path-separable, then the size of all these covers is $O(\frac{1}{\epsilon}\cdot\ell\cdot k\cdot(\frac{\pi}{\epsilon})^{\frac{1}{k}}\cdot\log^2n)$.

    If $G$ is $\boldsymbol{s}$\textbf{-vertex-separable}, then it admits a spanning forest cover and an HST cover, both with size $O(k\cdot s^{\frac{1}{k}}\cdot\log^2n)$ and stretch $4k-2$. In this case, $G$ also admits an almost-Ramsey spanning forest cover and an almost-Ramsey HST cover with the same size and stretch $8k-4$.
\end{theorem}

\begin{proof}

Theorem \ref{thm:LargeRadiusCoversForPathSeparable} provides a strong $s$-layered $\left(\Delta,(2k-1)(1+\epsilon)\right)$-pairwise cover and a strong $s$-layered $\left(\frac{\Delta}{2},(4k-2)(1+\epsilon)\right)$-neighborhood cover of $G$, with $s=O(\ell\cdot(\frac{\pi}{\epsilon})^{\frac{1}{k}}\cdot\log^2n)$. Note that such covers exist for every $\Delta>0$ and every minor $G^*$ of $G$, since these minors are also $(\ell,\pi)$-path-separable graphs. Thus, by Corollary \ref{lemma:PCtoFC}, the graph $G$ admits a spanning forest cover and an HST cover, both with size $O(\frac{1}{\epsilon}\cdot\ell\cdot(\frac{\pi}{\epsilon})^{\frac{1}{k}}\cdot\log^3n)$ and stretch $(2+\epsilon)(2k-1)(1+\epsilon)<(4k-2)(1+2\epsilon)$. Moreover, $G$ admits an almost-Ramsey spanning forest cover, and an almost-Ramsey HST cover, both with stretch $(2+\epsilon)(4k-2)(1+\epsilon)<(8k-4)(1+2\epsilon)$. Replacing $\epsilon$ by $\frac{\epsilon}{2}$ gives the desired results.

For a tree-like $(\ell,\pi)$-path-separable graph $G$, Theorem \ref{thm:LargeRadiusCoversForPathSeparable} provides $O(\ell\cdot k\cdot(\frac{\pi}{\epsilon})^{\frac{1}{k}}\cdot\log n)$-layered pairwise and neighborhood covers with the same properties, thus the same reasoning as above yields the same results, but with size $O(\frac{1}{\epsilon}\cdot\ell\cdot k\cdot(\frac{\pi}{\epsilon})^{\frac{1}{k}}\cdot\log^2n)$ rather than $O(\frac{1}{\epsilon}\cdot\ell\cdot(\frac{\pi}{\epsilon})^{\frac{1}{k}}\cdot\log^3n)$.
    
\end{proof}

Recall that $K_r$-minor-free graphs are (weakly) tree-like $(\ell,\pi)$-path-separable, for $\ell=O(r^2)$ and $\pi=O(r^{c_{AG}})$, where $c_{AG}=4602$, and that graphs with bounded genus $g$ are strongly tree-like $O(g)$-path-separable (see Items $(2)$ and $(3)$ in Theorem \ref{thm:PathSeparableFamilies}). Thus, the following corollary is derived by Theorem \ref{thm:SmallStretchForPathSeparable} and by Theorem \ref{thm:LargeStretchTreeCoverForPathSeparators}.

\begin{corollary} \label{cor:TreeCoversForSpecialFamilies}
    Let $G$ be an $n$-vertex graph, let $k>0$ be an integer, and let $0<\epsilon\leq1$ be a real parameter.
    \begin{enumerate}
        \item If $G$ is $K_r$-minor-free, then it admits a spanning forest cover $\mathcal{F}$ with size $O(r^{c_{AG}}\cdot\frac{\log^2n}{\epsilon})$ and stretch $1+\epsilon$, and an HST cover with size $O(r^{c_{AG}}\cdot\frac{\log^2n}{\epsilon^2})$ and stretch $2+\epsilon$. 
        
        In addition, the graph $G$ admits an almost-Ramsey spanning forest cover $\mathcal{F}'$ with stretch $3+\epsilon$, and an almost-Ramsey HST cover $\mathcal{H}'$ with stretch $4+\epsilon$, both with size $O(r^{c_{AG}}\cdot\frac{\log^2n}{\epsilon^2})$.

        Lastly, $G$ admits an almost-Ramsey spanning forest cover $\mathcal{F}''$ and an almost-Ramsey HST cover $\mathcal{H}''$, both with stretch $O(k)$ and size 
        \[O\left(kr^{2+\frac{1}{k}}\cdot\log^2n\right)~.\]

        \item If $G$ has bounded genus $g$, then it admits a spanning forest cover $\mathcal{F}$ with size $O(g\cdot\frac{\log^2n}{\epsilon})$ and stretch $1+\epsilon$, and an HST cover with size $O(g\cdot\frac{\log^2n}{\epsilon^2})$ and stretch $2+\epsilon$. 

        In addition, the graph $G$ admits an almost-Ramsey spanning forest cover $\mathcal{F}'$ with stretch $3+\epsilon$, and an almost-Ramsey HST cover $\mathcal{H}'$ with stretch $4+\epsilon$, both with size $O(g\cdot\frac{\log^2n}{\epsilon^2})$.

        Lastly, $G$ admits a spanning forest cover $\mathcal{F}''$ and an HST cover $\mathcal{H}''$, both with stretch $(4k-2)(1+\epsilon)$ and size 
        \[O\left(\frac{1}{\epsilon}k\left(\frac{g}{\epsilon}\right)^{\frac{1}{k}}\cdot\log^2n\right)~.\]
        Moreover, $\mathcal{F}''$ is also an almost-Ramsey spanning forest cover, and $\mathcal{H}''$ is an almost-Ramsey HST cover, both with stretch $(8k-4)(1+\epsilon)$.
        The result applies for both orientable and non-orientable genus.
        
    \end{enumerate}

    If $G$ is connected, then by Observation \ref{obs:FromForestCoverToTreeCover}, there are almost-Ramsey spanning tree covers with the same stretch and size.
    
\end{corollary}

The existence of the (not necessarily almost-Ramsey) forest covers and HST covers in Corollary \ref{cor:TreeCoversForSpecialFamilies} was proved in \cite{ES26} directly. Our framework enables to re-deduce them in an alternative, arguably simpler way.

For $K_r$-minor-free graphs, by applying Corollary \ref{lemma:PCtoFC} on the neighborhood covers from Items $(2)$, $(3)$ and $(4)$ in Theorem \ref{thm:KnownNeighborhoodCovers}, and from Theorem \ref{thm:CFAfterReductions}, we get the following results.

\begin{theorem} \label{thm:SpanningTCForMinorFree}
    Let $G$ be an $n$-vertex $K_r$-minor-free graph, let $k>0$ be an integer, and let $0<\epsilon\leq1$ be a real parameter.
    The graph $G$ admits an almost-Ramsey spanning tree cover $\mathcal{T}$ and an almost-Ramsey HST cover $\mathcal{H}$, both with stretch $\alpha$ and size $M$, for every choice of the following pairs of values for $\alpha$ and $M$.
    \begin{enumerate}
        \item (Item $(3)$ in Theorem \ref{thm:KnownNeighborhoodCovers}) $\alpha=8+\epsilon$ and $M=O\left(\frac{1}{\epsilon}\right)^{r+1}\cdot\log n$,

        \item (Item $(2)$ in Theorem \ref{thm:KnownNeighborhoodCovers}) $\alpha=O(r)$ and $M=O\left(r^2\log n\right)$.
    \end{enumerate}
\end{theorem}

\begin{theorem} \label{thm:NonSpanningTCForMinorFree}
    Let $G$ be an $n$-vertex $K_r$-minor-free graph, let $k>0$ be an integer, and let $0<\epsilon\leq1$ be a real parameter.
    The graph $G$ admits an almost-Ramsey (not necessarily spanning) tree cover $\mathcal{T}$ and an almost-Ramsey HST cover $\mathcal{H}$, both with stretch $\alpha$ and size $M$, for every choice of the following pairs of values for $\alpha$ and $M$.
    \begin{enumerate}
        \item (Item $(4)$ in Theorem \ref{thm:KnownNeighborhoodCovers}) $\alpha=16+\epsilon$ and $M=O\left(r^4\cdot\frac{\log n}{\epsilon^3}\right)$,

        \item (Theorem \ref{thm:CFAfterReductions}) $\alpha=O(k)$ and $M=O\left(r^{\frac{1}{k}}\log^2n\right)$.
    \end{enumerate}
\end{theorem}

Applying Corollary \ref{lemma:PCtoFC} on top of Theorem \ref{thm:NeighborhoodCoverForDoubling} and Items $(5)$ and $(6)$ in Theorem \ref{thm:KnownNeighborhoodCovers}, we also derive the following almost-Ramsey spanning tree covers and almost-Ramsey HST covers for doubling graphs and graphs with bounded highway dimension.

\begin{theorem} \label{thm:DoublingAndHighwayTreeCovers}
    Let $G=(V,E)$ be a connected $n$-vertex graph, let $k\geq1$ be an integer parameter, and let $0<\epsilon\leq1$ be a real parameter.
    \begin{enumerate}
        \item If $G$ has doubling parameter at most $D$, it admits an almost-Ramsey spanning tree cover and an almost-Ramsey HST cover, both with stretch $O(k)$ and size $O(D^{\frac{1}{k}}\log^2n)$.

        \item If $G$ has highway dimension at most $h(\epsilon)$, it admits an almost-Ramsey spanning tree cover and an almost-Ramsey HST cover, both with stretch $O\left(\frac{1}{\epsilon}\right)$ and size $O(h(\epsilon)^2\cdot\log n)$. It also admits such covers with stretch $O(k)$ and size $O(h(\epsilon)^{\frac{1}{k}}\cdot\log^2 n)$.
    \end{enumerate}
\end{theorem}

%%%%%%%%%%%%%%%%%%%%%%%%%%%%%%%%%%%%%%%%%%%%%%%%%%%%%%%%%%%%%%%%%%%55
\subsection{A Reduction from Clusterings to Tree Covers}\label{sec:InverseReduction}
%%%%%%%%%%%%%%%%%%%%%%%%%%%%%%%%%%%%%%%%%%%%%%%%%%%%%%%%%%%%%%%%%%%%%

In Section \ref{sec:PCtoFC} we showed that stretch-$\alpha$ pairwise covers of size $s$ can be converted into pairwise stretch-$\alpha$ tree covers of size $O(s \log n)$. Moreover, layered neighborhood covers with radius blow-up $\alpha$ can be converted to almost-Ramsey tree covers with the same radius blow-up, and the size also grows by a factor $O(\log n)$. In this section we devise a reduction in the opposite direction.

\begin{definition} ($\alpha$-satisfy)
    Consider a graph $G = (V,E)$, a set ${\cal P} \subseteq {V \choose 2}$ of vertex pairs, a parameter $\alpha$ and a tree $T$, which may be either a a spanning tree of $G$ or a (dominating) metric tree for $G$, or a (dominating) HST for $G$. We say that $T$ {\em $\alpha$-satisfies} ${\cal P}$ if for every $\{u,v\} \in {\cal P}$, we have 
    $$d_T(u,v) \le \alpha \cdot d_G(u,v)~.$$
    For a fixed $\Delta > 0$, we will also say that $T$ {\em $(\alpha,\Delta)$-satisfies a vertex $v$}, if for every $u \in B_G(v,\Delta)$, the tree $T$ $\alpha$-satisfies the pair $\{v,u\}$. 
\end{definition}
We will also use the notion ($\alpha$-satisfy) for clusterings with the same meaning.

\begin{definition} ($\Delta$-close)
    For a parameter $\Delta$, we say that a vertex pair $\{u,v\}$ is {\em $\Delta$-close}  if $d_G(u,v) \le \Delta$.
\end{definition}

\begin{lemma}
\label{lm:inverse_reduction_pairwise}
Let $\alpha \ge 1$ and $\Delta > 0$ be a pair of parameters.
Given an $n$-vertex weighted undirected graph $G = (V,E)$ and a spanning (respectively, metric) tree that $\alpha$-satisfies a subset ${\cal P} \subseteq {V \choose 2}$ of $\Delta$-close pairs.  Then for any $\epsilon > 0$, there exists an $O(1/\epsilon)$-layered clustering with maximum strong (resp., weak) radius $\alpha ( 1+\epsilon)\Delta$ that $\alpha$-satisfies the subset ${\cal P}$. 
\end{lemma}
\begin{proof}
Let $r$ be an arbitrary root of $T$. Set $t = \lceil 1/\epsilon \rceil$.
We define $t+1$ partitions $\Pi_0, \Pi_1,\ldots,\Pi_t$ of $G$ in the following way. For $i = 0,1,\ldots,t$,
let $C_i^0 = B_T(r, i \cdot {\alpha \over t} \cdot \Delta)$ be the {\em cluster of level zero} of $\Pi_i$. 
We retain the rooted subtree of $T$ induced by $C_i^0$ as the tree {\em associated with this cluster}.  (It is rooted at $r$. For $i =0$ this cluster and its associated tree are defined as empty.)
Then consider the set
$$C_i^1 = B_T(r,{\alpha \over t} \cdot \Delta \cdot (i + (t+1))) \setminus C_i^0~.$$
Note that it decomposes into disjoint clusters.
Each cluster $C$ is rooted at the single closest to $r$ vertex $r_C \in C$.
The radius of each cluster $C$ with respect to $r_C$ in $T$ is at most $\alpha \cdot (1 +1/t) \cdot \Delta$.
These are {\em clusters of level 1} of $\Pi_i$. We retain subtrees of $T$ induced by these clusters as trees {\em associated} with these clusters.

In general, suppose that we have already constructed $C_i^0,C_i^1,\ldots,C_i^j$, for some $j = 0,1,2,\ldots$. 
We define 
\begin{eqnarray*}
 C_i^{j+1} &= & B_T(r,{\alpha \over t} \cdot \Delta \cdot (i + (j+1)(t+1)) \setminus \bigcup_{k=0}^j C_i^j \\
 &=&
B_T(r,{\alpha \over t} \cdot \Delta \cdot (i + (j+1)(t+1)) \setminus   B_T(r,{\alpha \over t} \cdot \Delta \cdot (i + j (t+1))~.
\end{eqnarray*}

$C_i^{j+1}$ also decomposes into vertex-disjoint clusters.
Each cluster $C$ among these clusters is rooted at the closest to $r$ vertex $r_C \in C$.
Its  radius with respect to $r_C$ is at most $\alpha \cdot(1+1/t)\cdot \Delta$. We add these clusters to $\Pi_i$, and retain their induced (rooted) subtrees of $T$ as their associated trees. 

We continue this way until the vertex set of $T$ is exhausted, and do it separately for every $i = 0,1,2,\ldots,t$.
As a result we obtain a $(t+1)$-layered clustering $\bigcup_{i=0}^t \Pi_i$. Each  cluster $C$  has strong radius at most $\alpha \cdot (1+1/t) \cdot \Delta$ with respect to $r_C$ in $T_C$, i.e., 
$$Rad_{T_C}(r_C,C) \le \alpha \cdot (1+1/t) \cdot \Delta~.$$
If $T$ is a spanning tree of $G$, then each cluster $C$ in the clustering has strong radius at most $\alpha \cdot (1+1/t) \cdot \Delta$ with respect to its root $r_C$ in the graph $G$; otherwise the  weak radius of each cluster $C$ with respect to $r_C$ (in $G$) is bounded by this expression. 

Consider a $\Delta$-close vertex pair $\{u,v\} \in {\cal P}$. The tree $T$ $\alpha$-satisfies the pair, i.e.,
$d_T(u,v) \le \alpha \cdot d_G(u,v) \le \alpha \cdot \Delta$.
Let $z$ be the LCA of $u$ and $v$ in $T$, and let $d = d_T(r,z)$ be the distance in $T$ between the root $r$ of $T$ and $z$.
Let $q$ be the integer such that 
$$q \cdot {{\alpha \Delta} \over t} \le d < (q+ 1) \cdot {{\alpha \Delta} \over t}~.$$
Let $i \equiv q \mod (t+1)$. 
Then the partition $\Pi_i$ contains a cluster $C$ rooted at an ancestor $z'$ of $z$ (possibly $z' = z$) such that 
$d_T(z',z) \le {{\alpha \Delta} \over t}$.
Observe that 
$d_T(z,u),d_T(z,v) \le d_T(u,v) \le \alpha \Delta$, 
i.e., 
$d_T(z',u),d_T(z',v) \le d_T(u,v) \le \alpha (1 + 1/t) \Delta$.
Hence $u,v \in C$.
Moreover, in the subtree $T_C$ of $C$ associated with $C$ (induced by $C$ in $T$), we have
\begin{eqnarray*}
d_{T_C}(u,v) & \le & d_{T_C}(u,z) + d_{T_C}(z,v) \\
& = & d_T(u,z) + d_T(z,v) ~=~ d_T(u,v) ~\le~ \alpha d_G(u,v) ~\le~ \alpha \Delta~. 
\end{eqnarray*}
As $t = \lceil 1/\epsilon \rceil$, the maximum radius is at most $\alpha (1+ \epsilon)\Delta$, and the number of layers is $\lceil 1/\epsilon \rceil + 1$.
\end{proof}

The proof easily extends to the scenario that ${\cal P}$ $(\alpha,\Delta)$-satisfies (with respect to a given scale $\Delta$) a vertex set $U \subseteq V$. At this case, however, we need to cut clusters of twice larger radius, i.e., of radius $2 \alpha (1+1/t) \Delta$, and the number of layers grows by a factor of 2 as well. We summarize this result below.

\begin{lemma}
Let $\alpha \ge 1$ and $\Delta > 0$ be a pair of parameters. Given an $n$-vertex weighted undirected graph $G = (V,E)$ and a spanning (respectively, metric) tree that $(\alpha,\Delta)$-satisfies a subset $U \subseteq V$.
Then for any $\epsilon > 0$, there exists an $O(1/\epsilon)$-layered clustering with maximum strong (resp., weak) radius 
$2 \cdot \alpha (1+\epsilon) \Delta$ that $(\alpha,\Delta)$-satisfies the subset $U$. 
\end{lemma}

Consider now a pairwise tree cover $\tau$ of size $s$ and stretch $\alpha$. Fix $\Delta > 0$ and $\epsilon >0$.
Apply Lemma \ref{lm:inverse_reduction_pairwise} to each tree $T \in \tau$ separately. We obtain an $O(1/\epsilon)$-layered 
 clustering ${\cal C}_T$ with maximum radius $\alpha(1+\epsilon)\Delta$ that $\alpha$-satisfies all $\Delta$-close vertex $\{u,v\} \in {V \choose 2}$. 
(This is because for each $\Delta$-close pair $\{u,v\}$, there is a a tree $T \in \tau$ that $\alpha$-satisfies it.)
The union of these clusterings ${\cal C} = \bigcup_{T \in \tau} {\cal C}_T$ is our ultimate $O(s/\epsilon)$-layered 
$(\Delta,\alpha(1+\epsilon))$-pairwise cover.

\begin{corollary}
\label{cor:tree_cover_to_pairwise_cover}
Let $\Delta > 0$, $\epsilon > 0$ and $\alpha \ge 1$ be fixed parameters.
Given a pairwise tree cover of size $s$ in a weighted undirected graph $G = (V,E)$ that $\alpha$-satisfies  all $\Delta$-close pairs $\{u,v\} \in {V \choose 2}$, our reduction constructs an $O(s/\epsilon)$-layered $(\Delta,\alpha(1+\epsilon))$-pairwise cover for $G$.
Moreover, if the pairwise tree cover is spanning, so is the resulting layered pairwise cover.
\end{corollary}

Finally, if we start from an almost-Ramsey tree cover $\tau$ of size $s$, then the argument above results in a neighborhood cover.
Its radius blow-up, however, increases by a factor of 2.

\begin{corollary}
\label{cor:AR_cover_to_neighb_cover}
Let $\Delta > 0$, $\epsilon > 0$ and $\alpha \ge 1$ be fixed parameters.
Given an almost-Ramsey tree cover with stretch $\alpha$ of size $s$ in a weighted undirected graph $G = (V,E)$,
 our reduction constructs an $O(s/\epsilon)$-layered $(\Delta,2\alpha(1+\epsilon))$-neighborhood cover for $G$.
Moreover, if the almost-Ramsey tree cover is spanning, so is the resulting layered neighborhood cover.
\end{corollary}

%%%%%%%%%%%%%%%%%%%%%%%%%%%%%%%%%%%%%%%%%%%%%%%%%%%%%%%%%%%%%%%%%%%%%%%%%%%%%%%%%%%%%%%%%%%%
\section{Almost-Ramsey Trees} \label{sec:ARTrees}

Bartal et al. \cite{BLMN03} initiated the research on \textit{metric Ramsey problems}. These problems seek the maximal size $s=s(n,\alpha)$, such that every $n$-point metric space $(X,d_X)$ must have a subspace $(Y,d_Y)$ (where $Y\subseteq X$ and $d_Y=d_X\big|_Y$) with $|Y|\geq s$, that is embeddable in a simple metric space with stretch at most $\alpha$. Natural choices for the target simple metric space are Euclidean spaces, Hilbert spaces, and ultrametric spaces.

Mendel and Naor \cite{MN06} showed that for every $k\geq1$, every $n$-point metric space has a subspace of size at least $n^{1-\frac{1}{k}}$ that embeds in an unlrametric space with distortion $128k$. This implies that $s(n,128k)\geq n^{1-\frac{1}{k}}$ also for Hilbert spaces, since ultrametrics embed isometrically in Hilbert spaces (see, e.g., \cite{BLMN04}). Bartal et al. \cite{BLMN03} showed that $s(n,k)=n^{1-\Omega(\frac{1}{k})}$, and thus the result of \cite{MN06} is optimal up to the constant coefficient of the distortion.

Recall that ultrametrics can always be represented as HSTs (see Fact \ref{fact:UM<->HST}). Hence, for undirected weighted graphs, the above results have the following interpretation. Every $n$-vertex graph $G=(V,E)$ has a subset $S\subseteq V$ of size $|S|\geq n^{1-\frac{1}{k}}$, and an HST $H$ with leaves $L(H)=S$, such that for every $u,v\in S$,
\[d_G(u,v)\leq\rho_{H}(u,v)\leq128k\cdot d_G(u,v)~.\]
We refer to the HST $H$ as a \textit{Ramsey HST} for the graph $G$, that \textit{satisfies} at least $\Omega(n^{1-\frac{1}{k}})$ vertices, with stretch $128k$. In addition, by Lemma \ref{lemma:FromUMToTree}, a similar bounds applies for a non-spanning tree (i.e., a tree that is not a sub-graph of $G$). Specifically, for every $n$-vertex undirected weighted graph and a parameter $k\geq1$, there exists a \textit{non-spanning Ramsey tree} $T$ that satisfies a subset $S\subseteq V$ with $|S|\geq n^{1-\frac{1}{k}}$ vertices, with stretch $O(k)$ (that is, $d_G(u,v)\leq d_T(u,v)\leq O(k)\cdot d_G(u,v)$ for every $u,v\in S$).

Abraham et al. \cite{ACEFN20} addressed a natural extension to \textit{spanning} Ramsey trees. They showed that for every $k\geq1$, every $n$-vertex undirected weighted graph $G=(V,E)$ has a subset $S\subseteq V$ with $|S|\geq n^{1-\frac{1}{k}}$ vertices, and a \textit{spanning} tree $T=(V,E')$, $E'\subseteq E$, such that for every $u,v\in S$ (and, in fact, for every $u\in S$ and $v\in V$),
\[d_T(u,v)\leq O(k\log\log n)\cdot d_G(u,v)~.\]
Note that the stretch of the spanning Ramsey trees of \cite{ACEFN20} depends on $n$, and in particular, it is always $\Omega(\log\log n)$ 

Ramsey trees have numerous of important applications, such as constructing tree covers, distance oracles, and distance labeling schemes. Employing \textit{spanning} Ramsey trees in these constructions makes them significantly stronger. In particular, distance oracles that rely on spanning Ramsey trees (see, e.g., \cite{ES26}) are \textit{path-reporting} distance oracles. Moreover, distance labeling schemes that rely on Ramsey trees can be converted to \textit{routing schemes} if the Ramsey trees are spanning. Hence, improving the stretch $O(k\log\log n)$ of spanning Ramsey trees stands as a highly significant open problem.

We next introduce the notion of a \textit{(single) almost-Ramsey tree}. This relaxation enables us to achieve a constant stretch even for spanning trees.

\begin{definition} \label{def:AlmostRamseyTree}
    Given an undirected weighted connected graph $G=(V,E)$, an \textbf{almost-Ramsey tree} for scale $\Delta>0$, that satisfies $s$ vertices with stretch $\alpha$, is a tree $T=(V,E')$, such that there exists a subset $S\subseteq V$ of size $|S|\geq s$, and for every $u\in S$ and $v\in V$ with $d_G(u,v)\leq\Delta$,
    \[d_G(u,v)\leq d_T(u,v)\leq\alpha\Delta~.\]
    If $E'\subseteq E$, i.e., $T$ is a sub-graph of $G$, we say that $T$ is a \textbf{spanning} almost-Ramsey tree of $G$.

    Similarly, an \textbf{almost-Ramsey HST} for scale $\Delta>0$, that satisfies $s$ vertices with stretch $\alpha$, is an HST $H$ with leaves $L(H)=V$, such that there exists a subset $S\subseteq V$ with $|S|\geq s$ vertices, and for every $u\in S$ and $v\in V$ with $d_G(u,v)\leq\Delta$,
    \[d_G(u,v)\leq\rho_{H}(u,v)\leq\alpha\Delta~.\]
\end{definition}

Given a scale-$\Delta$ Ramsey tree cover or HST cover (see Definition \ref{def:ScaleDeltaRamsey}), an almost-Ramsey tree/HST can be obtained by a simple application of the pigeonhole principle, as described in the following lemma.

\begin{lemma} \label{lemma:ScaleDeltaToRamseyTree}
    Suppose that the graph $G=(V,E)$ admits a scale-$\Delta$ Ramsey tree cover $\mathcal{F}$ (respectively, HST cover $\mathcal{H}$) with stretch $\alpha$ and size $s$. Then, $G$ admits an almost-Ramsey tree $T$ (resp., HST $H$) for scale $\Delta$, that satisfies $\frac{n}{s}$ vertices with stretch $\alpha$. If the tree cover $\mathcal{T}$ is spanning, then $T$ is an almost-Ramsey spanning tree.
\end{lemma}

\begin{proof}

By Definition \ref{def:ScaleDeltaRamsey}, every vertex $u\in V$ has a home tree $home(u)\in\mathcal{T}$ (respectively, a home HST $home(u)\in\mathcal{H}$), such that every $v\in V$ with $d_G(u,v)\leq\Delta$ satisfies $d_{home(u)}(u,v)\leq\alpha\Delta$ (resp., $\rho_{home(u)}(u,v)\leq\alpha\Delta$). Since there are at most $s$ trees in $\mathcal{T}$ and at most $s$ HSTs in $\mathcal{H}$, by the pigeonhole principle, there is a tree $T\in\mathcal{T}$ (resp., an HST $H\in\mathcal{H}$) such that $home(u)=T$ (resp., $home(u)=H$) for at least $\frac{n}{s}$ vertices. Denote the set of these vertices by $S$. Thus, for every $u\in S$ and $v\in V$ with $d_G(u,v)\leq\Delta$, we have $d_T(u,v),\rho_H(u,v)\leq\alpha\Delta$. We conclude that $T$ (resp., $H$) is an almost-Ramsey tree (resp., HST) for scale $\Delta$, that satisfies $\frac{n}{s}$ vertices with stretch $\alpha$.
    
\end{proof}

We note that by Lemma \ref{lemma:PCtoScaledFC}, $(\Delta,\alpha)$-neighborhood covers imply scale-$\Delta$ Ramsey tree covers (or forest covers for disconnected graphs) with stretch $2\alpha$. Thus, by Lemma \ref{lemma:ScaleDeltaToRamseyTree}, they also imply almost-Ramsey tree covers. For convenience, we formally state this transition in the following lemma.

\begin{lemma} \label{lemma:NCToRamseyTree}
    Suppose that the graph $G$ admits a strong (respectively, weak) $s$-layered $(\Delta,\alpha)$-neighborhood cover. Then, $G$ admits a spanning (resp., not necessarily spanning) almost-Ramsey tree $T$ and an almost-Ramsey HST $H$ for scale $\Delta$, that satisfies $\frac{n}{s}$ vertices with stretch $2\alpha$.
\end{lemma}

We now apply Lemma \ref{lemma:NCToRamseyTree} on several results of scale-$\Delta$ Ramsey tree covers, to obtain results for almost-Ramsey trees. We start by applying the lemma on Item $(1)$ in Theorem \ref{thm:KnownNeighborhoodCovers}, to obtain an almost-Ramsey tree for general graphs.

\begin{theorem} \label{thm:RamseyTreeForGeneralGraphs}
    For every real parameter $\Delta>0$ and every integer parameter $k>0$,
    any $n$-vertex undirected weighted connected graph $G$ admits an almost-Ramsey spanning tree $T$ and an almost-Ramsey HST $H$ for scale $\Delta$, that satisfies $\Omega\left(\frac{1}{k}n^{1-\frac{1}{k}}\right)$ vertices with stretch $4k-2$.
\end{theorem}

For $p$-path-separable graphs, applying Lemma \ref{lemma:NCToRamseyTree} on Theorem \ref{thm:SmallRadiusCoversForPathSeparable} gives the following result.

\begin{theorem} \label{thm:SmallStretchRamseyTreeForPathSeparable}
    For every real parameters $\Delta,\epsilon>0$, any $n$-vertex connected $p$-path-separable graph $G$ admits an almost-Ramsey spanning tree $T$ and an almost-Ramsey HST $H$ for scale $\Delta$, that satisfies $\Omega(\frac{\epsilon n}{p\log n})$ vertices with stretch $4+\epsilon$.
\end{theorem}

For $(\ell,\pi)$-path-separable graphs, we apply Lemma \ref{lemma:NCToRamseyTree} on Theorem \ref{thm:LargeRadiusCoversForPathSeparable}, and obtain the following result.

\begin{theorem} \label{thm:LargeStretchRamseyTreeForPathSeparable}
    For every real parameters $\Delta,\epsilon>0$ and every integer parameter $k>0$, any $n$-vertex connected $(\ell,\pi)$-path-separable graph $G$ admits an almost-Ramsey spanning tree $T$ and an almost-Ramsey HST $H$ for scale $\Delta$, that satisfies $\Omega\left(\frac{n}{\ell\log^2n}\cdot\left(\frac{\pi}{\epsilon}\right)^{-\frac{1}{k}}\right)$ vertices with stretch $(8k-4)(1+\epsilon)$. If $G$ is \textbf{tree-like} $(\ell,\pi)$-path-separable, then the number of satisfied vertices is $\Omega\left(\frac{n}{k\ell\log n}\cdot\left(\frac{\pi}{\epsilon}\right)^{-\frac{1}{k}}\right)$.

    If $G$ is $s$-vertex-separable, then it admits an almost-Ramsey spanning tree $T$ and an almost-Ramsey HST $H$ for scale $\Delta$, that satisfies $\Omega(\frac{n}{k\log n}\cdot s^{-\frac{1}{k}})$ vertices with stretch $8k-4$.
\end{theorem}

Recall that $K_r$-minor-free graphs are tree-like $(\ell,\pi)$-path-separable, for $\ell=O(r^2)$ and $\pi=O(r^{c_{AG}})$, where $c_{AG}=4602$, and that graphs with bounded genus $g$ are strongly tree-like $O(g)$-path-separable (see Items $(2)$ and $(3)$ in Theorem \ref{thm:PathSeparableFamilies}). Thus, the following corollary is derived by Theorem \ref{thm:SmallStretchRamseyTreeForPathSeparable} and  Theorem \ref{thm:LargeStretchRamseyTreeForPathSeparable}.

\begin{corollary} \label{cor:RamseyTreesForSpecialFamilies}
    Let $G$ be an $n$-vertex graph, let $k>0$ be an integer, and let $0<\epsilon\leq1$ and $\Delta>0$ be real parameters.
    \begin{enumerate}
        \item If $G$ is $K_r$-minor-free, then it admits an almost-Ramsey spanning tree $T$ and an almost-Ramsey HST $H$ for scale $\Delta$, that satisfies $\Omega\left(\frac{\epsilon n}{r^{O(1)}\cdot\log n}\right)$ vertices with stretch $4+\epsilon$.
        
        In addition, $G$ admits an almost-Ramsey spanning tree $T$ and an almost-Ramsey HST $H$ for scale $\Delta$, that satisfies $\Omega\left(\frac{n}{k\log n}\cdot r^{-2-\frac{1}{k}}\right)$ vertices with stretch $O(k)$.
        
        \item If $G$ has bounded genus $g$, then it admits an almost-Ramsey spanning tree $T$ and an almost-Ramsey HST $H$ for scale $\Delta$, that satisfies $\Omega\left(\frac{\epsilon n}{g\log n}\right)$ vertices with stretch $4+\epsilon$.
        
        In addition, $G$ admits an almost-Ramsey spanning tree $T$ and an almost-Ramsey HST $H$ for scale $\Delta$, that satisfies $\Omega\left(\frac{n}{k\log n}\cdot\left(\frac{g}{\epsilon}\right)^{-\frac{1}{k}}\right)$ vertices with stretch $(8k-4)(1+\epsilon)$.
        
        These results apply for both orientable and non-orientable genus.
    \end{enumerate}

\end{corollary}

Bartal et al. \cite{BFN22} showed that a stretch-$O(k)$ Ramsey tree for graphs of treewidth $2$ (i.e., they have $s$-vertex-separators with $s\leq3$ and exclude a minor of size $r=O(1)$) can satisfy (in all scales) at most $n^{1-\frac{1}{O(k\log n)}}$. Hence, these results demonstrate a clear separation between Ramsey and almost-Ramsey trees in these graph families.

For $K_r$-minor-free graphs, Items $(2)$, $(3)$, and $(4)$ in Theorem \ref{thm:KnownNeighborhoodCovers}, and Theorem \ref{thm:CFAfterReductions} provide neighborhood covers. Applying Lemma \ref{lemma:NCToRamseyTree} on these theorems gives the following results.

\begin{theorem} \label{thm:SpanningARTreesForMinorFree}
    Let $G$ be a connected $n$-vertex $K_r$-minor-free graph, let $k>0$ be an integer, and let $0<\epsilon\leq1$ and $\Delta>0$ be real parameters. 
    Then, $G$ admits an almost-Ramsey spanning tree $T$ and an almost-Ramsey HST $H$ for scale $\Delta$, that satisfies $\frac{n}{s}$ vertices with stretch $\alpha$, for every choice of the following pairs of values for $\alpha$ and $s$.
    \begin{enumerate}
        \item (Item $(3)$ in Theorem \ref{thm:KnownNeighborhoodCovers}) $\alpha=8+\epsilon$ and $s=O\left(\frac{1}{\epsilon}\right)^r$,
        
        \item (Item $(2)$ in Theorem \ref{thm:KnownNeighborhoodCovers}) $\alpha=O(r)$ and $s=O(r^2)$.
    \end{enumerate}
\end{theorem}

\begin{theorem} \label{thm:NonSpanningARTreesForMinorFree}
    Let $G$ be a connected $n$-vertex $K_r$-minor-free graph, let $k>0$ be an integer, and let $0<\epsilon\leq1$ and $\Delta>0$ be real parameters. 
    Then, $G$ admits an almost-Ramsey (not necessarily spanning) tree $T$ and an almost-Ramsey HST $H$ for scale $\Delta$, that satisfies $\frac{n}{s}$ vertices with stretch $\alpha$, for every choice of the following pairs of values for $\alpha$ and $s$.
    \begin{enumerate}
        \item (Item $(4)$ in Theorem \ref{thm:KnownNeighborhoodCovers}) $\alpha=16+\epsilon$ and $s=O\left(\frac{r^4}{\epsilon^2}\right)$,
        
        \item (Theorem \ref{thm:CFAfterReductions}) $\alpha=O(k)$ and $s=O(r^{\frac{1}{k}}\log n)$.
    \end{enumerate}
\end{theorem}

Analogously, applying Lemma \ref{lemma:NCToRamseyTree} on Theorem \ref{thm:NeighborhoodCoverForDoubling} and on Items $(5)$ and $(6)$ in Theorem \ref{thm:KnownNeighborhoodCovers} implies the following results.

\begin{theorem} \label{thm:ARTreesForDoublingAndHighway}
    Let $G$ be a connected $n$-vertex graph, let $k\geq1$ be an integer parameter, and let $\Delta,\epsilon>0$ be real parameters.

    \begin{enumerate}
        \item If $G$ has doubling parameter at most $D$, it admits an almost-Ramsey spanning tree and an almost-Ramsey HST, that satisfy $\Omega\left(\frac{n}{D^{\frac{1}{k}}\log n}\right)$ vertices with stretch $O(k)$.

        \item If $G$ has $(1+\epsilon)$-highway dimension at most $h(\epsilon)$, it admits an almost-Ramsey spanning tree and an almost-Ramsey HST, that satisfy $\Omega\left(\frac{n}{h(\epsilon)^2}\right)$ vertices with stretch $O\left(\frac{1}{\epsilon}\right)$. It also admits an almost-Ramsey spanning tree and an almost-Ramsey HST, that satisfy $\Omega\left(\frac{n}{h(\epsilon)^{\frac{1}{k}}\cdot\log n}\right)$ vertices with stretch $O(k)$.
    \end{enumerate}
\end{theorem}

\section{Applications} \label{sec:Applications}

Tree covers give rise to a handful of applications, such as constructions of spanners, emulators, distance oracles, distance labeling schemes and routing schemes. In this section we demonstrate how the new notion of \textit{almost-Ramsey} tree covers derives improved properties for the resulting applications. In particular, almost-Ramsey tree covers often induce a faster query time for distance oracles, and smaller labels in distance labeling schemes and in routing schemes.

\subsection{Distance Oracles}

We start with some conventional definitions.

\begin{definition}[Distance Oracles] \label{def:DistanceOracles}
    Given an undirected weighted graph $G=(V,E)$, a \textbf{distance oracle} with stretch $\alpha$ is a data structure $D$, such that when given a pair of vertices $(u,v)\in V^2$, called query, $D$ outputs a distance estimate $\hat{d}(u,v)$, that satisfies
    \[d_G(u,v)\leq\hat{d}(u,v)\leq\alpha\cdot d_G(u,v)~.\]
    The maximum time it takes for $D$ to output an estimate is called the query time of $D$. The size of $D$ is defined as the total storage space of the data structure $D$.

    A \textbf{path-reporting distance oracle}, or shortly, a \textbf{PRDO}, is a distance oracle that, given a query $(u,v)\in V^2$, can provide either only a distance estimate $\hat{d}(u,v)$ as above, or a distance estimate $\hat{d}(u,v)$ and a $u$-$v$ path $P_{u,v}\subseteq E$ in $G$ of weight $\hat{d}(u,v)$. The query time of a PRDO $D$ is the minimal value $q$ such that, upon a query, $D$ outputs a distance estimate in $q$ time, and outputs a distance estimate and a corresponding $u$-$v$ path in $q+O(|P_{u,v}|)$ time.
\end{definition}

Given a path-reporting distance oracle, querying it on every vertex pair $(u,v)\in V^2$ and unifying the resulting paths in $G$, we trivially obtain a sub-graph of $G$ that approximates (up to stretch $\alpha$) pairwise distances in the graph $G$. Such sub-graph is known as a graph \textit{spanner}, where mostly a bound on its \textit{size} (i.e., number of edges) is required. We bring here the definitions of the fundamental notions of \textit{spanners} and \textit{emulators}.

\begin{definition} \label{def:SpannersAndEmulators}
Given an undirected weighted graph $G=(V,E)$, an \textbf{$\alpha$-emulator} is a weighted graph $G'=(V,E')$ (not necessarily $E'\subseteq E$) such that for every $u,v\in V$,
\[d_G(u,v)\leq d_{G'}(u,v)\leq\alpha\cdot d_G(u,v)~.\]
If $E'\subseteq E$, we say that $G'$ is an \textbf{$\alpha$-spanner}.
We say that the emulator/spanner $G'$ has \textbf{stretch} at most $\alpha$ and size $|E'|$.
\end{definition}
%For a metric space $(X,d_X)$, a graph $G=(V,E)$ is called an \textbf{$\alpha$-spanner} if it is an $\alpha$-spanner for the complete graph $(X,\binom{X}{2})$, with the weight function $w(x,y)=d_X(x,y)$, for every $x,y\in X$. Note that for a metric space $(V,d_G)$ that is induced by an undirected weighted graph $G=(V,E)$, an $\alpha$-spanner for $(V,d_G)$ is actually an $\alpha$-emulator for $G$.

We sometimes identify an emulator or a spanner with its set of edges (thus calling $E'$ itself an emulator/spanner).

As mentioned above, the union of all output paths of a path-reporting distance oracle with stretch $\alpha$ is an $\alpha$-spanner. PRDOs for which the size of the resulting spanner is bounded are called \textit{path-reporting spanners}. We bring here the formal definition of these objects.

\begin{definition}[Path-Reporting Emulators and Spanners] \label{def:PathReportingStructures}
Given an undirected weighted graph $G=(V,E)$, %and a subset $\mathcal{P}\subseteq V^2$ of vertex pairs, 
a \textbf{%$\mathcal{P}$-pairwise 
path-reporting $\alpha$-emulator} with query time $q$ is a pair $(S,D)$, where $S\subseteq\binom{V}{2}$ is called the set of \textbf{underlying edges}, equipped with weights $w(u,v)=d_G(u,v)$ for every $\{u,v\}\in S$, and $D$ is an oracle that receives a query $(u,v)\in V^2$ as an input, and can provide either only a distance estimate $\hat{d}(u,v)$ within time $q$, or a distance estimate $\hat{d}(u,v)$ and a $u$-$v$ path $P_{u,v}\subseteq S$, with weight $w(P_{u,v})=\hat{d}(u,v)$, within time $q+O(|P_{u,v}|)$. The distance estimate must satisfy %$d_G(u,v)\leq\hat{d}(u,v)$, and if $(u,v)\in\mathcal{P}$, also
\[d_G(u,v)\leq\hat{d}(u,v)\leq\alpha\cdot d_G(u,v)~.\]
The size of the path-reporting emulator $(S,D)$ is defined as the maximum between $|S|$ and the storage size of $D$.
If $S\subseteq E$, then $(S,D)$ is called a \textbf{%$\mathcal{P}$-pairwise 
path-reporting $\alpha$-spanner}. %In the case that $\mathcal{P}=V^2$ we omit the word ``pairwise", i.e., we call $(S,D)$ a \textbf{path-reporting $\alpha$-emulator}, or \textbf{path-reporting $\alpha$-spanner}.
\end{definition}

Path-reporting emulators and spanners are a more restricted form of classic emulators and spanners. On the other hand, these notions can be viewed as special cases of distance oracles and path-reporting distance oracles.

Elkin and Shabat \cite{ES26} formulated a direct (straightforward) reduction that converts tree covers to path-reporting spanners and emulators.

\begin{lemma}[\cite{ES26}] \label{lemma:TreeCoverToPREmulator}
Let $G=(V,E)$ be an undirected weighted graph %, let $\mathcal{P}\subseteq V^2$ be a set of vertex pairs, 
and let $\mathcal{T}$ be a %$\mathcal{P}$-pairwise 
tree cover for $G$ with stretch $\alpha$ and size $q$. %overlap $q$. % and average overlap $s$. 
Then, the graph $G$ has a %$\mathcal{P}$-pairwise 
path-reporting $\alpha$-emulator $(S,D)$ with query time $O(q)$ and size $O(q|V|)$. Moreover, if $\mathcal{T}$ is a spanning tree cover, then $(S,D)$ is a %$\mathcal{P}$-pairwise 
path-reporting spanner with the same properties.
\end{lemma}

This lemma from \cite{ES26} relies on a simple construction of a path-reporting $1$-spanner for trees.

\begin{lemma}[Lemma $10$ from \cite{ES26}] \label{lemma:TreeOracle}
    Let $T=(V,E)$ be an undirected weighted tree with $n$ vertices. There is a path-reporting $1$-spanner $(S_T,D_T)$ with constant query time and size $O(n)$.
\end{lemma}

In the case of almost-Ramsey tree cover $\mathcal{T}$, we prove the following lemma.

\begin{lemma} \label{lemma:ARTCToPREmulator}
Let $G=(V,E)$ be an $n$-vertex undirected weighted graph with aspect ratio $\Lambda$, %=\frac{\max_{u\neq v}d_G(u,v)}{\min_{u\neq v}d_G(u,v)}$, 
let $\epsilon>0$ be some real parameter, and let $\mathcal{T}$ be an almost-Ramsey tree cover for $G$ with stretch $\alpha$ and size $q$. % overlap $q$. %and average overlap $s$. 
Suppose that $G$ also admits a (not necessarily path-reporting) distance oracle $D_0$ with size $s_0\cdot n$, stretch $\alpha_0$ and query time $q_0$. 

Then, the graph $G$ admits a path-reporting $(1+\epsilon)\alpha$-emulator $(S,D)$ with query time $O(\min\{q,q_0+\log\log\alpha_0+\log\frac{1}{\epsilon}\})$ and size $O(s_0+q+\frac{1}{\epsilon}\log\Lambda)\cdot n$. Moreover, if $\mathcal{T}$ is a spanning tree cover, then $(S,D)$ is a path-reporting spanner with the same properties.
\end{lemma}

\begin{proof}

We assume that $\min_{u\neq v\in V}d_G(u,v)=\min_{e\in E}w(e)=1$, as otherwise we multiply the weight of each edge by $(\min_{u\neq v\in V}d_G(u,v))^{-1}$. Then, the aspect ratio $\Lambda$ is simply the diameter $\max_{u,v\in V}d_G(u,v)$.

The construction is similar to the construction from \cite{ES26}, but with several extensions. Specifically, for every $T\in\mathcal{T}$ we consider the path-reporting $1$-spanner $(S_T,D_T)$ from Lemma \ref{lemma:TreeOracle}, that has size $O(|V(T)|)$. The underlying edges of the desired path-reporting emulator $(S,D)$ are defined as $S=\bigcup_{T\in\mathcal{T}}S_T$. The oracle $D$ contains the distance oracle $D_0$ and all the oracles $\{D_T\}_{T\in\mathcal{T}}$. In addition, for every $u\in V$ and scale $R=(1+\epsilon)^i$, $0\leq i\leq\left\lceil\log_{1+\epsilon}\Lambda\right\rceil$, we store a pointer to the tree $home(u,R)\in\mathcal{T}$ which we can access using only $u$ and $R$.

The total size of the subsets $\{S_T\}_{T\in\mathcal{T}}$ and of the oracles $\{D_T\}_{T\in\mathcal{T}}$ is %, by the definition of average overlap,
\[O\left(\sum_{T\in\mathcal{T}}|V(T)|\right) %=O\left(\sum_{v\in V}|\{T\in\mathcal{T}\;|\;v\in V(T)\}|\right)
=O(q|V|)~.\]
The list of pointers $home(u,R)$, for every $R=(1+\epsilon)^i$, $0\leq i\leq\left\lceil\log_{1+\epsilon}\Lambda\right\rceil$, is of length $O(\log_{1+\epsilon}\Lambda)=O(\frac{1}{\epsilon}\log\Lambda)$. Lastly, the size of the distance oracle $D_0$ is $M_0$. Thus, the total size of the resulting oracle $D$, and of the path-reporting emulator $(S,D)$, is
\[O\left(M_0+q|V|+|V|\cdot\frac{1}{\epsilon}\log\Lambda\right)=O\left(M_0+|V|\cdot\left(q+\frac{1}{\epsilon}\log\Lambda\right)\right)~.\]

Given a query $(u,v)\in V^2$, the oracle $D$ first applies $D_0$ on $(u,v)$ to obtain an estimate $d'(u,v)$ with $d_G(u,v)\leq d'(u,v)\leq\alpha_0\cdot d'(u,v)$, i.e., $d_G(u,v)\in\left[\frac{d'(u,v)}{\alpha_0},d'(u,v)\right]$. Then, it finds the smallest and largest integers $i$ such that $(1+\epsilon)^{i}\in\left[\frac{d'(u,v)}{\alpha_0},d'(u,v)\right]$. Denote these integers by $i_{min}$ and $i_{max}$, respectively. Then, using a binary search, it finds an index $i\in[i_{min},i_{max}+1]$, such that the condition
\begin{equation} \label{eq:IndexCondition}
    \text{Success}(i):\;\;d_{home(u,(1+\epsilon)^i)}(u,v)\leq\alpha(1+\epsilon)^i~,
\end{equation}
is satisfied for $i$, and \textbf{is not} satisfied for $i-1$. Lastly, the oracle $D$ outputs either $d_{home(u,(1+\epsilon)^i)}(u,v)$, if only a distance estimate is required, or the unique $u$-$v$ path in $home(u,(1+\epsilon)^i)$, if a path is required. Recall that $T=home(u,(1+\epsilon)^i)$ is the home tree of $u$ and $R=(1+\epsilon)^i$ in $\mathcal{T}$, that satisfies $d_T(u,v)\leq\alpha(1+\epsilon)^i$ for every $v\in V$ with $d_G(u,v)\leq(1+\epsilon)^i$. Note also that $d_T(u,v)$ and the unique $u$-$v$ path in $T$ can be computed by $D$, by first using the pointer to $home(u,(1+\epsilon)^i)$ that is stored in $D$, then using the oracle $D_T$ on $u$ and $v$ to obtain their distance (with stretch $1$), or a suitable path.

The query algorithm described above takes $q_0$ time to apply the oracle $D_0$, then $O(1)$ time to compute $i_{min}$ and $i_{max}$, and lastly
\begin{eqnarray*}
    O(\log(i_{max}-i_{min}))&=&O\left(\log\left(\log_{1+\epsilon}d'(u,v)-\log_{1+\epsilon}\frac{d'(u,v)}{\alpha_0}\right)\right)\\
    &=&O(\log\log_{1+\epsilon}\alpha_0)=O\left(\log\log\alpha_0+\log\frac{1}{\epsilon}\right)
\end{eqnarray*}
time to perform the binary search in the interval $[i_{min},i_{max}+1]$. Thus, the running time of this algorithm is $O(q_0+\log\log\alpha_0+\log\frac{1}{\epsilon})$. If $q\leq q_0+\log\log\alpha_0+\log\frac{1}{\epsilon}$, we run instead the $O(q)$-time query algorithm of the path-reporting emulator (or spanner) of Lemma \ref{lemma:TreeCoverToPREmulator}, and we get a query time of $O(\min\{q,q_0+\log\log\alpha_0+\log\frac{1}{\epsilon}\})$, as desired.

We note that the binary search might fail. In this case, within $O(\log(i_{max}-i_{min}))=$\newline$O\left(\log\log\alpha_0+\log\frac{1}{\epsilon}\right)$ steps, the oracle $D$ finds that $\text{Success}(i_{min}-1)$ is true, or that $\text{Success}(i_{max}+1)$ is false. We claim that the latter is not possible, as $d_G(u,v)\leq d'(u,v)<(1+\epsilon)^{i_{max}+1}$ (by the definition of $i_{max}$), and therefore the definition of almost-Ramsey tree covers implies that 
\[d_{home(u,(1+\epsilon)^{i_{max}+1})}(u,v)\leq\alpha(1+\epsilon)^{i_{max}+1}~,\] 
i.e., $\text{Success}(i_{max}+1)$ is true.

In the former case, $D$ applies $D_{T_{min}}$, for $T_{min}=home(u,(1+\epsilon)^{i_{min}-1})$, to output either a distance estimate $\hat{d}(u,v)$ or a $u$-$v$ path of weight $\hat{d}(u,v)$ in $T_{min}$. Since $\text{Success}(i_{min}-1)$ is true and $d_G(u,v)\in\left[\frac{d'(u,v)}{\alpha_0},d'(u,v)\right]$, and by the definition of $i_{min}$, we have
\[\hat{d}(u,v)\leq\alpha(1+\epsilon)^{i_{min}-1}<\alpha\cdot\frac{d'(u,v)}{\alpha_0}\leq\alpha\cdot d_G(u,v)~.\]

If the binary search succeeds, the output estimate of $D$ (or the weight of its output path), $\hat{d}(u,v)$, is $d_{home(u,(1+\epsilon)^i)}(u,v)$, which satisfies $\hat{d}(u,v)\leq\alpha(1+\epsilon)^i$, as $\text{Success}(i)$ is true. Note that $\text{Success}(i-1)$ is false, and thus it must be that $d_G(u,v)>(1+\epsilon)^{i-1}$: otherwise, by the definition of almost-Ramsey tree covers we have $d_{home(u,(1+\epsilon)^{i-1})}(u,v)\leq\alpha(1+\epsilon)^{i-1}$, i.e., $\text{Success}(i-1)$ is true. We conclude that the output estimate of $D$ satisfies
\[\hat{d}(u,v)\leq\alpha(1+\epsilon)^i<(1+\epsilon)\alpha\cdot d_G(u,v)~.\]
This shows that the stretch of the path-reporting emulator $(S,D)$ is at most $(1+\epsilon)\alpha$.

To complete the proof, we note that if $\mathcal{T}$ is a spanning tree cover, then all trees $T\in\mathcal{T}$ are sub-graphs of $G$. Therefore, the output paths of $D$, which are output paths of suitable oracles $D_T$, for $T\in\mathcal{T}$, are paths in $\bigcup_{T\in\mathcal{T}}S_T=S$.
    
\end{proof}

To get rid of the dependence on the aspect ratio $\Lambda$, we apply a reduction that is based on \cite{KS97}. Specifically, in Appendix \ref{app:KleinSairam}, we prove the following lemma.

\begin{lemma} \label{lemma:KleinSairam}  
    Let $G=(V,E)$ be an $n$-vertex undirected weighted graph, and let $\epsilon\in(0,\frac{1}{2}]$ be a real parameter. Suppose that every minor $G^*=(V^*,E^*)$ of $G$ admits a path-reporting emulator $(S^*,D^*)$ with stretch $\alpha$, query time $q$, and size at most $|V^*|\cdot s(\Lambda^*)$, where $\Lambda^*$ is the aspect ratio of $G^*$, and $s$ is some monotone non-decreasing function.
    
    Then, $G$ admits a path-reporting emulator $(S,D)$ with size $(s(\frac{n}{\epsilon})+\log n)\cdot O(n\log\frac{n}{\epsilon})$, 
    stretch $\alpha+2\epsilon$, and query time $O(q\cdot\log n)$. 
    Moreover, if $(S^*,D^*)$ is a path-reporting spanner for every minor $G^*$, then $(S,D)$ is a path-reporting spanner as well.
\end{lemma}

Applying this lemma on the path-reporting emulator from Lemma \ref{lemma:ARTCToPREmulator}, we obtain the following reduction.

\begin{lemma} \label{lemma:ARTCToPREmulatorNoAspectRatio}
    Let $G=(V,E)$ be an $n$-vertex undirected weighted graph with aspect ratio $\Lambda$, %=\frac{\max_{u\neq v}d_G(u,v)}{\min_{u\neq v}d_G(u,v)}$, 
    let $\epsilon\in(0,\frac{1}{2}]$ be some real parameter, and let $\mathcal{T}$ be an almost-Ramsey tree cover for $G$ with stretch $\alpha$ and size $q$. % overlap $q$. 
    Suppose that $G$ also admits a (not necessarily path-reporting) distance oracle $D_0$ with size $s_0\cdot n$, stretch $\alpha_0$ and query time $q_0$. 

    Then, $G$ admits a path-reporting emulator $(S,D)$ with size $(s_0+q+\frac{1}{\epsilon}\log n)\cdot O(n\log n)$, 
    stretch $(1+\epsilon)\alpha$, and query time $O(\min\{q,q_0+\log\log\alpha_0+\log\frac{1}{\epsilon}\}\cdot\log n)$. 
    Moreover, if $\mathcal{T}$ is a spanning tree cover, then $(S,D)$ is a path-reporting spanner.
\end{lemma}

To obtain meaningful results from Lemma \ref{lemma:ARTCToPREmulatorNoAspectRatio}, we typically use a simple distance oracle as $D_0$, that has size $O(sn)$, even if its stretch $\alpha_0$ is large (as it only affects the query time by an additive factor of $\log\log\alpha_0$). For example, the distance oracle of \cite{MN06} has size $O(n^{1+\frac{1}{k}})$, stretch $O(k)$ and query time $O(1)$, for any choice of an integer parameter $k\geq1$. Using it as the distance oracle $D_0$ gives the following corollary.

\begin{corollary} \label{cor:MendelNaorWithAspectRatio}
    Let $G=(V,E)$ be an $n$-vertex undirected weighted graph, let $\epsilon\in(0,\frac{1}{2}]$ be some real parameter, let $k\geq1$ be an integer parameter, and let $\mathcal{T}$ be an almost-Ramsey tree cover for $G$ with stretch $\alpha$ and size $q$. % overlap $q$. 
    Then, the graph $G$ admits a path-reporting $(1+\epsilon)\alpha$-emulator $(S,D)$ with query time $O(\min\{q,\log\log k+\log\frac{1}{\epsilon}\})\cdot\log n$ and size $(n^{\frac{1}{k}}+q+\frac{1}{\epsilon}\log n)\cdot O(n\log n)$. Moreover, if $\mathcal{T}$ is a spanning tree cover, then $(S,D)$ is a path-reporting spanner with the same properties.
\end{corollary}

\begin{comment}
\begin{corollary} \label{cor:MendelNaorWithAspectRatio}
    Let $G=(V,E)$ be an $n$-vertex undirected weighted graph with aspect ratio $\Lambda$, let $\epsilon>0$ be some real parameter, and let $\mathcal{T}$ be an almost-Ramsey tree cover for $G$ with stretch $\alpha$ and overlap $q$. %and average overlap $s$. 
    Then, the graph $G$ admits a path-reporting $(1+\epsilon)\alpha$-emulator $(S,D)$ with query time $O(\min\{q,\log\log\log n+\log\frac{1}{\epsilon}\})$ and size $O(n\cdot(q+\frac{1}{\epsilon}\log\Lambda))$. Moreover, if $\mathcal{T}$ is a spanning tree cover, then $(S,D)$ is a path-reporting spanner with the same properties.
\end{corollary}
\end{comment}

We now apply Lemma \ref{lemma:ARTCToPREmulatorNoAspectRatio} (or corollary \ref{cor:MendelNaorWithAspectRatio}) on several results of almost-Ramsey tree covers, to obtain results for path-reporting emulators and spanners. We start by applying Corollary \ref{cor:MendelNaorWithAspectRatio} on Theorem \ref{thm:TreeCoversForGeneralGraphs}, to obtain an almost-Ramsey tree for general graphs.

\begin{theorem} \label{thm:PRSpannerForGeneralGraphs}

Let $k>0$ be an integer parameter, let $0<\epsilon\leq1$ be a real parameter, and let $G$ be an $n$-vertex undirected weighted graph. The graph $G$ admits a path-reporting spanner with size $(\frac{1}{\epsilon}kn^{\frac{1}{k}}\cdot\log n)\cdot O(n\log n)$, stretch $(4k-2)(1+\epsilon)$, and query time $O(\log\log k+\log\frac{1}{\epsilon})\cdot\log n$. 

\end{theorem}

For $p$-path-separable graphs, applying Corollary \ref{cor:MendelNaorWithAspectRatio} with $k=\left\lceil\frac{\log n}{\log p}\right\rceil$ on Theorem \ref{thm:SmallStretchForPathSeparable} gives the following result.

\begin{theorem} \label{thm:SmallStretchPRSpannerForPathSeparable}

    Let $G=(V,E)$ be an $n$-vertex $p$-path-separable graph and let $0<\epsilon\leq\frac{1}{2}$ be a real parameter. Then, $G$ admits a path-reporting spanner with size $O\left(np\cdot\frac{\log^3n}{\epsilon^2}\right)$, stretch $3+\epsilon$, and query time $O\left(\log\log\left\lceil\frac{\log n}{\log p}\right\rceil+\log\frac{1}{\epsilon}\right)\cdot\log n$.
\end{theorem}

For $(\ell,\pi)$-path-separable graphs, we apply Corollary \ref{cor:MendelNaorWithAspectRatio} with $k=\left\lceil\frac{\log n}{\log \ell}\right\rceil$ on Theorem \ref{thm:LargeStretchTreeCoverForPathSeparators}, and obtain the following result.

\begin{theorem} \label{thm:LargeStretchPRSpannerForPathSeparable}

    Let $G=(V,E)$ be an $n$-vertex $(\ell,\pi)$-path-separable graph, such that every minor of $G$ is $(\ell,\pi)$-path-separable as well. Let $0<\epsilon\leq\frac{1}{2}$ be a real parameter, and let $k>0$ be an integer parameter. Then, $G$ admits a path-reporting spanner with size $O(n\cdot\frac{\ell}{\epsilon}\cdot(\frac{\pi}{\epsilon})^{\frac{1}{k}}\cdot\log^4n)$, 
    stretch $(8k-4)(1+\epsilon)$, and query time $O\left(\log\log\left\lceil\frac{\log n}{\log \ell}\right\rceil+\log\frac{1}{\epsilon}\right)\cdot\log n$.

    If $G$ is \textbf{tree-like} $(\ell,\pi)$-path-separable, then the size is $O(n\cdot\frac{\ell}{\epsilon}\cdot(\frac{\pi}{\epsilon})^{\frac{1}{k}}\cdot\log^3n)$.

    If $G$ is $\boldsymbol{s}$\textbf{-vertex-separable}, then it admits a path-reporting spanner with size $O(k\cdot s^{\frac{1}{k}}\cdot\log^3n+\frac{1}{\epsilon}\log^2n)\cdot n$, 
    stretch $(8k-4)(1+\epsilon)$, and query time $O\left(\log\log\left\lceil\frac{\log n}{\log s}\right\rceil+\log\frac{1}{\epsilon}\right)\cdot\log n$.
\end{theorem}

Recall that $K_r$-minor-free graphs are tree-like $(\ell,\pi)$-path-separable, for $\ell=O(r^2)$ and $\pi=O(r^{c_{AG}})$, where $c_{AG}=4602$, and that graphs with bounded genus $g$ are strongly tree-like $O(g)$-path-separable (see Items $(2)$ and $(3)$ in Theorem \ref{thm:PathSeparableFamilies}). Thus, the following corollary is derived by Theorem \ref{thm:SmallStretchPRSpannerForPathSeparable} and  Theorem \ref{thm:LargeStretchPRSpannerForPathSeparable}.

\begin{corollary} \label{cor:PRSpannerForSpecialFamilies}
    Let $G$ be an $n$-vertex graph, let $k>0$ be an integer, and let $0<\epsilon\leq\frac{1}{2}$ and $\Delta>0$ be real parameters.
    \begin{enumerate}
        \item If $G$ is $K_r$-minor-free, then it admits a path-reporting spanner with size $O\left(n\cdot r^{c_{AG}}\cdot\frac{\log^3n}{\epsilon^2}\right)$, stretch $3+\epsilon$, and query time $O\left(\log\log\left\lceil\frac{\log n}{\log r}\right\rceil+\log\frac{1}{\epsilon}\right)\cdot\log n$.
        
        In addition, $G$ admits a path-reporting spanner with size $O(n\cdot r^{2+\frac{1}{k}}\cdot\log^3n)$, stretch $O(k)$, and query time $O\left(\log\log\left\lceil\frac{\log n}{\log r}\right\rceil+\log\frac{1}{\epsilon}\right)\cdot\log n$.
        
        \item If $G$ has bounded genus $g$, then it admits a path-reporting spanner with size $O\left(ng\cdot\frac{\log^3n}{\epsilon^2}\right)$, stretch $3+\epsilon$, and query time $O\left(\log\log\left\lceil\frac{\log n}{\log g}\right\rceil+\log\frac{1}{\epsilon}\right)\cdot\log n$.
        
        In addition, $G$ admits a path-reporting spanner with size $O(n\cdot\frac{1}{\epsilon}\cdot(\frac{g}{\epsilon})^{\frac{1}{k}}\cdot\log^3n)$, stretch $(8k-4)(1+\epsilon)$, and query time $O\left(\log\log\log n+\log\frac{1}{\epsilon}\right)\cdot\log n$.
        
        These results apply for both orientable and non-orientable genus.
    \end{enumerate}
        
\end{corollary}

For $K_r$-minor-free graphs, Theorem \ref{thm:SpanningTCForMinorFree} provides spanning tree covers, and Theorem \ref{thm:NonSpanningTCForMinorFree} provides non-spanning ones. Applying Corollary \ref{cor:MendelNaorWithAspectRatio}, with $\left\lceil\frac{k\log n}{\log r}\right\rceil$ instead of $k$, gives the following results.

\begin{theorem} \label{thm:PRSpannerForMinorFree}

    Let $G$ be an $n$-vertex $K_r$-minor-free graph, let $k>0$ be an integer, and let $0<\epsilon\leq\frac{1}{2}$ be a real parameter. Then, $G$ admits a path-reporting $\alpha$-spanner with query time $q$ and size $s\cdot n$, for every choice of the following sets of values for $\alpha$, $q$, and $s$.
    \begin{enumerate}
        \item $\alpha=8+\epsilon$, $q=O\left(\log\log\left\lceil\frac{k\log n}{\log r}\right\rceil+\log\frac{1}{\epsilon}\right)\cdot\log n$, and $s=O\left(\frac{1}{\epsilon}\right)^{r+1}\cdot\log^2n$,
        
        \item $\alpha=O(r)$, $q=O\left(\log\log\left\lceil\frac{k\log n}{\log r}\right\rceil\right)\cdot\log n$, and $s=O(r^2\log^2n)$.
    \end{enumerate}
\end{theorem}

\begin{theorem} \label{thm:PREmulatorForMinorFree}

    Let $G$ be an $n$-vertex $K_r$-minor-free graph, let $k>0$ be an integer, and let $0<\epsilon\leq\frac{1}{2}$ be a real parameter. Then, $G$ admits a path-reporting $\alpha$-emulator with query time $q$ and size $s\cdot n$, for every choice of the following sets of values for $\alpha$, $q$, and $s$.
    \begin{enumerate}
        \item $\alpha=16+\epsilon$, $q=O\left(\log\log\left\lceil\frac{k\log n}{\log r}\right\rceil+\log\frac{1}{\epsilon}\right)\cdot\log n$, and $s=O\left(r^4\cdot\frac{\log^2n}{\epsilon^3}\right)$,

        \item $\alpha=O(k)$, $q=O\left(\log\log\left\lceil\frac{k\log n}{\log r}\right\rceil\right)\cdot\log n$, and $s=O(r^{\frac{1}{k}}\log^3n)$.
    \end{enumerate}
\end{theorem}

Analogously, applying Corollary \ref{cor:MendelNaorWithAspectRatio} (with suitable values of $k$) on Theorem \ref{thm:DoublingAndHighwayTreeCovers} implies the following results.

\begin{theorem} \label{thm:PRSpannerForDoublingAndHighway}

    Let $G=(V,E)$ be a connected $n$-vertex graph, let $k\geq1$ be an integer parameter, and let $0<\epsilon\leq1$ be a real parameter.
    \begin{enumerate}
        \item If $G$ has doubling parameter at most $D$, it admits a path-reporting spanner with size $O(n\cdot D^{\frac{1}{k}}\log^3 n)$, stretch $O(k)$, and query time $O\left(\log\log\left\lceil\frac{k\log n}{\log d}\right\rceil\right)\cdot\log n$.

        \item If $G$ has $(1+\epsilon)$-highway dimension at most $h(\epsilon)$, it admits a path-reporting spanner with size $O(n\cdot h(\epsilon)^2\cdot\log^2n)$, stretch $O\left(\frac{1}{\epsilon}\right)$, and query time $O\left(\log\log\left\lceil\frac{\log n}{\log h(\epsilon)}\right\rceil\right)\cdot\log n$.

        It also admits a path-reporting spanner with size $O(n\cdot h(\epsilon)^{\frac{1}{k}}\cdot\log^3n)$, stretch $O(k)$, and query time $O\left(\log\log\left\lceil\frac{k\log n}{\log h(\epsilon)}\right\rceil\right)\cdot\log n$.
    \end{enumerate}
\end{theorem}

\subsection{Routing Schemes} \label{sec:RoutingSchemes}

A routing scheme $\mathcal{R}$ for an undirected and weighted graph $G=(V,E)$ is a distributed method to pass messages from one vertex to another. It consists of several objects. First, each vertex $v\in V$ is assigned a \textbf{label} $l(v)$, that contains required data for sending a message to destination $v$. Additionally, every vertex $u\in V$ is provided with a \textbf{routing table} $R(u)$, which is a data structure that helps $u$ route messages. When a vertex $u$ wants to send a message to a destination $v$, it accepts as an input its own routing table $R(u)$ and its label $l(u)$, as well as the label $l(v)$ of the destination $v$. Given this information, it is allowed to create a short \textbf{header} $h=h(u,v)$ and attach it to the message. Most importantly, it needs to compute the \textit{next hop}, i.e., the neighbor $u'$ of $u$ to which it will send the message (possibly with the header attached to it). The vertex $u'$, and any subsequent vertex which receives the message, acts similarly: based on its routing table $R(u')$, the destination label $l(v)$, and the header $h$, it computes the next vertex $u''$ (which is a neighbor of $u'$), recomputes the header, and sends the updated message to $u''$.

This process creates a \textit{routing path} 
\[P_{\mathcal{R}}(u,v)=(u,u',u'',...)~.\] 
The routing scheme $\mathcal{R}$ is said to be \textbf{correct} for the graph $G=(V,E)$, if for every origin $u\in V$ and destination $v\in V$, the routing path $P_{\mathcal{R}}(u,v)$ ends in $v$. It is said to have \textbf{stretch} $\alpha$ if
\[w(P_{\mathcal{R}}(u,v))\leq\alpha\cdot d_G(u,v)~.\]

When constructing a routing scheme, we are interested at minimizing the stretch, minimizing the sizes of the labels $\{l(v)\}_{v\in V}$, of the headers $\{h(u,v)\}_{u,v\in V}$ and of the routing tables $\{R(u)\}_{u\in V}$ (all measured in words), and minimizing the time required for computing the next hop. We will refer to it as the \textbf{routing time} of the scheme $\mathcal{R}$.

For trees, a well-known routing scheme provides the following bounds.

\begin{theorem}[\cite{TZ01-spaa}] \label{thm:TreeRoutingScheme}
Every weighted tree $T=(V,E)$ on $n$ vertices has a routing scheme with stretch $1$, labels of size $O(\log n)$ and tables of size $O(1)$, all measured in words (there are no headers). The routing time is $O(1)$.
\end{theorem}

In \cite{ES26}, Theorem \ref{thm:TreeRoutingScheme} was used to show that spanning tree covers imply routing schemes. They obtained the following lemma.

\begin{lemma}[Lemma $17$ from \cite{ES26}] \label{lemma:TreeCoverToRoutingScheme}
Suppose that an $n$-vertex undirected weighted graph $G=(V,E)$ admits a spanning tree cover $\mathcal{T}$ with stretch $\alpha$ and size $t$. % overlap $t$. 
Then, $G$ has a routing scheme with stretch $\alpha$, labels of size $O(t\log n)$, tables of size $O(t)$ and headers of size $O(1)$. %The routing time is $O(t\log n)$ for the origin, and $O(1)$ for any other vertex along the routing path.
\end{lemma}

We next employ the almost-Ramsey property of tree covers, and derive a routing scheme with potentially smaller labels. %and routing time
For this purpose, we also employ a given \textit{distance labeling scheme} for trees.

A distance labeling scheme of a graph is an assignment of a short \textbf{label} to each vertex, such that the (possibly approximate) distance between any two vertices can be computed efficiently by considering only their labels. The label of a vertex may contain any data, and its size is measured in words. Results on distance labeling schemes include \cite{Mat96,P00a,GPPR04,TZ01}. Usually, the main focus while constructing distance labeling schemes, is to reduce the stretch and the maximal %, or sometimes average, 
size of a label. Next, we formally define distance labeling schemes.

\begin{definition} \label{def:DistanceLabelingSchemes}
Given an $n$-vertex undirected weighted graph $G=(V,E)$, a \textbf{distance labeling scheme} $\mathcal{L}(G)$ is a collection of labels $\{l(v)\}_{v\in V}\subseteq\{0,1\}^*$, and an algorithm $\mathcal{Q}$ that receives the labels $l(u),l(v)$ of two vertices $u,v\in V$, and returns an estimate $\hat{d}(u,v)$. We say that $\mathcal{L}(G)$ has \textbf{stretch} $\alpha$, for some real number $\alpha>0$, if for every $u,v\in V$,
\[d_G(u,v)\leq\hat{d}(u,v)\leq\alpha\cdot d_G(u,v)~.\]
We denote by $|l(v)|$ the length (in words) of the label $l(v)$. Then, we define the \textbf{(maximum) label size} of $\mathcal{L}(G)$ as $\max_{v\in V}|l(v)|$. %, and the \textbf{average label size} of $\mathcal{L}(G)$ as $\frac{1}{n}\sum_{v\in V}|l(v)|$.
Lastly, the \textbf{query time} of $\mathcal{L}(G)$ is the maximum time required for the algorithm $\mathcal{Q}$ to return a distance estimate, given two labels.
\end{definition}

The following result of Peleg \cite{P00b} provides distance labeling schemes in trees.

\begin{theorem}[\cite{P00a,P00b}] \label{thm:TreeLabels}
Let $T=(V,E)$ be an undirected weighted tree with $n$ vertices. There exists a distance labeling scheme for $T$ with stretch $1$, and maximum label size $O(\log n)$. %, and query time $O(\log n)$. \ref{?} %MAYBE LOGLOG N IS ENOUGH?
\end{theorem}

We are now ready to present our reduction to almost-Ramsey spanning tree covers.

\begin{lemma} \label{lemma:AlmostRamseyTCToRS}
Let $G=(V,E)$ be an undirected weighted graph with aspect ratio $\Lambda$, %=\frac{\max_{u\neq v}d_G(u,v)}{\min_{u\neq v}d_G(u,v)}$, 
let $\epsilon>0$ be some real parameter, and let $\mathcal{T}$ be an almost-Ramsey spanning tree cover for $G$ with stretch $\alpha$ and size $t$. % (maximum) overlap $t$. %Suppose also that $G$ admits a distance labeling scheme with stretch $\alpha_0$, maximum label size $s_0$, and query time $q_0$.
Then, the graph $G$ admits a routing scheme with stretch $(1+\epsilon)\alpha$, labels of size $O(\frac{1}{\epsilon}\log\Lambda\cdot\log n)$, %+s_0$ 
tables of size $O(t\log n)$ and headers of size $O(1)$. %The routing time is $O((\log\log\alpha_0+\log\frac{1}{\epsilon})\log n)$ for the origin, and $O(1)$ for any other vertex along the routing path.
\end{lemma}

\begin{proof}

We assume that $\min_{u\neq v}d_G(u,v)=1$, and thus $\Lambda=\max_{u\neq v}d_G(u,v)$ is the diameter of $G$.

For every tree $T\in\mathcal{T}$, we apply Theorem \ref{thm:TreeRoutingScheme} and obtain a routing scheme in the tree $T$ with routing tables $\{R_T(u)\}_{u\in V}$ and labels $\{l_T(v)\}_{v\in V}$. This routing scheme has stretch $1$, and we have $|R_T(u)|=O(1)$ and $|l_T(v)|=O(\log n)$ for every $u,v\in V$ (measured in words).

In addition, for every $T\in\mathcal{T}$ and for every $v\in V(T)$, let $l'_T(v)$ be the distance label of $v$ in the tree $T$, from the distance labeling scheme from Theorem \ref{thm:TreeLabels}. Recall that this labeling scheme has stretch $1$ and $|l'_T(v)|=O(\log n)$ for every $v\in V(T)$.

To build the desired routing scheme for the graph $G$, for each $u\in V$ we define a routing table $R(u)$, that contains $R_T(u)$ and $l'_T(u)$, 
for every tree $T\in\mathcal{T}$ that contains $u$ (i.e., $u\in V(T)$). As the size of $\mathcal{T}$ is $t$, the size of $R(u)$ is $t\cdot(O(1)+O(\log n))=O(t\log n)$ for every $u\in V$. 
%$t\cdot O(1)=O(t)$ for every $u\in V$.

As the label $l(v)$ of a vertex $v\in V$, we store the labels $l_{T^i_v}(v)$ and $l'_{T^i_v}(v)$ for every $0\leq i\leq\left\lceil\log_{1+\epsilon}\Lambda\right\rceil$, where $T^i_v=home(v,(1+\epsilon)^i)$ is the home tree of $v$ and the scale $(1+\epsilon)^i$ in $\mathcal{T}$. The size of the labels $l_{T^i_v}(v)$ and $l'_{T^i_v}(v)$ is $O(\log n)$, and therefore we have $|l(v)|=O(\log_{1+\epsilon}\Lambda\cdot\log n)=O(\frac{1}{\epsilon}\log\Lambda\cdot\log n)$ for every $v\in V$.

Suppose that a message to a destination $v\in V$ originates in a vertex $u\in V$. First, the vertex $u$ iterates over all $0\leq i\leq\left\lceil\log_{1+\epsilon}\Lambda\right\rceil$, and uses $l'_{T^i_v}(v)$ (from $l(v)$) and $l'_{T^i_v}(u)$ (from $R(u)$) to precisely compute the distance $d_{T^i_v}(u,v)=d_{home(v,(1+\epsilon)^i)}(u,v)$. Let $j$ be the index that minimizes this distance, and denote this distance by 
\[\hat{d}(u,v)=d_{T^j_v}(u,v)=\min_{0\leq i\leq\left\lceil\log_{1+\epsilon}\Lambda\right\rceil}d_{T^i_v}(u,v)~.\]

Next, $u$ creates a header $h(u,v)$ that consists of the index $j$. Using the table $R_{T^j_v}(u)$, it passes the message to the next vertex on the $u$-$v$ path in $T^j_v$. Each such vertex $u'$ proceeds to route the message, using the routing scheme of the tree $T^j_v$. Note that $u'$ receives the index $j$ through the header, and that $R(u')$ contains the corresponding table $R_{T^j_v}(u')$. The routing scheme is correct, i.e., this routing path eventually reaches to $v$, since $v$ is a vertex in the tree $T^j_v=home(v,(1+\epsilon)^j)$, by definition.

For the stretch analysis, suppose that $(1+\epsilon)^i\leq d_G(u,v)<(1+\epsilon)^{i+1}$, for some index $0\leq i\leq\left\lceil\log_{1+\epsilon}\Lambda\right\rceil$. By the definition of almost-Ramsey tree covers, we have
\[d_{home(v,(1+\epsilon)^{i+1})}(u,v)=d_{T^{i+1}_v}(u,v)\leq\alpha(1+\epsilon)^{i+1}\leq(1+\epsilon)\alpha\cdot d_G(u,v)~.\]
In particular, as $j$ is the index with minimal value of $d_{T^j_v}(u,v)$, we have $d_{T^j_v}(u,v)\leq(1+\epsilon)\alpha\cdot d_G(u,v)$. Note that the algorithm above routes the message between $u$ and $v$ on the unique $u$-$v$ path in $T^j_v$ between them. Therefore, the weight of the routing path is at most $(1+\epsilon)\alpha\cdot d_G(u,v)$, i.e., the routing scheme has stretch at most $(1+\epsilon)\alpha$.

%Lastly, the routing time of the origin $u$ is $O(\log_{1+\epsilon}\Lambda)=O(\frac{1}{\epsilon}\log\Lambda)$ for finding the index $j$, plus $O(1)$ time for the routing on the tree $T^j_v$ (by Theorem \ref{thm:TreeRoutingScheme}). Then, every vertex $u'$ on the routing path already has the index $j$. Hence, its routing time is just $O(1)$.

\end{proof}

To construct routing schemes, Lemma \ref{lemma:AlmostRamseyTCToRS} used almost-Ramsey tree covers as a black-box. Recall that our framework that produces almost-Ramsey uses given constructions of neighborhood covers (see Lemma \ref{lemma:PCtoScaledFC} and Lemma \ref{lemma:PCtoFC}). The resulting \textit{forest} cover (i.e., before it is turned into a tree cover using Observation \ref{obs:FromForestCoverToTreeCover}) is in fact a union of scale-$\Delta$ forest covers, and each of them enjoys a useful property of having a \textit{bounded radius}. That is, for every forest $F$ in the cover, and every tree $T$ in $F$, there is a vertex $q\in V(T)$ such that $d_T(q,v)\leq\alpha\Delta$ for every $v\in V(T)$, where $\alpha$ is the radius blow-up of the given neighborhood cover (see Remark \ref{remark:BoundedRadiusForestCover}).

Next, we employ this property of bounded radius, to obtain a routing scheme with improved parameters. In particular, a factor of $\log n$ is saved from the tables size, and the \textit{routing time} is short.

\begin{lemma} \label{lemma:BoundedAlmostRamseyFCToRS}
Let $G=(V,E)$ be an undirected weighted graph with aspect ratio $\Lambda$, %=\frac{\max_{u\neq v}d_G(u,v)}{\min_{u\neq v}d_G(u,v)}$, 
let $\epsilon>0$ be some real parameter, and let $\mathcal{F}$ be an almost-Ramsey spanning forest cover for $G$ with stretch $\alpha$ and size $t$.
Suppose also that for every $u\in V$ and $\Delta>0$, the home forest $home(u,\Delta)\in\mathcal{F}$ satisfies that every tree $T$ in $home(u,\Delta)$ has a vertex $q\in V(T)$ such that $d_T(q,v)\leq\frac{\alpha}{2}\Delta$ for every $v\in V(T)$.
Then, the graph $G$ admits a routing scheme with stretch $(1+\epsilon)\alpha$, labels of size $O(\frac{1}{\epsilon}\log\Lambda\cdot\log n)$, 
tables of size $O(t)$ and headers of size $O(1)$. The routing time is $O(\log\log\Lambda+\log\frac{1}{\epsilon})$ for the origin, and $O(1)$ for any other vertex along the routing path.
\end{lemma}

\begin{proof}

Assume that $\min_{u\neq v}d_G(u,v)=1$, and thus $\Lambda=diam(G)$.

For every forest $F\in\mathcal{F}$, let $R_F(v)$ and $l_F(v)$ be the routing tables and labels from Theorem \ref{thm:TreeRoutingScheme}, in the tree of $F$ that contains $v$, for every vertex $v\in V$. Recall that $|R_T(u)|=O(1)$ and $|l(v)|=O(\log n)$ (measured in words), and that this routing scheme has stretch $1$ and routing time $O(1)$.

We now define the desired routing scheme for the graph $G$. For each $u\in V$, the routing table $R(u)$ contains $R_F(u)$ for every forest $F\in\mathcal{F}$ that contains $u$. Moreover, for every such $F\in\mathcal{F}$, the table $R(u)$ contains the identity of the unique tree in $F$ that contains $u$. The size of $R(u)$ is $O(t)$ for every $u\in V$. 

In the label $l(v)$ of a vertex $v\in V$, we store the label $l_{F^i_v}(v)$, for every $0\leq i\leq\left\lceil\log_{1+\epsilon}\Lambda\right\rceil$, where $F^i_v=home(v,(1+\epsilon)^i)$ is the home forest of $v$ and the scale $(1+\epsilon)^i$ in $\mathcal{F}$. Moreover, for every such $i$, we store in $l(v)$ the identity of the unique tree in $F^i_v$ that contains $v$. The size of the label $l_{F^i_v}(v)$ is $O(\log n)$, and therefore we have $|l(v)|=O(\log_{1+\epsilon}\Lambda\cdot\log n)=O(\frac{1}{\epsilon}\log\Lambda\cdot\log n)$ for every $v\in V$.

Suppose that a message to a destination $v\in V$ originates in a vertex $u\in V$. First, the vertex $u$ performs a binary search to find an index $0\leq i\leq\left\lceil\log_{1+\epsilon}\Lambda\right\rceil$, such that $u$ and $v$ are in the same tree of $F^i_v=home(v,(1+\epsilon)^i)$, but are not in the same tree of $F^{i-1}_v=home(v,(1+\epsilon)^{i-1})$ (recall that the identity of these trees are stored both in $R(u)$ and in $l(v)$). If such an index $i$ does not exist, we set $i=0$. 

Next, $u$ creates an $O(1)$-sized header $h(u,v)$ that consists of the index $i$. Using the table $R_{F^i_v}(u)$, it passes the message to the next vertex on the $u$-$v$ path in $T^i_v$. Each such vertex $u'$ proceeds to route the message, using the routing scheme of the tree $T^i_v$. Note that $u'$ receives the index $i$ through the header, and that $R(u')$ contains the corresponding table $R_{T^i_v}(u')$.

Since for $i=\left\lceil\log_{1+\epsilon}\Lambda\right\rceil$ we have $d_G(u,v)\leq\Lambda\leq(1+\epsilon)^i$, then $F^i_v\in\mathcal{F}$ satisfies $d_{F^i_v}(u,v)\leq\alpha(1+\epsilon)^i$, and in particular, $u$ and $v$ are in the same tree of $F^i_v$. Hence, if there is no index $i$ such that $u$ and $v$ are in the same tree of $F^i_v$, but not in $F^{i-1}_v$, it must be that they are in the same tree of $F^0_v$. If the index $i$ does exist, then we must have $d_G(u,v)>(1+\epsilon)^{i-1}$, as otherwise the home forest $F^{i-1}_v$ satisfies $d_{F^{i-1}_v}(u,v)\leq\alpha(1+\epsilon)^{i-1}$, in contradiction to $u$ and $v$ not being in the same tree of $F^{i-1}_v$. Note that even if $i$ does not exist, and thus we set $i=0$, we still have $d_G(u,v)\geq1>(1+\epsilon)^{-1}=(1+\epsilon)^{i-1}$. In both cases, the routing is done in the tree $F^i_v$. The unique tree $T$ of $F^i_v$ that contains both $u$ and $v$, by our assumption, contains a vertex $q$ such that
\[d_{F^i_v}(u,v)=d_T(u,v)\leq d_T(u,q)+d_T(q,v)\leq2\cdot\frac{\alpha}{2}\cdot(1+\epsilon)^i<(1+\epsilon)\alpha\cdot d_G(u,v)~.\]
That is, we get stretch at most $(1+\epsilon)\alpha$.

Lastly, the routing time of the origin $u$ is $O(\log\log_{1+\epsilon}\Lambda)=O(\log\log\Lambda+\log\frac{1}{\epsilon})$ for finding the index $i$, plus $O(1)$ time for the routing in the forest $F^i_v$ (by Theorem \ref{thm:TreeRoutingScheme}). Then, every vertex $u'$ on the routing path already has the index $i$. Hence, its routing time is just $O(1)$.
    
\end{proof}

\begin{remark} \label{remark:FasterRoutingScheme}
    In the routing scheme described in Lemma \ref{lemma:BoundedAlmostRamseyFCToRS}, one can avoid performing the binary search in the entire range $\left[0,\left\lceil\log_{1+\epsilon}\Lambda\right\rceil\right]$, by using an additional existing labeling scheme. That is, suppose that each table and label also store a distance label of the corresponding vertices, and suppose that these labels are of maximum size $s_0$ and that they provide stretch $\alpha_0$ within time $q_0$. Then, the size of the tables and the labels grows by $s_0$, and the routing time for the origin becomes $O(q_0+\log\log_{1+\epsilon}\alpha_0)=O(q_0+\log\log\alpha_0+\log\frac{1}{\epsilon})$.
\end{remark}

We apply Lemma \ref{lemma:BoundedAlmostRamseyFCToRS} on our new results for almost-Ramsey spanning forest covers. To use Remark \ref{remark:BoundedRadiusForestCover} as a justification for our assumption of bounded radius, note that we have to rely on variants of these forest covers that does not use Lemma \ref{lemma:UnifyScalesAdvanced}. Instead, we apply Lemma \ref{lemma:BoundedAlmostRamseyFCToRS} on the almost-Ramsey spanning forest covers that arise from Lemma \ref{lemma:UnifyScalesForestCovers}, when applied on (the scale-$\Delta$ forest covers that implied by) Lemma \ref{lemma:PCtoScaledFC}.

\begin{theorem} \label{thm:RoutingSchemesForGeneralGraphs}
    Let $k>0$ be an integer parameter and let $0<\epsilon\leq1$ be a real parameter. Any $n$-vertex undirected weighted graph $G$ with aspect ratio $\Lambda$ admits a routing scheme with stretch $(4k-2)(1+\epsilon)$, labels of size $O(\frac{1}{\epsilon}\log\Lambda\cdot\log n)$, tables of size $O(\frac{1}{\epsilon}kn^{\frac{1}{k}}\cdot\log\Lambda)$ and headers of size $O(1)$. The routing time is $O(\log\log\Lambda+\log\frac{1}{\epsilon})$ for the origin, and $O(1)$ for any other vertex along the routing path.    
\end{theorem}

\begin{theorem} \label{thm:RoutingSmallStretchForPathSeparable}
    Let $G=(V,E)$ be an $n$-vertex $p$-path-separable graph with aspect ratio $\Lambda$, and let $0<\epsilon\leq1$ be a real parameter. Then, $G$ admits a routing scheme with stretch $3+\epsilon$, labels of size $O(\frac{1}{\epsilon}\log\Lambda\cdot\log n)$, tables of size $O(p\cdot\frac{\log n\cdot\log\Lambda}{\epsilon^2})$ and headers of size $O(1)$. The routing time is $O(\log\log\Lambda+\log\frac{1}{\epsilon})$ for the origin, and $O(1)$ for any other vertex along the routing path.
\end{theorem}

\begin{theorem} \label{thm:RoutingLargeStretchForPathSeparable}
    Let $G=(V,E)$ be an $n$-vertex $(\ell,\pi)$-path-separable graph with aspect ratio $\Lambda$. Let $0<\epsilon\leq1$ be a real parameter, and let $k>0$ be an integer parameter. Then, $G$ admits a routing scheme with stretch $(8k-4)(1+\epsilon)$, labels of size $O(\frac{1}{\epsilon}\log\Lambda\cdot\log n)$, tables of size $O(\frac{1}{\epsilon}\cdot\ell\cdot(\frac{\pi}{\epsilon})^{\frac{1}{k}}\cdot\log^2n\cdot\log\Lambda)$ and headers of size $O(1)$. The routing time is $O(\log\log\Lambda+\log\frac{1}{\epsilon})$ for the origin, and $O(1)$ for any other vertex along the routing path.
    
    If $G$ is \textbf{tree-like} $(\ell,\pi)$-path-separable, then the routing tables have size $O(\frac{1}{\epsilon}\cdot\ell\cdot k\cdot(\frac{\pi}{\epsilon})^{\frac{1}{k}}\cdot\log n\log\Lambda)$.

    If $G$ is $\boldsymbol{s}$\textbf{-vertex-separable}, then the routing tables have size $O(k\cdot s^{\frac{1}{k}}\cdot\log n\log\Lambda)$.
\end{theorem}

Recall that $K_r$-minor-free graphs are (weakly) tree-like $(\ell,\pi)$-path-separable, for $\ell=O(r^2)$ and $\pi=O(r^{c_{AG}})$, where $c_{AG}=4602$, and that graphs with bounded genus $g$ are strongly tree-like $O(g)$-path-separable (see Items $(2)$ and $(3)$ in Theorem \ref{thm:PathSeparableFamilies}). Thus, the following corollary is derived by Theorem \ref{thm:RoutingSmallStretchForPathSeparable} and by Theorem \ref{thm:RoutingLargeStretchForPathSeparable}.

\begin{corollary} \label{cor:RoutingSchemesForSpecialFamilies}
    Let $G$ be an $n$-vertex graph with aspect ratio $\Lambda$, let $k>0$ be an integer, and let $0<\epsilon\leq1$ be a real parameter.
    \begin{enumerate}
        \item If $G$ is $K_r$-minor-free, then it admits a routing scheme with stretch $3+\epsilon$, labels of size $O(\frac{1}{\epsilon}\log\Lambda\cdot\log n)$, tables of size $O(r^{c_{AG}}\cdot\frac{\log n\cdot\log\Lambda}{\epsilon^2})$ and headers of size $O(1)$. The routing time is $O(\log\log\Lambda+\log\frac{1}{\epsilon})$ for the origin, and $O(1)$ for any other vertex along the routing path.
        
        In addition, the graph $G$ admits a routing scheme with stretch $O(k)$, labels of size $O(\log\Lambda\cdot\log n)$, tables of size $O(r^{2+\frac{1}{k}}\cdot\log n\cdot\log\Lambda)$ and headers of size $O(1)$. The routing time is $O(\log\log\Lambda)$ for the origin, and $O(1)$ for any other vertex along the routing path.

        \item If $G$ has bounded genus $g$, then it admits a routing scheme with stretch $3+\epsilon$, labels of size $O(\frac{1}{\epsilon}\log\Lambda\cdot\log n)$, tables of size $O(g\cdot\frac{\log n\cdot\log\Lambda}{\epsilon^2})$ and headers of size $O(1)$. The routing time is $O(\log\log\Lambda+\log\frac{1}{\epsilon})$ for the origin, and $O(1)$ for any other vertex along the routing path.

        In addition, the graph $G$ admits a routing scheme with stretch $(8k-4)(1+\epsilon)$, labels of size $O(\frac{1}{\epsilon}\log\Lambda\cdot\log n)$, tables of size $O(\frac{1}{\epsilon}\cdot(\frac{g}{\epsilon})^{\frac{1}{k}}\cdot\log n\cdot\log\Lambda)$ and headers of size $O(1)$. The routing time is $O(\log\log\Lambda+\log\frac{1}{\epsilon})$ for the origin, and $O(1)$ for any other vertex along the routing path.

        The result applies for both orientable and non-orientable genus.
        
    \end{enumerate}    
\end{corollary}

\begin{theorem} \label{thm:RoutingSchemesForDoublingAndHighway}
    Let $G=(V,E)$ be a connected $n$-vertex graph with aspect ratio $\Lambda$, let $k\geq1$ be an integer parameter, and let $0<\epsilon\leq1$ be a real parameter.
    \begin{enumerate}
        \item If $G$ has doubling parameter at most $D$, it admits a routing scheme with stretch $O(k)$, labels of size $O(\log\Lambda\cdot\log n)$, tables of size $O(D^{\frac{1}{k}}\log n\cdot\log\Lambda)$ and headers of size $O(1)$. The routing time is $O(\log\log\Lambda)$ for the origin, and $O(1)$ for any other vertex along the routing path.

        \item If $G$ has $(1+\epsilon)$-highway dimension at most $h(\epsilon)$, it admits a routing scheme with stretch $O\left(\frac{1}{\epsilon}\right)$, labels of size $O(\log\Lambda\cdot\log n)$, tables of size $O(h(\epsilon)^2\cdot\log\Lambda)$ and headers of size $O(1)$. The routing time is $O(\log\log\Lambda)$ for the origin, and $O(1)$ for any other vertex along the routing path.
        
        It also admits routing scheme with stretch $O(k)$, labels of size $O(\log\Lambda\cdot\log n)$, tables of size $O(h(\epsilon)^{\frac{1}{k}}\cdot\log n\cdot\log\Lambda)$ and headers of size $O(1)$. The routing time is $O(\log\log\Lambda)$ for the origin, and $O(1)$ for any other vertex along the routing path.
    \end{enumerate}
\end{theorem}

\section{Embeddings} \label{sec:Embeddings}

Filtser \cite{Fil25} proved that graphs with weak layered neighborhood covers can be embedded into $\ell_{\infty}$ with low distortion and low dimension. Specifically, we will use the following lemma.

\begin{lemma}[Lemma $8$ from \cite{Fil25}] \label{lemma:EmbeddingNonCURW}
    Let $G=(V,E)$ be an $n$-vertex undirected weighted graph with aspect ratio $\Lambda$, %=\frac{\max_{u\neq v}d_G(u,v)}{\min_{u\neq v}d_G(u,v)}$, 
    and suppose that for every $\Delta>0$, $G$ admits a weak $s$-layered $(\Delta,\alpha)$-neighborhood cover. Then, for every $0<\epsilon<1$, there is an (efficiently computable) embedding $f:V\rightarrow\ell^k_\infty$ with distortion $(2+\epsilon)\alpha$ and dimension $k=O(\frac{s}{\epsilon}\log\frac{\alpha}{\epsilon}\cdot\log(n\Lambda))$.
\end{lemma}

For graph families that are \textit{closed under re-weighting} of the edges, the dependence on $\Lambda$ was removed. A family $\mathcal{F}$ of weighted graphs is closed under re-weighting of the edges, or CURW for short, if for every graph $G=(V,E,w)\in\mathcal{F}$, replacing its edge weights $w$ by any other weights $w':E\rightarrow\mathbb{R}_{\geq0}$ results in a graph $G'=(V,E,w')$ that is still in $\mathcal{F}$. For these families, the following result was presented in \cite{Fil25}.

\begin{lemma}[\cite{Fil25}] \label{lemma:EmbeddingCURW}
    Consider a CURW graph family $\mathcal{F}$, such that every $G\in\mathcal{F}$ admits a weak $s$-layered $(\Delta,\alpha)$-neighborhood cover, for every $\Delta>0$. Then, for every $\epsilon>0$, every $n$-vertex graph $G=(V,E)\in\mathcal{F}$ admits an efficiently computable embedding $f:V\rightarrow\ell^k_\infty$ with distortion $(2+\epsilon)\alpha$ and dimension\footnote{The dimension of $f$ in \cite{Fil25} is $k=O(\frac{s}{\epsilon}\log\frac{\alpha}{\epsilon}\cdot\log\frac{n\alpha}{\epsilon})$. However, if $\frac{1}{\epsilon}\geq n$, the simple embedding $f:V\rightarrow\ell^k_\infty$ defined by $f(v)=(d_G(v,x))_{x\in V}$ has distortion $1$ and $k=n=O(\frac{s}{\epsilon}\log\frac{\alpha}{\epsilon}\cdot\log(n\alpha))$. Thus, we assume that $\frac{1}{\epsilon}<n$, and therefore $k=O(\frac{s}{\epsilon}\log\frac{\alpha}{\epsilon}\cdot\log(n\alpha))$.} $k=O(\frac{s}{\epsilon}\log\frac{\alpha}{\epsilon}\cdot\log(n\alpha))$.
\end{lemma}

By applying Lemma \ref{lemma:EmbeddingNonCURW} and Lemma \ref{lemma:EmbeddingCURW} on the neighborhood covers that were discussed in this paper we obtain the following results (the specific neighborhood cover on which we apply the lemmas is disclosed for each result).

\begin{theorem} \label{thm:LInfEmbeddings}
    Let $G=(V,E)$ be an $n$-vertex undirected weighted graph with aspect ratio $\Lambda$, let $k\geq1$ be an integer parameter, and let $\epsilon>0$ be a real parameter.
    \begin{enumerate}
        \item (Item $1$ in Theorem \ref{thm:KnownNeighborhoodCovers})
        The graph $G$ admits an efficiently computable embedding $f:V\rightarrow\ell^k_\infty$ with distortion $(1+\epsilon)(4k-2)$ and dimension $k=O(kn^{\frac{1}{k}}\cdot\frac{1}{\epsilon}\log\frac{k}{\epsilon}\cdot\log n)$.

        \item (Theorem \ref{thm:SmallRadiusCoversForPathSeparable})
        If $G$ is $p$-path-separable, then it admits an (efficiently computable) embedding $f:V\rightarrow\ell^k_\infty$ with distortion $4+\epsilon$ and dimension $k=O(p\cdot\frac{1}{\epsilon^2}\log\frac{1}{\epsilon}\cdot\log n\cdot\log(n\Lambda))$.

        \item (Theorem \ref{thm:LargeRadiusCoversForPathSeparable})
        If $G$ is $(\ell,\pi)$-path-separable, then it admits an (efficiently computable) embedding $f:V\rightarrow\ell^k_\infty$ with distortion $(4k-2)(2+\epsilon)$ and dimension $k=O(\ell\cdot\left(\frac{\pi}{\epsilon}\right)^{\frac{1}{k}}\cdot\log^2n\cdot\frac{1}{\epsilon}\cdot\log k\cdot\log(n\Lambda))$.
        
        If $G$ is \textbf{tree-like} $(\ell,\pi)$-path-separable, then the dimension is $k=O(\ell\cdot\left(\frac{\pi}{\epsilon}\right)^{\frac{1}{k}}\cdot\log n\cdot\frac{1}{\epsilon}\cdot\log k\cdot\log(n\Lambda))$.

        \item (Theorem \ref{thm:LargeRadiusCoversForPathSeparable})
        If $G$ is $s$-vertex-separable, then it admits an efficiently computable embedding $f:V\rightarrow\ell^k_\infty$ with distortion $(1+\epsilon)(8k-4)$ and dimension $k=O(k\cdot s^{\frac{1}{k}}\cdot\frac{1}{\epsilon}\log\frac{k}{\epsilon}\cdot\log^2n)$.

        \item (Corollary \ref{cor:SmallRadiusCoversForSpecialFamilies})
        If $G$ is $K_r$-minor-free, then it admits an efficiently computable embedding $f:V\rightarrow\ell^k_\infty$ with distortion $4+\epsilon$ and dimension $k=O(r^{c_{AG}}\cdot\frac{1}{\epsilon^2}\log\frac{1}{\epsilon}\cdot\log^2n)$.

        \item (Item $3$ in Theorem \ref{thm:KnownNeighborhoodCovers})
        If $G$ is $K_r$-minor-free, then it admits an efficiently computable embedding $f:V\rightarrow\ell^k_\infty$ with distortion $8+\epsilon$ and dimension $k=O\left(\frac{1}{\epsilon}\right)^{r+1}\cdot\log\frac{1}{\epsilon}\cdot\log n$.

        \item (Item $4$ in Theorem \ref{thm:KnownNeighborhoodCovers})
        If $G$ is $K_r$-minor-free, then it admits an efficiently computable embedding $f:V\rightarrow\ell^k_\infty$ with distortion $16+\epsilon$ and dimension $k=O(\frac{r^4}{\epsilon^3}\cdot\log\frac{1}{\epsilon}\cdot\log n)$.

        \item (Theorem \ref{thm:CFAfterReductions})
        If $G$ is $K_r$-minor-free, then it admits an efficiently computable embedding $f:V\rightarrow\ell^k_\infty$ with distortion $O(k)$ and dimension $k=O(r^{\frac{1}{k}}\log k\cdot\log^2n)$.

        %\item (Corollary \ref{cor:LargeRadiusCoversForSpecialFamilies})
        %If $G$ is $K_r$-minor-free, then it admits an efficiently computable embedding $f:V\rightarrow\ell^k_\infty$ with distortion $O(k)$ and dimension $k=O(kr^{2+\frac{1}{k}}\cdot\log k\cdot\log^2n)$.

        %\item (Item $2$ in Theorem \ref{thm:KnownNeighborhoodCovers})
        %If $G$ is $K_r$-minor-free, then it admits an efficiently computable embedding $f:V\rightarrow\ell^k_\infty$ with distortion $O(r)$ and dimension $k=O(r^2\log r\cdot\log n)$.

        \item (Corollary \ref{cor:SmallRadiusCoversForSpecialFamilies})
        If $G$ has bounded genus $g$, then it admits an efficiently computable embedding $f:V\rightarrow\ell^k_\infty$ with distortion $4+\epsilon$ and dimension $k=O(g\cdot\frac{1}{\epsilon^2}\log\frac{1}{\epsilon}\cdot\log^2n)$.
        This result applies for both orientable and non-orientable genus.
        
        \item (Corollary \ref{cor:LargeRadiusCoversForSpecialFamilies})
        If $G$ has bounded genus $g$, then it admits an efficiently computable embedding $f:V\rightarrow\ell^k_\infty$ with distortion $(1+\epsilon)(8k-4)$ and dimension $k=O(k\cdot\left(\frac{g}{\epsilon}\right)^{\frac{1}{k}}\cdot\frac{1}{\epsilon}\log\frac{k}{\epsilon}\cdot\log^2n)$.
        This result applies for both orientable and non-orientable genus.

        \item (Theorem \ref{thm:NeighborhoodCoverForDoubling})
        If the induced metric of $G$ has doubling parameter at most $D$, then $G$ admits an (efficiently computable) embedding $f:V\rightarrow\ell^k_\infty$ with distortion $O(k)$ and dimension $k=O(D^{\frac{1}{k}}\cdot\log k\cdot\log n\cdot\log(n\Lambda))$.

        \item (Item $5$ in Theorem \ref{thm:KnownNeighborhoodCovers})
        If $G$ has a $(1+\epsilon)$-highway dimension $h(\epsilon)$, then it admits an (efficiently computable) embedding $f:V\rightarrow\ell^k_\infty$ with distortion $O\left(\frac{1}{\epsilon}\right)$ and dimension $k=O(h(\epsilon)^2\cdot\log\frac{1}{\epsilon}\cdot\log(n\Lambda))$.

        \item (Item $6$ in Theorem \ref{thm:KnownNeighborhoodCovers})
        If $G$ has a $(1+\epsilon)$-highway dimension $h(\epsilon)$, then it admits an (efficiently computable) embedding $f:V\rightarrow\ell^k_\infty$ with distortion $O(k)$ and dimension $k=O(h(\epsilon)^{\frac{1}{k}}\cdot\log k\cdot\log n\cdot\log(n\Lambda))$.
        
    \end{enumerate}
\end{theorem}

\subsection{Almost-Ramsey Embeddings}

Note that all the embeddings from Theorem \ref{thm:LInfEmbeddings} have dimension at least $\Omega(\log n)$. Moreover, for constant $k$ and non-constant $p$, $r$, or $\frac{1}{\epsilon}$, this dimension is even $\omega(\log n)$. In this section we use a result by \cite{BLMN04}, to obtain constant-distortion embeddings to $\ell_q$, for \textit{any} $1\leq q\leq\infty$, with dimension $O(\log n)$. This embeddings, however, do not provide a constant distortion to every pair of vertices, but rather provide this distortion only for pairs in $S\times V$ that are within a certain distance from each other (for some polynomially large subset $S\subset V$). We refer to such embeddings as \textit{almost-Ramsey embeddings}.

\begin{definition} \label{def:AlmostRamseyEmbedding}
    Given an undirected weighted graph $G=(V,E)$ and a metric space $(Y,d_Y)$, an embedding $f:V\rightarrow Y$ is called an \textbf{almost-Ramsey embedding} for scale $\Delta>0$, that satisfies $s$ vertices with distortion $\alpha$, if there exists a subset $S\subseteq V$ of size $|S|\geq s$, such that for every $u\in S$ and $v\in V$ with $d_G(u,v)\leq\Delta$,
    \[d_G(u,v)\leq d_Y(f(u),f(v))\leq\alpha\Delta~.\]
\end{definition}

In our construction of almost-Ramsey embeddings, we use the following result by \cite{BLMN04}.

\begin{theorem}[\cite{BLMN04}] \label{thm:BLMNEmbedding}
    For every $1\leq q\leq\infty$, any $n$-point ultrametric can be embedded into $\ell_q$ with distortion $O(1)$ and dimension $O(\log n)$.
\end{theorem}

Recall Definition \ref{def:AlmostRamseyTree} of an almost-Ramsey HST. For a scale $\Delta>0$, an almost-Ramsey HST $H$ with stretch $\alpha$ provides distance at most $\alpha\Delta$ for every $u\in S$ and $v\in V$ with $d_G(u,v)\leq\Delta$, for some subset $S\subseteq V$ of size $|S|\geq s$. As the distance metric $\rho_H$ of an HST is an ultrametric, applying Theorem \ref{thm:BLMNEmbedding} produces an embedding $f:V\rightarrow\ell_q^{O(\log n)}$ with constant distortion with respect to $\rho_H$. Thus, this embedding provides distortion $O(\alpha)$ to pairs of vertices $u\in S$ and $v\in V$ such that $d_G(u,v)\leq\Delta$. We summarize this result in the following lemma.

\begin{lemma} \label{lemma:AlmostHSTToAlmostEmbedding}
    Suppose that the graph $G=(V,E)$ admits an almost-Ramsey HST for scale $\Delta>0$, that satisfies $s$ vertices with stretch $\alpha$. Then, for every $1\leq q\leq\infty$, there is an almost-Ramsey embedding $f:V\rightarrow\ell_q^{O(\log n)}$ (with dimension $O(\log n)$), that satisfies $s$ vertices with distortion $O(\alpha)$.
\end{lemma}

%We next apply Lemma \ref{lemma:AlmostHSTToAlmostEmbedding} on the almost-Ramsey HSTs that were presented in this paper, to obtain the following results.

We now apply Lemma \ref{lemma:AlmostHSTToAlmostEmbedding} on several results of almost-Ramsey HSTs, to obtain results for almost-Ramsey embeddings. We start by applying the lemma on Theorem \ref{thm:RamseyTreeForGeneralGraphs}, to obtain an almost-Ramsey tree for general graphs.

\begin{theorem} \label{thm:AREmbeddingForGeneralGraphs}
    For every real parameters $\Delta>0$ and $1\leq q\leq\infty$, and for every integer parameter $k>0$, any $n$-vertex undirected weighted connected graph $G$ admits an almost-Ramsey embedding $f:V\rightarrow\ell_q^{O(\log n)}$ for scale $\Delta$, that satisfies $\Omega\left(\frac{1}{k}n^{1-\frac{1}{k}}\right)$ vertices with distortion $O(k)$.
\end{theorem}

For $p$-path-separable graphs, applying Lemma \ref{lemma:AlmostHSTToAlmostEmbedding} on Theorem \ref{thm:SmallStretchRamseyTreeForPathSeparable} gives the following result.

\begin{theorem} \label{thm:SmallDistortionAREmbeddingForPathSeparable}
    For every real parameters $\Delta,\epsilon>0$ and $1\leq q\leq\infty$, any $n$-vertex connected $p$-path-separable graph $G$ admits an almost-Ramsey embedding $f:V\rightarrow\ell_q^{O(\log n)}$ for scale $\Delta$, that satisfies $\Omega(\frac{n}{p\log n})$ vertices with stretch $O(1)$.
\end{theorem}

For $(\ell,\pi)$-path-separable graphs, we apply Lemma \ref{lemma:AlmostHSTToAlmostEmbedding} on Theorem \ref{thm:LargeStretchRamseyTreeForPathSeparable}, and obtain the following result.

\begin{theorem} \label{thm:LargeDistortionAREmbeddingForPathSeparable}
    For every real parameters $\Delta,\epsilon>0$ and $1\leq q\leq\infty$, and every integer parameter $k>0$, any $n$-vertex connected $(\ell,\pi)$-path-separable graph $G$ admits an almost-Ramsey embedding $f:V\rightarrow\ell_q^{O(\log n)}$ for scale $\Delta$, that satisfies $\Omega\left(\frac{n}{\ell\log^2n}\cdot\pi^{-\frac{1}{k}}\right)$ vertices with stretch $O(k)$. If $G$ is \textbf{tree-like} $(\ell,\pi)$-path-separable, then the number of satisfied vertices is $\Omega\left(\frac{n}{k\ell\log n}\cdot\pi^{-\frac{1}{k}}\right)$.

    If $G$ is $s$-vertex-separable, then it admits an almost-Ramsey embedding $f:V\rightarrow\ell_q^{O(\log n)}$ for scale $\Delta$, that satisfies $\Omega(\frac{n}{k\log n}\cdot s^{-\frac{1}{k}})$ vertices with stretch $O(k)$.
\end{theorem}

Recall that $K_r$-minor-free graphs are tree-like $(\ell,\pi)$-path-separable, for $\ell=O(r^2)$ and $\pi=O(r^{c_{AG}})$, where $c_{AG}=4602$, and that graphs with bounded genus $g$ are strongly tree-like $O(g)$-path-separable (see Items $(2)$ and $(3)$ in Theorem \ref{thm:PathSeparableFamilies}). Thus, the following corollary is derived by Theorem \ref{thm:SmallDistortionAREmbeddingForPathSeparable} and  Theorem \ref{thm:LargeDistortionAREmbeddingForPathSeparable}.

\begin{corollary} \label{cor:AREmbeddingForSpecialFamilies}
    Let $G$ be an $n$-vertex graph, let $k>0$ be an integer, and let $0<\epsilon\leq1$, $\Delta>0$, and $1\leq q\leq\infty$ be real parameters.
    \begin{enumerate}
        \item If $G$ is $K_r$-minor-free, then it admits an almost-Ramsey embedding $f:V\rightarrow\ell_q^{O(\log n)}$ for scale $\Delta$, that satisfies $\Omega\left(\frac{n}{r^{O(1)}\cdot\log n}\right)$ vertices with stretch $O(1)$.
        
        In addition, $G$ admits an almost-Ramsey embedding $f:V\rightarrow\ell_q^{O(\log n)}$ for scale $\Delta$, that satisfies $\Omega\left(\frac{n}{k\log n}\cdot r^{-2-\frac{1}{k}}\right)$ vertices with stretch $O(k)$.
        
        \item If $G$ has bounded genus $g$, then it admits an almost-Ramsey embedding $f:V\rightarrow\ell_q^{O(\log n)}$ for scale $\Delta$, that satisfies $\Omega\left(\frac{n}{g\log n}\right)$ vertices with stretch $O(1)$.
        
        In addition, $G$ admits an almost-Ramsey embedding $f:V\rightarrow\ell_q^{O(\log n)}$ for scale $\Delta$, that satisfies $\Omega\left(\frac{n}{k\log n}\cdot g^{-\frac{1}{k}}\right)$ vertices with stretch $O(k)$.
        
        These results apply for both orientable and non-orientable genus.
    \end{enumerate}
    
\end{corollary}

Applying Lemma \ref{lemma:AlmostHSTToAlmostEmbedding} on Theorems \ref{thm:SpanningARTreesForMinorFree}\ref{thm:NonSpanningARTreesForMinorFree} gives the following results.

\begin{theorem} \label{thm:AREmbeddingForMinorFree}
    Let $G$ be a connected $n$-vertex $K_r$-minor-free graph, let $k>0$ be an integer, and let $0<\epsilon\leq1$, $\Delta>0$, and $1\leq q\leq\infty$ be real parameters. 
    Then, $G$ admits an almost-Ramsey embedding $f:V\rightarrow\ell_q^{O(\log n)}$ for scale $\Delta$, that satisfies $\frac{n}{s}$ vertices with stretch $\alpha$, for every choice of the following pairs of values for $\alpha$ and $s$.
    \begin{enumerate}
        \item $\alpha=O(1)$ and $s=O\left(r^4\right)$,
        
        \item $\alpha=O(k)$ and $s=O(r^{\frac{1}{k}}\log n)$,
        
        \item $\alpha=O(r)$ and $s=O(r^2)$.
    \end{enumerate}
\end{theorem}

Analogously, applying Lemma \ref{lemma:AlmostHSTToAlmostEmbedding} on Theorem \ref{thm:ARTreesForDoublingAndHighway} implies the following results.

\begin{theorem} \label{thm:AREmbeddingForDoublingAndHighway}
    Let $G$ be a connected $n$-vertex graph, let $k\geq1$ be an integer parameter, and let $\Delta,\epsilon>0$ and $1\leq q\leq\infty$ be real parameters.

    \begin{enumerate}
        \item If $G$ has doubling parameter at most $D$, it admits an almost-Ramsey embedding $f:V\rightarrow\ell_q^{O(\log n)}$ for scale $\Delta$, that satisfy $\Omega\left(\frac{n}{D^{\frac{1}{k}}\log n}\right)$ vertices with stretch $O(k)$.

        \item If $G$ has $(1+\epsilon)$-highway dimension at most $h(\epsilon)$, it admits an almost-Ramsey embedding $f:V\rightarrow\ell_q^{O(\log n)}$ for scale $\Delta$, that satisfy $\Omega\left(\frac{n}{h(\epsilon)^2}\right)$ vertices with stretch $O\left(\frac{1}{\epsilon}\right)$. It also admits an almost-Ramsey embedding $f:V\rightarrow\ell_q^{O(\log n)}$ for scale $\Delta$, that satisfy $\Omega\left(\frac{n}{\log n}\cdot h(\epsilon)^{-\frac{1}{k}}\right)$ vertices with stretch $O(k)$.
    \end{enumerate}
\end{theorem}

%%%%%%%%%%%%%%%%%%%%%%%%%%%%%%%%%%%%%%%%%%%%%%%%%%%%%%
\section{Oblivious Reliable Spanners}
\label{sec:ReliableSpanners}
%%%%%%%%%%%%%%%%%%%%%%%%%%%%%%%%%%%%%%%%%%%%%%%%%%%%%%

Reliable spanners is an interesting generalization of the classical notion of spanners. It is particularly important in dynamic and fault-tolerant environments, where coping with vertex-failures is a major challenge.
Following Filtser and Le \cite{FL22}, we define {\em oblivious reliable spanners} in the following way:

\begin{definition}
    \cite{FL22} (Oblivious Reliable Spanners)
    A weighted graph $G' = (X,H,\omega')$ over a point set $X$ is a {\em deterministic $\nu$-reliable $\alpha$-spanner} of a metric space
    $(X,d_X)$ if $d_{G'}$ dominates $d_X$, and for every set $Y \subseteq X$ of vertex faults, there is a superset $Y^+ \supseteq Y$ such that
    \begin{enumerate}
\item 
$|Y^+| \le (1 +\nu) |Y|$.
\item 
For every $x,y \in X \setminus Y^+$, we have
$$d_{G'[X \setminus Y]}(x,y) \le \alpha \cdot d_X(x,y)~.$$
    \end{enumerate}
    An {\em oblivious $\nu$-reliable $\alpha$-spanner} is a distribution ${\cal D}$ over dominating graphs $G'$, such that for every set $Y \subseteq X$ of faults and $G'$ in the support of ${\cal D}$, there exists a superset $Y^+(G') \supseteq Y$ such that for every $x,y \in X \setminus Y^+(G')$, we have 
    $d_{G'[X \setminus Y]}(x,y) \le \alpha \cdot d_X(x,y)$, and also 
    $$\mathbb{E}_{G' \sim {\cal D}} [|Y^+(G')|] \le (1+\nu)|Y|~.$$
    The {\em size} of the oblivious reliable spanner ${\cal D}$ is the maximum over the sizes (numbers of edges) of graphs $G'$ in the support of ${\cal D}$.
\end{definition}

We will next define the notion of triangle locality sensitive ordering (LTSO) from \cite{FL22}, which plays a crucial role in their reduction from oblivious reliable spanners to HST covers.

\begin{definition}
    \cite{FL22}
    An $(s,\alpha)$-triangle LSO (TLSO) for a metrix space $(X,d_X)$ is a collection $\Sigma$ of at most $s$ linear orderings over $X$, such that for every $x,y \in X$, there is an ordering $\sigma \in \Sigma$ in which for every two points $z,q \in X$ satisfying 
    $x \preceq_\sigma z \preceq_\sigma q \preceq_\sigma y$ (or  $y \preceq_\sigma z \preceq_\sigma q \preceq_\sigma x$), we have
    $d_X(z,q) \le \alpha \cdot d_X(x,y)$. 
\end{definition}

We will use the next theorem from \cite{FL22}:

\begin{theorem} (\cite{FL22}, Theorem 4 and Lemma 11):
\label{thm:FL_LSO}
\begin{enumerate}
\item 
Every metric space that admits an $(s,\alpha)$-TLSO admits an oblivious $\nu$-reliable $2\alpha$-spanner with
$n \cdot s \cdot O(\log^2 n + \nu^{-1} \cdot s \cdot \log n \cdot \log\log n)$ edges (for all $\nu \in (0,1)$). 
\item 
If a metric space $(X,d_X)$ admits an HST-cover of stretch $\alpha$ and size $s$, then it also admits an $(s,\alpha)$-TLSO.
\end{enumerate}
\end{theorem}

An immediate corollary of Theorem \ref{thm:FL_LSO} is that if a metric space admits an HST-cover of stretch $\alpha$ and size $s$, then it admits an $\nu$-reliable oblivious (for any $\nu \in (0,1)$) $2\alpha$-spanner with size 
$n \cdot s \cdot O(\log^2 n + \nu^{-1} \cdot s \cdot \log n \cdot \log\log n)$.

\section*{AI Disclosure}
This paper is essentially human-made. We used AI a little bit for typesetting and for one of the figures in the presentation that accompanies this paper.

\pagestyle{empty}
\bibliography{references}

\appendix

\newpage
\pagestyle{plain}
\pagenumbering{Roman}

\section{Aspect Ratio Reduction} \label{app:AspectRatioReduction}

Recall that Lemma \ref{lemma:UnifyScalesForestCovers} constructs a forest cover or an HST cover simply by unifying $\lceil\log_{1+\epsilon}\Lambda\rceil$ scale-$\Delta$ forest covers or HST covers, for various values of $\Delta$. For weighted graphs, the aspect ratio $\Lambda=\frac{\max_{u,v\in V}d_G(u,v)}{\min_{u\neq v\in V}d_G(u,v)}$ may be very large, thus the size of the resulting covers may be large as well.

In this appendix, we use the same aspect ratio reduction of \cite{ES26}, and merge the covers for different scales in a more subtle way. As a result, the size of the resulting forest or HST cover is only multiplied by a factor of $O(\frac{\log n}{\epsilon})$, rather than $\log\Lambda$. For convenience, we use the following definition from \cite{ES26}, of \textit{pairwise} forest/HST covers -- these are covers that provide low stretch only for a predefined subset of vertex pairs, rather than for all pairs in $V^2$.

\begin{definition}

Given an undirected weighted graph $G=(V,E)$, a real parameter $\alpha\geq1$, and a set $\mathcal{P}\subseteq V^2$ of vertex pairs, a \textbf{$\boldsymbol{\mathcal{P}}$-pairwise forest cover} with stretch $\alpha$ is a forest cover $\mathcal{F}$, such that for every $(u,v)\in\mathcal{P}$, 
\[\min_{F\in\mathcal{F}}d_F(u,v)\leq\alpha\cdot d_G(u,v)~.\]

Similarly, a \textbf{$\boldsymbol{\mathcal{P}}$-pairwise HST cover} with stretch $\alpha$ is an HST cover $\mathcal{H}$, such that for every $(u,v)\in\mathcal{P}$, 
\[\min_{T\in\mathcal{H}}\rho_T(u,v)\leq\alpha\cdot d_G(u,v)~.\]
    
\end{definition}

We start with the construction of spanning forest covers.

\begin{lemma} \label{lemma:AspectRatioReductionForests}
    Let $G=(V,E)$ be an $n$-vertex undirected weighted graph, and let $\epsilon\in(0,1]$ and $\alpha\geq1$ be real parameters. Suppose that, for every $\Delta>0$, every minor $G^*=(V^*,E^*)$ of $G$ admits a scale-$\Delta$ forest cover $\mathcal{F}^*_{\Delta}$ with size at most $M(\epsilon)$ and stretch at most $\alpha$. Then, $G$ admits a forest cover $\mathcal{F}$ with size $M(\frac{\epsilon}{5})\cdot O(\frac{1}{\epsilon}\log\frac{n}{\epsilon})$ and stretch $(1+\epsilon)\alpha$.

    Moreover, if for every $\Delta>0$ and every minor $G^*$ the forest cover $\mathcal{F}^*_{\Delta}$ is a Ramsey scale-$\Delta$ forest cover, then $\mathcal{F}$ is a almost-Ramsey forest cover with size $M(\frac{\epsilon}{2})\cdot O(\frac{1}{\epsilon}\log\frac{n}{\epsilon})$ and stretch $(1+\epsilon)\alpha$.

    If for every minor $G^*$ and $\Delta$ the forest cover $\mathcal{F}^*_{\Delta}$ is spanning, then $\mathcal{F}$ is a spanning forest cover for $G$.
\end{lemma}

\begin{proof}

We assume that $\min_{u\neq v\in V}d_G(u,v)=\min_{e\in E}w(e)=1$, as otherwise we multiply the weight of each edge by $(\min_{u\neq v\in V}d_G(u,v))^{-1}$. Then, the aspect ratio $\Lambda$ is simply the diameter $\max_{u,v\in V}d_G(u,v)$.

Fix some $\Delta<\frac{n^2}{\epsilon}$, and consider the sequence 
\begin{equation}
\label{eq:Delta_i}
\Delta_i=\Delta\cdot\left(\frac{n^2}{\epsilon}\right)^i~.
\end{equation}
In the proof, we will show the existence of a $\mathcal{P}_\Delta$-pairwise forest cover $\mathcal{F}_\Delta$ for $G$, with size at most $M(\epsilon)$ and stretch $(1+5\epsilon)\alpha$, for the set of pairs
\[\mathcal{P}_\Delta=\left\{(u,v)\in V^2\;\bigg|\;\exists_{i\geq0}\;\frac{\Delta_i}{1+\epsilon}<d_G(u,v)\leq\Delta_i\right\}~.\]
As we argue below, unifying these pairwise forest covers, for $O(\frac{1}{\epsilon}\log\frac{n}{\epsilon})$ different values of $\Delta$, produces the desired forest cover for $G$.
To construct the pairwise forest cover $\mathcal{F}_\Delta$, we prove the following claim by induction over $h\geq0$.

\begin{claim} \label{claim:InductiveForestCover}
    Given a graph $G=(V,E)$ and a positive parameter $\Delta>0$, for every integer $h\geq0$ there is a $\mathcal{P}_{\Delta,h}$-pairwise forest cover $\mathcal{F}_{\Delta,h}$ for $G$, with size $M(\epsilon)$ and stretch $(1+5\epsilon)\alpha$, where
    \[\mathcal{P}_{\Delta,h}=\left\{(u,v)\in V^2\;\bigg|\;\frac{\Delta_i}{1+\epsilon}<d_G(u,v)\leq\Delta_i\text{ for some }\boldsymbol{0\leq i\leq h}\right\}~.\]

    Moreover, if $\mathcal{F}^*_\Delta$ is a Ramsey scale-$\Delta$ forest cover for every $\Delta>0$ and every minor $G^*$, the following holds. For every $R\in\bigcup_{i=0}^h[\frac{\Delta_i}{1+\epsilon},\Delta_i]$ and every $u\in V$ there is a forest $home(u,R)\in\mathcal{F}_{\Delta,h}$ such that $d_{home(u,R)}(u,v)\leq(1+2\epsilon)\alpha\cdot R$, for every $v\in V$ with $d_G(u,v)\leq R$.

    If for every minor $G^*$ and $\Delta$ the forest cover $\mathcal{F}^*_{\Delta}$ is spanning, then $\mathcal{F}_{\Delta,h}$ is a spanning forest cover too.
\end{claim}

\begin{proof}

For $h=0$, consider the sub-graph $G^*_{\Delta}$, that is obtained from $G$ by removing all edges of weight greater than $\Delta=\Delta_0$. This sub-graph (which is also a minor of $G$) has a scale-$\Delta$ forest cover $\mathcal{F}^*_{\Delta}$ of size at most $M(\epsilon)$. For $(u,v)\in\mathcal{P}_{\Delta,0}$ we have $\frac{\Delta}{1+\epsilon}<d_G(u,v)\leq\Delta$. In particular, the edges of any shortest $u$-$v$ path in $G$ are of weight at most $\Delta$, and therefore they exist in the sub-graph $G^*_{\Delta}$, and $d_{G^*_{\Delta}}(u,v)=d_G(u,v)\leq\Delta$. Hence, there is a forest $F\in\mathcal{F}^*_{\Delta}$ with
\[d_F(u,v)\leq\alpha\cdot\Delta<\alpha\cdot(1+\epsilon)d_G(u,v)~.\]
This shows that $\mathcal{F}^*_{\Delta}$ is a $\mathcal{P}_{\Delta,0}$-pairwise forest cover with size at most $M(\epsilon)$ and stretch $(1+\epsilon)\alpha<(1+5\epsilon)\alpha$. To complete the proof of the induction basis, assume that $\mathcal{F}^*_{\Delta}$ is a Ramsey scale-$\Delta$ forest cover with stretch $\alpha$. Then, for every $u\in V$ there is a forest $home(u)\in\mathcal{F}^*_\Delta$ such that $d_{home(u)}(u,v)\leq\alpha\Delta$, for every $v\in V$ with $d_G(u,v)\leq\Delta$. For every $R\in[\frac{\Delta_0}{1+\epsilon},\Delta_0]=[\frac{\Delta}{1+\epsilon},\Delta]$ and every $u\in V$, we simply set $home(u,R)=home(u)$. Then $d_{home(u,R)}(u,v)\leq\alpha\Delta\leq(1+\epsilon)\alpha\cdot R<(1+2\epsilon)\alpha\cdot R$ whenever $d_G(u,v)\leq R\leq\Delta$, as desired.

Next, fix some $h>0$. Consider the minor $G^*_{\Delta_h}$ that is obtained from $G$ by removing edges with a weight greater than $\Delta_h$, and contracting the edges with weight at most $\frac{\epsilon\Delta_h}{n^2}=\Delta_{h-1}$. For every vertex $v^*$ in $G^*_{\Delta_h}$, let $G[v^*]=(V[v^*],E[v^*])$ be the sub-graph of $G$, where $V[v^*]$ is the set of vertices in $V$ that are contracted into $v^*$ in $G^*_{\Delta_h}$, and $E[v^*]$ are the edges of $G$ with weight at most $\frac{\epsilon\Delta_h}{n^2}=\Delta_{h-1}$ between vertices of $V[v^*]$. Note that $G[v^*]$ is a connected graph, since its vertices and edges were all contracted to the same vertex $v^*$.

Let $\mathcal{F}^*_{\Delta_h}$ be a scale-$\Delta_h$ forest cover for $G^*_{\Delta_h}$, with size at most $M(\epsilon)$. 
For every vertex $v^*$, we apply the induction hypothesis on the graph $G[v^*]$, and obtain a $\mathcal{P}_{\Delta,h-1}$-pairwise forest cover $\mathcal{F}_{\Delta,h-1}[v^*]$ with size at most $M(\epsilon)$ and stretch at most $(1+5\epsilon)\alpha$. By Observation \ref{obs:FromForestCoverToTreeCover}, there is also a $\mathcal{P}_{\Delta,h-1}$-pairwise \textit{tree} cover $\mathcal{T}_{\Delta,h-1}[v^*]$ for $G[v^*]$, with the same size and stretch, which is spanning if $\mathcal{F}_{\Delta,h-1}[v^*]$ is spanning. The latter happens, in particular, if for every minor $G^*$ and $\Delta$ the forest cover $\mathcal{F}^*_\Delta$ is spanning, as implied by the induction hypothesis.

We now merge the forest cover $\mathcal{F}^*_{\Delta_h}$ (for the graph $G^*_{\Delta_h}$) with the pairwise tree covers $\mathcal{T}_{\Delta,h-1}[v^*]$ (for the graphs $G[v^*]$), for every $v^*\in V(G^*_{\Delta_h})$. Under some arbitrary enumeration of the forests in these covers, let $F^j$ be the $j$'th forest of $\mathcal{F}^*_{\Delta_h}$, and let $T^j[v^*]$ be the $j$'th tree of $\mathcal{T}_{\Delta,h-1}[v^*]$, for every vertex $v^*$ in $G^*_{\Delta_h}$. Here, since the sizes of $\mathcal{F}^*_{\Delta_h}$ and $\{\mathcal{T}_{\Delta,h-1}[v^*]\}_{v^*}$ are at most $M(\epsilon)$, the index $j$ is at most $M(\epsilon)$. If there are less than $j$ forests in $\mathcal{F}^*_{\Delta_h}$, we arbitrarily assign $F^j=F^1\in\mathcal{F}^*_{\Delta_h}$. Similarly, if for some $v^*$ the size of $\{\mathcal{T}_{\Delta,h-1}[v^*]\}_{v^*}$ is less than $j$, we define $T^j[v^*]=T^1[v^*]$.

Fix some index $j\leq M(\epsilon)$ and consider the forest $F^j\in\mathcal{F}^*_{\Delta_h}$. Recall that $F^j$ is not necessarily a spanning forest of the minor $G^*_{\Delta_h}$. That is, every edge $\{u^*,v^*\}$ of $F^j$ may exist in $G^*_{\Delta_h}$ or not. In the former case, this edge originates at some edge $\{u,v\}$ of $G$, with the same weight $w(u,v)=w(u^*,v^*)$, such that $u$ and $v$ were contracted to $u^*$ and $v^*$, respectively (i.e., $u\in V[u^*]$ and $v\in V[v^*]$). In the latter case, fix two arbitrary vertices $u\in V[u^*]$ and $v\in V[v^*]$ and define a new edge $\{u,v\}\in\binom{V}{2}$ with weight $d_G(u,v)$. In both cases, we say that the edge $\{u^*,v^*\}$ \textit{corresponds} to the edge $\{u,v\}$, and vice versa.

We are now ready to define the merged forest $\bar{F}^j$. This forest consists of all the corresponding edges to the edges of $F^j$, and of the edges of the trees $T^j[v^*]$, for every $v^*\in V(G^*_{\Delta_h})$. Note that $\bar{F}^j$ is a forest with vertices in $V$, i.e., a (not necessarily spanning) forest of $G$. Moreover, if $\mathcal{F}^*_{\Delta_h}$ and $\{\mathcal{T}_{\Delta,h-1}[v^*]\}_{v^*}$ are spanning, then $\bar{F}^j$ \textit{is} a spanning forest of $G$. To observe that $\bar{F}^j$ is indeed a forest, note that it cannot contain a cycle in any of the trees $\{T^j[v^*]\}_{v^*}$. Hence if there is a cycle in $\bar{F}^j$, a subset of its edges corresponds to a cycle in $F^j$, in contradiction to $F^j$ being a forest. The desired forest cover $\mathcal{F}_{\Delta,h}$ is now defined as 
\[\mathcal{F}_{\Delta,h}=\{\bar{F}^j\;|\;1\leq j\leq M(\epsilon)\}~.\]

Fix some $(u,v)\in\mathcal{P}_{\Delta,h}$. To analyze the stretch of $\mathcal{F}_{\Delta,h}$ for the pair $(u,v)$, we consider two cases. First, if $(u,v)\in\mathcal{P}_{\Delta,h-1}\subseteq\mathcal{P}_{\Delta,h}$, then it means, in particular, that $d_G(u,v)\leq\Delta_{h-1}$, and therefore there is a shortest $u$-$v$ path in $G$ that consists only of edges with weight at most $\Delta_{h-1}=\frac{\epsilon\Delta_h}{n^2}$. In the graph $G^*_{\Delta_h}$, this entire path is contracted to the same vertex $v^*$. Thus, it is fully contained in the graph $G[v^*]$, and we have
\[\frac{\Delta_i}{1+\epsilon}<d_{G[v^*]}(u,v)=d_G(u,v)\leq\Delta_i~,\]
for some $0\leq i\leq h-1$. Recall that $\mathcal{T}_{\Delta,h-1}[v^*]$ is a $\mathcal{P}_{\Delta,h-1}$-pairwise tree cover with stretch $(1+5\epsilon)\alpha$, where $\mathcal{P}_{\Delta,h-1}$ is defined over the graph $G[v^*]$. We conclude that there is a tree $T^j[v^*]\in\mathcal{T}_{\Delta,h-1}[v^*]$ (where $T^j[v^*]$ is the $j$'th tree of $\mathcal{T}_{\Delta,h-1}[v^*]$) with 
\[d_{T^j[v^*]}(u,v)\leq(1+5\epsilon)\alpha\cdot d_{G[v^*]}(u,v)=(1+5\epsilon)\alpha\cdot d_{G}(u,v)~.\]
The forest $\bar{F}^j$ contains $T^j[v^*]$, and thus $d_{\bar{F}^j}(u,v)\leq(1+5\epsilon)\alpha\cdot d_{G}(u,v)$ as well.

The second case is that $\frac{\Delta_h}{1+\epsilon}<d_G(u,v)\leq\Delta_h$, i.e., $(u,v)\in\mathcal{P}_{\Delta,h}\setminus\mathcal{P}_{\Delta,h-1}$. Suppose that $u$ and $v$ were contracted to vertices $u^*$ and $v^*$, respectively, in the minor $G^*_{\Delta_h}$. Since $d_G(u,v)\leq\Delta_h$, every edge on the shortest $u$-$v$ path in $G$ is either contracted or present in $G^*_{\Delta_h}$, and therefore $d_{G^*_{\Delta_h}}(u^*,v^*)\leq d_G(u,v)\leq\Delta_h$. Thus, by our assumption on the forest cover $\mathcal{F}^*_{\Delta_h}$, there is a forest $F^j\in\mathcal{F}^*_{\Delta_h}$ (which is the $j$'th forest in $\mathcal{F}^*_{\Delta_h}$) such that
\begin{equation} \label{eq:OuterPath}
    d_{F^j}(u^*,v^*)\leq\alpha\cdot\Delta_h~.
\end{equation}

Consider the unique $u^*$-$v^*$ path $P^*=(u^*_0,u^*_1,u^*_2,...,u^*_l)$ in $F^j$, which has weight $w(P^*)=d_{F^j}(u^*,v^*)\leq\alpha\cdot\Delta_h$. For every $1\leq t\leq l$, the edge $\{u^*_{t-1},u^*_t\}$ corresponds to some edge $\{x_{t-1},y_t\}\in\binom{V}{2}$, where $x_{t-1}\in V[u^*_{t-1}]$ and $y_t\in V[u^*_t]$. Denoting $y_0=u$ and $x_l=v$, we can say that $x_t,y_t\in V[u^*_t]$ for every $0\leq t\leq l$. For every $0\leq t\leq l$, recall that $T^j[u^*_t]$ is a tree in the tree cover $\mathcal{T}_{\Delta,h-1}[u^*_t]$. Thus, it contains a path $P_t$ between $y_t$ and $x_t$, such that every edge $\{a,b\}$ on $P_t$ is an edge of $G[u^*_t]$, or has weight $d_{G[u^*_t]}(a,b)$. In both cases, the weight of the edge $\{a,b\}$ is the weight of some simple path in $G[u^*_t]$, and thus bounded by $n\cdot\frac{\epsilon\Delta_h}{n^2}=\frac{\epsilon\Delta_h}{n}$ (since, by definition, all edges in $G[u^*_t]$ have weight at most $\frac{\epsilon\Delta_h}{n^2}$). This proves that the weight of the path $P_t$ is at most $|P_t|\cdot\frac{\epsilon\Delta_h}{n}$.

Since the paths $P_t$ are pairwise vertex disjoint, their total weight is
\begin{equation} \label{eq:PathTotalWeight}
    \sum_{t=0}^l w(P_t)\leq\frac{\epsilon\Delta_h}{n}\cdot\sum_{t=0}^l|P_t|<\frac{\epsilon\Delta_h}{n}\cdot n=\epsilon\Delta_h~.
\end{equation}

Concatenating the paths $P_t$, for every $0\leq t\leq l$, with the edges $\{x_{t-1},y_t\}$, for every $1\leq t\leq l$, we obtain a $u$-$v$ path $P_{u,v}$ in $\bar{F}^j$. To bound its weight, we analyze the weight of an edge $\{x_{t-1},y_t\}$, for some $1\leq t\leq l$. Recall that this edge corresponds to the edge $\{u^*_{t-1},u^*_t\}$ of $F^j$. If the forest $F^j$ is spanning, then $\{x_{t-1},y_t\}$ is an edge of $G^*_{\Delta_h}$, and we have $w(x_{t-1},y_t)=w(u^*_{t-1},u^*_t)$. Otherwise, this weight was defined as $w(x_{t-1},y_t)=d_G(x_{t-1},y_t)$. Consider a simple $x_{t-1}$-$y_t$ path $Q_t$ in $G$ that follows the edges that correspond to the edges in the shortest $u^*_{t-1}$-$u^*_t$ path in $G^*_{\Delta_h}$, and connects any two of them with an arbitrary simple path in an appropriate graph $G[s^*]$. These simple paths have a total of at most $n-1$ edges (of $G$), each of weight at most $\frac{\epsilon\Delta_h}{n^2}$, by the definition of the graphs $G[s^*]$. Thus, $w(Q_t)\leq d_{G^*_{\Delta_h}}(u^*_{t-1},u^*_t)+(n-1)\cdot\frac{\epsilon\Delta_h}{n^2}<d_{G^*_{\Delta_h}}(u^*_{t-1},u^*_t)+\frac{\epsilon\Delta_h}{n}$, and therefore the weight of $\{x_{t-1},y_t\}$ is $w(x_{t-1},y_t)=d_G(x_{t-1},y_t)<d_{G^*_{\Delta_h}}(u^*_{t-1},u^*_t)+\frac{\epsilon\Delta_h}{n}$. %Since in non-spanning forest covers, the weight of each edge is at least the distance between its endpoints, we conclude that $w(x_{t-1},y_t)<w(u^*_{t-1},u^*_t)+\frac{\epsilon\Delta_h}{n}$.

In both cases above, of $F^j$ being spanning or non-spanning, we obtained the bound $w(x_{t-1},y_t)<w(u^*_{t-1},u^*_t)+\frac{\epsilon\Delta_h}{n}$ on the weight of every edge of the form $\{x_{t-1},y_t\}$, $1\leq t\leq l$, that participates in the path $P_{u,v}$ in the forest $\bar{F}^j$. Using this bound, we get
\begin{eqnarray*}
    w(P_{u,v})&=&\sum_{t=1}^l w(x_{t-1},y_t)+\sum_{t=0}^l w(P_t)
    \stackrel{(\ref{eq:PathTotalWeight})}{<}\sum_{t=1}^l(d_{G^*_{\Delta_h}}(u^*_{t-1},u^*_t)+\frac{\epsilon\Delta_h}{n})+\epsilon\Delta_h\\
    &<&\sum_{t=1}^l d_{G^*_{\Delta_h}}(u^*_{t-1},u^*_t)+2\epsilon\Delta_h
    =d_{F^j}(u^*,v^*)+2\epsilon\Delta_h\\
    &\stackrel{(\ref{eq:OuterPath})}{\leq}&\alpha\cdot\Delta_h+2\epsilon\Delta_h
    =(\alpha+2\epsilon)\Delta_h\\
    &\leq&(\alpha+2\epsilon)\cdot(1+\epsilon)d_G(u,v)
    \leq(1+5\epsilon)\alpha\cdot d_G(u,v)~.
\end{eqnarray*}

In conclusion, we saw that whenever $(u,v)\in\mathcal{P}_{\Delta,h}$, the forest cover $\mathcal{F}_{\Delta,h}$, that has size at most $M(\epsilon)$, has a forest $\bar{F}^j\in\mathcal{F}_{\Delta,h}$ with $d_{\bar{F}^j}(u,v)\leq(1+5\epsilon)\alpha\cdot d_G(u,v)$. We conclude that $\mathcal{F}_{\Delta,h}$ is a $\mathcal{P}_{\Delta,h}$-pairwise forest cover with stretch $(1+5\epsilon)\alpha$ and size at most $M(\epsilon)$.

Suppose now that for every $\Delta>0$ and every minor $G^*$, $\mathcal{F}^*_\Delta$ is a Ramsey scale-$\Delta$ forest cover. In particular, $\mathcal{F}^*_{\Delta_h}$ is a Ramsey scale-$\Delta_h$ forest cover for the graph $G^*_{\Delta_h}$ with stretch $\alpha$. In addition, by the induction hypothesis, the tree covers $\mathcal{T}_{\Delta,h-1}[v^*]$ satisfy the assertion of the claim in this case: for every $R\in\bigcup_{i=0}^{h-1}[\frac{\Delta_i}{1+\epsilon},\Delta_i]$ and $u\in V[v^*]$ there is a tree $home[v^*](u,R)\in\mathcal{T}_{\Delta,h-1}[v^*]$ such that $d_{home[v^*](u,R)}(u,v)\leq(1+2\epsilon)\alpha\cdot R$ for every $v\in V[v^*]$ with $d_{G[v^*]}(u,v)\leq R$. For every $v^*$, $u$ and $R$, denote by $\overline{home}[v^*](u,R)$ the forest in $\mathcal{F}_{\Delta,h}$ that contains the tree $home[v^*](u,R)$.

Fix $R\in\bigcup_{i=0}^h[\frac{\Delta_i}{1+\epsilon},\Delta_i]$ and $u\in V$. There is a vertex $u^*$ of $G^*_{\Delta_h}$ such that $u\in V[u^*]$. We again consider two cases. If $R\in\bigcup_{i=0}^{h-1}[\frac{\Delta_i}{1+\epsilon},\Delta_i]$, we set $home(u,R)=\overline{home}[u^*](u,R)$. Indeed, if $d_G(u,v)\leq R$ for some $v\in V$, then since $R\leq\Delta_{h-1}=\frac{\epsilon\Delta_h}{n}$, every edge in every shortest $u$-$v$ path is contracted in $G^*_{\Delta_h}$, and therefore $v\in V[u^*]$ and $d_{G[u^*]}(u,v)=d_G(u,v)\leq R$. By the induction hypothesis, we have $d_{home(u,R)}(u,v)=d_{\overline{home}[v^*](u,R)}(u,v)=d_{home[v^*](u,R)}(u,v)\leq(1+2\epsilon)\alpha\cdot R$.

The second case is where $R\in[\frac{\Delta_h}{1+\epsilon},\Delta_h]$. In this case, we consider the home forest $home(u^*)$ of $u^*$ in the Ramsey scale-$\Delta_h$ forest cover $\mathcal{F}^*_{\Delta_h}$. It satisfies $d_{home(u^*)}(u^*,v^*)\leq\alpha R$ for every $v^*$ in $G^*_{\Delta_h}$ such that $d_{G^*_{\Delta_h}}(u^*,v^*)\leq R$. When constructing the forest cover $\mathcal{F}_{\Delta,h}$, the forest $home(u^*)$ was merged with some trees from the tree covers $\mathcal{T}_{\Delta,h-1}[v^*]$, for each vertex $v^*$ in $G^*_{\Delta_h}$. Let $home(u,R)$ denote the forest of $\mathcal{F}_{\Delta,h}$ in which $home(u^*)$ was merged.

Let $v\in V$ be a vertex such that $d_G(u,v)\leq R$, and let $v^*$ be the vertex of $G^*_{\Delta_h}$ such that $v\in V[v^*]$. In $G^*_{\Delta_h}$, some of the edges of the shortest $u$-$v$ path might have been  contracted, so $d_{G^*_{\Delta_h}}(u^*,v^*)\leq d_G(u,v)\leq R$. Thus, we have $d_{home(u^*)}(u^*,v^*)\leq\alpha R$. Similarly to the proof above, we consider the corresponding edges $\left\{\{x_{t-1},y_t\}\right\}_{t=1}^l$ of a shortest $u^*$-$v^*$ path edges in $G^*_{\Delta_h}$, and concatenate them with vertex disjoint simple paths $P_t$, each with vertices from a suitable graph $G[z^*]$, for some node $z^*$ from $G^*_{\Delta_h}$.
%(these are paths in the forest $home(u,R)$).
By Inequality (\ref{eq:PathTotalWeight}), the total weight of these paths is at most $\epsilon\Delta_h$. Hence, the resulting $u$-$v$ path in $G$ has weight at most 
\[d_{home(u^*)}(u^*,v^*)+\sum_{t=0}^l w(P_t)<\alpha R+\epsilon\Delta_h\leq\alpha R+\epsilon(1+\epsilon)R\leq(1+2\epsilon)\alpha\cdot R~.\]
We conclude that in the forest $home(u,R)$, which contains $home(u^*)$ and all the paths $P_t$, we have $d_{home(u,R)}(u,v)\leq(1+2\epsilon)\alpha\cdot R$, as desired.

\end{proof}

Next, we note that for $h=\left\lceil\log_{n^2/\epsilon}\left(\frac{\Lambda}{\Delta}\right)\right\rceil$, every $u,v\in V$ have $d_G(u,v)\leq\Lambda\leq\Delta\cdot\left(\frac{n^2}{\epsilon}\right)^h=\Delta_h$, and therefore $\mathcal{P}_{\Delta,h}=\mathcal{P}_{\Delta}=\left\{(u,v)\in V^2\;\bigg|\;\exists_{i\geq0}\;\frac{\Delta_i}{1+\epsilon}<d_G(u,v)\leq\Delta_i\right\}$. By Claim \ref{claim:InductiveForestCover}, there is a $\mathcal{P}_{\Delta}$-pairwise forest cover $\mathcal{F}_{\Delta}$ with size at most $M(\epsilon)$ and stretch $(1+5\epsilon)\alpha$, which is spanning if for every $\Delta>0$ and every minor $G^*$, the forest covers $\mathcal{F}^*_{\Delta}$ are spanning. Moreover, if $\mathcal{F}^*_\Delta$ are Ramsey scale-$\Delta$ forest covers, then $\mathcal{F}_\Delta$ satisfies the following. For every $R\in\bigcup_{i=0}^h[\frac{\Delta_i}{1+\epsilon},\Delta_i]$ and every $u\in V$ there is a forest $home(u,R)\in\mathcal{F}_{\Delta}$ such that $d_{home(u,R)}(u,v)\leq(1+2\epsilon)\alpha\cdot R$ for every $v\in V$ with $d_G(u,v)\leq R$.

We define
\[\mathcal{F}=\bigcup_{t=0}^{\lceil\log_{1+\epsilon}(\frac{n^2}{\epsilon})\rceil}\mathcal{F}_{(1+\epsilon)^t}~,\]
where $\mathcal{F}_{(1+\epsilon)^t}$ is the pairwise forest cover $\mathcal{F}_{\Delta}$ with $\Delta=(1+\epsilon)^t$.
Since the size of each $\mathcal{F}_{\Delta}$ is at most $M(\epsilon)$, the size of the forest cover $\mathcal{F}$ is $M(\epsilon)\cdot O(\log_{1+\epsilon}\frac{n^2}{\epsilon})=M(\epsilon)\cdot O(\frac{1}{\epsilon}\log\frac{n}{\epsilon})$.

To analyze the stretch of $\mathcal{F}$, fix some $u,v\in V$. There is a unique index $h\geq0$ such that $(\frac{n^2}{\epsilon})^h<d_G(u,v)\leq(\frac{n^2}{\epsilon})^{h+1}$. Then, there is a unique index $0\leq t\leq\lceil\log_{1+\epsilon}(\frac{n^2}{\epsilon})\rceil-1$ such that $(1+\epsilon)^t\cdot(\frac{n^2}{\epsilon})^h<d_G(u,v)\leq(1+\epsilon)^{t+1}\cdot(\frac{n^2}{\epsilon})^h$. Denoting $\Delta=(1+\epsilon)^{t+1}$, we have
\[\frac{\Delta_h}{1+\epsilon}=\frac{\Delta}{1+\epsilon}\cdot\left(\frac{n^2}{\epsilon}\right)^h<d_G(u,v)\leq\Delta\cdot\left(\frac{n^2}{\epsilon}\right)^h=\Delta_h~.\]
Thus, $(u,v)\in\mathcal{P}_{\Delta}$, and there is a forest $F\in\mathcal{F}_{\Delta}\subseteq\mathcal{F}$ with $d_F(u,v)\leq(1+5\epsilon)\alpha\cdot d_G(u,v)$. 

We conclude that $\mathcal{F}$ is a forest cover of $G$ with stretch at most $(1+5\epsilon)\alpha$ and size $M(\epsilon)\cdot O(\frac{1}{\epsilon}\log\frac{n}{\epsilon})$, and that it is a spanning forest cover if for every minor $G^*$ and every $\Delta>0$, $\mathcal{F}^*_\Delta$ is a spanning forest cover. Replacing $\epsilon$ by $\frac{\epsilon}{5}$, we obtain the desired result.

If for every $\Delta>0$ and every minor $G^*$ the forest cover $\mathcal{F}^*_\Delta$ is a Ramsey scale-$\Delta$ forest cover, we now show that $\mathcal{F}$ is an almost-Ramsey forest cover. Indeed, for any $R>0$, there are indices $h\geq0$ and $0\leq t\leq\lceil\log_{1+\epsilon}(\frac{n^2}{\epsilon})\rceil-1$ such that $(1+\epsilon)^t\cdot(\frac{n^2}{\epsilon})^h<R\leq(1+\epsilon)^{t+1}\cdot(\frac{n^2}{\epsilon})^h$. Denoting $\Delta=(1+\epsilon)^{t+1}$, this is equivalent to
$\frac{\Delta_h}{1+\epsilon}<R\leq\Delta_h$
(and $\Delta_h = \Delta \cdot \left({{n^2} \over \epsilon}\right)^{h}$, see (\ref{eq:Delta_i})). By Claim \ref{claim:InductiveForestCover}, for every $u\in V$ there is a forest $home(u,R)\in\mathcal{F}_{\Delta}\subseteq\mathcal{F}$ such that $d_{home(u,R)}(u,v)\leq(1+2\epsilon)\alpha\cdot R$ for every $v\in V$ with $d_G(u,v)\leq R$. Thus, $\mathcal{F}$ is an almost-Ramsey forest cover with stretch at most $(1+2\epsilon)\alpha$ and size at most $M(\epsilon)$. Replacing $\epsilon$ by $\frac{\epsilon}{2}$, we obtain the desired result.

\end{proof}

%Next, we prove an analogous lemma to Lemma \ref{lemma:AspectRatioReductionForests} for non-spanning forest covers.

Finally, we prove an analogous lemma to Lemma \ref{lemma:AspectRatioReductionForests} for HST covers.

\begin{lemma} \label{lemma:AspectRatioReductionHSTs}
    Let $G=(V,E)$ be an $n$-vertex undirected weighted graph, and let $\epsilon\in(0,1]$ and $\alpha\geq1$ be real parameters. Suppose that, for every $\Delta>0$, every minor $G^*=(V^*,E^*)$ of $G$ admits a scale-$\Delta$ HST cover $\mathcal{H}^*_{\Delta}$ with stretch $\alpha$ and size at most $M(\epsilon)$. Then, $G$ admits an HST cover $\mathcal{H}$ with size at most $M(\frac{\epsilon}{3})\cdot O(\frac{1}{\epsilon}\log\frac{n}{\epsilon})$ and stretch $(1+\epsilon)\alpha$.

    Moreover, if for every $\Delta>0$ and every minor $G^*$ the HST cover $\mathcal{H}^*_{\Delta}$ is a Ramsey scale-$\Delta$ HST cover, then $\mathcal{H}$ is an almost-Ramsey HST cover with size $M(\frac{\epsilon}{2})\cdot O(\frac{1}{\epsilon}\log\frac{n}{\epsilon})$ and stretch $(1+\epsilon)\alpha$.
\end{lemma}

\begin{proof}

As in the proof of Lemma \ref{lemma:AspectRatioReductionForests}, we assume w.l.o.g. that $\min_{u\neq v\in V}d_G(u,v)=1$, and thus $\Lambda=diam(G)=\max_{u,v\in V}d_G(u,v)$. %We also assume that $\epsilon\geq\frac{1}{n}$, as otherwise the required size for the HST cover is $\Omega(n)$, and it can be obtained by considering, for every $v\in V$, the HST that represents the following ultrametric (see Fact \ref{fact:UM<->HST})
%\[\forall_{x,y\in V}\;\;\;\rho_v(x,y)=\max\{d_G(x,v),d_G(v,y)\}~.\]
%This is a set of $n$ HSTs, one for each $v\in V$, such that for every $u,v\in V$, the HST of $v$ provides distance $\rho_v(u,v)=d_G(u,v)$ (so the stretch is $1$).

Fix some $\Delta<\frac{n}{\epsilon}$, and consider the sequence 
\[\Delta_i=\Delta\cdot\left(\frac{n}{\epsilon}\right)^i~.\]
This sequence differs from the one in the proof of Lemma \ref{lemma:AspectRatioReductionForests} by replacing $n^2$ by $n$.
We again define
\begin{eqnarray*}
    \mathcal{P}_\Delta&=&\left\{(u,v)\in V^2\;\bigg|\;\exists_{i\geq0}\;\frac{\Delta_i}{1+\epsilon}<d_G(u,v)\leq\Delta_i\right\}~,\\
    \mathcal{P}_{\Delta,h}&=&\left\{(u,v)\in V^2\;\bigg|\;\frac{\Delta_i}{1+\epsilon}<d_G(u,v)\leq\Delta_i\text{ for some }\boldsymbol{0\leq i\leq h}\right\}~.
\end{eqnarray*}
Note that $\mathcal{P}_\Delta=\mathcal{P}_{\Delta,h}$ for $h=\left\lceil\log_{n/\epsilon}\left(\frac{\Lambda}{\Delta}\right)\right\rceil$. Thus, to obtain a $\mathcal{P}_\Delta$-pairwise HST cover for $G$, it is enough to prove the following claim (by induction over $h\geq0$).

\begin{claim} \label{claim:InductiveHSTCover}
    Given a graph $G=(V,E)$ and a positive parameter $\Delta>0$, for every integer $h\geq0$ there is a $\mathcal{P}_{\Delta,h}$-pairwise HST cover $\mathcal{H}_{\Delta,h}$ for $G$, with size $M(\epsilon)$ and stretch $(1+3\epsilon)\alpha$.

    Moreover, if for every $\Delta>0$ and every minor $G^*$, $\mathcal{H}^*_\Delta$ is a Ramsey scale-$\Delta$ HST cover, then the following holds. For every $R\in\bigcup_{i=0}^h[\frac{\Delta_i}{1+\epsilon},\Delta_i]$ and every $u\in V$ there is an HST $home(u,R)\in\mathcal{F}_{\Delta,h}$ such that $\rho_{home(u,R)}(u,v)\leq(1+2\epsilon)\alpha\cdot R$, for every $v\in V$ with $d_G(u,v)\leq R$.
\end{claim}

\begin{proof}

For $h=0$, consider the sub-graph $G^*_{\Delta}$, that is obtained from $G$ by removing all edges of weight greater than $\Delta=\Delta_0$. This sub-graph (which is also a minor of $G$) has a scale-$\Delta$ HST cover $\mathcal{H}^*_{\Delta}$ of size $M(\epsilon)$ and stretch $\alpha$. For $(u,v)\in\mathcal{P}_{\Delta,0}$ we have $\frac{\Delta}{1+\epsilon}<d_G(u,v)\leq\Delta$. In particular, the edges of any shortest $u$-$v$ path in $G$ are of weight at most $\Delta$, and therefore they exist in the sub-graph $G^*_{\Delta}$, and $d_{G^*_{\Delta}}(u,v)=d_G(u,v)\leq\Delta$. Hence, there is an HST $T\in\mathcal{H}^*_{\Delta}$ with
\[\rho_T(u,v)\leq\alpha\cdot\Delta<(1+\epsilon)\alpha\cdot d_G(u,v)<(1+3\epsilon)\alpha\cdot d_G(u,v)~.\]
This shows that $\mathcal{H}^*_{\Delta}$ is a $\mathcal{P}_{\Delta,0}$-pairwise HST cover with size $M(\epsilon)$ and stretch $(1+3\epsilon)\alpha$. To complete the proof of the induction basis, assume that $\mathcal{H}^*_{\Delta}$ is a Ramsey scale-$\Delta$ HST cover with stretch $\alpha$. Then, for every $u\in V$ there is an HST $home(u)\in\mathcal{H}^*_\Delta$ such that $\rho_{home(u)}(u,v)\leq\alpha\Delta$, for every $v\in V$ with $d_G(u,v)\leq\Delta$. For every $R\in[\frac{\Delta_0}{1+\epsilon},\Delta_0]=[\frac{\Delta}{1+\epsilon},\Delta]$ and every $u\in V$, we simply set $home(u,R)=home(u)$ Then $\rho_{home(u,R)}(u,v)\leq\alpha\Delta\leq(1+\epsilon)\alpha\cdot R<(1+2\epsilon)\alpha\cdot R$ whenever $d_G(u,v)\leq R\leq\Delta$, as desired.

Next, fix some $h>0$. Consider the minor $G^*_{\Delta_h}$ that is obtained from $G$ by removing edges with a weight greater than $\Delta_h$, and contracting the edges with weight at most $\frac{\epsilon\Delta_h}{n}$. Let $\mathcal{H}^*_{\Delta_h}$ be a scale-$\Delta_h$ HST cover for $G^*_{\Delta_h}$ with size $M(\epsilon)$.
For every vertex $v^*$ in $G^*_{\Delta_h}$, we denote by $G[v^*]$ the induced graph of $G$ on the collection of vertices in $V$ that are contracted into $v^*$ in $G^*_{\Delta_h}$. Note that every two vertices in $G[v^*]$ have a path between them, with edges of weight at most $\frac{\epsilon\Delta_h}{n}=\Delta_{h-1}$. For this graph, we apply the induction hypothesis, and obtain a $\mathcal{P}_{\Delta,h-1}$-pairwise HST cover $\mathcal{H}_{\Delta,h-1}[v^*]$ with size $M(\epsilon)$ and stretch $(1+3\epsilon)\alpha$.

We now merge the HST cover $\mathcal{H}^*_{\Delta_h}$ (for the graph $G^*_{\Delta_h}$) with the pairwise HST covers $\mathcal{H}_{\Delta,h-1}[v^*]$ (for the graphs $G[v^*]$), for every $v^*\in V(G^*_{\Delta_h})$. Under some arbitrary enumeration of the HSTs in these HST covers, let $T^j$ be the $j$'th HST of $\mathcal{H}^*_{\Delta_h}$, and let $T^j[v^*]$ be the $j$'th HST of $\mathcal{H}_{\Delta,h-1}[v^*]$, for every vertex $v^*$ in $G^*_{\Delta_h}$. Here, since the sizes of $\mathcal{H}^*_{\Delta_h}$ and $\{\mathcal{H}_{\Delta,h-1}[v^*]\}_{v^*}$ are at most $M(\epsilon)$, the index $j$ is at most $M(\epsilon)$. If there are less than $j$ HSTs in $\mathcal{H}^*_{\Delta_h}$, we arbitrarily assign $T^j=T^1\in\mathcal{H}^*_{\Delta_h}$. Similarly, if for some $v^*$ the size of $\{\mathcal{H}_{\Delta,h-1}[v^*]\}_{v^*}$ is less than $j$, we define $T^j[v^*]=T^1[v^*]$.

Recall that the vertices $v^*\in V(G^*_{\Delta_h})$ are exactly the leaves of the HSTs $T^j$, for every $j \in [M(\epsilon)]$. We replace each leaf $v^*$ in $T^j$ by $r^j[v^*]$ -- the root of the HST $T^j[v^*]$. In addition, we add an additive factor of $\epsilon\Delta_h$ to the label of every non-leaf vertex of $T^j$. Denote by $\bar{T}^j$ the resulting tree, and let $\mathcal{H}_{\Delta,h}=\{\bar{T}^1,\bar{T}^2,\bar{T}^3,...\}$. We next prove that each of the trees in $\mathcal{H}_{\Delta,h}$ are HSTs, and thus $\mathcal{H}_{\Delta,h}$ is an HST cover with size at most $M(\epsilon)$.

To verify that $\bar{T}^j\in\mathcal{H}_{\Delta,h}$ is an HST, for any $j\leq M(\epsilon)$, it is enough to show that the label of $r^j[v^*]$, for any $v^*\in V(G^*_{\Delta_h})$, is not larger than the labels of all the inner vertices in $T^j$, to which we added $\epsilon\Delta_h$. Fix $j$ and $v^*$. Note that without loss of generality, we may assume that the label of $r^j[v^*]$ is at most $diam(G[v^*])$, as otherwise we can replace it by $diam(G[v^*])$ without damaging the HST property or the approximation of the HST $T^j[v^*]$. Thus, it is enough to show that $diam(G[v^*])\leq\epsilon\Delta_h$. Indeed, for every two vertices $u,v$ in $G[v^*]$, since they were contracted to the same vertex $v^*$ of $G^*_{\Delta_h}$, there is a $u$-$v$ path in $G[v^*]$ with edges of weight at most $\frac{\epsilon\Delta_h}{n}$ each. In particular, $diam(G[v^*])<n\cdot\frac{\epsilon\Delta_h}{n}=\epsilon\Delta_h$. This proves that $\bar{T}^j$ is indeed an HST.

Fix some pair of vertices $(u,v)\in\mathcal{P}_{\Delta,h}$. We consider two cases. First, if $(u,v)\in\mathcal{P}_{\Delta,h-1}\subseteq\mathcal{P}_{\Delta,h}$, then it means, in particular, that $d_G(u,v)\leq\Delta_{h-1}$, and therefore there is a shortest $u$-$v$ path in $G$ that consists only of edges with weight at most $\Delta_{h-1}=\frac{\epsilon\Delta_h}{n}$. In the graph $G^*_{\Delta_h}$, this entire path is contracted to the same vertex $v^*$. Thus, $u$ and $v$ are both in the graph $G[v^*]$, and moreover, we have
\[\frac{\Delta_i}{1+\epsilon}<d_{G[v^*]}(u,v)=d_G(u,v)\leq\Delta_i~,\]
for some $0\leq i\leq h-1$. Since $\mathcal{H}_{\Delta,h-1}[v^*]$ is a $\mathcal{P}_{\Delta,h-1}$-pairwise HST cover with stretch $(1+3\epsilon)\alpha$, where $\mathcal{P}_{\Delta,h-1}$ is defined over the graph $G[v^*]$, we conclude that there is an HST $T^j[v^*]\in\mathcal{H}_{\Delta,h-1}[v^*]$ (where $T^j[v^*]$ is the $j$'th HST of $\mathcal{H}_{\Delta,h-1}[v^*]$) with 
\[\rho_{T^j[v^*]}(u,v)\leq(1+3\epsilon)\alpha\cdot d_{G[v^*]}(u,v)=(1+3\epsilon)\alpha\cdot d_{G}(u,v)~.\]
In the HST $\bar{T}^j \in {\cal H}_{\Delta,h}$, the vertices $u,v$ are leaves of the same sub-tree, which is a copy of $T^j[v^*]$. Thus $\rho_{\bar{T}^j}(u,v)\leq(1+3\epsilon)\alpha\cdot d_{G}(u,v)$ as well.

The second case is when $\frac{\Delta_h}{1+\epsilon}<d_G(u,v)\leq\Delta_h$, i.e., $(u,v)\in\mathcal{P}_{\Delta,h}\setminus\mathcal{P}_{\Delta,h-1}$. Suppose that $u$ and $v$ were contracted to vertices $u^*$ and $v^*$, respectively, in the graph $G^*_{\Delta_h}$. Since $d_G(u,v)\leq\Delta_h$, every edge on the shortest $u$-$v$ path in $G$ is either contracted or present in $G^*_{\Delta_h}$, and therefore $d_{G^*_{\Delta_h}}(u^*,v^*)\leq d_G(u,v)\leq\Delta_h$. Thus, since $\mathcal{H}^*_{\Delta_h}$ is a scale-$\Delta_h$ HST cover, there is an HST $T^j\in\mathcal{H}^*_{\Delta_h}$ (which is the $j$'th HST in $\mathcal{H}^*_{\Delta_h}$) such that 
$\rho_{T^j}(u^*,v^*)\leq\alpha\cdot\Delta_h$.
Recall that $\rho_{T^j}(u^*,v^*)$ is the label of the LCA of $u^*$ and $v^*$ in $T^j$, and that the HST $\bar{T}^j$ contains a copy of $T^j$, with labels increased by (an additive term of) $\epsilon\Delta_h$. Also, the leaves of $T^j$ are replaced by some sub-trees. Specifically, the sub-trees that replace the leaves $u^*,v^*$ contain $u,v$, respectively, and therefore 
\begin{eqnarray*}
    \rho_{\bar{T}^j}(u,v)&\leq&\rho_{T^j}(u^*,v^*)+\epsilon\Delta_h
    \leq\alpha\cdot\Delta_h+\epsilon\Delta_h\\
    &=&(\alpha+\epsilon)\Delta_h<(\alpha+\epsilon)\cdot(1+\epsilon)d_G(u,v)\\
    &\leq&(1+3\epsilon)\alpha\cdot d_G(u,v)~.
\end{eqnarray*}

In both cases we saw that whenever $(u,v)\in\mathcal{P}_{\Delta,h}$, the HST cover $\mathcal{H}_{\Delta,h}$, that has size at most $M(\epsilon)$, has an HST $\bar{T}^j\in\mathcal{H}_{\Delta,h}$ with $\rho_{\bar{T}^j}(u,v)\leq(1+3\epsilon)\alpha\cdot d_G(u,v)$. We conclude that $\mathcal{H}_{\Delta,h}$ is a $\mathcal{P}_{\Delta,h}$-pairwise HST cover with stretch $(1+3\epsilon)\alpha$ and size at most $M(\epsilon)$.

Suppose now that for every $\Delta>0$ and every minor $G^*$, $\mathcal{H}^*_\Delta$ is a Ramsey scale-$\Delta$ HST cover. In particular, $\mathcal{H}^*_{\Delta_h}$ is a Ramsey scale-$\Delta_h$ HST cover for the graph $G^*_{\Delta_h}$ with stretch $\alpha$. In addition, by the induction hypothesis, the HST covers $\mathcal{H}_{\Delta,h-1}[v^*]$ satisfy the assertion of the claim in this case: for every $R\in\bigcup_{i=0}^{h-1}[\frac{\Delta_i}{1+\epsilon},\Delta_i]$ and $u\in V[v^*]$ there is an HST $home[v^*](u,R)\in\mathcal{H}_{\Delta,h-1}[v^*]$ such that $\rho_{home[v^*](u,R)}(u,v)\leq(1+2\epsilon)\alpha\cdot R$ for every $v\in V[v^*]$ with $d_{G[v^*]}(u,v)\leq R$. For every $v^*$, $u$ and $R$, denote by $\overline{home}[v^*](u,R)$ the HST in $\mathcal{H}_{\Delta,h}$ that contains the HST $home[v^*](u,R)$.

Fix $R\in\bigcup_{i=0}^h[\frac{\Delta_i}{1+\epsilon},\Delta_i]$ and $u\in V$. There is a vertex $u^*$ of $G^*_{\Delta_h}$ such that $u\in V[u^*]$. We again consider two cases. If $R\in\bigcup_{i=0}^{h-1}[\frac{\Delta_i}{1+\epsilon},\Delta_i]$, we set $home(u,R)=\overline{home}[u^*](u,R)$. Indeed, if $d_G(u,v)\leq R$ for some $v\in V$, then since $R\leq\Delta_{h-1}=\frac{\epsilon\Delta_h}{n}$, every edge on every shortest $u$-$v$ path is contracted in $G^*_{\Delta_h}$, and therefore $v\in V[u^*]$ and $d_{G[u^*]}(u,v)=d_G(u,v)\leq R$. By the induction hypothesis, we have $\rho_{home(u,R)}(u,v)=\rho_{\overline{home}[v^*](u,R)}(u,v)=\rho_{home[v^*](u,R)}(u,v)\leq(1+2\epsilon)\alpha\cdot R$.

The second case is that $R\in[\frac{\Delta_h}{1+\epsilon},\Delta_h]$. In this case, we consider the home HST $home(u^*)$ of $u^*$ in the Ramsey scale-$\Delta_h$ HST cover $\mathcal{H}^*_{\Delta_h}$. It satisfies  that $\rho_{home(u^*)}(u^*,v^*)\leq\alpha R$ for every $v^*$ in $G^*_{\Delta_h}$ such that $d_{G^*_{\Delta_h}}(u^*,v^*)\leq R$. When constructing the HST cover $\mathcal{H}_{\Delta,h}$, the HST $home(u^*)$ was merged with some HSTs from the lower-scale HST covers $\mathcal{H}_{\Delta,h-1}[v^*]$, for each vertex $v^*$ in $G^*_{\Delta_h}$. Let $home(u,R)$ denote the HST of $\mathcal{H}_{\Delta,h}$ in which $home(u^*)$ was merged. Recall that the label of every non-leaf vertex in $home(u,R)$ is larger than the respective label in $home(u^*)$, by an additive term of $\epsilon\Delta_h$.

Let $v\in V$ be a vertex such that $d_G(u,v)\leq R$, and let $v^*$ be the vertex of $G^*_{\Delta_h}$ such that $v\in V[v^*]$. In $G^*_{\Delta_h}$, some of the edges of the shortest $u$-$v$ path could have been contracted, so $d_{G^*_{\Delta_h}}(u^*,v^*)\leq d_G(u,v)\leq R$. Thus, we have $\rho_{home(u^*)}(u^*,v^*)\leq\alpha R$. Recall that $\rho_{home(u^*)}(u^*,v^*)$ is the label of the LCA of $u^*$ and $v^*$ in the HST $home(u^*)$. In $home(u,R)$, there is a copy of $home(u^*)$, where the respective label is 
\[\rho_{home(u^*)}(u^*,v^*)+\epsilon\Delta_h\leq\alpha R+\epsilon\Delta_h\leq\alpha R+\epsilon(1+\epsilon)R<(1+2\epsilon)\alpha\cdot R~.\]
Also, the leaves of $home(u^*)$ are replaced by sub-trees, such that the sub-trees that replace the leaves $u^*,v^*$ contain $u,v$, respectively. Therefore, $\rho_{home(u,R)}(u,v)<(1+2\epsilon)\alpha\cdot R$.

In conclusion, we saw that for every $R\in\bigcup_{i=0}^h[\frac{\Delta_i}{1+\epsilon},\Delta_i]$ and $u\in V$, there is an HST $home(u,R)\in\mathcal{H}_{\Delta,h}$ such that $\rho_{home(u,R)}(u,v)\leq(1+2\epsilon)\alpha\cdot R$ for every $v\in V$ with $d_G(u,v)\leq R$.

\end{proof}

For $h=\left\lceil\log_{n/\epsilon}\left(\frac{\Lambda}{\Delta}\right)\right\rceil$ we have $\mathcal{P}_{\Delta,h}=\mathcal{P}_{\Delta}$, and therefore Claim \ref{claim:InductiveHSTCover} implies that there is a $\mathcal{P}_{\Delta}$-pairwise HST cover $\mathcal{H}_{\Delta}$ with size at most $M(\epsilon)$ and stretch $(1+3\epsilon)\alpha$. We define
\[\mathcal{H}=\bigcup_{t=0}^{\lceil\log_{1+\epsilon}(\frac{n}{\epsilon})\rceil}\mathcal{H}_{(1+\epsilon)^t}~,\]
where $\mathcal{H}_{(1+\epsilon)^t}$ is the pairwise HST cover $\mathcal{H}_{\Delta}$ for $\Delta=(1+\epsilon)^t$.
The size of $\mathcal{H}$ is $M(\epsilon)\cdot O(\frac{1}{\epsilon}\log\frac{n}{\epsilon})$.

For the stretch analysis, fix some $u,v\in V$. There are unique indices $h\geq0$ and $0\leq t\leq \lceil\log_{1+\epsilon}(\frac{n}{\epsilon})\rceil-1$ such that $(1+\epsilon)^t\cdot(\frac{n}{\epsilon})^h<d_G(u,v)\leq(1+\epsilon)^{t+1}\cdot(\frac{n}{\epsilon})^h$. Denoting $\Delta=(1+\epsilon)^{t+1}$, we have
\[\frac{\Delta_h}{1+\epsilon}=\frac{\Delta}{1+\epsilon}\cdot\left(\frac{n}{\epsilon}\right)^h<d_G(u,v)\leq\Delta\cdot\left(\frac{n}{\epsilon}\right)^h=\Delta_h~.\]
Thus, $(u,v)\in\mathcal{P}_{\Delta}$, and there is an HST $T\in\mathcal{H}_{\Delta}\subseteq\mathcal{H}$ with $\rho_T(u,v)\leq(1+3\epsilon)\alpha\cdot d_G(u,v)$. 

We conclude that $\mathcal{H}$ has stretch at most $(1+3\epsilon)\alpha$ and size at most $M(\epsilon)\cdot O(\frac{1}{\epsilon}\log\frac{n}{\epsilon})$. Replacing $\epsilon$ by $\frac{\epsilon}{3}$, we obtain the desired result.

If for every $\Delta>0$ and every minor $G^*$ the HST cover $\mathcal{H}^*_\Delta$ is a Ramsey scale-$\Delta$ HST cover, we want to show that $\mathcal{H}$ is an almost-Ramsey HST cover. Indeed, for any $R>0$, there are indices $h\geq0$ and $0\leq t\leq\lceil\log_{1+\epsilon}\Lambda\rceil-1$ such that $(1+\epsilon)^t\cdot(\frac{n}{\epsilon})^h<R\leq(1+\epsilon)^{t+1}\cdot(\frac{n}{\epsilon})^h$. Denoting $\Delta=(1+\epsilon)^{t+1}$, this is equivalent to
$\frac{\Delta_h}{1+\epsilon}<R\leq\Delta_h$. By Claim \ref{claim:InductiveHSTCover}, for every $u\in V$ there is an HST $home(u,R)\in\mathcal{H}_{\Delta}\subseteq\mathcal{H}$ such that $\rho_{home(u,R)}(u,v)\leq(1+2\epsilon)\alpha\cdot R$ for every $v\in V$ with $d_G(u,v)\leq R$. Thus, $\mathcal{H}$ is an almost-Ramsey HST cover with stretch at most $(1+2\epsilon)\alpha$ and size at most $M(\epsilon) \cdot O(1/\epsilon \cdot \log n/\epsilon)$. Replacing $\epsilon$ by $\frac{\epsilon}{2}$, we obtain the desired result.

\end{proof}

\begin{remark} \label{remark:RedundantEpsilon}
    Lemmas \ref{lemma:AspectRatioReductionForests} and \ref{lemma:AspectRatioReductionHSTs} provide a spanning forest cover and an HST cover, respectively, both with size $M(\frac{\epsilon}{5})\cdot O(\frac{1}{\epsilon}\log\frac{n}{\epsilon})$. For values of $\epsilon$ such that $\epsilon<\frac{1}{n^2}$, this size bound is more than $n^2$. Since forest covers and HST covers with stretch $1$ and size $n^2$ trivially exist\footnote{The collection of all shortest path trees in a graph serves as a spanning tree cover with stretch $1$ and size $n\leq n^2$. An HST cover with stretch $1$ and size $n^2$ is $\{T_{u,v}\}_{u,v\in V}$, where $T_{u,v}$ is a $3$-vertex HST with root labeled by $d_G(u,v)$, and two leaves $u$ and $v$.}, we can assume that $\epsilon\geq\frac{1}{n^2}$. Thus, $\log\frac{n}{\epsilon}=O(\log n)$, and the size of the forest cover and the HST cover provided by Lemmas \ref{lemma:AspectRatioReductionForests} and \ref{lemma:AspectRatioReductionHSTs}, respectively, is $M(\frac{\epsilon}{5})\cdot O(\frac{\log n}{\epsilon})$.
\end{remark}

\subsection{Improved Tree Covers for Path-Separable Graphs} \label{app:strongerTreeCoversForPathSeparable}

Recall the strong $(\Delta,1+\epsilon)$-pairwise cover and strong $(\Delta,2+\epsilon)$-neighborhood cover provided by Theorem \ref{thm:SmallRadiusCoversForPathSeparable} for path-separable graphs. Applying the reduction from Corollary \ref{lemma:PCtoFC} on these covers results in a spanning tree cover, and an almost-Ramsey spanning tree cover, with stretch $2+\epsilon'$ and stretch $4+\epsilon'$, respectively, for $\epsilon'=\Theta(\epsilon)$. In fact, Remark \ref{remark:StrongerCovers} identifies a stronger property of the covers from Theorem \ref{thm:SmallRadiusCoversForPathSeparable}: for two vertices $u,v$ of distance at most $\Delta$, not only that they are both contained in a single cluster $C$ with radius $(1+\epsilon)\Delta$, but also the shortest $u$-$v$ path that goes through a designated center of $C$ has weight at most $d_G(u,v)+\epsilon\Delta$. Similarly, if $v$ is in the $\frac{\Delta}{2}$-ball of $u$, then not only $u,v$ are in the home cluster $home(u)$ of $u$, but also the shortest $u$-$v$ path that goes through a designated center of this cluster has weight at most $d_G(u,v)+(1+\epsilon)\Delta$.

In this section we employ this stronger property of pairwise/neighborhood covers to obtain tree covers with smaller stretch and size. The proof consists of a carefully analysis of Lemma \ref{lemma:PCtoScaledFC} and of Lemma \ref{lemma:AspectRatioReductionForests}.

\begin{theorem*}[Theorem \ref{thm:SmallStretchForPathSeparable}]
    Let $G=(V,E)$ be an $n$-vertex $p$-path-separable graph and let $0<\epsilon\leq1$ be a real parameter. Then, $G$ admits a spanning forest cover $\mathcal{F}$ with size $O(p\cdot\frac{\log^2n}{\epsilon})$ and stretch $1+\epsilon$, and an HST cover with size $O(p\cdot\frac{\log^2n}{\epsilon^2})$ and stretch $2+\epsilon$. 

    In addition, the graph $G$ admits an almost-Ramsey spanning forest cover $\mathcal{F}'$ with size $O(p\cdot\frac{\log^2n}{\epsilon^2})$ and stretch $3+\epsilon$, and an almost-Ramsey HST cover with size $O(p\cdot\frac{\log^2n}{\epsilon^2})$ and stretch $4+\epsilon$.
\end{theorem*}

\begin{proof}

The desired results for HST covers are directly derived by Lemma \ref{lemma:AspectRatioReductionHSTs} when applied on Theorem \ref{thm:SmallRadiusCoversForPathSeparable}. We therefore focus on constructing spanning forest covers.

By Theorem \ref{thm:SmallRadiusCoversForPathSeparable}, the graph $G$ admits a strong $(\Delta,1+\epsilon)$-pairwise cover $\mathcal{C}_P$ and a strong $(\Delta,2+\epsilon)$-neighborhood cover $\mathcal{C}_N$, both are $O(p\cdot\frac{\log n}{\epsilon})$-layered. Moreover, by Remark \ref{remark:StrongerCovers}, the covers $\mathcal{C}_P$ and $\mathcal{C}_N$ satisfy the following properties. In $\mathcal{C}_P$, every cluster $C\in\mathcal{C}_P$ has a \textit{center} $q(C)$, such that for every $u,v\in V$ with $d_G(u,v)\leq\Delta$, we have $u,v\in C$ for some cluster $C\in\mathcal{C}_P$, and
\begin{equation} \label{eq:StrongPairwise}
    d_{G[C]}(u,q(C))+d_{G[C]}(q(C),v)\leq d_G(u,v)+\epsilon\Delta~.
\end{equation}

In $\mathcal{C}_N$, every $u\in V$ has $B_G(u,\frac{\Delta}{2})\subseteq C$, for a cluster $C\in\mathcal{C}_N$, and for every $v\in B_G(u,\frac{\Delta}{2})$,
\begin{equation} \label{eq:StrongNeighborhood}
    d_{G[C]}(u,q(C))+d_{G[C]}(q(C),v)\leq d_G(u,v)+(1+\epsilon)\Delta~.
\end{equation}

Following the proof of Lemma \ref{lemma:PCtoScaledFC}, we convert every partition $\Pi$ of the $O(p\cdot\frac{\log n}{\epsilon})$ partitions of $\mathcal{C}_P$ and of $\mathcal{C}_N$ into a spanning forest $F_{\Pi}$ of $G$, in which each tree $T_C$ corresponds to a cluster $C\in\mathcal{C}_P$ (respectively, $C\in\mathcal{C}_N$), and is rooted at $q(C)$. For any two vertices $u,v$ such that $d_G(u,v)\leq\Delta$, there is a cluster $C\in\mathcal{C}_P$ such that $u,v\in C$, and for the partition $\Pi$ for which $C\in\Pi$, we have
\[d_{F_{\Pi}}(u,v)=d_{T_C}(u,v)\leq d_{G[C]}(u,q(C))+d_{G[C]}(q(C),v)\stackrel{(\ref{eq:StrongPairwise})}{\leq} d_G(u,v)+\epsilon\Delta~.\]
Similarly, every $u\in V$ has a cluster $C_u\in\mathcal{C}_N$, such that every $v\in B_G(u,\frac{\Delta}{2})$ satisfies $v\in C_u$ and
\[d_{F_{\Pi}}(u,v)=d_{T_C}(u,v)\leq d_{G[C]}(u,q(C))+d_{G[C]}(q(C),v)\stackrel{(\ref{eq:StrongNeighborhood})}{\leq} d_G(u,v)+(1+\epsilon)\Delta~,\]
for the partition $\Pi$ that contains the cluster $C$. Replacing $\Delta$ by $2\Delta$, we conclude that every $u\in V$ has a forest $F_{\Pi}$ such that for every $v\in B_G(u,\Delta)$,
\[d_{F_{\Pi}}(u,v)\leq d_G(u,v)+(2+2\epsilon)\Delta~.\]

We denote by $\mathcal{F}^P_{\Delta}$ the collection of all $O(p\cdot\frac{\log n}{\epsilon})$ forests $F_{\Pi}$, for the partitions $\Pi$ that form $\mathcal{C}_P$, and by $\mathcal{F}^N_{\Delta}$ the collection of all $O(p\cdot\frac{\log n}{\epsilon})$ forests $F_{\Pi}$, for the partitions $\Pi$ that form $\mathcal{C}_N$.

Next, we follow the steps in the proof of Lemma \ref{lemma:AspectRatioReductionForests}. Fix some $\Delta<\frac{n^2}{\epsilon}$, and consider the sequence 
\begin{equation*}
\Delta_i=\Delta\cdot\left(\frac{n^2}{\epsilon}\right)^i~.
\end{equation*}
We prove the existence of a $\mathcal{P}'_\Delta$-pairwise forest cover $\mathcal{F}_\Delta$ for $G$, with size at most $O(p\cdot\frac{\log n}{\epsilon})$ and stretch $1+6\epsilon$, for the set of pairs
\[\mathcal{P}'_\Delta=\left\{(u,v)\in V^2\;\bigg|\;\exists_{i\geq0}\;\frac{\Delta_i}{2}<d_G(u,v)\leq\Delta_i\right\}~.\]
For this purpose, we prove a variant of Claim \ref{claim:InductiveForestCover}, by induction over $h\geq0$.

\begin{claim} \label{claim:InductiveForestCoverModified}
    Given a graph $G=(V,E)$ and a positive parameter $\Delta>0$, for every integer $h\geq0$ there is a $\mathcal{P}'_{\Delta,h}$-pairwise spanning forest cover $\mathcal{F}_{\Delta,h}$ for $G$, with size $O(p\cdot\frac{\log n}{\epsilon})$ and stretch $1+6\epsilon$, where
    \[\mathcal{P}'_{\Delta,h}=\left\{(u,v)\in V^2\;\bigg|\;\frac{\Delta_i}{2}<d_G(u,v)\leq\Delta_i\text{ for some }0\leq i\leq h\right\}~.\]

    Moreover, for every $R\in\bigcup_{i=0}^h[\frac{\Delta_i}{1+\epsilon},\Delta_i]$ and every $u\in V$ there is a forest $home(u,R)\in\mathcal{F}_{\Delta,h}$ such that $d_{home(u,R)}(u,v)\leq(3+8\epsilon)\cdot R$, for every $v\in V$ with $d_G(u,v)\leq R$.
\end{claim}

\begin{proof}

To prove Claim \ref{claim:InductiveForestCoverModified}, we repeat the proof of Lemma \ref{lemma:AspectRatioReductionForests}, with the following modifications. As the forest cover $\mathcal{F}^*_{\Delta_h}$ for the minor $G^*_{\Delta_h}$, use the forest cover $\mathcal{F}^P_{\Delta_h}$ (or $\mathcal{F}^N_{\Delta_h}$), when constructed for the same minor. Instead of Inequality (\ref{eq:OuterPath}), we have
\[d_{F^j}(u^*,v^*)\leq d_{G^*_{\Delta_h}}(u^*,v^*)+\epsilon\Delta_h\leq d_G(u,v)+\epsilon\Delta_h~,\]
for the $j$'th forest in the forest cover $\mathcal{F}^P_{\Delta_h}$. Then, the path $P_{u,v}$ has weight at most
\begin{eqnarray*}
    d_{F^j}(u^*,v^*)+2\epsilon\Delta_h&\leq& d_G(u,v)+\epsilon\Delta_h+2\epsilon\Delta_h\\
    &=&d_G(u,v)+3\epsilon\Delta_h\\
    &\leq&d_G(u,v)+3\epsilon\cdot2d_G(u,v)\leq(1+6\epsilon)d_G(u,v)~.
\end{eqnarray*}
This shows that the $\mathcal{P}'_{\Delta,h}$-pairwise forest cover $\mathcal{F}_{\Delta,h}$ built in the proof of Claim \ref{claim:InductiveForestCover} has stretch $1+6\epsilon$ and size at most $O(p\cdot\frac{\log n}{\epsilon})$. 
In a similar way, one can show that when $\mathcal{F}_{\Delta,h}$ is built using the forest covers $\mathcal{F}^N_{\Delta_h}$ (for the minor $G^*_{\Delta_h}$), the following holds for every $R\in[\frac{\Delta_h}{1+\epsilon},\Delta_h]$. Every $u\in V$ has a home forest $home(u,R)\in\mathcal{F}^N_{\Delta,h}$ such that for every $v\in B_G(u,R)$,
\begin{eqnarray*}
    d_{home(u,R)}(u,v)&\leq&d_G(u,v)+(2+2\epsilon)\Delta_h+\epsilon\Delta_h\\
    &=&d_G(u,v)+(2+3\epsilon)\Delta_h\\
    &\leq&d_G(u,v)+(2+3\epsilon)(1+\epsilon)R\\
    &\leq&d_G(u,v)+(2+8\epsilon)R\leq(3+8\epsilon)R~.
\end{eqnarray*}
By induction, this holds for every $R\in\bigcup_{i=0}^h[\frac{\Delta_i}{1+\epsilon},\Delta_i]$ as well.

\end{proof}

Note that for $h=\left\lceil\log_{n^2/\epsilon}\left(\frac{\Lambda}{\Delta}\right)\right\rceil$ we have $\mathcal{P}'_{\Delta,h}=\mathcal{P}'_{\Delta}=\left\{(u,v)\in V^2\;\bigg|\;\exists_{i\geq0}\;\frac{\Delta_i}{1+\epsilon}<d_G(u,v)\leq\Delta_i\right\}$. By Claim \ref{claim:InductiveForestCoverModified}, there is a $\mathcal{P}'_{\Delta}$-pairwise spanning forest cover $\mathcal{F}_{\Delta}$ with size at most $O(p\cdot\frac{\log n}{\epsilon})$ and stretch $1+6\epsilon$. 
Moreover, for every $R\in\bigcup_{i=0}^h[\frac{\Delta_i}{1+\epsilon},\Delta_i]$ and every $u\in V$ there is a forest $home(u,R)\in\mathcal{F}_{\Delta}$ such that $d_{home(u,R)}(u,v)\leq(3+8\epsilon)\cdot R$ for every $v\in V$ with $d_G(u,v)\leq R$.

We define
\[\mathcal{F}=\bigcup_{t=0}^{\lceil\log_{2}(\frac{n^2}{\epsilon})\rceil}\mathcal{F}_{2^t}~,\]
where $\mathcal{F}_{2^t}$ is the pairwise forest cover $\mathcal{F}_{\Delta}$ with $\Delta=2^t$ (recall that in the proof of Lemma \ref{lemma:AspectRatioReductionForests} we used $\mathcal{F}_{\Delta}$ with $\Delta=(1+\epsilon)^t$).
Since the size of each $\mathcal{F}_{\Delta}$ is at most $O(p\cdot\frac{\log n}{\epsilon})$, the size of the forest cover $\mathcal{F}$ is $O(p\cdot\frac{\log n}{\epsilon})\cdot O(\log\frac{n^2}{\epsilon})=O(p\cdot\frac{\log^2n}{\epsilon})$.

To analyze the stretch of $\mathcal{F}$, fix some $u,v\in V$. There is a unique index $h\geq0$ such that $(\frac{n^2}{\epsilon})^h<d_G(u,v)\leq(\frac{n^2}{\epsilon})^{h+1}$. Then, there is a unique index $0\leq t\leq\lceil\log_{2}(\frac{n^2}{\epsilon})\rceil-1$ such that $2^t\cdot(\frac{n^2}{\epsilon})^h<d_G(u,v)\leq2^{t+1}\cdot(\frac{n^2}{\epsilon})^h$. Denoting $\Delta=2^{t+1}$, we have
\[\frac{\Delta_h}{2}=\frac{\Delta}{2}\cdot\left(\frac{n^2}{\epsilon}\right)^h<d_G(u,v)\leq\Delta\cdot\left(\frac{n^2}{\epsilon}\right)^h=\Delta_h~.\]
Thus, $(u,v)\in\mathcal{P}'_{\Delta}$, and there is a forest $F\in\mathcal{F}_{\Delta}\subseteq\mathcal{F}$ with $d_F(u,v)\leq(1+6\epsilon)\cdot d_G(u,v)$. 

We conclude that $\mathcal{F}$ is a spanning forest cover of $G$ with stretch at most $1+6\epsilon$ and size $O(p\cdot\frac{\log^2n}{\epsilon})$. Replacing $\epsilon$ by $\frac{\epsilon}{6}$, we obtain the desired result.

To construct an almost-Ramsey spanning forest cover, we use the original definition from Lemma the proof of \ref{lemma:AspectRatioReductionForests}:
\[\mathcal{F}'=\bigcup_{t=0}^{\lceil\log_{1+\epsilon}(\frac{n^2}{\epsilon})\rceil}\mathcal{F}_{(1+\epsilon)^t}~,\]

We now show that $\mathcal{F}'$ is an almost-Ramsey forest cover. Indeed, for any $R>0$, there are indices $h\geq0$ and $0\leq t\leq\lceil\log_{1+\epsilon}(\frac{n^2}{\epsilon})\rceil-1$ such that $(1+\epsilon)^t\cdot(\frac{n^2}{\epsilon})^h<R\leq(1+\epsilon)^{t+1}\cdot(\frac{n^2}{\epsilon})^h$. Denoting $\Delta=(1+\epsilon)^{t+1}$, this is equivalent to
$\frac{\Delta_h}{1+\epsilon}<R\leq\Delta_h$
(and $\Delta_h = \Delta \cdot \left({{n^2} \over \epsilon}\right)^{h}$, see (\ref{eq:Delta_i})). By Claim \ref{claim:InductiveForestCoverModified}, for every $u\in V$ there is a forest $home(u,R)\in\mathcal{F}_{\Delta}\subseteq\mathcal{F}'$ such that $d_{home(u,R)}(u,v)\leq(3+8\epsilon)\cdot R$ for every $v\in V$ with $d_G(u,v)\leq R$. Thus, $\mathcal{F}'$ is an almost-Ramsey forest cover with stretch at most $3+8\epsilon$ and size at most $O(p\cdot\frac{\log n}{\epsilon})\cdot O(\log_{1+\epsilon}\frac{n}{\epsilon})=O(p\cdot\frac{\log^2n}{\epsilon^2})$. Replacing $\epsilon$ by $\frac{\epsilon}{8}$, we obtain the desired result.

\end{proof}

\subsection{Proof of Lemma \ref{lemma:KleinSairam}} \label{app:KleinSairam}

In this section we prove Lemma \ref{lemma:KleinSairam}. It is based on \cite{KS93}. 

\begin{lemma*}[Lemma \ref{lemma:KleinSairam}]
    Let $G=(V,E)$ be an $n$-vertex undirected weighted graph, and let $\epsilon\in(0,\frac{1}{2}]$ be a real parameter. Suppose that every minor $G^*=(V^*,E^*)$ of $G$ admits a path-reporting emulator $(S^*,D^*)$ with stretch $\alpha$, query time $q$, and size at most $|V^*|\cdot s(\Lambda^*)$, where $\Lambda^*$ is the aspect ratio of $G^*$, and $s$ is some monotone non-decreasing function. %Suppose that $G$ also admits a (not necessarily path-reporting) distance oracle $D_0$ with size $s_0$, stretch $\alpha_0$ and query time $q_0$.
    
    Then, $G$ admits a path-reporting emulator $(S,D)$ with size $(s(\frac{n}{\epsilon})+\log n)\cdot O(n\log\frac{n}{\epsilon})$, 
    stretch $\alpha+2\epsilon$, and query time $O(q\cdot\log n)$. 
    Moreover, if $(S^*,D^*)$ is a path-reporting spanner for every minor $G^*$, then $(S,D)$ is a path-reporting spanner as well.
\end{lemma*}

\begin{proof}

We assume that $\min_{u\neq v\in V}d_G(u,v)=1$, and therefore the aspect ratio of $G$ is $\Lambda=diam(G)$.

For every real integer $i\geq0$, consider the minor $G^*_i=(V^*_i,E^*_i)$ that is obtained from $G$ by deleting edges with a weight greater than $2^i$, and contracting the edges with weight at most $\frac{\epsilon}{n}\cdot2^i$. By definition, the aspect ratio of $G^*_i$ is $\Lambda^*\leq\frac{n}{\epsilon}$. For every vertex $v^*$ in $G^*_i$, let $G_i[v^*]=(V_i[v^*],E_i[v^*])$ be a sub-graph of $G$, where $V_i[v^*]$ is the set of vertices in $V$ that are contracted into $v^*$ in $G^*_i$, and $E_i[v^*]$ are the edges of $G$ with weight at most $\frac{\epsilon}{n}\cdot2^i$ between vertices of $V_i[v^*]$. Note that $G^*_i$ might contain isolated vertices, i.e., vertices $u^*\in V^*_i$ with no neighbors in $G^*_i$. We denote the set of non-isolated vertices of $G^*_i$ by
\[A^*_i=\{u^*\in V^*_i\;|\;\exists{v^*\in V^*_i}\;\;\;\{u^*,v^*\}\in E^*_i\}~.\]

\begin{claim} \label{claim:SumOfAi}
    For every index $i\geq\left\lceil\log_2(\frac{n}{\epsilon})\right\rceil\cdot(\log_2n+1)$ we have $A_i=\emptyset$. Moreover,
    \[\sum_{i=0}^{\left\lceil\log_2(\frac{n}{\epsilon}\cdot\Lambda)\right\rceil}|A^*_i|=O\left(n\log\frac{n}{\epsilon}\right)~.\]
\end{claim}

\begin{proof}

Denote $\delta=\left\lceil\log_2(\frac{n}{\epsilon})\right\rceil$. It is enough to prove that for every $i$, 
\begin{equation} \label{eq:AiSizeBound}
    \left|A^*_{i+\delta}\right|\leq\frac{1}{2}\left|A^*_i\right|~,
\end{equation}
as we then have
\[|A^*_{i}|\leq\frac{1}{2}|A^*_{i-\delta}|\leq\frac{1}{4}|A^*_{i-2\delta}|\leq\cdots\leq\frac{1}{2^{\left\lfloor i/\delta\right\rfloor}}|A^*_{i-\left\lfloor i/\delta\right\rfloor\cdot\delta}|\leq\frac{n}{2^{\left\lfloor i/\delta\right\rfloor}}~.\]
(Note that $j = i - \lfloor i/\delta\rfloor \cdot \delta < \delta$, and thus there are no contractions in $G^*_j$, i.e., $|A^*_j| \le n$.)
For $i\geq\delta\cdot(\log_2n+1)=\left\lceil\log_2(\frac{n}{\epsilon})\right\rceil\cdot(\log_2n+1)$, this is less than $1$. Moreover,
\begin{eqnarray*}
    X=\sum_{i=0}^{\left\lceil\log_2(\frac{n}{\epsilon}\cdot\Lambda)\right\rceil}|A^*_i|&=&\sum_{i=0}^{\delta-1}|A^*_i|+\sum_{i=\delta}^{\left\lceil\log_2(\frac{n}{\epsilon}\cdot\Lambda)\right\rceil}|A^*_i|\\
    &\leq&\sum_{i=0}^{\delta-1}|A^*_i|+\frac{1}{2}\cdot\sum_{i=\delta}^{\left\lceil\log_2(\frac{n}{\epsilon}\cdot\Lambda)\right\rceil}|A^*_{i-\delta}|\\
    &=&\sum_{i=0}^{\delta-1}|A^*_i|+\frac{1}{2}\cdot\sum_{i=0}^{\left\lceil\log_2(\frac{n}{\epsilon}\cdot\Lambda)\right\rceil-\delta}|A^*_i|\\
    &\leq&\delta n+\frac{1}{2}\cdot\sum_{i=0}^{\left\lceil\log_2(\frac{n}{\epsilon}\cdot\Lambda)\right\rceil}|A^*_i|=\delta n+\frac{1}{2}X~.
\end{eqnarray*}
Thus, $X=\sum_{i=0}^{\left\lceil\log_2(\frac{n}{\epsilon}\cdot\Lambda)\right\rceil}|A^*_i|\leq2\delta n=O\left(n\log\frac{n}{\epsilon}\right)$.

To prove Inequality (\ref{eq:AiSizeBound}), consider the induced graph $G^*_i[A^*_i]$, in which every connected component is of size at least $2$ (by the definition of $A^*_i$). The number of connected components is, therefore, at most $\frac{1}{2}|A^*_i|$. By the definition of $G^*_i$, all the edges in this graph are of weight at most $2^i\leq\frac{\epsilon}{n}\cdot2^{i+\delta}$, and therefore they are all contracted in the minor $G^*_{i+\delta}$. In particular, the number of vertices in $G^*_{i+\delta}$ is bounded by the number of connected components of $G^*_i[A^*_i]$, i.e.,  at most $\frac{1}{2}|A^*_i|$. Since $A^*_{i+\delta}\subseteq V^*_{i+\delta}$, Inequality (\ref{eq:AiSizeBound}) follows.
    
\end{proof}

We next prove the following claim regarding the minors $G^*_i$.

\begin{claim} \label{claim:MinorFacts}
    Fix two vertices $u,v\in V$. Let $i\geq0$ be the smallest index such that $d_G(u,v)\leq2^i$. Then, there is an index $j\geq0$ that is the smallest index such that $u$ and $v$ are contracted to the same vertex of $G^*_j$, and
    \[j-\left\lceil\log_2\frac{n}{\epsilon}\right\rceil\leq i\leq j-\left\lfloor\log_2\frac{1}{\epsilon}\right\rfloor~.\]

    Moreover, in the minor $G^*_i$, $u$ and $v$ are contracted to vertices of $A^*_i$ (i.e., non-isolated vertices).
\end{claim}

\begin{proof}

First, note that for $h=\left\lceil\log_2(\frac{n}{\epsilon}\cdot\Lambda)\right\rceil$, all the edges of $G$ are of weight at most $\Lambda=\frac{\epsilon}{n}\cdot\frac{n}{\epsilon}\cdot\Lambda\leq\frac{\epsilon}{n}\cdot2^h$, and therefore in the minor $G^*_h$ all of them contract, i.e., $G^*_h$ consists of a single vertex. This shows that the smallest index $j$, such that $u$ and $v$ are contracted to the same vertex in $G^*_j$, does exist.

Since $u$ and $v$ are contracted to the same vertex in $G^*_j$, there is a $u$-$v$ path in $G$ with all edges of weight at most $\frac{\epsilon}{n}\cdot2^j$. The weight of this path is therefore at most $\epsilon\cdot2^j$, and thus 
\[d_G(u,v)\leq\epsilon\cdot2^j\leq2^{j-\left\lfloor\log_2\frac{1}{\epsilon}\right\rfloor}~.\]
As $i$ is the minimal index such that $d_G(u,v)\leq2^i$, this implies that $i\leq j-\left\lfloor\log_2\frac{1}{\epsilon}\right\rfloor$. This completes the proof of the right-hand inequality in the claim.

On the other hand, since $d_G(u,v)\leq2^i$, the shortest $u$-$v$ path in $G$ consists of edges of weight at most 
\[2^i=\frac{\epsilon}{n}\cdot\frac{n}{\epsilon}\cdot2^i\leq\frac{\epsilon}{n}\cdot2^{i+\left\lceil\log_2\frac{n}{\epsilon}\right\rceil}~.\]
By definition, these edges are all contracted in the minor $G^*_{i+\left\lceil\log_2\frac{n}{\epsilon}\right\rceil}$. Since $j$ is the smallest index such that $u$ and $v$ are contracted to the same vertex of $G^*_j$, it implies that $j\leq i+\left\lceil\log_2\frac{n}{\epsilon}\right\rceil$, which proves the left-hand inequality in the claim.

To prove the last part of the claim, note that $i\leq j-\left\lfloor\log_2\frac{1}{\epsilon}\right\rfloor\leq j - \left\lfloor\log_22\right\rfloor=j-1$, and therefore $i<j$. By the definition of $j$, it means that $u$ and $v$ are not contracted to the same vertex of $G^*_i$. Let $u^*$ and $v^*$ be the vertices to which $u$ and $v$ are contracted, respectively. By the definition of $i$, we have $d_G(u,v)\leq2^i$, and therefore any shortest $u$-$v$ path $P_{u,v}$ in $G$ has edges with weight at most $2^i$. In the minor $G^*_i$, every such edge is either contracted or present, and thus there is a $u^*$-$v^*$ path in $G^*_i$ with edges of weight at most $2^i$. In particular, $u^*$ and $v^*$ are not isolated, i.e., $u^*,v^*\in A^*_i$.
    
\end{proof}

By the assumption of the lemma, for every $i$, the minor $G^*_i$ admits a path-reporting emulator $(S^*_i,D^*_i)$ with stretch $\alpha$ and query time $q$. The size of this emulator is at most $|V^*_i|\cdot s(\Lambda^*)\leq|V^*_i|\cdot s(\frac{n}{\epsilon})$. However, since path-reporting emulators of the sub-graph $G^*_i[A^*_i]$ are also path-reporting emulators of the graph $G^*_i$, we can assume that the size of $(S^*_i,D^*_i)$ is at most $|A^*_i|\cdot s(\frac{n}{\epsilon})$.

Recall that $S^*_i$ is not necessarily a spanner, but rather an emulator. That is, every edge $\{u^*,v^*\}\in S^*_i$ may exist in $G^*_i$ or not. In the former case, this edge originates at some edge $\{u,v\}\in E$ of $G$, with the same weight $w(u,v)=w(u^*,v^*)$, such that $u\in V_i[u^*]$ and $v\in V_i[v^*]$. In the latter case, fix two arbitrary vertices $u\in V_i[u^*]$ and $v\in V_i[v^*]$ and define a new edge $\{u,v\}\in\binom{V}{2}$ with weight $d_G(u,v)$. In both cases, we say that the edge $\{u^*,v^*\}$ \textit{corresponds} to the edge $\{u,v\}$, and vice versa. Denote by $\bar{S}_i\subseteq\binom{V}{2}$ the set of corresponding edges to the edges in $S^*_i$, and note that if $(S^*_i,D^*_i)$ is a path-reporting spanner, then $\bar{S}_i\subseteq E$.

Let $T$ be a minimum spanning tree of $G$, and let $(S_{MST},D_{MST})$ be a path-reporting $1$-spanner for $T$, from Lemma \ref{lemma:TreeOracle}, that has size $O(|V(T)|)=O(n)$ and query time $O(1)$.

Before we move on, we prove the following claim regarding the path-reporting $1$-spanner $(S_{MST},D_{MST})$ of $T$.

\begin{claim} \label{claim:MST}
    Suppose that every edge of an $x$-$y$ path in $G$, for some $x,y\in V$, has weight at most $W$. Then, every edge in the output path of $D_{MST}$ on the query $(x,y)$ has weight at most $W$.

    Moreover,
    \begin{enumerate}
        \item If $x,y\in V$ were contracted to the same vertex $u^*$ of the minor $G^*_i$, then the output path of $D_{MST}$ on the query $(x,y)$ is contained in the graph $G_i[u^*]$ (and each of its edges has weight at most $\frac{\epsilon}{n}\cdot2^i$).

        \item $(S_{MST},D_{MST})$ is a path-reporting $(n-1)$-spanner of the graph $G$.
    \end{enumerate}

\end{claim}

\begin{proof}

Let $P_{x,y}$ be an $x$-$y$ path in $G$ with edges of weight at most $M$. We claim that the edges of the unique $x$-$y$ path $Q_{x,y}$ in the minimum spanning tree $T$ also have weight at most $M$, which will complete the proof of the main assertion of the claim (as $D_{MST}$ has stretch $1$, and thus must output this unique path). Seeking contradiction, if there was an edge $\{a,b\}$ on $Q_{x,y}$ with weight larger than $M$, then removing $\{a,b\}$ from the tree $T$ would create a cut $(A,V\setminus A)$, such that $x\in A$ and $y\in V\setminus A$. The path $P_{x,y}$ must intersect this cut, i.e., contain an edge $\{a',b'\}$ with $a'\in A$ and $b'\in V\setminus A$. Adding this edge to $T\setminus\{a,b\}$ creates a spanning tree of $G$, and since $w(a',b')\leq M<w(a,b)$, the weight of this tree is less than that of $T$, in contradiction to $T$ being a minimum spanning tree of $G$.

For Item $(1)$, suppose that $x$ and $y$ are contracted to the same vertex $u^*$ of $G^*_i$. It means that there is an $x$-$y$ path $P_{x,y}$ in $G$ with edges of weight at most $W=\frac{\epsilon}{n}\cdot2^i$. By the main assertion of the claim, the oracle $D_{MST}$ outputs an $x$-$y$ path $Q_{x,y}$ in which each edge has weight at most $\frac{\epsilon}{n}\cdot2^i$. Since all these edges are contracted in $G^*_i$, this path is fully contained in $G_i[u^*]$.

For Item $(2)$, let $x,y\in V$ be vertices with shortest path $P_{x,y}$. Clearly, every edge on $P_{x,y}$ has weight at most $w(P_{x,y})=d_G(x,y)$, and therefore, by the main assertion of the claim, $D_{MST}$ outputs an $x$-$y$ path $Q_{x,y}$ in which every edge has weight at most $d_G(x,y)$. As $Q_{x,y}$ is simple, we conclude that
\[d_G(x,y)\leq w(Q_{x,y})\leq\sum_{e\in E(Q_{x,y})}w(e)\leq(n-1)\cdot d_G(x,y)~.\]
    
\end{proof}

We are now ready to define the desired path-reporting oracle $(S,D)$. The set $S$ is given by 
\[S=S_{MST}\cup\bigcup_{i=0}^{\left\lceil\log_2(\frac{n}{\epsilon}\cdot\Lambda)\right\rceil}\bar{S}_i~.\]
If $(S^*_i,D^*_i)$ are path-reporting spanners for every $i$, then $\bar{S}_i\subseteq E$ for every $i$, and thus $S\subseteq E$.

The oracle $D$ stores, for every $0\leq i\leq\left\lceil\log_2(\frac{n}{\epsilon}\cdot\Lambda)\right\rceil$, the oracle $D^*_i$, a mapping between the edges of $S^*_i$ and their corresponding edges in $\bar{S}_i$, and a mapping between every vertex $u\in V$ and the unique $u^*\in V^*_i$ such that $u\in V[u^*]$. The latter mapping is stored only for vertices $u\in V[u^*]$ such that $u^*\in A^*_i$, i.e., only for vertices of $G$ that are not contracted to isolated vertices in $G^*_i$. %In addition, $D$ stores the oracle $D_0$. Lastly, the oracle 
In addition, $D$ also stores the oracle $D_{MST}$.

Given a query $(u,v)\in V^2$, the oracle $D$ first applies $D_{MST}$ on $(u,v)$, to get an estimate $d'(u,v)\in\left[d_G(u,v),(n-1)d_G(u,v)\right]$, i.e., $d_G(u,v)\in\left[\frac{d'(u,v)}{n-1},d'(u,v)\right]$, within constant time. Let $i$ be the smallest index such that $d_G(u,v)\leq2^i$, i.e., $i=\left\lceil\log_2d_G(u,v)\right\rceil$. We have $i\in\left[\left\lceil\log_2\frac{d'(u,v)}{n-1}\right\rceil,\left\lceil\log_2d'(u,v)\right\rceil\right]$. 
Then, the oracle $D$ performs a binary search to find the smallest index $j$ such that $u$ and $v$ are contracted to the same vertex of $G^*_j$. By Claim \ref{claim:MinorFacts}, it is enough to perform the binary search in the interval
\[\mathcal{I}=\left[\left\lceil\log_2\frac{d'(u,v)}{n-1}\right\rceil+\left\lfloor\log_2\frac{1}{\epsilon}\right\rfloor,\left\lceil\log_2d'(u,v)\right\rceil+\left\lceil\log_2\frac{n}{\epsilon}\right\rceil\right]~.\]
Note that the binary search is possible, since if $u$ and $v$ are contracted to the same vertex of $G^*_h$ for some index $h$, then they are also contracted to the same vertex of $G^*_{h'}$, for every $h'\geq h$.

After finding the index $j$, the oracle $D$ performs the following for every $i\in\left[j-\left\lceil\log_2\frac{n}{\epsilon}\right\rceil,j-\left\lfloor\log_2\frac{1}{\epsilon}\right\rfloor\right]$. First, it maps the vertices $u,v$ to the vertices $u^*,v^*\in A^*_i$ that they are contracted to. If $u$ or $v$ are not contracted to vertices in $A^*_i$, then $D$ moves on to the next index $i$ in the interval. Then, $D$ applies the oracle $D^*_i$ on the query $(u^*,v^*)$ and obtains a distance estimate $\hat{d}(u^*,v^*)$. Let $i$ be the index that provides the minimal value of $\hat{d}(u^*,v^*)+\epsilon\cdot2^i$. If only a distance estimate is required, $D$ outputs $\hat{d}(u^*,v^*)+\epsilon\cdot2^i$.

If a $u$-$v$ path is also required, the oracle $D$ applies $D^*_i$ to obtain a path $P^*_i=(u^*=u^*_0,u^*_1,...,u^*_l=v^*)$ in $S^*_i$. Next, the oracle maps each edge $\{u^*_{t-1},u^*_t\}$, $0<t\leq l$, to its corresponding edge $\{x_{t-1},y_t\}\in\bar{S}_i$, and denotes $y_0=u$ and $x_l=v$. For every $0<t\leq l$, the vertices $x_t,y_t$ are both in $V_i[u^*_t]$. The oracle $D$ applies $D_{MST}$ on the query $(y_t,x_t)$ to obtain an $y_t$-$x_t$ path $P_t$ in $G$ (in particular, in $S_{MST}$) with edges of weight at most $\frac{\epsilon}{n}\cdot2^i$ (by Claim \ref{claim:MST}). In fact, this bound on the weight of the edges implies that the path $P_t$ is in the graph $G_i[u^*_t]$. Finally, the oracle $D$ outputs the concatenation
\[P_0\circ\{x_0,y_1\}\circ P_1\circ\{x_1,y_2\}\circ\cdots\circ\{x_{l-1},y_l\}\circ P_l~.\]
Note that this path is indeed contained in $S$. Thus, if $(S^*_i,D^*_i)$ is a path-reporting spanner for every $i$, then $(S,D)$ is a path-reporting spanner as well.

Since each path $P_t$ is contained in $G_i[u^*_t]$, these paths are vertex disjoint. Recall that their edges have weight at most $\frac{\epsilon}{n}\cdot2^i$. Hence, the total weight of the output path is
\begin{eqnarray*}
    \sum_{t=0}^lw(P_t)+\sum_{t=0}^{l-1}w(x_t,y_{t+1})&\leq&\frac{\epsilon}{n}\cdot2^i\cdot\sum_{t=0}^l|P_t|+\sum_{t=0}^{l-1}w(u^*_t,u^*_{t+1})\\
    &\leq&\frac{\epsilon}{n}\cdot2^i\cdot(n-1)+w(P^*_i)\\
    &<&\epsilon\cdot2^i+\hat{d}(u^*,v^*) ~.%\leq\epsilon\cdot2^i+\alpha\cdot d_{G^*_i}(u^*,v^*)~.
\end{eqnarray*}

To bound this value, denote by $i_0$ the smallest index such that $d_G(u,v)\leq2^{i_0}$. By Claim \ref{claim:MinorFacts}, $i_0$ is in the interval $\left[j-\left\lceil\log_2\frac{n}{\epsilon}\right\rceil,j-\left\lfloor\log_2\frac{1}{\epsilon}\right\rfloor\right]$, in which $D$ iterates over all indices $i$. Moreover, in $G^*_{i_0}$, the vertices $u$ and $v$ are contracted to vertices $u^*$ and $v^*$ in $A^*_{i_0}$ (by Claim \ref{claim:MinorFacts}), such that $d_{G^*_{i_0}}(u^*,v^*)\leq d_G(u,v)\leq2^{i_0}$. Hence, applying $D^*_{i_0}$ on $(u^*,v^*)$ results in an estimate $\hat{d}(u^*,v^*)\leq\alpha\cdot d_{G^*_{i_0}}(u^*,v^*)\leq\alpha\cdot d_G(u,v)$, and therefore
\[\hat{d}(u^*,v^*)+\epsilon\cdot2^{i_0}\leq\alpha\cdot d_G(u,v)+2\epsilon\cdot2^{i_0-1}<\alpha\cdot d_G(u,v)+2\epsilon\cdot d_G(u,v)=(\alpha+2\epsilon)\cdot d_G(u,v)~.\]
We conclude that the chosen index $i$ by the query algorithm of $D$ corresponds to a distance estimate $\hat{d}(u^*,v^*)+\epsilon\cdot2^i$ and a $u$-$v$ path of weight at most $\hat{d}(u^*,v^*)+\epsilon\cdot2^i$, which is at most $(\alpha+2\epsilon)\cdot d_G(u,v)$. That is, the stretch of $(S,D)$ is at most $\alpha+2\epsilon$.

We now analyze the query time of $D$. Applying $D_{MST}$ on $(u,v)$ takes constant time. The binary search to find $j$ takes
\[O\left(\log\left(\left\lceil\log_2d'(u,v)\right\rceil+\left\lceil\log_2\frac{n}{\epsilon}\right\rceil-\left\lceil\log_2\frac{d'(u,v)}{n-1}\right\rceil-\left\lfloor\log_2\frac{1}{\epsilon}\right\rfloor\right)\right)=O(\log\log n)\]
time. For every index $i$ in the interval $\left[j-\left\lceil\log_2\frac{n}{\epsilon}\right\rceil,j-\left\lfloor\log_2\frac{1}{\epsilon}\right\rfloor\right]$, mapping $u$ and $v$ to $A^*_i$ and applying $D^*_i$ on the resulting vertices takes $O(q)$ time. The number of such indices $i$ is $\left\lceil\log_2\frac{n}{\epsilon}\right\rceil-\left\lfloor\log_2\frac{1}{\epsilon}\right\rfloor+1=O(\log n)$, and thus this adds $O(q\cdot\log n)$ to the query time. Lastly, if an output path is required, the additional time is proportional to the number of edges in it (since the mapping of each edge $\{u^*_{t-1},u^*_t\}\in S^*_i$ to an edge $\{x_{t-1},y_t\}\in\bar{S}_i$ and applying $D_{MST}$ takes $O(1)$ time). The overall query time of $D$ is therefore
\[O(\log\log n+q\cdot\log n)=O(q\cdot\log n)~.\]

Finally, we analyze the size of $(S,D)$. Since $D$ stores the oracles $D_{MST}$ and $D^*_i$ for every $0\leq i\leq\left\lceil\log_2(\frac{n}{\epsilon}\cdot\Lambda)\right\rceil$, its size dominates the size of $S$, i.e., the size of $(S,D)$ is the size of the oracle $D$. %Storing $D_0$ takes $s_0$ space. 
Storing $D_{MST}$ requires $O(n)$ space. The size of the mapping between each edge of $S^*_i$ and its corresponding edge in $\bar{S}_i$ is $|S^*_i|$. For every $i$, both this set and the oracle $D^*_i$ are of size at most $|A^*_i|\cdot s(\frac{n}{\epsilon})$. By Claim \ref{claim:SumOfAi}, the sum of these sizes is $O(n\log\frac{n}{\epsilon})\cdot s(\frac{n}{\epsilon})$.

The mapping between every $u\in V$ and the vertices $u^*\in A^*_i$ that it contracts to, stores $|\{i\;|\;u\in V_i[u^*]\text{ for some }u^*\in A^*_i\}|$ pointers for every vertex $u\in V$. By Claim \ref{claim:SumOfAi}, this is at most $O(\log\frac{n}{\epsilon}\cdot\log n)$, as for $i\geq\left\lceil\log_2\frac{n}{\epsilon}\right\rceil\cdot(\log_2n+1)$ we have $A^*_i=\emptyset$. Thus, the total storage space for this mapping is $O(n\log n\cdot\log\frac{n}{\epsilon})$. We conclude that the total size of the path-reporting emulator $(S,D)$ is $O(n\log\frac{n}{\epsilon})\cdot(s(\frac{n}{\epsilon})+\log n)$.

\end{proof}

\section{Network Decompositions} \label{app:NetworkDecompositions}

Recall Definition \ref{def:NetworkDecomposition} of network decompositions. In general $N$-vertex undirected unweighted graphs, \cite{LS93} provided a $\left(O(N^{\frac{1}{k}}\cdot\log N,k-1)\right)$-network decomposition, for any parameter $k\geq1$. A more careful analysis gives the result we stated in Theorem \ref{thm:LSNetworkDecomposition}: a $\left(O(kN^{\frac{1}{k}},k-1)\right)$-network decomposition for general $N$-vertex undirected unweighted graphs. For completeness, we present the full proof here. The main technique in this proof is the \textit{ball-carving} technique (see \cite{LS93,Bar96,FRT03}), which we also used in the proof of Lemma \ref{lemma:EllPiColoring}.

\begin{proof}[Proof of Theorem \ref{thm:LSNetworkDecomposition}]

Given the $N$-vertex graph $G=(V,E)$, for every $u\in V$ and a radius $r\geq0$, we consider the $r$-ball
\[B_G(u,r)=\{v\in V\;|\;d_G(u,v)\leq r\}~.\]

Let $Z=\left\lceil4kN^{\frac{1}{k}}\right\rceil$. To form the coloring $f:V\rightarrow\{1,2,...,Z\}$, each time we find a ball $B$, color its vertices by the color $\sigma=1$, and remove the vertices of $B$ and their neighbors from the graph $G$. We proceed in the same way (using only the color $\sigma=1$) until the graph $G$ remains empty. Then, we move on to the next color $\sigma=2$, and repeat the process with the graph induced by the currently uncolored vertices.

Formally, let $G_{\sigma,j}=(V_{\sigma,j},E_{\sigma,j})$ be the remaining graph after removing the $j$'th ball that was colored by $\sigma$ (thus, $G_{1,0}=G$ and $V_{\sigma,0}$ is the set of uncolored vertices after we finished using the color $\sigma-1$). Inductively, after removing the $(j-1)$'th ball that was colored by $\sigma$, we fix an arbitrary vertex $u_{\sigma,j}\in V_{\sigma,j-1}$ and consider the product
\begin{eqnarray*}
    \frac{|B_{G_{\sigma,j-1}}(u_{\sigma,j},1)|}{|B_{G_{\sigma,j-1}}(u_{\sigma,j},0)|}\cdot\frac{|B_{G_{\sigma,j-1}}(u_{\sigma,j},2)|}{|B_{G_{\sigma,j-1}}(u_{\sigma,j},1)|}\cdots\frac{|B_{G_{\sigma,j-1}}(u_{\sigma,j},k)|}{|B_{G_{\sigma,j-1}}(u_{\sigma,j},k-1)|}&=&\left|B_{G_{\sigma,j-1}}(u_{\sigma,j},k)\right|
    \leq|V_{\sigma,0}|~.
\end{eqnarray*}
At least one of the terms in this product must be bounded by the geometric mean, i.e., there is $r\in\{0,1,...,k-1\}$ with 
\[\frac{|B_{G_{\sigma,j-1}}(u_{\sigma,j},r+1)|}{|B_{G_{\sigma,j-1}}(u_{\sigma,j},r)|}\leq|V_{\sigma,0}|^{\frac{1}{k}}~.\]
We denote $r_{\sigma,j}=r$, color the vertices in $B_{G_{\sigma,j-1}}(u_{\sigma,j},r_{\sigma,j})$ by the color $\sigma$, and remove all the vertices of the padded ball $B_{G_{\sigma,j-1}}(u_{\sigma,j},r_{\sigma,j}+1)$ from the graph $G_{\sigma,j-1}$, to form the graph $G_{\sigma,j}$. If this graph contains no vertices, we move on to the graph $G_{\sigma+1,0}$ of all currently uncolored vertices.

We claim that after at most $Z=\left\lceil4kN^{\frac{1}{k}}\right\rceil$ colors, all the vertices of $G$ are colored, thus the coloring $f$ is well-defined. Indeed, denote by $\gamma_\sigma$ the number of balls $B_{G_{\sigma,j-1}}(u_{\sigma,j},r_{\sigma,j})$ that were colored by $\sigma$ and were removed along with the padded ball $B_{G_{\sigma,j-1}}(u_{\sigma,j},r_{\sigma,j}+1)$. Note that these padded balls cover all of $V_{\sigma,0}$. We bound the number of vertices colored by $\sigma$ as follows.
\[\sum_{j=0}^{\gamma_\sigma-1}|B_{G_{\sigma,j}}(u_{\sigma,j},r_{\sigma,j})|\geq\sum_{j=0}^{\gamma_\sigma-1}|B_{G_{\sigma,j}}(u_{\sigma,j},r_{\sigma,j}+1)|\cdot|V_{\sigma,0}|^{-\frac{1}{k}}=|V_{\sigma,0}|\cdot|V_{\sigma,0}|^{-\frac{1}{k}}=|V_{\sigma,0}|^{1-\frac{1}{k}}~.\]

That is, the number of uncolored vertices after $\sigma$ colors is 
\[|V_{\sigma+1,0}|\leq|V_{\sigma,0}|-|V_{\sigma,0}|^{1-\frac{1}{k}}=|V_{\sigma,0}|(1-|V_{\sigma,0}|^{-\frac{1}{k}})~.\]

To solve this recursive relation, let us denote $x_k(t)=1-t^{-\frac{1}{k}}$. After each of the first $\left\lceil N^{\frac{1}{k}}\right\rceil$ colors, the number of the uncolored vertices decreases from some $N_0$ (at the beginning $N_0=N$) to $x_k(N_0)N_0\leq x_k(N)N_0$. Thus, after $\left\lceil N^{\frac{1}{k}}\right\rceil$ colors, the number of uncolored vertices is at most
$(x_k(N))^{N^{\frac{1}{k}}}\cdot N=\left(1-N^{-\frac{1}{k}}\right)^{N^{\frac{1}{k}}}\cdot N\leq\frac{N}{e}$.
By the same argument, after another $\left\lceil\left(\frac{N}{e}\right)^{\frac{1}{k}}\right\rceil$ colors, it is at most $\frac{N}{e^2}$ vertices, and after another $\left\lceil\left(\frac{N}{e^2}\right)^{\frac{1}{k}}\right\rceil$ calls, at most $\frac{N}{e^3}$. If we proceed in the same way until there are no uncolored vertices in $G$, the number of colors we use is at most
\[\sum_{i=0}^{\left\lceil\ln N\right\rceil}\left\lceil\left(\frac{N}{e^i}\right)^{\frac{1}{k}}\right\rceil
    <
    \left\lceil\ln N\right\rceil+\sum_{i=0}^\infty\left(\frac{N}{e^i}\right)^{\frac{1}{k}}
    =
    \left\lceil\ln N\right\rceil+\frac{N^{\frac{1}{k}}}{1-e^{-\frac{1}{k}}}
    \leq
    \left\lceil\ln N\right\rceil+2kN^{\frac{1}{k}}
    \leq
    3kN^{\frac{1}{k}}+1~,\]
where we used the fact that $k\cdot N^{\frac{1}{k}}\geq\ln N$ for every $k$. Thus, $Z=\left\lceil4kN^{\frac{1}{k}}\right\rceil$ colors are enough for the network decomposition $f$ to be well-defined.

Finally, notice that each ball $B_{G_{\sigma,j-1}}(u_{\sigma,j},r_{\sigma,j})$ that we colored by $\sigma$, for every $\sigma$ and $j$, is a connected component in $L[f^{-1}(\sigma)]$, since neighboring vertices of this ball are immediately removed from $G_{\sigma,j}$ (as they are in the padded ball $B_{G_{\sigma,j-1}}(u_{\sigma,j},r_{\sigma,j}+1)$), and are not colored by $\sigma$. As $r_{\sigma,j}$ is always at most $k-1$, we conclude that the radius of the network decomposition $f$ is at most $k-1$.
    
\end{proof}

\section{Neighborhood Covers for General Graphs} \label{app:NCForGeneral}

Recall Theorem \ref{thm:LargeRadiusCoversForPathSeparable}, that provides neighborhood and pairwise covers to path-separable graphs. 
Clearly, a general $n$-vertex graph $G=(V,E)$ is also an $n$-vertex-separable graph. By Theorem \ref{thm:LargeRadiusCoversForPathSeparable}, it has an $O(kn^{\frac{1}{k}}\log n)$-layered strong $(\Delta,2k-1)$-pairwise cover, and a strong $O(kn^{\frac{1}{k}}\log n)$-layered $\left(\Delta,4k-2\right)$-neighborhood cover. In this section, we show that for neighborhood covers for general graphs, one can avoid a factor of $\frac{\log n}{k}$ in the number of layers, and a factor of $2$ in the radius blow-up, and obtain an $O(kn^{\frac{1}{k}})$-layered strong $(\Delta,2k-1)$-neighborhood cover. Hence, this result yields Item $1$ in Theorem \ref{thm:KnownNeighborhoodCovers} by \cite{AP90a}. We bring here the proof for completeness. The proof of this theorem is essentially the same proof as of Lemma \ref{lemma:NDtoPCandNC} (using the network decomposition from Theorem \ref{thm:LSNetworkDecomposition}). The difference is that we now take advantage of the fact that after only one recursive layer the graph becomes empty, and the fact that the vertices of the path-clusters graph are all $\Delta$-balls in the original graph $G$. For comparison, in the proof of Lemma \ref{lemma:NDtoPCandNC}, the vertices of the path-clusters graph $L$ in lower levels of the recursion are not necessarily full $\Delta$-balls in $G$.

\begin{theorem*}[Item $1$ in Theorem \ref{thm:KnownNeighborhoodCovers}]
    Any $n$-vertex undirected weighted graph $G=(V,E)$ admits an $O(kn^{\frac{1}{k}})$-layered strong $(\Delta,2k-1)$-neighborhood cover, for any choice of a real parameter $\Delta>0$ and an integer parameter $k>0$.
\end{theorem*}

\begin{proof}

Consider the path-clusters graph $L=(V_L,E_L)$ of $G$ with respect to $S=V$, $\Delta$ and $\eta=0$. The vertices of $L$ are clusters in $G$, which are exactly the $\Delta$-balls $V_L=\{B_G(u,\Delta)\;|\;u\in V\}$. Two balls in $V_L$ are adjacent in $L$ if and only if they intersect in $G$. By Theorem \ref{thm:LSNetworkDecomposition}, there is an $(O(kn^{\frac{1}{k}}),k-1)$-network decomposition $f:V_L\rightarrow\{1,2,...,Z\}$ (where $Z=O(kn^{\frac{1}{k}})$).

For each color $c\in\{1,2,...,Z\}$ we define a partition $\Pi^c$ in the same way as in the proof of Lemma \ref{lemma:NDtoPCandNC}. Namely, every connected component $L'$ of $L[f^{-1}(c)]$ defines a cluster $\bar{\mathcal{C}}_{L'}=\bigcup_{C\in V_{L'}}C$, and each vertex of $V$ that is not in any of these clusters $\bar{\mathcal{C}}_{L'}$ serves as a cluster by itself. The definition of the path-clusters graph $L$ implies that $\Pi^c$ is indeed a partition of $G$. Moreover, note that each cluster $\bar{\mathcal{C}}_{L'}$ is a union of $\Delta$-balls, which form a cluster in $L$ with radius at most $k-1$. That is, there is a $\Delta$-ball $B\in V_{L'}$ such that $d_{L'}(B,B')\leq k-1$ for every $B'\in V_{L'}$. Thus, the distance of every $V$-vertex in $\bar{\mathcal{C}}_{L'}$ from the center $u$ of $B$ is at most
\[\Delta+(k-1)\cdot2\Delta=(2k-1)\Delta~.\]
We conclude that the partition $\Pi^c$ has strong radius at most $(2k-1)\Delta$.

We finally define
\[\mathcal{C}=\Pi^1\cup\Pi^2\cup\cdots\cup\Pi^Z~.\]
By definition, $\mathcal{C}$ is a $Z$-layered clustering, where $Z=O(kn^{\frac{1}{k}})$. We also already proved that the clusters in $\mathcal{C}$ have strong radius of at most $(2k-1)\Delta$. Lastly, note that for every $u\in V$, the $\Delta$-ball $B_G(u,\Delta)$ is a vertex of $L$, and therefore has a color $c\in\{1,2,...,Z\}$. In the partition $\Pi^c$, the cluster/ball $B_G(u,\Delta)$ forms one of the clusters $\bar{\mathcal{C}}_{L'}$ (for the connected component $L'$ of $L[f^{-1}(c)]$), and in particular, we have $B_G(u,\Delta)\subseteq\bar{\mathcal{C}}_{L'}\in\Pi^c\subseteq\mathcal{C}$.
    
\end{proof}

An alternative proof can be derived from Theorem \ref{thm:LSNetworkDecomposition}.
Let ${\cal G} = ({\cal V},{\cal E})$ be the intersection graph of $\Delta$-balls in $G$, i.e., its  vertex set is ${\cal V} = \{B_G(u,\Delta) \mid u \in V \}$  and edge set ${\cal E} = \{\{B_G(u,\Delta),B_G(v,\Delta)\} \mid B_G(u,\Delta) \cap B_G(v,\Delta) \neq \emptyset\}$. 
Build an $(O(k n^{1/k}),k-1)$-network decomposition  ${\cal P}$ for this graph. For each cluster $C$ of the decomposition, let
$$\hat{C} = \bigcup_{B_G(u,\Delta) \in C} B_G(u,\Delta)$$ be a cluster of our neighborhood cover.

Each color class of the decomposition ${\cal P}$ defines a single layer of the cover 
$$\hat{\cal C} = \{\hat{C} = \bigcup_{B_G(u,\Delta) \in C} B_G(u,\Delta) \mid C \in {\cal P}\}~.$$
Indeed, for two distinct clusters $C \neq C'$ of ${\cal P}$ with the same color, there is no edge in ${\cal G}$ between a vertex in $C$ and a vertex in $C'$, i.e., for any $B_G(u,\Delta) \in C$ and $B_G(u',\Delta) \in C'$, we have
$B_G(u,\Delta) \cap B_G(u',\Delta) = \emptyset$. Thus, the corresponding clusters $\hat{C}$ and $\hat{C'}$ do not intersect.

Also, for any $\Delta$-ball $B_G(u,\Delta)$ in $G$, there exists a cluster $C \in {\cal P}$ with $B_G(u,\Delta) \in C$. Thus, there is also a cluster $\hat{C} \in \hat{\cal C}$ that corresponds to $C$, such that $B_G(u,\Delta) \subseteq \hat{C}$.

Finally, consider a cluster $\hat{C} \in \hat{\cal C}$, and let $C \in {\cal P}$ be its corresponding cluster in the network decomposition ${\cal P}$. Suppose that $C$ is centered  around $B_G(u,\Delta)$, for some vertex $u\in V$.
Then $Rad_{\cal G}(C,B_G(u,\Delta)) \le k-1$, i.e.,
$$Rad_G(\hat{C},u) \le \Delta + 2\Delta(k-1) = \Delta(2k-1)~.$$
Hence $\hat{\cal C}$ is an $O(k n^{1/k})$-layered $(\Delta,2k-1)$-neighborhood cover for $G$, as desired.

\section{Missing Proofs}\label{sec:MissingProofs}

Next we provide the proof of Lemma \ref{lemma:PDtoNC}:

\Proof-lmPDtoNC

\end{document}